\documentclass[reprint, twocolumn, amsmath, amssymb, aps, prl, superscriptaddress]{revtex4-2}
\usepackage[utf8]{inputenc}
\usepackage{amsthm,mathtools,bm}
\usepackage{physics}
\usepackage{graphicx}
\usepackage[colorlinks]{hyperref}
\hypersetup{linkcolor=magenta,urlcolor=blue,citecolor=blue}

\newtheorem{theorem}{Theorem}

\newcommand{\cE}{\mathcal{E}}
\newcommand{\cH}{\mathcal{H}}

\newcommand{\cP}{\mathcal{P}}
\newcommand{\cS}{\mathcal{S}}

\newcommand{\cG}{\mathsf{G}}
\newcommand{\Fmat}{\bm{F}}
\newcommand{\FQ}{F_{\mathrm{Q}}}
\newcommand{\Var}{\operatorname{Var}}
\newcommand{\Cov}{\operatorname{Cov}}
\newcommand{\MSE}{\operatorname{MSE}}

\newcommand{\id}{\mathbb{I}}

\begin{document}

\title{Preparation Incompatibility in Multiparameter Quantum Metrology}

\author{Hai Wang}
\affiliation{School of Mathematics and Statistics, Nanjing University of Science and Technology, Nanjing 210094, Jiangsu, China}
\author{Xingze Qiu}
\email{xingze@tongji.edu.cn}
\affiliation{School of Physics Science and Engineering, Tongji University, Shanghai 200092, China}

\date{\today}

\begin{abstract}
A mixed quantum probe admits many pure-state decompositions. For one phase, erasing the record of a suitable decomposition loses no sensitivity. For multiple commuting phases, different directions need not share a lossless decomposition, an obstruction we call preparation incompatibility. We define a gap from the minimum quantum Fisher information matrix (QFIM) trace loss upon erasure. For independently prepared probes with locally estimable relative phases, a positive gap guarantees that record-conditioned single-copy readouts beat any unrecorded collective strategy. Under local unbiasedness, this holds for every pure decomposition, sample size, and positive-definite cost, and is asymptotically necessary. At any rank, the gap vanishes precisely when all symmetric logarithmic derivative commutators vanish once projected onto the support. With one mode per path, rank at least three ensures a positive gap for estimable phases. Under partial erasure, full-rank probes sharing identical populations and QFIMs can reverse source selection between optimized preparation and universal worst-case guarantees. In multimode interferometers, retaining Fourier labels at a fraction inverse to the path count still beats the collective limit by a finite factor. These results show why mixed-state source characterization must extend beyond the QFIM and how classical records can replace entangling detection.
\end{abstract}

\maketitle

{\it Introduction}---Simultaneous multiparameter estimation is a central task in quantum metrology \cite{Helstrom1976,Holevo1982,YuenLax1973,BraunsteinCaves1994,Giovannetti2011,TothApellaniz2014,PezzeRMP2018,Szczykulska2016,Liu2019,SidhuKok2020,DemkowiczDobrzanski2020}, underpinning multiport interferometry \cite{Pezze2017,Gessner2018,Polino2020,Valeri2020}, phase imaging \cite{Humphreys2013}, and distributed sensing \cite{Proctor2018,Ge2018}. For pure probes with commuting generators, single-copy readouts saturate an invertible quantum Fisher information matrix (QFIM) at a calibrated operating point \cite{Matsumoto2002,Pezze2017}. Practical probes are often mixed due to loss or decoherence \cite{Escher2011,Demkowicz2012,Modi2011}, where the QFIM alone does not fix attainable precision \cite{DemkowiczDobrzanski2020}. Optimal measurements for distinct parameters can conflict and separate single-copy from collective limits \cite{GillMassar2000,Ragy2016,Albarelli2019,Yang2019,YangCMP2019,ChenChenYuan2022,Conlon2025,Das2025,Mi2025,YangImaiPezze2026,ImaiYangPezze2026,WangChenYuan2026,Yung2026}, alongside uncertainty tradeoffs \cite{Ozawa2004,Branciard2013Tradeoff,Ozawa2014Mixed,LuWang2021,Chen2024} and Bayesian analyses \cite{Rubio2020,ABR2026,ACR2026}. Related work addresses probe and control incompatibility across distinct inputs or dynamics \cite{RandomSensing2022,Hu2024Control} and environment monitoring \cite{Albarelli2018Monitoring}.

A fixed mixed probe also has a preparation freedom at the source. By the Schr\"odinger-HJW theorem \cite{Schroedinger1936,Gisin1989,HJW1993,NielsenChuang2010}, any mixed state $\rho$ admits infinitely many pure-state decompositions, each realized by measuring a purifying environment. If the source records the branch label $i$ on each trial, the receiver can adapt local readouts to $i$, even though its distribution carries no information about the encoded phases. For one generator, the variance-roof theorem of T\'oth, Petz, and Yu \cite{TothPetz2013,Yu2013} guarantees a decomposition whose label can be erased without loss. For multiple commuting generators, however, lossless decompositions for different directions need not coincide \cite{Xu2021Preprint,Xu2022,TothFroewis2022,KudoTajima2023,TothSpin2026}. Does discarding the record then impose an unavoidable precision penalty across every pure realization of $\rho$, even against collective measurements? It is equally unclear whether the reduced-state QFIM suffices to diagnose this effect and guide source selection.

Here we develop an operational theory of \emph{preparation incompatibility} resolving both questions. We measure this obstruction by the smallest QFIM trace loss upon record erasure. Whenever this minimum loss is positive, single-copy readouts conditioned on the record beat every unrecorded collective strategy across all pure decompositions, already at finite sample size under local unbiasedness. To test this obstruction without ensemble optimization, we prove an exact arbitrary-rank relation linking it to symmetric logarithmic derivative (SLD) commutators projected onto the probe support. With one mode per path, this relation shows that any probe of rank at least three with estimable phases guarantees a strict record-assisted gain. We further show that full-rank probes with identical populations and QFIMs can reverse source selection under partial erasure. In multimode interferometers, retaining a vanishing fraction of labels still beats collective detection by a finite factor. Our results establish when classical records must be preserved and how state preparation, record retention, and local readouts should be designed jointly.

{\it Preparation records and incompatibility}---Consider a $d$-dimensional probe $\rho$ and a finite projection-valued measure (PVM) $\cP=\{P_n\}_{n=1}^N$ ($N\geq 2$, $P_n\neq 0$) partitioning the Hilbert space $\cH$ into $N$ orthogonal phase sectors with populations $p_n=\Tr(\rho P_n)$. Removing the unobservable global phase leaves $m=N-1$ relative-phase coordinates spanned by zero-sum vectors in $\mathbb{R}^N$. Choosing an orthonormal basis $\{\bm{\xi}_\alpha\}_{\alpha=1}^m$ of this subspace defines commuting simplex generators $H_\alpha=\sum_n\xi_{\alpha n}P_n$, collected as $\bm{H}_{\cP}\equiv(H_1,\ldots,H_m)$, and unitary encoding $U_{\bm{\theta}}={\rm exp}(-i\sum_\alpha\theta_\alpha H_\alpha)$. In these coordinates, the unweighted local squared error equals the sum of squared errors over all unordered pairwise phase differences divided by $N$, whereas referencing all phases to one path induces an anisotropic cost \cite{Gorecki2022} [Sec.~S1 of the Supplemental Material (SM)~\cite{OurSM}]. Around a calibrated operating point $\bm{\theta}_0=\bm{0}$, each Hermitian SLD $L_\alpha$ solves $\{\rho,L_\alpha\}/2=-i[H_\alpha,\rho]$. The unrecorded QFIM $\Fmat\equiv\Fmat(\rho)$ then has entries $F_{\alpha\beta}=\Tr(\rho\{L_\alpha,L_\beta\})/2$ \cite{Helstrom1976,BraunsteinCaves1994,Liu2019}.

Suppose the source prepares $\rho$ independently on each trial by drawing label $i$ with known phase-independent probability $w_i>0$ from a known pure decomposition $\cE=\{w_i,|\psi_i\rangle\}$ ($\rho=\sum_i w_i|\psi_i\rangle\langle\psi_i|$), storing $i$ in an orthogonal classical register $R$. Retaining $R$ identifies the pure branch before readout, whereas tracing out $R$ recovers the unrecorded state $\rho_{\bm{\theta}}\equiv U_{\bm{\theta}}\rho U_{\bm{\theta}}^\dagger$ (Sec.~S1 of the SM~\cite{OurSM}). Because $w_i$ is phase independent and each pure branch has QFIM $4\Cov_{\psi_i}(\bm{H}_{\cP})$, the recorded QFIM equals $\Fmat_{\cE}=\sum_i w_i\Fmat(|\psi_i\rangle\langle\psi_i|)$. With total generator covariance $\bm{V}=\Cov_\rho(\bm{H}_{\cP})$ and branch means $\bm{h}_i=\langle\psi_i|\bm{H}_{\cP}|\psi_i\rangle$, the law of total covariance separates the fixed budget $\bm{V}$ into within-branch quantum fluctuations and between-branch classical spread, $\Fmat_{\cE}=4[\bm{V}-\Cov_{i\sim w}(\bm{h}_i)]$ (Secs.~S1 and S3 of the SM~\cite{OurSM}). Decompositions whose branches carry more dispersed generator means therefore retain less quantum sensitivity. By QFIM monotonicity under tracing out $R$, record erasure incurs a positive-semidefinite loss $\bm{D}_{\cE}\equiv\Fmat_{\cE}-\Fmat\succeq 0$ \cite{AlipourRezakhani2015,YadinFadelGessner2021}, whose trace $\delta F_{\cE}\equiv\Tr\bm{D}_{\cE}$ is invariant under orthogonal changes of relative-phase basis. Minimizing this trace loss over all pure decompositions defines the \emph{preparation incompatibility gap},
\begin{equation}
 \Delta_{\cP}(\rho)\equiv\frac{1}{4}\min_{\cE}\delta F_{\cE}
 =\frac{1}{4}\min_{\cE}\Tr(\Fmat_{\cE}-\Fmat)\geq 0,
 \label{eq:erasure-main}
\end{equation}
attained by a finite ensemble via compactness (Sec.~S1 of the SM~\cite{OurSM}). Since $\bm{D}_{\cE}\succeq 0$, vanishing trace forces $\Fmat_{\cE}=\Fmat$. Thus $\Delta_{\cP}(\rho)=0$ means $\rho$ admits a common QFIM-lossless preparation, whereas $\Delta_{\cP}(\rho)>0$ means every pure preparation loses sensitivity in at least one direction upon record erasure.

This obstruction follows directly from the single-generator variance-roof theorem \cite{TothPetz2013,Yu2013}. For any pure state $\ket{\psi}$ with sector populations $q_n(\psi)=\mel{\psi}{P_n}{\psi}$, the directional QFI equals $4\Var_\psi(H_\alpha)$. Summing $\Var_\psi(H_\alpha)$ over all $m$ orthonormal directions yields $\Tr\Fmat(\dyad{\psi})/4=\sum_{n=1}^N\Var_\psi(P_n)=L(\bm{q}(\psi))$, where $L(\bm{q})\equiv 1-\sum_{n=1}^N q_n^2$ is the linear entropy \cite{HarremoesTopsoe2001}. Equation~\eqref{eq:erasure-main} therefore splits into a shared convex roof minus the sum of single-direction variance roofs,
\begin{equation}
\begin{aligned}
 T_{\cP}(\rho)&\equiv\frac{1}{4}\Tr\Fmat=\sum_{\alpha=1}^m\min_{\cE}\sum_i w_i\Var_{\psi_i}(H_\alpha),\\
 C_{\cP}(\rho)&\equiv\min_{\cE}\sum_i w_i L\qty(\bm{q}(\psi_i)),
\end{aligned}
\label{eq:gap-def}
\end{equation}
so that $\Delta_{\cP}(\rho)=C_{\cP}(\rho)-T_{\cP}(\rho)$ (Sec.~S1 of the SM~\cite{OurSM}). Each phase direction admits a lossless preparation individually, yet those preparations need not coincide. Although the inequivalence of shared and separate variance roofs appeared in coherence and uncertainty studies \cite{LuMaZhang2020,LiEtAl2021,Xu2021Preprint,Xu2022,TothFroewis2022,ZhaoZhangFei2022,KudoTajima2023,TothSpin2026,Bischof2019,Losada2022,Cui2023}, here we establish its operational estimation consequences when preparation records are accessible. While $\Delta_{\cP}$ vanishes for pure states, states block-diagonal across $\cP$, and all two-sector models ($N=2$), three sectors already admit a positive gap $\Delta_{\cP}>0$.

Preparation timing also gives $\Delta_{\cP}(\rho)$ a direct scalar meaning. Draw a unit direction $\bm{c}\in\mathbb{R}^m$ isotropically and independently of $i$, encode an unknown scalar amplitude $\theta$ via $\sum_{\alpha=1}^m c_\alpha H_\alpha$, and announce $\bm{c}$ to the receiver before local readout. Retaining $i$ yields directional QFI gain $\delta\FQ(\cE,\bm{c})=\bm{c}^{\mathsf T}\bm{D}_{\cE}\bm{c}\geq 0$. If $\bm{c}$ is revealed before preparation, choosing a $\bm{c}$-adapted decomposition eliminates the loss completely. If $\cE$ must be fixed beforehand, isotropy $\mathbb{E}_{\bm{c}}[\bm{c}\bm{c}^{\mathsf T}]=\id_m/m$ gives (Sec.~S1 of the SM~\cite{OurSM})
\begin{equation}
\begin{aligned}
 \mathbb{E}_{\bm{c}}\Bigl[\min_{\cE}\delta\FQ(\cE,\bm{c})\Bigr]&=0\quad(\text{direction-early}),\\
 \min_{\cE}\mathbb{E}_{\bm{c}}\bigl[\delta\FQ(\cE,\bm{c})\bigr]&=\frac{4\Delta_{\cP}(\rho)}{N-1}\quad(\text{direction-late}).
\end{aligned}
\label{eq:early-vs-late-comparison}
\end{equation}
A strictly positive average gain persists for any direction distribution spanning $\mathbb{R}^m$, distinguishing this fixed-state obstruction from probe incompatibility across distinct pure inputs \cite{RandomSensing2022}.

{\it Universal precision advantage}---We now turn from scalar estimation along an announced direction to \emph{simultaneous} local estimation of all $m=N-1$ relative phases around $\bm{\theta}_0=\bm{0}$ over $\nu$ independent probe uses, evaluated by the scaled weighted risk $\nu\Tr[\bm{W}\,\MSE_\nu(\hat{\bm{\theta}})]$ for $\bm{W}\succ 0$ \cite{Holevo1982,Ragy2016,DemkowiczDobrzanski2020,Gorecki2022}. All estimators are restricted to be locally unbiased at $\bm{0}$, averaged jointly over labels and outcomes in the recorded model. Finite locally unbiased risk for all relative phases requires $\Fmat\succ 0$, which holds if and only if the coherence graph $\cG(\rho,\cP)$ (connecting sectors $n\neq k$ whenever $P_n\rho P_k\neq 0$) is connected, ensuring that no sector subset can shift in phase without altering $\rho_{\bm{\theta}}$ (Sec.~S2 of the SM~\cite{OurSM}). Let $c_0^{(\nu)}(\bm{W})$ denote the scaled risk of any unrecorded strategy at finite $\nu$. Let $c_{\mathrm{coll}}(\rho,\bm{W})$ and $c_{\mathrm{sep}}(\rho,\bm{W})$ denote the asymptotic infima over collective measurements on $\rho_{\bm{\theta}}^{\otimes\nu}$ and over adaptive single-copy readouts, respectively; unless stated otherwise, omitting $\bm{W}$ denotes $\bm{W}=\id_m$.

When label $i$ of a known decomposition $\cE$ is retained, commutativity of $\{H_\alpha\}$ makes the phase derivatives on each pure branch $|\psi_i\rangle$ have purely real inner products. Branch-conditioned projective readouts with outcomes $x$ therefore saturate $\Fmat(|\psi_i\rangle\langle\psi_i|)$ \cite{Matsumoto2002,Pezze2017}. Even when individual branch QFIMs are singular, the joint logarithmic derivative $\bm{s}(i,x)$ of the outcome probabilities at $\bm{0}$ has covariance and response Jacobian $\Fmat_{\cE}\succ 0$. Rescaling the sample-mean score by $\Fmat_{\cE}^{-1}$ thus attains $c_{\mathrm{record}}(\cE,\bm{W})=\Tr(\bm{W}\Fmat_{\cE}^{-1})$ at every $\nu\geq 1$ (Sec.~S2 of the SM~\cite{OurSM}). Conversely, every locally unbiased unrecorded strategy obeys $c_0^{(\nu)}(\bm{W})\geq\Tr(\bm{W}\Fmat^{-1})$ \cite{Helstrom1976,Holevo1982}. Because matrix inversion reverses $\Fmat_{\cE}\succeq\Fmat\succ 0$, a positive trace gain $\Tr\bm{D}_{\cE}\geq 4\Delta_{\cP}(\rho)>0$ makes $\Fmat^{-1}-\Fmat_{\cE}^{-1}$ positive semidefinite and nonzero, strictly lowering the risk for every positive-definite weight matrix.

\begin{theorem}[Universal multiparameter precision advantage]
\label{thm:mse-guarantee}
Let $\rho$ have a connected coherence graph $\cG(\rho,\cP)$ so that $\Fmat\succ 0$ with largest eigenvalue $\alpha_{\max}\equiv\lambda_{\max}(\Fmat)>0$, and let $\bm{W}\succ 0$ have smallest eigenvalue $\lambda_{\min}(\bm{W})>0$.
(i) For every known pure-state decomposition $\cE$ of $\rho$, every $\nu\geq 1$, and any locally unbiased unrecorded strategy $c_0^{(\nu)}(\bm{W})$, including arbitrary collective measurements on $\rho_{\bm{\theta}}^{\otimes\nu}$, record-conditioned single-copy estimation satisfies
\begin{equation}
\begin{aligned}
 &c_0^{(\nu)}(\bm{W})-c_{\mathrm{record}}(\cE,\bm{W}) \\
 \geq&\Tr\bigl[\bm{W}(\Fmat^{-1}-\Fmat_{\cE}^{-1})\bigr]
 \geq\frac{4\lambda_{\min}(\bm{W})\Delta_{\cP}(\rho)}{\alpha_{\max}\bigl[\alpha_{\max}+4\Delta_{\cP}(\rho)\bigr]}.
\end{aligned}
\label{eq:mse-guarantee}
\end{equation}
The same lower bound holds asymptotically.
(ii) For the asymptotic locally unbiased collective risk $c_{\mathrm{coll}}(\rho,\bm{W})$, a positive preparation gap is necessary and sufficient for universal strict improvement,
\begin{equation}
 \Delta_{\cP}(\rho)>0\iff c_{\mathrm{coll}}(\rho,\bm{W})>c_{\mathrm{record}}(\cE,\bm{W})\quad\forall\,\cE.
 \label{eq:mse-iff}
\end{equation}
\end{theorem}

Integrating $\dd(\Fmat+t\bm{D}_{\cE})^{-1}/\dd t$ on $[0,1]$ and bounding $\lambda_{\max}(\Fmat+t\bm{D}_{\cE})\leq\alpha_{\max}+t\delta$ ($\delta=\Tr\bm{D}_{\cE}\geq 4\Delta_{\cP}$) proves Eq.~\eqref{eq:mse-guarantee}. For the converse in Eq.~\eqref{eq:mse-iff}, $\Delta_{\cP}=0$ gives a lossless ensemble and, by Theorem~\ref{thm:zerogap} below, weak commutativity $\Tr(\rho[L_\alpha,L_\beta])=0$. An arbitrary-rank Gaussian-pointer measurement then attains $\Tr(\bm{W}\Fmat^{-1})$ asymptotically, complementing full-rank results \cite{KahnGuta2009,Yamagata2013,YangCMP2019,Fujiwara2023} (Sec.~S2 of the SM~\cite{OurSM}). At full rank, zero gap forces commuting SLDs, so this equivalence holds at every finite $\nu$ against collective measurements. Positive definiteness $\bm{W}\succ 0$ is necessary, because targeting one combination $\bm{a}^{\mathsf T}\bm{\theta}$ under unknown nuisance phases always admits a lossless decomposition along $\Fmat^{-1}\bm{a}$ with zero variance gain \cite{SuzukiYangHayashi2020} (Sec.~S2 of the SM~\cite{OurSM}).

Concretely, consider a three-path interferometer ($N=3$, $P_n=\dyad{n}$) with the rank-two probe $\rho_*=(\id_3-\dyad{s_3})/2$, where $\ket{s_d}=d^{-1/2}\sum_{n=1}^d\ket{n}$. Here $\Delta_{\cP}(\rho_*)=1/6$ and $\Fmat=(2/3)\id_2$. Weak commutativity gives $c_{\mathrm{coll}}(\rho_*)=\Tr\Fmat^{-1}=3$, while $c_{\mathrm{sep}}(\rho_*)=6$ (Secs.~S5 and S6 of the SM~\cite{OurSM}). Across all pure decompositions, $3/2\leq c_{\mathrm{record}}(\cE)\leq 9/4<3<6$ (Table~S4 of the SM~\cite{OurSM}). Equally mixing a real orthonormal basis of $\operatorname{supp}\rho_*$ ($\cE_{\mathrm{worst}}$) attains $9/4$, already $25\%$ below $c_{\mathrm{coll}}=3$ and saturating the asymptotic bound in Eq.~\eqref{eq:mse-guarantee}. Equally mixing the two Fourier modes orthogonal to $\ket{s_3}$ ($\cE_{\mathrm{F}}$) attains $c_{\mathrm{best}}(\rho_*)=3/2$. Both sources send one classical bit per shot. Yet the Fourier branches populate all paths equally, keeping the full budget $4\bm{V}=(4/3)\id_2$, whereas the real branches have unequal populations and split the QFIM eigenvalues into $4/3$ and $2/3$.

{\it Origin of preparation incompatibility}---We now diagnose preparation incompatibility directly from $\rho$ and $\cP$ without ensemble optimization. Let $\cS=\operatorname{supp}\rho$ have projector $P_{\cS}$ and restricted state $\rho_{\cS}=P_{\cS}\rho P_{\cS}$. Writing any pure decomposition as $\sqrt{w_i}|\psi_i\rangle=\sqrt{\rho}|u_i\rangle$ with $\sum_i|u_i\rangle\langle u_i|=P_{\cS}$ in $\cS$, each sector defines a Hermitian \emph{Yu operator} $Y_n$ on $\cS$ solving $\{\rho_{\cS},Y_n\}/2=\sqrt{\rho}\,P_n\sqrt{\rho}$ \cite{Yu2013}. Because $w_i q_n(\psi_i)=\operatorname{Re}\langle u_i|\rho Y_n|u_i\rangle$, completing the square yields $\delta F_{\cE}/4=\sum_{i,n}\|\sqrt{\rho}[Y_n-q_n(\psi_i)P_{\cS}]|u_i\rangle\|^2$. A lossless decomposition therefore exists if and only if all $\{Y_n\}$ share a common eigenbasis on $\cS$, recovering Xu's commutation test \cite{Xu2021Preprint,Xu2022}. Forming $Y(H_\alpha)\equiv\sum_n\xi_{\alpha n}Y_n$ links this preparation test directly to the SLDs at arbitrary rank (Sec.~S3 of the SM~\cite{OurSM}).

\begin{theorem}[Lossless preparation and partial SLD commutativity]
\label{thm:zerogap}
For every quantum state $\rho$ with support projector $P_{\cS}$ and every finite PVM $\cP=\{P_n\}_{n=1}^N$, let $K_{\alpha\beta}\equiv[Y(H_\alpha),Y(H_\beta)]$. Then
\begin{equation}
 \{\rho_{\cS},K_{\alpha\beta}\}
 =-\frac{1}{2}\rho_{\cS}^{1/2}\bigl(P_{\cS}[L_\alpha,L_\beta]P_{\cS}\bigr)\rho_{\cS}^{1/2}.
 \label{eq:sld-yu-operator-id}
\end{equation}
Hence these three conditions are equivalent,
\begin{equation}
\begin{aligned}
 \Delta_{\cP}(\rho)=0
 &\iff [Y_n,Y_k]=0\quad\forall\,n,k\text{ on }\cS\\
 &\iff P_{\cS}[L_\alpha,L_\beta]P_{\cS}=0\quad\forall\,\alpha,\beta.
\end{aligned}
\label{eq:zerogap-main}
\end{equation}
At full rank ($P_{\cS}=\id$), these conditions are equivalent to single-copy joint attainability of the QFIM $\Fmat$ \cite{Yang2019}.
\end{theorem}

To prove Eq.~\eqref{eq:sld-yu-operator-id}, introduce $A_\alpha\equiv L_\alpha+2iH_\alpha$. Since the SLD equation fixes $L_\alpha=-2iH_\alpha$ on transitions from $\cS$ to $\ker\rho$, $A_\alpha$ preserves $\cS$ with zero kernel leakage and restricts on $\cS$ to $2i\rho_{\cS}^{1/2}Y(H_\alpha)\rho_{\cS}^{-1/2}$. Taking the skew-Hermitian part of $P_{\cS}[A_\alpha,A_\beta]P_{\cS}$ yields Eq.~\eqref{eq:sld-yu-operator-id} via $[H_\alpha,H_\beta]=0$. Here $[L_\alpha,L_\beta]$ must be formed on $\cH$ before projection, because virtual transitions through $\ker\rho$ can contribute even when $P_{\cS}L_\alpha P_{\cS}=0$, as at $\rho_*$. At deficient rank, partial commutativity alone does not ensure exact single-copy QFIM saturation \cite{Conlon2025,YangImaiPezze2026,ImaiYangPezze2026}. Consistent with Uhlmann-curvature geometry \cite{Uhlmann1986,MatsumotoParallel1997,DittmannUhlmann1999,Carollo2018,Carollo2019,HouGuo2026,Ge2026}, Eq.~\eqref{eq:sld-yu-operator-id} separates weak commutativity $\Tr(\rho[L_\alpha,L_\beta])=0$ (asymptotic collective attainability) from operator-level vanishing on $\cS$ (lossless preparation). Microscopically, unequal eigenvalues scale off-diagonal elements of $P_n$ in $Y_n$ by $2\sqrt{\mu_j\mu_k}/(\mu_j+\mu_k)<1$, while rank deficiency removes transitions through $\ker\rho$, breaking $[P_n,P_k]=0$. Real-analyticity then gives $\Delta_{\cP}(\rho)>0$ for almost every full-rank state at $N\geq 3$ (Sec.~S3 of the SM~\cite{OurSM}).

For rank-one phase sectors ($P_n=\dyad{n}$), this test gives a complete classification (Sec.~S3 of the SM~\cite{OurSM}). Whenever $\cG(\rho,\cP)$ is connected, $\Delta_{\cP}(\rho)=0$ holds if and only if $\rho$ is pure or rank two with support spanned by two vectors on disjoint path sets, equivalently $\operatorname{rank}(\bm{V}-\Fmat/4)\leq 1$. Indeed, for the linearly independent branches $|\psi_i\rangle$ from a common eigenbasis of $\{Y_n\}$ with amplitudes $z_{ni}=\langle n|\psi_i\rangle$, the defining equation of $Y_n$ yields $2z_{ni}^*z_{nj}=(|z_{ni}|^2+|z_{nj}|^2)\langle\psi_i|\psi_j\rangle$. Connectivity forces $z_{ni}\neq 0$ and $\langle\psi_i|\psi_j\rangle\neq 0$. Dividing by $|z_{ni}||z_{nj}|$ gives $\cosh(\ln|z_{ni}|-\ln|z_{nj}|)=1/|\langle\psi_i|\psi_j\rangle|$, so log-amplitude distances are independent of path $n$. After rephasing, each row of logarithms differs from the first by a shift and optional reflection, leaving at most two path profiles. By Theorem~\ref{thm:mse-guarantee}, every locally estimable rank-one probe of rank at least three has $\Delta_{\cP}(\rho)>0$ and guarantees a strict record-assisted gain over collective readout.

Directly computable bounds bracket $\Delta_{\cP}(\rho)$ for any sector rank. Let $\mu_{\min}^+$ be the smallest positive eigenvalue of $\rho$ and define the commutator certificate $B_{\cP}(\rho)\equiv(\mu_{\min}^+/4)\sum_{n<k}\|[Y_n,Y_k]\|_{\mathrm{HS}}^2$. Residual bounds and a square-root decomposition with Wigner-Yanase skew information \cite{WignerYanase1963} yield, for $L(\bm{p})>0$ (Sec.~S4 of the SM~\cite{OurSM}),
\begin{equation}
\begin{aligned}
 B_{\cP}(\rho)\leq\Delta_{\cP}(\rho)
 &\leq T_{\cP}(\rho)\qty[1-\frac{T_{\cP}(\rho)}{L(\bm{p})}]\\
 &\leq\frac{L(\bm{p})}{4}\leq\frac{N-1}{4N}.
\end{aligned}
\label{eq:universal-sandwich}
\end{equation}
Since $B_{\cP}(\rho)>0\iff\Delta_{\cP}(\rho)>0$, replacing $\Delta_{\cP}$ by $B_{\cP}$ in Eq.~\eqref{eq:mse-guarantee} certifies a quantitative finite-sample risk reduction directly from $\rho$ and $\cP$.

{\it What the unrecorded QFIM misses}---For connected rank-one sectors, $(\bm{p},\Fmat)$ determines whether $\Delta_{\cP}$ vanishes via $\operatorname{rank}(\bm{V}-\Fmat/4)\leq 1$, yet fixes neither its magnitude nor operational thresholds. Consider the permutation-symmetric family $\rho_v=[(1-v)/d]\id_d+v\dyad{s_d}$ ($-1/(d-1)\leq v\leq 1$) with rank-one sectors. At $d=3$, the full-rank probes $\rho_{-2/5}$ and $\rho_{1/2}$ share identical $p_n=1/3$, $\Fmat=(2/5)\id_2$, $c_{\mathrm{coll}}=5$, and $c_{\mathrm{best}}\equiv\min_{\cE}c_{\mathrm{record}}=3/2$. Yet our all-$d$ symmetric convex roof (Sec.~S6 of the SM~\cite{OurSM}; cf.\ Refs.~\cite{VollbrechtWerner2001,RungtaCaves2003,Benatti2003,Hellmund2013}) yields $\Delta_{\cP}(\rho_{-2/5})\approx 0.0190$ versus $\Delta_{\cP}(\rho_{1/2})=1/270\approx 0.00370$. Combining Eq.~\eqref{eq:mse-guarantee} with permutation symmetrization places their worst-case recorded risks $c_{\mathrm{worst}}\equiv\max_{\cE}c_{\mathrm{record}}$ in disjoint intervals, $[4.565,4.601]$ versus $[4.909,4.911]$. Thus $\rho_{-2/5}$ yields over four times the guaranteed gain $c_{\mathrm{coll}}-c_{\mathrm{worst}}$ despite its worse single-copy risk ($9.375$ versus $6$).

Under heralded partial record erasure before readout with label survival probability $\eta$, this contrast reverses source selection (Secs.~S5 and S7 of the SM~\cite{OurSM}). Let $\eta_{\mathrm{best}}$ be the threshold to beat $c_{\mathrm{coll}}=5$ under jointly optimized preparation and single-copy readout, and $\eta_{\mathrm{guar}}$ the threshold above which every known decomposition beats $c_{\mathrm{coll}}=5$ with ensemble-adapted local readout. We find opposite orderings, $\eta_{\mathrm{best}}(\rho_{-2/5})=1/6>1/15=\eta_{\mathrm{best}}(\rho_{1/2})$, whereas $\eta_{\mathrm{guar}}(\rho_{-2/5})\in[0.830,0.843]$ lies strictly below $\eta_{\mathrm{guar}}(\rho_{1/2})\in[0.900,0.902]$. At $\eta=0.10$ with Fourier preparation, erased shots dominate, so only $\rho_{1/2}$ beats the collective benchmark ($60/13\approx 4.62<5<6.15\approx 375/61$) owing to its lower single-copy risk. At $\eta=0.85$ with a guarantee across all known preparations, retained shots dominate and preference reverses, since $\rho_{-2/5}$ guarantees risk below $4.98<5$ while $\rho_{1/2}$ admits a decomposition above $5.04$.

For degenerate phase sectors, $(\bm{p},\Fmat)$ cannot even decide whether preparation incompatibility exists. On $\mathbb{C}^3\otimes\mathbb{C}^2$ with $P_n=\dyad{n}\otimes\id_2$, compare $\rho_{\mathrm{pair}}$ (an equal direct sum of three orthogonal two-path blocks of coherence $u=\sqrt{2/5}$) against $\rho_{\mathrm{triple}}=\rho_{1/2}\otimes(\id_2/2)$. Although $\rho_{1/2}=(\sum_{j<k}|\psi_{jk}^+\rangle\langle\psi_{jk}^+|)/3$ with $|\psi_{jk}^+\rangle=(\ket{j}+\ket{k})/\sqrt{2}$ also decomposes into two-path states, those branches overlap. By contrast, the blocks of $\rho_{\mathrm{pair}}$ occupy orthogonal subspaces preserved by phase encoding and readable without disturbance, whereas the independent internal mode of $\rho_{\mathrm{triple}}$ carries no pair-identifying information. Both full-rank probes share $p_n=1/3$, $\Fmat=(2/5)\id_2$, and $c_{\mathrm{coll}}=5$, yet $\Delta_{\cP}(\rho_{\mathrm{pair}})=0$ ($c_{\mathrm{sep}}=5$) while $\Delta_{\cP}(\rho_{\mathrm{triple}})=1/270>0$ ($c_{\mathrm{sep}}=6$). This extends to all $N\geq 3$ in dimension $d=N(N-1)$ (Sec.~S7 of the SM~\cite{OurSM}). Structurally, $(\bm{p},\Fmat)$ fixes $\bm{V}$ and $\bm{V}-\Fmat/4$, leaving the attainable set $\{\Cov_{i\sim w}(\bm{h}_i)\}$ undetermined (Sec.~S3 of the SM~\cite{OurSM}).

{\it Extremal probes and multimode sensing}---We now characterize saturation of Eq.~\eqref{eq:universal-sandwich} and multimode record-assisted scaling. At $N=3$ with rank-one sectors, $\Delta_{\cP}=1/6$ uniquely selects the diagonal-unitary orbit of $\rho_*$ (Sec.~S6 of the SM~\cite{OurSM}; cf.\ Ref.~\cite{Xu2021Preprint}). For $N\geq 3$, an $(N,r)$ complex equiangular tight frame (ETF, $1<r<N$) gives a rank-$r$ projector $Q$ with $\Delta_{\cP}(Q/r)=(r-1)(N-r)/[N(N-1)]$ \cite{Rastegin2023} (Sec.~S4 of the SM~\cite{OurSM}), saturating $(N-1)/(4N)$ at $r=(N+1)/2$ for infinite odd Singer and Paley families such as $N=3,7,11,15$ \cite{Xia2005,Renes2007}. In a seven-port Fourier difference-set interferometer ($N=7$, $r=4$, $\Delta_{\cP}=3/14$), a 2-bit Fourier label halves the risk from $21$ to $10.5$ (Table~S3 of the SM~\cite{OurSM}). Conversely, for rank-one PVMs, saturating $(N-1)/(4N)$ forces $\rho$ to be a maximally mixed $(N,(N+1)/2)$ ETF projector. Since $r=(N+1)/2$ must be an integer, every even $N\geq 4$ strictly obeys $\max_\rho\Delta_{\cP}(\rho)<(N-1)/(4N)$ (Sec.~S4 of the SM~\cite{OurSM}).

Returning to the $d$-dimensional symmetric probe $\rho_v$ ($d\geq 3$) with rank-one sectors, white noise on $\ket{s_d}$ realizes $v\geq 0$ \cite{Yao2014}, while applying random Fourier phase masks $Z^k$ ($Z=\sum_{n=1}^d {\rm exp}[2\pi i(n-1)/d]\dyad{n}$) to $\ket{s_d}$ realizes both signs of $v$ (Sec.~S5 of the SM~\cite{OurSM}). Refining any single-copy measurement into rank-one outcomes with squared overlaps $t$ on $\ket{s_d}$ and applying concavity of $t(1-t)/[(1-v)/d+vt]$ bounds the classical Fisher information trace by $4v^2(d-1)/d$. Applying $U_d^\dagger=i\id_d+(1-i)\dyad{s_d}$ before path detection saturates this bound isotropically without ancillas. For all $v\neq 0$,
\begin{equation}
 \mathcal{R}(v,d)\equiv\frac{c_{\mathrm{sep}}(\rho_v)}{c_{\mathrm{coll}}(\rho_v)}
 =\frac{d}{2+(d-2)v}.
 \label{eq:penalty-ratio}
\end{equation}
For this isotropic $m=d-1$ family, Eq.~\eqref{eq:penalty-ratio} strictly tightens the Gill-Massar bound \cite{GillMassar2000} ($\mathcal{R}\geq 1$). Our all-$d$ convex roof also extends the $(\rho_{-2/5},\rho_{1/2})$ separation to $\Delta_{\cP}(\rho_{v'})>\Delta_{\cP}(\rho_v)$ across the full-rank QFIM-matched family $v'=-2v/[2+(d-2)v]$ for $0<v<2/d$ (Secs.~S6 and S7 of the SM~\cite{OurSM}).

When $v$ scales as $O(1/d)$ ($v\neq 0$), $\mathcal{R}$ grows linearly with $d$ and reaches $d-1$ at the negative endpoint $\rho_*^{(d)}=(\id_d-\dyad{s_d})/(d-1)$ \cite{Das2025}. Preparation records reverse this penalty. Using Fourier masks $Z^k$, conditional compensation $Z^{-k}$ on retained shots, and $U_d^\dagger$ on every shot gives the optimal partial-erasure risk ratio $c_{\mathrm{sep},\eta}^{\mathrm{opt}}/c_{\mathrm{coll}}=(d-1)/[1+\eta d(d-2)]$ at $\rho_*^{(d)}$ (Sec.~S5 of the SM~\cite{OurSM}). Any survival fraction $\eta>1/d$ beats all unrecorded collective strategies. Retaining $\eta=\kappa/d$ ($\kappa>1$) yields a finite risk ratio approaching $1/\kappa$ as $d\to\infty$, while expected label information vanishes as $O(\log d/d)$. By contrast, the $(d,d-1)$ ETF decomposition forces $\eta_{\mathrm{guar}}(\rho_*^{(d)})\geq 1/2$ for all $d\geq 3$ (with equality at $d=3$, where $\eta_{\mathrm{best}}=1/3$ and $\eta_{\mathrm{guar}}=1/2$, Secs.~S5 and S6 of the SM~\cite{OurSM}), showing that preparation control grows increasingly valuable with dimension.

These predictions can be tested on programmable glass three-port interferometers \cite{Valeri2020} (Sec.~S8 of the SM~\cite{OurSM}). Synthesizing $\rho_v$ with Fourier masks, conditional $Z^{-k}$ compensation, and $U_3^\dagger$ tests $\eta_{\mathrm{best}}(\rho_*)=1/3$ and the $\rho_{-2/5}$ versus $\rho_{1/2}$ contrast at $\eta=0.10$. Comparing the probes at $\eta=0.85$ tests the reversed preference, while $\eta_{\mathrm{guar}}(\rho_*)=1/2$ can be tested with either the symmetric two-path decomposition or $\cE_{\mathrm{worst}}$ (Table~S4 of the SM~\cite{OurSM}). Section~S8 of the SM~\cite{OurSM} extends these scalings to lossy $K$-photon phase imaging \cite{Humphreys2013,Escher2011,YueZhangFan2014} and $N$-node frequency sensing \cite{Proctor2018}.

{\it Discussion}---We have developed an operational theory of preparation incompatibility in commuting multiparameter phase estimation. Different pure decompositions of $\rho$ split its generator covariance between within-branch quantum sensitivity and between-branch classical spread. Because the reduced state hides this split, full-rank probes with identical populations and unrecorded QFIMs can reverse preference between optimized preparation and universal guarantees. Characterizing a mixed sensing source therefore requires specifying both its preparation procedure and record accessibility. Without convex-roof optimization, the projected SLD test [Eq.~\eqref{eq:zerogap-main}], the rank-three criterion, and Eq.~\eqref{eq:universal-sandwich} diagnose this obstruction directly from $\rho$ and $\cP$. Before building entangling detectors, these criteria show when keeping labels guarantees finite-sample single-copy gains over every unrecorded collective strategy. In multimode interferometers, Fourier preparation approaches risk ratio $1/\kappa$ with a vanishing retention fraction $\kappa/d$, whereas uncontrolled realizations require $\eta_{\mathrm{guar}}\geq 1/2$ for all $d\geq 3$. Preparation control thus lets a vanishing classical memory rate replace collective entanglement. Open problems include multi-probe collective preparation, exact even-$N$ gap maxima \cite{Xia2005,Renes2007}, and minimum label rates under asymmetric costs, nuisance parameters, and noisy or constrained readouts \cite{Gorecki2022,Mi2025,Sheng2026,SidhuKok2020,DemkowiczDobrzanski2020,SuzukiYangHayashi2020}.

\begin{acknowledgments}
H.W. is supported by the National Natural Science Foundation of China (Grant No.~12401158) and the Fundamental Research Funds for the Central Universities (Grant No.~30925010422). X.Q. acknowledges support from the Shanghai Science and Technology Project (No.~24LZ1401600).
\end{acknowledgments}

\nocite{Cerezo2021,GlashoffBronstein2013,KiukasMcNultyPellonpaa2022,Osborne2005,Uhlmann2010,YaoCloner2014}
\bibliography{Refs}

\begin{thebibliography}{96}%
\makeatletter
\providecommand \@ifxundefined [1]{%
 \@ifx{#1\undefined}
}%
\providecommand \@ifnum [1]{%
 \ifnum #1\expandafter \@firstoftwo
 \else \expandafter \@secondoftwo
 \fi
}%
\providecommand \@ifx [1]{%
 \ifx #1\expandafter \@firstoftwo
 \else \expandafter \@secondoftwo
 \fi
}%
\providecommand \natexlab [1]{#1}%
\providecommand \enquote  [1]{``#1''}%
\providecommand \bibnamefont  [1]{#1}%
\providecommand \bibfnamefont [1]{#1}%
\providecommand \citenamefont [1]{#1}%
\providecommand \href@noop [0]{\@secondoftwo}%
\providecommand \href [0]{\begingroup \@sanitize@url \@href}%
\providecommand \@href[1]{\@@startlink{#1}\@@href}%
\providecommand \@@href[1]{\endgroup#1\@@endlink}%
\providecommand \@sanitize@url [0]{\catcode `\\12\catcode `\$12\catcode
  `\&12\catcode `\#12\catcode `\^12\catcode `\_12\catcode `\%12\relax}%
\providecommand \@@startlink[1]{}%
\providecommand \@@endlink[0]{}%
\providecommand \url  [0]{\begingroup\@sanitize@url \@url }%
\providecommand \@url [1]{\endgroup\@href {#1}{\urlprefix }}%
\providecommand \urlprefix  [0]{URL }%
\providecommand \Eprint [0]{\href }%
\providecommand \doibase [0]{https://doi.org/}%
\providecommand \selectlanguage [0]{\@gobble}%
\providecommand \bibinfo  [0]{\@secondoftwo}%
\providecommand \bibfield  [0]{\@secondoftwo}%
\providecommand \translation [1]{[#1]}%
\providecommand \BibitemOpen [0]{}%
\providecommand \bibitemStop [0]{}%
\providecommand \bibitemNoStop [0]{.\EOS\space}%
\providecommand \EOS [0]{\spacefactor3000\relax}%
\providecommand \BibitemShut  [1]{\csname bibitem#1\endcsname}%
\let\auto@bib@innerbib\@empty
\bibitem [{\citenamefont {Helstrom}(1976)}]{Helstrom1976}%
  \BibitemOpen
  \bibfield  {author} {\bibinfo {author} {\bibfnamefont {C.~W.}\ \bibnamefont
  {Helstrom}},\ }\href@noop {} {\emph {\bibinfo {title} {Quantum Detection and
  Estimation Theory}}}\ (\bibinfo  {publisher} {Academic Press},\ \bibinfo
  {address} {New York},\ \bibinfo {year} {1976})\BibitemShut {NoStop}%
\bibitem [{\citenamefont {Holevo}(1982)}]{Holevo1982}%
  \BibitemOpen
  \bibfield  {author} {\bibinfo {author} {\bibfnamefont {A.~S.}\ \bibnamefont
  {Holevo}},\ }\href@noop {} {\emph {\bibinfo {title} {Probabilistic and
  Statistical Aspects of Quantum Theory}}}\ (\bibinfo  {publisher}
  {North-Holland},\ \bibinfo {address} {Amsterdam},\ \bibinfo {year}
  {1982})\BibitemShut {NoStop}%
\bibitem [{\citenamefont {Yuen}\ and\ \citenamefont {Lax}(1973)}]{YuenLax1973}%
  \BibitemOpen
  \bibfield  {author} {\bibinfo {author} {\bibfnamefont {H.~P.}\ \bibnamefont
  {Yuen}}\ and\ \bibinfo {author} {\bibfnamefont {M.}~\bibnamefont {Lax}},\
  }\bibfield  {title} {\bibinfo {title} {Multiple-parameter quantum estimation
  and measurement of nonselfadjoint observables},\ }\href
  {https://doi.org/10.1109/TIT.1973.1055103} {\bibfield  {journal} {\bibinfo
  {journal} {IEEE Trans. Inf. Theory}\ }\textbf {\bibinfo {volume} {19}},\
  \bibinfo {pages} {740} (\bibinfo {year} {1973})}\BibitemShut {NoStop}%
\bibitem [{\citenamefont {Braunstein}\ and\ \citenamefont
  {Caves}(1994)}]{BraunsteinCaves1994}%
  \BibitemOpen
  \bibfield  {author} {\bibinfo {author} {\bibfnamefont {S.~L.}\ \bibnamefont
  {Braunstein}}\ and\ \bibinfo {author} {\bibfnamefont {C.~M.}\ \bibnamefont
  {Caves}},\ }\bibfield  {title} {\bibinfo {title} {Statistical distance and
  the geometry of quantum states},\ }\href
  {https://doi.org/10.1103/PhysRevLett.72.3439} {\bibfield  {journal} {\bibinfo
   {journal} {Phys. Rev. Lett.}\ }\textbf {\bibinfo {volume} {72}},\ \bibinfo
  {pages} {3439} (\bibinfo {year} {1994})}\BibitemShut {NoStop}%
\bibitem [{\citenamefont {Giovannetti}\ \emph {et~al.}(2011)\citenamefont
  {Giovannetti}, \citenamefont {Lloyd},\ and\ \citenamefont
  {Maccone}}]{Giovannetti2011}%
  \BibitemOpen
  \bibfield  {author} {\bibinfo {author} {\bibfnamefont {V.}~\bibnamefont
  {Giovannetti}}, \bibinfo {author} {\bibfnamefont {S.}~\bibnamefont {Lloyd}},\
  and\ \bibinfo {author} {\bibfnamefont {L.}~\bibnamefont {Maccone}},\
  }\bibfield  {title} {\bibinfo {title} {Advances in quantum metrology},\
  }\href {https://doi.org/10.1038/nphoton.2011.35} {\bibfield  {journal}
  {\bibinfo  {journal} {Nat. Photonics}\ }\textbf {\bibinfo {volume} {5}},\
  \bibinfo {pages} {222} (\bibinfo {year} {2011})}\BibitemShut {NoStop}%
\bibitem [{\citenamefont {T{\'o}th}\ and\ \citenamefont
  {Apellaniz}(2014)}]{TothApellaniz2014}%
  \BibitemOpen
  \bibfield  {author} {\bibinfo {author} {\bibfnamefont {G.}~\bibnamefont
  {T{\'o}th}}\ and\ \bibinfo {author} {\bibfnamefont {I.}~\bibnamefont
  {Apellaniz}},\ }\bibfield  {title} {\bibinfo {title} {Quantum metrology from
  a quantum information science perspective},\ }\href
  {https://doi.org/10.1088/1751-8113/47/42/424006} {\bibfield  {journal}
  {\bibinfo  {journal} {J. Phys. A: Math. Theor.}\ }\textbf {\bibinfo {volume}
  {47}},\ \bibinfo {pages} {424006} (\bibinfo {year} {2014})}\BibitemShut
  {NoStop}%
\bibitem [{\citenamefont {Pezz{\`e}}\ \emph {et~al.}(2018)\citenamefont
  {Pezz{\`e}}, \citenamefont {Smerzi}, \citenamefont {Oberthaler},
  \citenamefont {Schmied},\ and\ \citenamefont {Treutlein}}]{PezzeRMP2018}%
  \BibitemOpen
  \bibfield  {author} {\bibinfo {author} {\bibfnamefont {L.}~\bibnamefont
  {Pezz{\`e}}}, \bibinfo {author} {\bibfnamefont {A.}~\bibnamefont {Smerzi}},
  \bibinfo {author} {\bibfnamefont {M.~K.}\ \bibnamefont {Oberthaler}},
  \bibinfo {author} {\bibfnamefont {R.}~\bibnamefont {Schmied}},\ and\ \bibinfo
  {author} {\bibfnamefont {P.}~\bibnamefont {Treutlein}},\ }\bibfield  {title}
  {\bibinfo {title} {Quantum metrology with nonclassical states of atomic
  ensembles},\ }\href {https://doi.org/10.1103/RevModPhys.90.035005} {\bibfield
   {journal} {\bibinfo  {journal} {Rev. Mod. Phys.}\ }\textbf {\bibinfo
  {volume} {90}},\ \bibinfo {pages} {035005} (\bibinfo {year}
  {2018})}\BibitemShut {NoStop}%
\bibitem [{\citenamefont {Szczykulska}\ \emph {et~al.}(2016)\citenamefont
  {Szczykulska}, \citenamefont {Baumgratz},\ and\ \citenamefont
  {Datta}}]{Szczykulska2016}%
  \BibitemOpen
  \bibfield  {author} {\bibinfo {author} {\bibfnamefont {M.}~\bibnamefont
  {Szczykulska}}, \bibinfo {author} {\bibfnamefont {T.}~\bibnamefont
  {Baumgratz}},\ and\ \bibinfo {author} {\bibfnamefont {A.}~\bibnamefont
  {Datta}},\ }\bibfield  {title} {\bibinfo {title} {Multi-parameter quantum
  metrology},\ }\href {https://doi.org/10.1080/23746149.2016.1230476}
  {\bibfield  {journal} {\bibinfo  {journal} {Adv. Phys.: X}\ }\textbf
  {\bibinfo {volume} {1}},\ \bibinfo {pages} {621} (\bibinfo {year}
  {2016})}\BibitemShut {NoStop}%
\bibitem [{\citenamefont {Liu}\ \emph {et~al.}(2020)\citenamefont {Liu},
  \citenamefont {Yuan}, \citenamefont {Lu},\ and\ \citenamefont
  {Wang}}]{Liu2019}%
  \BibitemOpen
  \bibfield  {author} {\bibinfo {author} {\bibfnamefont {J.}~\bibnamefont
  {Liu}}, \bibinfo {author} {\bibfnamefont {H.}~\bibnamefont {Yuan}}, \bibinfo
  {author} {\bibfnamefont {X.-M.}\ \bibnamefont {Lu}},\ and\ \bibinfo {author}
  {\bibfnamefont {X.}~\bibnamefont {Wang}},\ }\bibfield  {title} {\bibinfo
  {title} {Quantum {F}isher information matrix and multiparameter estimation},\
  }\href {https://doi.org/10.1088/1751-8121/ab5d4d} {\bibfield  {journal}
  {\bibinfo  {journal} {J. Phys. A: Math. Theor.}\ }\textbf {\bibinfo {volume}
  {53}},\ \bibinfo {pages} {023001} (\bibinfo {year} {2020})}\BibitemShut
  {NoStop}%
\bibitem [{\citenamefont {Sidhu}\ and\ \citenamefont
  {Kok}(2020)}]{SidhuKok2020}%
  \BibitemOpen
  \bibfield  {author} {\bibinfo {author} {\bibfnamefont {J.~S.}\ \bibnamefont
  {Sidhu}}\ and\ \bibinfo {author} {\bibfnamefont {P.}~\bibnamefont {Kok}},\
  }\bibfield  {title} {\bibinfo {title} {Geometric perspective on quantum
  parameter estimation},\ }\href {https://doi.org/10.1116/1.5119961} {\bibfield
   {journal} {\bibinfo  {journal} {AVS Quantum Sci.}\ }\textbf {\bibinfo
  {volume} {2}},\ \bibinfo {pages} {014701} (\bibinfo {year}
  {2020})}\BibitemShut {NoStop}%
\bibitem [{\citenamefont {Demkowicz-Dobrza{\'n}ski}\ \emph
  {et~al.}(2020)\citenamefont {Demkowicz-Dobrza{\'n}ski}, \citenamefont
  {G{\'o}recki},\ and\ \citenamefont
  {Gu{\c{t}}{\u{a}}}}]{DemkowiczDobrzanski2020}%
  \BibitemOpen
  \bibfield  {author} {\bibinfo {author} {\bibfnamefont {R.}~\bibnamefont
  {Demkowicz-Dobrza{\'n}ski}}, \bibinfo {author} {\bibfnamefont
  {W.}~\bibnamefont {G{\'o}recki}},\ and\ \bibinfo {author} {\bibfnamefont
  {M.}~\bibnamefont {Gu{\c{t}}{\u{a}}}},\ }\bibfield  {title} {\bibinfo {title}
  {Multi-parameter estimation beyond quantum {F}isher information},\ }\href
  {https://doi.org/10.1088/1751-8121/ab8ef3} {\bibfield  {journal} {\bibinfo
  {journal} {J. Phys. A: Math. Theor.}\ }\textbf {\bibinfo {volume} {53}},\
  \bibinfo {pages} {363001} (\bibinfo {year} {2020})}\BibitemShut {NoStop}%
\bibitem [{\citenamefont {Pezz{\`e}}\ \emph {et~al.}(2017)\citenamefont
  {Pezz{\`e}}, \citenamefont {Ciampini}, \citenamefont {Spagnolo},
  \citenamefont {Humphreys}, \citenamefont {Datta}, \citenamefont {Walmsley},
  \citenamefont {Barbieri}, \citenamefont {Sciarrino},\ and\ \citenamefont
  {Smerzi}}]{Pezze2017}%
  \BibitemOpen
  \bibfield  {author} {\bibinfo {author} {\bibfnamefont {L.}~\bibnamefont
  {Pezz{\`e}}}, \bibinfo {author} {\bibfnamefont {M.~A.}\ \bibnamefont
  {Ciampini}}, \bibinfo {author} {\bibfnamefont {N.}~\bibnamefont {Spagnolo}},
  \bibinfo {author} {\bibfnamefont {P.~C.}\ \bibnamefont {Humphreys}}, \bibinfo
  {author} {\bibfnamefont {A.}~\bibnamefont {Datta}}, \bibinfo {author}
  {\bibfnamefont {I.~A.}\ \bibnamefont {Walmsley}}, \bibinfo {author}
  {\bibfnamefont {M.}~\bibnamefont {Barbieri}}, \bibinfo {author}
  {\bibfnamefont {F.}~\bibnamefont {Sciarrino}},\ and\ \bibinfo {author}
  {\bibfnamefont {A.}~\bibnamefont {Smerzi}},\ }\bibfield  {title} {\bibinfo
  {title} {Optimal measurements for simultaneous quantum estimation of multiple
  phases},\ }\href {https://doi.org/10.1103/PhysRevLett.119.130504} {\bibfield
  {journal} {\bibinfo  {journal} {Phys. Rev. Lett.}\ }\textbf {\bibinfo
  {volume} {119}},\ \bibinfo {pages} {130504} (\bibinfo {year}
  {2017})}\BibitemShut {NoStop}%
\bibitem [{\citenamefont {Gessner}\ \emph {et~al.}(2018)\citenamefont
  {Gessner}, \citenamefont {Pezz{\`e}},\ and\ \citenamefont
  {Smerzi}}]{Gessner2018}%
  \BibitemOpen
  \bibfield  {author} {\bibinfo {author} {\bibfnamefont {M.}~\bibnamefont
  {Gessner}}, \bibinfo {author} {\bibfnamefont {L.}~\bibnamefont {Pezz{\`e}}},\
  and\ \bibinfo {author} {\bibfnamefont {A.}~\bibnamefont {Smerzi}},\
  }\bibfield  {title} {\bibinfo {title} {Sensitivity bounds for multiparameter
  quantum metrology},\ }\href {https://doi.org/10.1103/PhysRevLett.121.130503}
  {\bibfield  {journal} {\bibinfo  {journal} {Phys. Rev. Lett.}\ }\textbf
  {\bibinfo {volume} {121}},\ \bibinfo {pages} {130503} (\bibinfo {year}
  {2018})}\BibitemShut {NoStop}%
\bibitem [{\citenamefont {Polino}\ \emph {et~al.}(2020)\citenamefont {Polino},
  \citenamefont {Valeri}, \citenamefont {Spagnolo},\ and\ \citenamefont
  {Sciarrino}}]{Polino2020}%
  \BibitemOpen
  \bibfield  {author} {\bibinfo {author} {\bibfnamefont {E.}~\bibnamefont
  {Polino}}, \bibinfo {author} {\bibfnamefont {M.}~\bibnamefont {Valeri}},
  \bibinfo {author} {\bibfnamefont {N.}~\bibnamefont {Spagnolo}},\ and\
  \bibinfo {author} {\bibfnamefont {F.}~\bibnamefont {Sciarrino}},\ }\bibfield
  {title} {\bibinfo {title} {Photonic quantum metrology},\ }\href
  {https://doi.org/10.1116/5.0007577} {\bibfield  {journal} {\bibinfo
  {journal} {AVS Quantum Sci.}\ }\textbf {\bibinfo {volume} {2}},\ \bibinfo
  {pages} {024703} (\bibinfo {year} {2020})}\BibitemShut {NoStop}%
\bibitem [{\citenamefont {Valeri}\ \emph {et~al.}(2020)\citenamefont {Valeri},
  \citenamefont {Polino}, \citenamefont {Poderini}, \citenamefont {Gianani},
  \citenamefont {Corrielli}, \citenamefont {Crespi}, \citenamefont {Osellame},
  \citenamefont {Spagnolo},\ and\ \citenamefont {Sciarrino}}]{Valeri2020}%
  \BibitemOpen
  \bibfield  {author} {\bibinfo {author} {\bibfnamefont {M.}~\bibnamefont
  {Valeri}}, \bibinfo {author} {\bibfnamefont {E.}~\bibnamefont {Polino}},
  \bibinfo {author} {\bibfnamefont {D.}~\bibnamefont {Poderini}}, \bibinfo
  {author} {\bibfnamefont {I.}~\bibnamefont {Gianani}}, \bibinfo {author}
  {\bibfnamefont {G.}~\bibnamefont {Corrielli}}, \bibinfo {author}
  {\bibfnamefont {A.}~\bibnamefont {Crespi}}, \bibinfo {author} {\bibfnamefont
  {R.}~\bibnamefont {Osellame}}, \bibinfo {author} {\bibfnamefont
  {N.}~\bibnamefont {Spagnolo}},\ and\ \bibinfo {author} {\bibfnamefont
  {F.}~\bibnamefont {Sciarrino}},\ }\bibfield  {title} {\bibinfo {title}
  {Experimental adaptive {B}ayesian estimation of multiple phases with limited
  data},\ }\href {https://doi.org/10.1038/s41534-020-00326-6} {\bibfield
  {journal} {\bibinfo  {journal} {npj Quantum Inf.}\ }\textbf {\bibinfo
  {volume} {6}},\ \bibinfo {pages} {92} (\bibinfo {year} {2020})}\BibitemShut
  {NoStop}%
\bibitem [{\citenamefont {Humphreys}\ \emph {et~al.}(2013)\citenamefont
  {Humphreys}, \citenamefont {Barbieri}, \citenamefont {Datta},\ and\
  \citenamefont {Walmsley}}]{Humphreys2013}%
  \BibitemOpen
  \bibfield  {author} {\bibinfo {author} {\bibfnamefont {P.~C.}\ \bibnamefont
  {Humphreys}}, \bibinfo {author} {\bibfnamefont {M.}~\bibnamefont {Barbieri}},
  \bibinfo {author} {\bibfnamefont {A.}~\bibnamefont {Datta}},\ and\ \bibinfo
  {author} {\bibfnamefont {I.~A.}\ \bibnamefont {Walmsley}},\ }\bibfield
  {title} {\bibinfo {title} {Quantum enhanced multiple phase estimation},\
  }\href {https://doi.org/10.1103/PhysRevLett.111.070403} {\bibfield  {journal}
  {\bibinfo  {journal} {Phys. Rev. Lett.}\ }\textbf {\bibinfo {volume} {111}},\
  \bibinfo {pages} {070403} (\bibinfo {year} {2013})}\BibitemShut {NoStop}%
\bibitem [{\citenamefont {Proctor}\ \emph {et~al.}(2018)\citenamefont
  {Proctor}, \citenamefont {Knott},\ and\ \citenamefont
  {Dunningham}}]{Proctor2018}%
  \BibitemOpen
  \bibfield  {author} {\bibinfo {author} {\bibfnamefont {T.~J.}\ \bibnamefont
  {Proctor}}, \bibinfo {author} {\bibfnamefont {P.~A.}\ \bibnamefont {Knott}},\
  and\ \bibinfo {author} {\bibfnamefont {J.~A.}\ \bibnamefont {Dunningham}},\
  }\bibfield  {title} {\bibinfo {title} {Multiparameter estimation in networked
  quantum sensors},\ }\href {https://doi.org/10.1103/PhysRevLett.120.080501}
  {\bibfield  {journal} {\bibinfo  {journal} {Phys. Rev. Lett.}\ }\textbf
  {\bibinfo {volume} {120}},\ \bibinfo {pages} {080501} (\bibinfo {year}
  {2018})}\BibitemShut {NoStop}%
\bibitem [{\citenamefont {Ge}\ \emph {et~al.}(2018)\citenamefont {Ge},
  \citenamefont {Jacobs}, \citenamefont {Eldredge}, \citenamefont {Gorshkov},\
  and\ \citenamefont {Foss-Feig}}]{Ge2018}%
  \BibitemOpen
  \bibfield  {author} {\bibinfo {author} {\bibfnamefont {W.}~\bibnamefont
  {Ge}}, \bibinfo {author} {\bibfnamefont {K.}~\bibnamefont {Jacobs}}, \bibinfo
  {author} {\bibfnamefont {Z.}~\bibnamefont {Eldredge}}, \bibinfo {author}
  {\bibfnamefont {A.~V.}\ \bibnamefont {Gorshkov}},\ and\ \bibinfo {author}
  {\bibfnamefont {M.}~\bibnamefont {Foss-Feig}},\ }\bibfield  {title} {\bibinfo
  {title} {Distributed quantum metrology with linear networks and separable
  inputs},\ }\href {https://doi.org/10.1103/PhysRevLett.121.043604} {\bibfield
  {journal} {\bibinfo  {journal} {Phys. Rev. Lett.}\ }\textbf {\bibinfo
  {volume} {121}},\ \bibinfo {pages} {043604} (\bibinfo {year}
  {2018})}\BibitemShut {NoStop}%
\bibitem [{\citenamefont {Matsumoto}(2002)}]{Matsumoto2002}%
  \BibitemOpen
  \bibfield  {author} {\bibinfo {author} {\bibfnamefont {K.}~\bibnamefont
  {Matsumoto}},\ }\bibfield  {title} {\bibinfo {title} {A new approach to the
  {C}ram{\'e}r--{R}ao-type bound of the pure-state model},\ }\href
  {https://doi.org/10.1088/0305-4470/35/13/307} {\bibfield  {journal} {\bibinfo
   {journal} {J. Phys. A: Math. Gen.}\ }\textbf {\bibinfo {volume} {35}},\
  \bibinfo {pages} {3111} (\bibinfo {year} {2002})}\BibitemShut {NoStop}%
\bibitem [{\citenamefont {Escher}\ \emph {et~al.}(2011)\citenamefont {Escher},
  \citenamefont {de~Matos~Filho},\ and\ \citenamefont
  {Davidovich}}]{Escher2011}%
  \BibitemOpen
  \bibfield  {author} {\bibinfo {author} {\bibfnamefont {B.~M.}\ \bibnamefont
  {Escher}}, \bibinfo {author} {\bibfnamefont {R.~L.}\ \bibnamefont
  {de~Matos~Filho}},\ and\ \bibinfo {author} {\bibfnamefont {L.}~\bibnamefont
  {Davidovich}},\ }\bibfield  {title} {\bibinfo {title} {General framework for
  estimating the ultimate precision limit in noisy quantum-enhanced
  metrology},\ }\href {https://doi.org/10.1038/nphys1958} {\bibfield  {journal}
  {\bibinfo  {journal} {Nat. Phys.}\ }\textbf {\bibinfo {volume} {7}},\
  \bibinfo {pages} {406} (\bibinfo {year} {2011})}\BibitemShut {NoStop}%
\bibitem [{\citenamefont {Demkowicz-Dobrza{\'n}ski}\ \emph
  {et~al.}(2012)\citenamefont {Demkowicz-Dobrza{\'n}ski}, \citenamefont
  {Ko{\l}ody{\'n}ski},\ and\ \citenamefont {Gu{\c{t}}{\u{a}}}}]{Demkowicz2012}%
  \BibitemOpen
  \bibfield  {author} {\bibinfo {author} {\bibfnamefont {R.}~\bibnamefont
  {Demkowicz-Dobrza{\'n}ski}}, \bibinfo {author} {\bibfnamefont
  {J.}~\bibnamefont {Ko{\l}ody{\'n}ski}},\ and\ \bibinfo {author}
  {\bibfnamefont {M.}~\bibnamefont {Gu{\c{t}}{\u{a}}}},\ }\bibfield  {title}
  {\bibinfo {title} {The elusive {H}eisenberg limit in quantum-enhanced
  metrology},\ }\href {https://doi.org/10.1038/ncomms2067} {\bibfield
  {journal} {\bibinfo  {journal} {Nat. Commun.}\ }\textbf {\bibinfo {volume}
  {3}},\ \bibinfo {pages} {1063} (\bibinfo {year} {2012})}\BibitemShut
  {NoStop}%
\bibitem [{\citenamefont {Modi}\ \emph {et~al.}(2011)\citenamefont {Modi},
  \citenamefont {Cable}, \citenamefont {Williamson},\ and\ \citenamefont
  {Vedral}}]{Modi2011}%
  \BibitemOpen
  \bibfield  {author} {\bibinfo {author} {\bibfnamefont {K.}~\bibnamefont
  {Modi}}, \bibinfo {author} {\bibfnamefont {H.}~\bibnamefont {Cable}},
  \bibinfo {author} {\bibfnamefont {M.}~\bibnamefont {Williamson}},\ and\
  \bibinfo {author} {\bibfnamefont {V.}~\bibnamefont {Vedral}},\ }\bibfield
  {title} {\bibinfo {title} {Quantum correlations in mixed-state metrology},\
  }\href {https://doi.org/10.1103/PhysRevX.1.021022} {\bibfield  {journal}
  {\bibinfo  {journal} {Phys. Rev. X}\ }\textbf {\bibinfo {volume} {1}},\
  \bibinfo {pages} {021022} (\bibinfo {year} {2011})}\BibitemShut {NoStop}%
\bibitem [{\citenamefont {Gill}\ and\ \citenamefont
  {Massar}(2000)}]{GillMassar2000}%
  \BibitemOpen
  \bibfield  {author} {\bibinfo {author} {\bibfnamefont {R.~D.}\ \bibnamefont
  {Gill}}\ and\ \bibinfo {author} {\bibfnamefont {S.}~\bibnamefont {Massar}},\
  }\bibfield  {title} {\bibinfo {title} {State estimation for large
  ensembles},\ }\href {https://doi.org/10.1103/PhysRevA.61.042312} {\bibfield
  {journal} {\bibinfo  {journal} {Phys. Rev. A}\ }\textbf {\bibinfo {volume}
  {61}},\ \bibinfo {pages} {042312} (\bibinfo {year} {2000})}\BibitemShut
  {NoStop}%
\bibitem [{\citenamefont {Ragy}\ \emph {et~al.}(2016)\citenamefont {Ragy},
  \citenamefont {Jarzyna},\ and\ \citenamefont
  {Demkowicz-Dobrza{\'n}ski}}]{Ragy2016}%
  \BibitemOpen
  \bibfield  {author} {\bibinfo {author} {\bibfnamefont {S.}~\bibnamefont
  {Ragy}}, \bibinfo {author} {\bibfnamefont {M.}~\bibnamefont {Jarzyna}},\ and\
  \bibinfo {author} {\bibfnamefont {R.}~\bibnamefont
  {Demkowicz-Dobrza{\'n}ski}},\ }\bibfield  {title} {\bibinfo {title}
  {Compatibility in multiparameter quantum metrology},\ }\href
  {https://doi.org/10.1103/PhysRevA.94.052108} {\bibfield  {journal} {\bibinfo
  {journal} {Phys. Rev. A}\ }\textbf {\bibinfo {volume} {94}},\ \bibinfo
  {pages} {052108} (\bibinfo {year} {2016})},\ \bibinfo {note}
  {\href{https://doi.org/10.1103/PhysRevA.99.029905}{Phys. Rev. A \textbf{99},
  029905(E) (2019)}}\BibitemShut {NoStop}%
\bibitem [{\citenamefont {Albarelli}\ \emph {et~al.}(2019)\citenamefont
  {Albarelli}, \citenamefont {Friel},\ and\ \citenamefont
  {Datta}}]{Albarelli2019}%
  \BibitemOpen
  \bibfield  {author} {\bibinfo {author} {\bibfnamefont {F.}~\bibnamefont
  {Albarelli}}, \bibinfo {author} {\bibfnamefont {J.~F.}\ \bibnamefont
  {Friel}},\ and\ \bibinfo {author} {\bibfnamefont {A.}~\bibnamefont {Datta}},\
  }\bibfield  {title} {\bibinfo {title} {Evaluating the {H}olevo
  {C}ram{\'e}r--{R}ao bound for multiparameter quantum metrology},\ }\href
  {https://doi.org/10.1103/PhysRevLett.123.200503} {\bibfield  {journal}
  {\bibinfo  {journal} {Phys. Rev. Lett.}\ }\textbf {\bibinfo {volume} {123}},\
  \bibinfo {pages} {200503} (\bibinfo {year} {2019})}\BibitemShut {NoStop}%
\bibitem [{\citenamefont {Yang}\ \emph
  {et~al.}(2019{\natexlab{a}})\citenamefont {Yang}, \citenamefont {Pang},
  \citenamefont {Zhou},\ and\ \citenamefont {Jordan}}]{Yang2019}%
  \BibitemOpen
  \bibfield  {author} {\bibinfo {author} {\bibfnamefont {J.}~\bibnamefont
  {Yang}}, \bibinfo {author} {\bibfnamefont {S.}~\bibnamefont {Pang}}, \bibinfo
  {author} {\bibfnamefont {Y.}~\bibnamefont {Zhou}},\ and\ \bibinfo {author}
  {\bibfnamefont {A.~N.}\ \bibnamefont {Jordan}},\ }\bibfield  {title}
  {\bibinfo {title} {Optimal measurements for quantum multiparameter estimation
  with general states},\ }\href {https://doi.org/10.1103/PhysRevA.100.032104}
  {\bibfield  {journal} {\bibinfo  {journal} {Phys. Rev. A}\ }\textbf {\bibinfo
  {volume} {100}},\ \bibinfo {pages} {032104} (\bibinfo {year}
  {2019}{\natexlab{a}})}\BibitemShut {NoStop}%
\bibitem [{\citenamefont {Yang}\ \emph
  {et~al.}(2019{\natexlab{b}})\citenamefont {Yang}, \citenamefont
  {Chiribella},\ and\ \citenamefont {Hayashi}}]{YangCMP2019}%
  \BibitemOpen
  \bibfield  {author} {\bibinfo {author} {\bibfnamefont {Y.}~\bibnamefont
  {Yang}}, \bibinfo {author} {\bibfnamefont {G.}~\bibnamefont {Chiribella}},\
  and\ \bibinfo {author} {\bibfnamefont {M.}~\bibnamefont {Hayashi}},\
  }\bibfield  {title} {\bibinfo {title} {Attaining the ultimate precision limit
  in quantum state estimation},\ }\href
  {https://doi.org/10.1007/s00220-019-03433-4} {\bibfield  {journal} {\bibinfo
  {journal} {Commun. Math. Phys.}\ }\textbf {\bibinfo {volume} {368}},\
  \bibinfo {pages} {223} (\bibinfo {year} {2019}{\natexlab{b}})}\BibitemShut
  {NoStop}%
\bibitem [{\citenamefont {Chen}\ \emph {et~al.}(2022)\citenamefont {Chen},
  \citenamefont {Chen},\ and\ \citenamefont {Yuan}}]{ChenChenYuan2022}%
  \BibitemOpen
  \bibfield  {author} {\bibinfo {author} {\bibfnamefont {H.}~\bibnamefont
  {Chen}}, \bibinfo {author} {\bibfnamefont {Y.}~\bibnamefont {Chen}},\ and\
  \bibinfo {author} {\bibfnamefont {H.}~\bibnamefont {Yuan}},\ }\bibfield
  {title} {\bibinfo {title} {Incompatibility measures in multiparameter quantum
  estimation under hierarchical quantum measurements},\ }\href
  {https://doi.org/10.1103/PhysRevA.105.062442} {\bibfield  {journal} {\bibinfo
   {journal} {Phys. Rev. A}\ }\textbf {\bibinfo {volume} {105}},\ \bibinfo
  {pages} {062442} (\bibinfo {year} {2022})}\BibitemShut {NoStop}%
\bibitem [{\citenamefont {Conlon}\ \emph {et~al.}(2025)\citenamefont {Conlon},
  \citenamefont {Suzuki}, \citenamefont {Lam},\ and\ \citenamefont
  {Assad}}]{Conlon2025}%
  \BibitemOpen
  \bibfield  {author} {\bibinfo {author} {\bibfnamefont {L.~O.}\ \bibnamefont
  {Conlon}}, \bibinfo {author} {\bibfnamefont {J.}~\bibnamefont {Suzuki}},
  \bibinfo {author} {\bibfnamefont {P.~K.}\ \bibnamefont {Lam}},\ and\ \bibinfo
  {author} {\bibfnamefont {S.~M.}\ \bibnamefont {Assad}},\ }\bibfield  {title}
  {\bibinfo {title} {Role of the extended {H}ilbert space in the attainability
  of the quantum {C}ram{\'e}r--{R}ao bound for multiparameter estimation},\
  }\href {https://doi.org/10.1016/j.physleta.2025.130445} {\bibfield  {journal}
  {\bibinfo  {journal} {Phys. Lett. A}\ }\textbf {\bibinfo {volume} {542}},\
  \bibinfo {pages} {130445} (\bibinfo {year} {2025})}\BibitemShut {NoStop}%
\bibitem [{\citenamefont {Das}\ \emph {et~al.}(2025)\citenamefont {Das},
  \citenamefont {Conlon}, \citenamefont {Suzuki}, \citenamefont {Yung},
  \citenamefont {Lam},\ and\ \citenamefont {Assad}}]{Das2025}%
  \BibitemOpen
  \bibfield  {author} {\bibinfo {author} {\bibfnamefont {A.}~\bibnamefont
  {Das}}, \bibinfo {author} {\bibfnamefont {L.~O.}\ \bibnamefont {Conlon}},
  \bibinfo {author} {\bibfnamefont {J.}~\bibnamefont {Suzuki}}, \bibinfo
  {author} {\bibfnamefont {S.~K.}\ \bibnamefont {Yung}}, \bibinfo {author}
  {\bibfnamefont {P.~K.}\ \bibnamefont {Lam}},\ and\ \bibinfo {author}
  {\bibfnamefont {S.~M.}\ \bibnamefont {Assad}},\ }\bibfield  {title} {\bibinfo
  {title} {{H}olevo {C}ram{\'e}r--{R}ao bound: How close can we get without
  entangling measurements?},\ }\href
  {https://doi.org/10.22331/q-2025-09-30-1867} {\bibfield  {journal} {\bibinfo
  {journal} {Quantum}\ }\textbf {\bibinfo {volume} {9}},\ \bibinfo {pages}
  {1867} (\bibinfo {year} {2025})}\BibitemShut {NoStop}%
\bibitem [{\citenamefont {Mi}\ \emph {et~al.}(2025)\citenamefont {Mi},
  \citenamefont {Wang},\ and\ \citenamefont {Zhang}}]{Mi2025}%
  \BibitemOpen
  \bibfield  {author} {\bibinfo {author} {\bibfnamefont {M.}~\bibnamefont
  {Mi}}, \bibinfo {author} {\bibfnamefont {B.}~\bibnamefont {Wang}},\ and\
  \bibinfo {author} {\bibfnamefont {L.}~\bibnamefont {Zhang}},\ }\bibfield
  {title} {\bibinfo {title} {Approaching the multiparameter quantum
  {C}ram{\'e}r--{R}ao bound via classical correlation and entangling
  measurements},\ }\href {https://doi.org/10.1103/37kb-qq6k} {\bibfield
  {journal} {\bibinfo  {journal} {Phys. Rev. Lett.}\ }\textbf {\bibinfo
  {volume} {135}},\ \bibinfo {pages} {110804} (\bibinfo {year}
  {2025})}\BibitemShut {NoStop}%
\bibitem [{\citenamefont {Yang}\ \emph {et~al.}(2026)\citenamefont {Yang},
  \citenamefont {Imai},\ and\ \citenamefont {Pezz{\`e}}}]{YangImaiPezze2026}%
  \BibitemOpen
  \bibfield  {author} {\bibinfo {author} {\bibfnamefont {J.}~\bibnamefont
  {Yang}}, \bibinfo {author} {\bibfnamefont {S.}~\bibnamefont {Imai}},\ and\
  \bibinfo {author} {\bibfnamefont {L.}~\bibnamefont {Pezz{\`e}}},\ }\href
  {https://doi.org/10.48550/arXiv.2601.21801} {\bibinfo {title} {A geometric
  criterion for optimal measurements in multiparameter quantum metrology}}
  (\bibinfo {year} {2026}),\ \Eprint {https://arxiv.org/abs/2601.21801}
  {arXiv:2601.21801 [quant-ph]} \BibitemShut {NoStop}%
\bibitem [{\citenamefont {Imai}\ \emph {et~al.}(2026)\citenamefont {Imai},
  \citenamefont {Yang},\ and\ \citenamefont {Pezz{\`e}}}]{ImaiYangPezze2026}%
  \BibitemOpen
  \bibfield  {author} {\bibinfo {author} {\bibfnamefont {S.}~\bibnamefont
  {Imai}}, \bibinfo {author} {\bibfnamefont {J.}~\bibnamefont {Yang}},\ and\
  \bibinfo {author} {\bibfnamefont {L.}~\bibnamefont {Pezz{\`e}}},\ }\href
  {https://doi.org/10.48550/arXiv.2602.12097} {\bibinfo {title} {Hierarchy of
  saturation conditions for multiparameter quantum metrology bounds}} (\bibinfo
  {year} {2026}),\ \Eprint {https://arxiv.org/abs/2602.12097} {arXiv:2602.12097
  [quant-ph]} \BibitemShut {NoStop}%
\bibitem [{\citenamefont {Wang}\ \emph {et~al.}(2026)\citenamefont {Wang},
  \citenamefont {Chen},\ and\ \citenamefont {Yuan}}]{WangChenYuan2026}%
  \BibitemOpen
  \bibfield  {author} {\bibinfo {author} {\bibfnamefont {L.}~\bibnamefont
  {Wang}}, \bibinfo {author} {\bibfnamefont {H.}~\bibnamefont {Chen}},\ and\
  \bibinfo {author} {\bibfnamefont {H.}~\bibnamefont {Yuan}},\ }\bibfield
  {title} {\bibinfo {title} {Minimal trade-off and optimal measurement for
  multiparameter quantum estimation},\ }\href
  {https://doi.org/10.1103/dvj7-9thf} {\bibfield  {journal} {\bibinfo
  {journal} {Phys. Rev. Lett.}\ }\textbf {\bibinfo {volume} {137}},\ \bibinfo
  {pages} {020804} (\bibinfo {year} {2026})}\BibitemShut {NoStop}%
\bibitem [{\citenamefont {Yung}\ \emph {et~al.}(2026)\citenamefont {Yung},
  \citenamefont {Yan}, \citenamefont {Feng}, \citenamefont {Das}, \citenamefont
  {Qin}, \citenamefont {Guo}, \citenamefont {Lam}, \citenamefont {Zhao},
  \citenamefont {Hou}, \citenamefont {Conlon}, \citenamefont {Assad},
  \citenamefont {Ren},\ and\ \citenamefont {Xiang}}]{Yung2026}%
  \BibitemOpen
  \bibfield  {author} {\bibinfo {author} {\bibfnamefont {S.~K.}\ \bibnamefont
  {Yung}}, \bibinfo {author} {\bibfnamefont {W.-Z.}\ \bibnamefont {Yan}},
  \bibinfo {author} {\bibfnamefont {L.-T.}\ \bibnamefont {Feng}}, \bibinfo
  {author} {\bibfnamefont {A.}~\bibnamefont {Das}}, \bibinfo {author}
  {\bibfnamefont {J.}~\bibnamefont {Qin}}, \bibinfo {author} {\bibfnamefont
  {G.-C.}\ \bibnamefont {Guo}}, \bibinfo {author} {\bibfnamefont {P.~K.}\
  \bibnamefont {Lam}}, \bibinfo {author} {\bibfnamefont {J.}~\bibnamefont
  {Zhao}}, \bibinfo {author} {\bibfnamefont {Z.}~\bibnamefont {Hou}}, \bibinfo
  {author} {\bibfnamefont {L.~O.}\ \bibnamefont {Conlon}}, \bibinfo {author}
  {\bibfnamefont {S.~M.}\ \bibnamefont {Assad}}, \bibinfo {author}
  {\bibfnamefont {X.-F.}\ \bibnamefont {Ren}},\ and\ \bibinfo {author}
  {\bibfnamefont {G.-Y.}\ \bibnamefont {Xiang}},\ }\href
  {https://doi.org/10.48550/arXiv.2604.08871} {\bibinfo {title} {Beating
  three-parameter precision trade-offs with entangling collective
  measurements}} (\bibinfo {year} {2026}),\ \Eprint
  {https://arxiv.org/abs/2604.08871} {arXiv:2604.08871 [quant-ph]} \BibitemShut
  {NoStop}%
\bibitem [{\citenamefont {Ozawa}(2004)}]{Ozawa2004}%
  \BibitemOpen
  \bibfield  {author} {\bibinfo {author} {\bibfnamefont {M.}~\bibnamefont
  {Ozawa}},\ }\bibfield  {title} {\bibinfo {title} {Uncertainty relations for
  joint measurements of noncommuting observables},\ }\href
  {https://doi.org/10.1016/j.physleta.2003.12.001} {\bibfield  {journal}
  {\bibinfo  {journal} {Phys. Lett. A}\ }\textbf {\bibinfo {volume} {320}},\
  \bibinfo {pages} {367} (\bibinfo {year} {2004})}\BibitemShut {NoStop}%
\bibitem [{\citenamefont {Branciard}(2013)}]{Branciard2013Tradeoff}%
  \BibitemOpen
  \bibfield  {author} {\bibinfo {author} {\bibfnamefont {C.}~\bibnamefont
  {Branciard}},\ }\bibfield  {title} {\bibinfo {title} {Error-tradeoff and
  error-disturbance relations for incompatible quantum measurements},\ }\href
  {https://doi.org/10.1073/pnas.1219331110} {\bibfield  {journal} {\bibinfo
  {journal} {Proc. Natl. Acad. Sci. U.S.A.}\ }\textbf {\bibinfo {volume}
  {110}},\ \bibinfo {pages} {6742} (\bibinfo {year} {2013})}\BibitemShut
  {NoStop}%
\bibitem [{\citenamefont {Ozawa}(2014)}]{Ozawa2014Mixed}%
  \BibitemOpen
  \bibfield  {author} {\bibinfo {author} {\bibfnamefont {M.}~\bibnamefont
  {Ozawa}},\ }\href {https://doi.org/10.48550/arXiv.1404.3388} {\bibinfo
  {title} {Error-disturbance relations in mixed states}} (\bibinfo {year}
  {2014}),\ \Eprint {https://arxiv.org/abs/1404.3388} {arXiv:1404.3388
  [quant-ph]} \BibitemShut {NoStop}%
\bibitem [{\citenamefont {Lu}\ and\ \citenamefont {Wang}(2021)}]{LuWang2021}%
  \BibitemOpen
  \bibfield  {author} {\bibinfo {author} {\bibfnamefont {X.-M.}\ \bibnamefont
  {Lu}}\ and\ \bibinfo {author} {\bibfnamefont {X.}~\bibnamefont {Wang}},\
  }\bibfield  {title} {\bibinfo {title} {Incorporating {H}eisenberg's
  uncertainty principle into quantum multiparameter estimation},\ }\href
  {https://doi.org/10.1103/PhysRevLett.126.120503} {\bibfield  {journal}
  {\bibinfo  {journal} {Phys. Rev. Lett.}\ }\textbf {\bibinfo {volume} {126}},\
  \bibinfo {pages} {120503} (\bibinfo {year} {2021})}\BibitemShut {NoStop}%
\bibitem [{\citenamefont {Chen}\ \emph {et~al.}(2024)\citenamefont {Chen},
  \citenamefont {Wang},\ and\ \citenamefont {Yuan}}]{Chen2024}%
  \BibitemOpen
  \bibfield  {author} {\bibinfo {author} {\bibfnamefont {H.}~\bibnamefont
  {Chen}}, \bibinfo {author} {\bibfnamefont {L.}~\bibnamefont {Wang}},\ and\
  \bibinfo {author} {\bibfnamefont {H.}~\bibnamefont {Yuan}},\ }\bibfield
  {title} {\bibinfo {title} {Simultaneous measurement of multiple incompatible
  observables and tradeoff in multiparameter quantum estimation},\ }\href
  {https://doi.org/10.1038/s41534-024-00894-x} {\bibfield  {journal} {\bibinfo
  {journal} {npj Quantum Inf.}\ }\textbf {\bibinfo {volume} {10}},\ \bibinfo
  {pages} {98} (\bibinfo {year} {2024})}\BibitemShut {NoStop}%
\bibitem [{\citenamefont {Rubio}\ and\ \citenamefont
  {Dunningham}(2020)}]{Rubio2020}%
  \BibitemOpen
  \bibfield  {author} {\bibinfo {author} {\bibfnamefont {J.}~\bibnamefont
  {Rubio}}\ and\ \bibinfo {author} {\bibfnamefont {J.}~\bibnamefont
  {Dunningham}},\ }\bibfield  {title} {\bibinfo {title} {{B}ayesian
  multiparameter quantum metrology with limited data},\ }\href
  {https://doi.org/10.1103/PhysRevA.101.032114} {\bibfield  {journal} {\bibinfo
   {journal} {Phys. Rev. A}\ }\textbf {\bibinfo {volume} {101}},\ \bibinfo
  {pages} {032114} (\bibinfo {year} {2020})}\BibitemShut {NoStop}%
\bibitem [{\citenamefont {Albarelli}\ \emph
  {et~al.}(2026{\natexlab{a}})\citenamefont {Albarelli}, \citenamefont
  {Branford},\ and\ \citenamefont {Rubio}}]{ABR2026}%
  \BibitemOpen
  \bibfield  {author} {\bibinfo {author} {\bibfnamefont {F.}~\bibnamefont
  {Albarelli}}, \bibinfo {author} {\bibfnamefont {D.}~\bibnamefont
  {Branford}},\ and\ \bibinfo {author} {\bibfnamefont {J.}~\bibnamefont
  {Rubio}},\ }\bibfield  {title} {\bibinfo {title} {Measurement incompatibility
  in {B}ayesian multiparameter quantum estimation},\ }\href
  {https://doi.org/10.22331/q-2026-08-13-2192} {\bibfield  {journal} {\bibinfo
  {journal} {Quantum}\ }\textbf {\bibinfo {volume} {10}},\ \bibinfo {pages}
  {2192} (\bibinfo {year} {2026}{\natexlab{a}})}\BibitemShut {NoStop}%
\bibitem [{\citenamefont {Albarelli}\ \emph
  {et~al.}(2026{\natexlab{b}})\citenamefont {Albarelli}, \citenamefont
  {Chessa},\ and\ \citenamefont {Rubio}}]{ACR2026}%
  \BibitemOpen
  \bibfield  {author} {\bibinfo {author} {\bibfnamefont {F.}~\bibnamefont
  {Albarelli}}, \bibinfo {author} {\bibfnamefont {S.}~\bibnamefont {Chessa}},\
  and\ \bibinfo {author} {\bibfnamefont {J.}~\bibnamefont {Rubio}},\ }\href
  {https://doi.org/10.48550/arXiv.2610.28070} {\bibinfo {title} {Measurement
  incompatibility in {B}ayesian quantum estimation beyond quadratic loss}}
  (\bibinfo {year} {2026}{\natexlab{b}}),\ \Eprint
  {https://arxiv.org/abs/2610.28070} {arXiv:2610.28070 [quant-ph]} \BibitemShut
  {NoStop}%
\bibitem [{\citenamefont {Albarelli}\ and\ \citenamefont
  {Demkowicz-Dobrza{\'n}ski}(2022)}]{RandomSensing2022}%
  \BibitemOpen
  \bibfield  {author} {\bibinfo {author} {\bibfnamefont {F.}~\bibnamefont
  {Albarelli}}\ and\ \bibinfo {author} {\bibfnamefont {R.}~\bibnamefont
  {Demkowicz-Dobrza{\'n}ski}},\ }\bibfield  {title} {\bibinfo {title} {Probe
  incompatibility in multiparameter noisy quantum metrology},\ }\href
  {https://doi.org/10.1103/PhysRevX.12.011039} {\bibfield  {journal} {\bibinfo
  {journal} {Phys. Rev. X}\ }\textbf {\bibinfo {volume} {12}},\ \bibinfo
  {pages} {011039} (\bibinfo {year} {2022})}\BibitemShut {NoStop}%
\bibitem [{\citenamefont {Hu}\ \emph {et~al.}(2024)\citenamefont {Hu},
  \citenamefont {Wang}, \citenamefont {Qiao}, \citenamefont {Isogawa},
  \citenamefont {Li}, \citenamefont {Yang}, \citenamefont {Wang}, \citenamefont
  {Cappellaro},\ and\ \citenamefont {Yuan}}]{Hu2024Control}%
  \BibitemOpen
  \bibfield  {author} {\bibinfo {author} {\bibfnamefont {Z.}~\bibnamefont
  {Hu}}, \bibinfo {author} {\bibfnamefont {S.}~\bibnamefont {Wang}}, \bibinfo
  {author} {\bibfnamefont {L.}~\bibnamefont {Qiao}}, \bibinfo {author}
  {\bibfnamefont {T.}~\bibnamefont {Isogawa}}, \bibinfo {author} {\bibfnamefont
  {C.}~\bibnamefont {Li}}, \bibinfo {author} {\bibfnamefont {Y.}~\bibnamefont
  {Yang}}, \bibinfo {author} {\bibfnamefont {G.}~\bibnamefont {Wang}}, \bibinfo
  {author} {\bibfnamefont {P.}~\bibnamefont {Cappellaro}},\ and\ \bibinfo
  {author} {\bibfnamefont {H.}~\bibnamefont {Yuan}},\ }\href
  {https://doi.org/10.48550/arXiv.2411.18896} {\bibinfo {title} {Control
  incompatibility in multiparameter quantum metrology}} (\bibinfo {year}
  {2024}),\ \Eprint {https://arxiv.org/abs/2411.18896} {arXiv:2411.18896
  [quant-ph]} \BibitemShut {NoStop}%
\bibitem [{\citenamefont {Albarelli}\ \emph {et~al.}(2018)\citenamefont
  {Albarelli}, \citenamefont {Rossi}, \citenamefont {Tamascelli},\ and\
  \citenamefont {Genoni}}]{Albarelli2018Monitoring}%
  \BibitemOpen
  \bibfield  {author} {\bibinfo {author} {\bibfnamefont {F.}~\bibnamefont
  {Albarelli}}, \bibinfo {author} {\bibfnamefont {M.~A.~C.}\ \bibnamefont
  {Rossi}}, \bibinfo {author} {\bibfnamefont {D.}~\bibnamefont {Tamascelli}},\
  and\ \bibinfo {author} {\bibfnamefont {M.~G.}\ \bibnamefont {Genoni}},\
  }\bibfield  {title} {\bibinfo {title} {Restoring {H}eisenberg scaling in
  noisy quantum metrology by monitoring the environment},\ }\href
  {https://doi.org/10.22331/q-2018-12-03-110} {\bibfield  {journal} {\bibinfo
  {journal} {Quantum}\ }\textbf {\bibinfo {volume} {2}},\ \bibinfo {pages}
  {110} (\bibinfo {year} {2018})}\BibitemShut {NoStop}%
\bibitem [{\citenamefont {Schr{\"o}dinger}(1936)}]{Schroedinger1936}%
  \BibitemOpen
  \bibfield  {author} {\bibinfo {author} {\bibfnamefont {E.}~\bibnamefont
  {Schr{\"o}dinger}},\ }\bibfield  {title} {\bibinfo {title} {Probability
  relations between separated systems},\ }\href
  {https://doi.org/10.1017/S0305004100019137} {\bibfield  {journal} {\bibinfo
  {journal} {Math. Proc. Cambridge Philos. Soc.}\ }\textbf {\bibinfo {volume}
  {32}},\ \bibinfo {pages} {446} (\bibinfo {year} {1936})}\BibitemShut
  {NoStop}%
\bibitem [{\citenamefont {Gisin}(1989)}]{Gisin1989}%
  \BibitemOpen
  \bibfield  {author} {\bibinfo {author} {\bibfnamefont {N.}~\bibnamefont
  {Gisin}},\ }\bibfield  {title} {\bibinfo {title} {Stochastic quantum dynamics
  and relativity},\ }\href {https://doi.org/10.5169/seals-116034} {\bibfield
  {journal} {\bibinfo  {journal} {Helv. Phys. Acta}\ }\textbf {\bibinfo
  {volume} {62}},\ \bibinfo {pages} {363} (\bibinfo {year} {1989})}\BibitemShut
  {NoStop}%
\bibitem [{\citenamefont {Hughston}\ \emph {et~al.}(1993)\citenamefont
  {Hughston}, \citenamefont {Jozsa},\ and\ \citenamefont {Wootters}}]{HJW1993}%
  \BibitemOpen
  \bibfield  {author} {\bibinfo {author} {\bibfnamefont {L.~P.}\ \bibnamefont
  {Hughston}}, \bibinfo {author} {\bibfnamefont {R.}~\bibnamefont {Jozsa}},\
  and\ \bibinfo {author} {\bibfnamefont {W.~K.}\ \bibnamefont {Wootters}},\
  }\bibfield  {title} {\bibinfo {title} {A complete classification of quantum
  ensembles having a given density matrix},\ }\href
  {https://doi.org/10.1016/0375-9601(93)90880-9} {\bibfield  {journal}
  {\bibinfo  {journal} {Phys. Lett. A}\ }\textbf {\bibinfo {volume} {183}},\
  \bibinfo {pages} {14} (\bibinfo {year} {1993})}\BibitemShut {NoStop}%
\bibitem [{\citenamefont {Nielsen}\ and\ \citenamefont
  {Chuang}(2010)}]{NielsenChuang2010}%
  \BibitemOpen
  \bibfield  {author} {\bibinfo {author} {\bibfnamefont {M.~A.}\ \bibnamefont
  {Nielsen}}\ and\ \bibinfo {author} {\bibfnamefont {I.~L.}\ \bibnamefont
  {Chuang}},\ }\href {https://doi.org/10.1017/CBO9780511976667} {\emph
  {\bibinfo {title} {Quantum Computation and Quantum Information, 10th
  Anniversary Edition}}}\ (\bibinfo  {publisher} {Cambridge University Press},\
  \bibinfo {address} {Cambridge},\ \bibinfo {year} {2010})\BibitemShut
  {NoStop}%
\bibitem [{\citenamefont {T{\'o}th}\ and\ \citenamefont
  {Petz}(2013)}]{TothPetz2013}%
  \BibitemOpen
  \bibfield  {author} {\bibinfo {author} {\bibfnamefont {G.}~\bibnamefont
  {T{\'o}th}}\ and\ \bibinfo {author} {\bibfnamefont {D.}~\bibnamefont
  {Petz}},\ }\bibfield  {title} {\bibinfo {title} {Extremal properties of the
  variance and the quantum {F}isher information},\ }\href
  {https://doi.org/10.1103/PhysRevA.87.032324} {\bibfield  {journal} {\bibinfo
  {journal} {Phys. Rev. A}\ }\textbf {\bibinfo {volume} {87}},\ \bibinfo
  {pages} {032324} (\bibinfo {year} {2013})}\BibitemShut {NoStop}%
\bibitem [{\citenamefont {Yu}(2013)}]{Yu2013}%
  \BibitemOpen
  \bibfield  {author} {\bibinfo {author} {\bibfnamefont {S.}~\bibnamefont
  {Yu}},\ }\href {https://doi.org/10.48550/arXiv.1302.5311} {\bibinfo {title}
  {Quantum {F}isher information as the convex roof of variance}} (\bibinfo
  {year} {2013}),\ \Eprint {https://arxiv.org/abs/1302.5311} {arXiv:1302.5311
  [quant-ph]} \BibitemShut {NoStop}%
\bibitem [{\citenamefont {Xu}(2021)}]{Xu2021Preprint}%
  \BibitemOpen
  \bibfield  {author} {\bibinfo {author} {\bibfnamefont {J.}~\bibnamefont
  {Xu}},\ }\href {https://doi.org/10.48550/arXiv.2107.10615} {\bibinfo {title}
  {Quantifying coherence with respect to general measurements via quantum
  {F}isher information}} (\bibinfo {year} {2021}),\ \Eprint
  {https://arxiv.org/abs/2107.10615v1} {arXiv:2107.10615v1 [quant-ph]}
  \BibitemShut {NoStop}%
\bibitem [{\citenamefont {Xu}(2022)}]{Xu2022}%
  \BibitemOpen
  \bibfield  {author} {\bibinfo {author} {\bibfnamefont {J.}~\bibnamefont
  {Xu}},\ }\bibfield  {title} {\bibinfo {title} {Comment on ``{Q}uantum
  coherence measures based on {F}isher information with applications''},\
  }\href {https://doi.org/10.1103/PhysRevA.105.056401} {\bibfield  {journal}
  {\bibinfo  {journal} {Phys. Rev. A}\ }\textbf {\bibinfo {volume} {105}},\
  \bibinfo {pages} {056401} (\bibinfo {year} {2022})}\BibitemShut {NoStop}%
\bibitem [{\citenamefont {T{\'o}th}\ and\ \citenamefont
  {Fr{\"o}wis}(2022)}]{TothFroewis2022}%
  \BibitemOpen
  \bibfield  {author} {\bibinfo {author} {\bibfnamefont {G.}~\bibnamefont
  {T{\'o}th}}\ and\ \bibinfo {author} {\bibfnamefont {F.}~\bibnamefont
  {Fr{\"o}wis}},\ }\bibfield  {title} {\bibinfo {title} {Uncertainty relations
  with the variance and the quantum {F}isher information based on convex
  decompositions of density matrices},\ }\href
  {https://doi.org/10.1103/PhysRevResearch.4.013075} {\bibfield  {journal}
  {\bibinfo  {journal} {Phys. Rev. Res.}\ }\textbf {\bibinfo {volume} {4}},\
  \bibinfo {pages} {013075} (\bibinfo {year} {2022})}\BibitemShut {NoStop}%
\bibitem [{\citenamefont {Kudo}\ and\ \citenamefont
  {Tajima}(2023)}]{KudoTajima2023}%
  \BibitemOpen
  \bibfield  {author} {\bibinfo {author} {\bibfnamefont {D.}~\bibnamefont
  {Kudo}}\ and\ \bibinfo {author} {\bibfnamefont {H.}~\bibnamefont {Tajima}},\
  }\bibfield  {title} {\bibinfo {title} {{F}isher information matrix as a
  resource measure in the resource theory of asymmetry with general
  connected-{L}ie-group symmetry},\ }\href
  {https://doi.org/10.1103/PhysRevA.107.062418} {\bibfield  {journal} {\bibinfo
   {journal} {Phys. Rev. A}\ }\textbf {\bibinfo {volume} {107}},\ \bibinfo
  {pages} {062418} (\bibinfo {year} {2023})}\BibitemShut {NoStop}%
\bibitem [{\citenamefont {T{\'o}th}\ and\ \citenamefont
  {Pitrik}(2026)}]{TothSpin2026}%
  \BibitemOpen
  \bibfield  {author} {\bibinfo {author} {\bibfnamefont {G.}~\bibnamefont
  {T{\'o}th}}\ and\ \bibinfo {author} {\bibfnamefont {J.}~\bibnamefont
  {Pitrik}},\ }\href {https://doi.org/10.48550/arXiv.2605.03022} {\bibinfo
  {title} {Quantum {F}isher information and separable energy minima in spin
  systems}} (\bibinfo {year} {2026}),\ \Eprint
  {https://arxiv.org/abs/2605.03022v3} {arXiv:2605.03022v3 [quant-ph]}
  \BibitemShut {NoStop}%
\bibitem [{\citenamefont {G{\'o}recki}\ and\ \citenamefont
  {Demkowicz-Dobrza{\'n}ski}(2022)}]{Gorecki2022}%
  \BibitemOpen
  \bibfield  {author} {\bibinfo {author} {\bibfnamefont {W.}~\bibnamefont
  {G{\'o}recki}}\ and\ \bibinfo {author} {\bibfnamefont {R.}~\bibnamefont
  {Demkowicz-Dobrza{\'n}ski}},\ }\bibfield  {title} {\bibinfo {title}
  {Multiple-phase quantum interferometry: Real and apparent gains of measuring
  all the phases simultaneously},\ }\href
  {https://doi.org/10.1103/PhysRevLett.128.040504} {\bibfield  {journal}
  {\bibinfo  {journal} {Phys. Rev. Lett.}\ }\textbf {\bibinfo {volume} {128}},\
  \bibinfo {pages} {040504} (\bibinfo {year} {2022})}\BibitemShut {NoStop}%
\bibitem [{Our()}]{OurSM}%
  \BibitemOpen
  \bibinfo {note} {{See Supplemental Material at [URL will be inserted by
  publisher] for derivations, preparation ensembles, and readout protocols,
  which includes
  Refs.~\cite{Cerezo2021,GlashoffBronstein2013,KiukasMcNultyPellonpaa2022,Osborne2005,Uhlmann2010,YaoCloner2014}.}}\BibitemShut
  {Stop}%
\bibitem [{\citenamefont {Alipour}\ and\ \citenamefont
  {Rezakhani}(2015)}]{AlipourRezakhani2015}%
  \BibitemOpen
  \bibfield  {author} {\bibinfo {author} {\bibfnamefont {S.}~\bibnamefont
  {Alipour}}\ and\ \bibinfo {author} {\bibfnamefont {A.~T.}\ \bibnamefont
  {Rezakhani}},\ }\bibfield  {title} {\bibinfo {title} {Extended convexity of
  quantum {F}isher information in quantum metrology},\ }\href
  {https://doi.org/10.1103/PhysRevA.91.042104} {\bibfield  {journal} {\bibinfo
  {journal} {Phys. Rev. A}\ }\textbf {\bibinfo {volume} {91}},\ \bibinfo
  {pages} {042104} (\bibinfo {year} {2015})}\BibitemShut {NoStop}%
\bibitem [{\citenamefont {Yadin}\ \emph {et~al.}(2021)\citenamefont {Yadin},
  \citenamefont {Fadel},\ and\ \citenamefont
  {Gessner}}]{YadinFadelGessner2021}%
  \BibitemOpen
  \bibfield  {author} {\bibinfo {author} {\bibfnamefont {B.}~\bibnamefont
  {Yadin}}, \bibinfo {author} {\bibfnamefont {M.}~\bibnamefont {Fadel}},\ and\
  \bibinfo {author} {\bibfnamefont {M.}~\bibnamefont {Gessner}},\ }\bibfield
  {title} {\bibinfo {title} {Metrological complementarity reveals the
  {E}instein--{P}odolsky--{R}osen paradox},\ }\href
  {https://doi.org/10.1038/s41467-021-22353-3} {\bibfield  {journal} {\bibinfo
  {journal} {Nat. Commun.}\ }\textbf {\bibinfo {volume} {12}},\ \bibinfo
  {pages} {2410} (\bibinfo {year} {2021})},\ \bibinfo {note}
  {\href{https://doi.org/10.1038/s41467-021-26597-x}{Author Correction, Nat.
  Commun. \textbf{12}, 6481 (2021)}}\BibitemShut {NoStop}%
\bibitem [{\citenamefont {Harremo{\"e}s}\ and\ \citenamefont
  {Tops{\o}e}(2001)}]{HarremoesTopsoe2001}%
  \BibitemOpen
  \bibfield  {author} {\bibinfo {author} {\bibfnamefont {P.}~\bibnamefont
  {Harremo{\"e}s}}\ and\ \bibinfo {author} {\bibfnamefont {F.}~\bibnamefont
  {Tops{\o}e}},\ }\bibfield  {title} {\bibinfo {title} {Inequalities between
  entropy and index of coincidence derived from information diagrams},\ }\href
  {https://doi.org/10.1109/18.959272} {\bibfield  {journal} {\bibinfo
  {journal} {IEEE Trans. Inf. Theory}\ }\textbf {\bibinfo {volume} {47}},\
  \bibinfo {pages} {2944} (\bibinfo {year} {2001})}\BibitemShut {NoStop}%
\bibitem [{\citenamefont {Lu}\ \emph {et~al.}(2020)\citenamefont {Lu},
  \citenamefont {Ma},\ and\ \citenamefont {Zhang}}]{LuMaZhang2020}%
  \BibitemOpen
  \bibfield  {author} {\bibinfo {author} {\bibfnamefont {X.-M.}\ \bibnamefont
  {Lu}}, \bibinfo {author} {\bibfnamefont {Z.}~\bibnamefont {Ma}},\ and\
  \bibinfo {author} {\bibfnamefont {C.}~\bibnamefont {Zhang}},\ }\bibfield
  {title} {\bibinfo {title} {Generalized-mean {C}ram{\'e}r--{R}ao bounds for
  multiparameter quantum metrology},\ }\href
  {https://doi.org/10.1103/PhysRevA.101.022303} {\bibfield  {journal} {\bibinfo
   {journal} {Phys. Rev. A}\ }\textbf {\bibinfo {volume} {101}},\ \bibinfo
  {pages} {022303} (\bibinfo {year} {2020})}\BibitemShut {NoStop}%
\bibitem [{\citenamefont {Li}\ \emph {et~al.}(2021)\citenamefont {Li},
  \citenamefont {Wang}, \citenamefont {Shen},\ and\ \citenamefont
  {Li}}]{LiEtAl2021}%
  \BibitemOpen
  \bibfield  {author} {\bibinfo {author} {\bibfnamefont {L.}~\bibnamefont
  {Li}}, \bibinfo {author} {\bibfnamefont {Q.-W.}\ \bibnamefont {Wang}},
  \bibinfo {author} {\bibfnamefont {S.-Q.}\ \bibnamefont {Shen}},\ and\
  \bibinfo {author} {\bibfnamefont {M.}~\bibnamefont {Li}},\ }\bibfield
  {title} {\bibinfo {title} {Quantum coherence measures based on {F}isher
  information with applications},\ }\href
  {https://doi.org/10.1103/PhysRevA.103.012401} {\bibfield  {journal} {\bibinfo
   {journal} {Phys. Rev. A}\ }\textbf {\bibinfo {volume} {103}},\ \bibinfo
  {pages} {012401} (\bibinfo {year} {2021})}\BibitemShut {NoStop}%
\bibitem [{\citenamefont {Zhao}\ \emph {et~al.}(2022)\citenamefont {Zhao},
  \citenamefont {Zhang},\ and\ \citenamefont {Fei}}]{ZhaoZhangFei2022}%
  \BibitemOpen
  \bibfield  {author} {\bibinfo {author} {\bibfnamefont {M.-J.}\ \bibnamefont
  {Zhao}}, \bibinfo {author} {\bibfnamefont {L.}~\bibnamefont {Zhang}},\ and\
  \bibinfo {author} {\bibfnamefont {S.-M.}\ \bibnamefont {Fei}},\ }\bibfield
  {title} {\bibinfo {title} {Standard symmetrized variance with applications to
  coherence, uncertainty, and entanglement},\ }\href
  {https://doi.org/10.1103/PhysRevA.106.012417} {\bibfield  {journal} {\bibinfo
   {journal} {Phys. Rev. A}\ }\textbf {\bibinfo {volume} {106}},\ \bibinfo
  {pages} {012417} (\bibinfo {year} {2022})}\BibitemShut {NoStop}%
\bibitem [{\citenamefont {Bischof}\ \emph {et~al.}(2019)\citenamefont
  {Bischof}, \citenamefont {Kampermann},\ and\ \citenamefont
  {Bru{\ss}}}]{Bischof2019}%
  \BibitemOpen
  \bibfield  {author} {\bibinfo {author} {\bibfnamefont {F.}~\bibnamefont
  {Bischof}}, \bibinfo {author} {\bibfnamefont {H.}~\bibnamefont
  {Kampermann}},\ and\ \bibinfo {author} {\bibfnamefont {D.}~\bibnamefont
  {Bru{\ss}}},\ }\bibfield  {title} {\bibinfo {title} {Resource theory of
  coherence based on positive-operator-valued measures},\ }\href
  {https://doi.org/10.1103/PhysRevLett.123.110402} {\bibfield  {journal}
  {\bibinfo  {journal} {Phys. Rev. Lett.}\ }\textbf {\bibinfo {volume} {123}},\
  \bibinfo {pages} {110402} (\bibinfo {year} {2019})}\BibitemShut {NoStop}%
\bibitem [{\citenamefont {Losada}\ \emph {et~al.}(2022)\citenamefont {Losada},
  \citenamefont {Bosyk}, \citenamefont {Freytes},\ and\ \citenamefont
  {Sergioli}}]{Losada2022}%
  \BibitemOpen
  \bibfield  {author} {\bibinfo {author} {\bibfnamefont {M.}~\bibnamefont
  {Losada}}, \bibinfo {author} {\bibfnamefont {G.~M.}\ \bibnamefont {Bosyk}},
  \bibinfo {author} {\bibfnamefont {H.}~\bibnamefont {Freytes}},\ and\ \bibinfo
  {author} {\bibfnamefont {G.}~\bibnamefont {Sergioli}},\ }\bibfield  {title}
  {\bibinfo {title} {Coherence resource power of isocoherent states},\ }\href
  {https://doi.org/10.1038/s41598-022-11300-x} {\bibfield  {journal} {\bibinfo
  {journal} {Sci. Rep.}\ }\textbf {\bibinfo {volume} {12}},\ \bibinfo {pages}
  {7329} (\bibinfo {year} {2022})}\BibitemShut {NoStop}%
\bibitem [{\citenamefont {Cui}\ and\ \citenamefont {Liu}(2023)}]{Cui2023}%
  \BibitemOpen
  \bibfield  {author} {\bibinfo {author} {\bibfnamefont {X.-D.}\ \bibnamefont
  {Cui}}\ and\ \bibinfo {author} {\bibfnamefont {C.~L.}\ \bibnamefont {Liu}},\
  }\bibfield  {title} {\bibinfo {title} {Closed expressions for one-qubit
  states of convex roof coherence measures},\ }\href
  {https://doi.org/10.1088/1751-8121/ace749} {\bibfield  {journal} {\bibinfo
  {journal} {J. Phys. A: Math. Theor.}\ }\textbf {\bibinfo {volume} {56}},\
  \bibinfo {pages} {345301} (\bibinfo {year} {2023})}\BibitemShut {NoStop}%
\bibitem [{\citenamefont {Kahn}\ and\ \citenamefont
  {Gu{\c{t}}{\u{a}}}(2009)}]{KahnGuta2009}%
  \BibitemOpen
  \bibfield  {author} {\bibinfo {author} {\bibfnamefont {J.}~\bibnamefont
  {Kahn}}\ and\ \bibinfo {author} {\bibfnamefont {M.}~\bibnamefont
  {Gu{\c{t}}{\u{a}}}},\ }\bibfield  {title} {\bibinfo {title} {Local asymptotic
  normality for finite dimensional quantum systems},\ }\href
  {https://doi.org/10.1007/s00220-009-0787-3} {\bibfield  {journal} {\bibinfo
  {journal} {Commun. Math. Phys.}\ }\textbf {\bibinfo {volume} {289}},\
  \bibinfo {pages} {597} (\bibinfo {year} {2009})}\BibitemShut {NoStop}%
\bibitem [{\citenamefont {Yamagata}\ \emph {et~al.}(2013)\citenamefont
  {Yamagata}, \citenamefont {Fujiwara},\ and\ \citenamefont
  {Gill}}]{Yamagata2013}%
  \BibitemOpen
  \bibfield  {author} {\bibinfo {author} {\bibfnamefont {K.}~\bibnamefont
  {Yamagata}}, \bibinfo {author} {\bibfnamefont {A.}~\bibnamefont {Fujiwara}},\
  and\ \bibinfo {author} {\bibfnamefont {R.~D.}\ \bibnamefont {Gill}},\
  }\bibfield  {title} {\bibinfo {title} {Quantum local asymptotic normality
  based on a new quantum likelihood ratio},\ }\href
  {https://doi.org/10.1214/13-AOS1147} {\bibfield  {journal} {\bibinfo
  {journal} {Ann. Stat.}\ }\textbf {\bibinfo {volume} {41}},\ \bibinfo {pages}
  {2197} (\bibinfo {year} {2013})}\BibitemShut {NoStop}%
\bibitem [{\citenamefont {Fujiwara}\ and\ \citenamefont
  {Yamagata}(2023)}]{Fujiwara2023}%
  \BibitemOpen
  \bibfield  {author} {\bibinfo {author} {\bibfnamefont {A.}~\bibnamefont
  {Fujiwara}}\ and\ \bibinfo {author} {\bibfnamefont {K.}~\bibnamefont
  {Yamagata}},\ }\bibfield  {title} {\bibinfo {title} {Efficiency of estimators
  for locally asymptotically normal quantum statistical models},\ }\href
  {https://doi.org/10.1214/23-AOS2285} {\bibfield  {journal} {\bibinfo
  {journal} {Ann. Stat.}\ }\textbf {\bibinfo {volume} {51}},\ \bibinfo {pages}
  {1159} (\bibinfo {year} {2023})}\BibitemShut {NoStop}%
\bibitem [{\citenamefont {Suzuki}\ \emph {et~al.}(2020)\citenamefont {Suzuki},
  \citenamefont {Yang},\ and\ \citenamefont {Hayashi}}]{SuzukiYangHayashi2020}%
  \BibitemOpen
  \bibfield  {author} {\bibinfo {author} {\bibfnamefont {J.}~\bibnamefont
  {Suzuki}}, \bibinfo {author} {\bibfnamefont {Y.}~\bibnamefont {Yang}},\ and\
  \bibinfo {author} {\bibfnamefont {M.}~\bibnamefont {Hayashi}},\ }\bibfield
  {title} {\bibinfo {title} {Quantum state estimation with nuisance
  parameters},\ }\href {https://doi.org/10.1088/1751-8121/ab8b78} {\bibfield
  {journal} {\bibinfo  {journal} {J. Phys. A: Math. Theor.}\ }\textbf {\bibinfo
  {volume} {53}},\ \bibinfo {pages} {453001} (\bibinfo {year} {2020})},\
  \bibinfo {note} {\href{https://doi.org/10.1088/1751-8121/ad2f10}{Corrigendum,
  J. Phys. A: Math. Theor. \textbf{57}, 129501 (2024)}}\BibitemShut {NoStop}%
\bibitem [{\citenamefont {Uhlmann}(1986)}]{Uhlmann1986}%
  \BibitemOpen
  \bibfield  {author} {\bibinfo {author} {\bibfnamefont {A.}~\bibnamefont
  {Uhlmann}},\ }\bibfield  {title} {\bibinfo {title} {Parallel transport and
  ``quantum holonomy'' along density operators},\ }\href
  {https://doi.org/10.1016/0034-4877(86)90055-8} {\bibfield  {journal}
  {\bibinfo  {journal} {Rep. Math. Phys.}\ }\textbf {\bibinfo {volume} {24}},\
  \bibinfo {pages} {229} (\bibinfo {year} {1986})}\BibitemShut {NoStop}%
\bibitem [{\citenamefont {Matsumoto}(1997)}]{MatsumotoParallel1997}%
  \BibitemOpen
  \bibfield  {author} {\bibinfo {author} {\bibfnamefont {K.}~\bibnamefont
  {Matsumoto}},\ }\href {https://doi.org/10.48550/arXiv.quant-ph/9711027}
  {\bibinfo {title} {{U}hlmann's parallelism in quantum estimation theory}}
  (\bibinfo {year} {1997}),\ \Eprint {https://arxiv.org/abs/quant-ph/9711027}
  {arXiv:quant-ph/9711027 [quant-ph]} \BibitemShut {NoStop}%
\bibitem [{\citenamefont {Dittmann}\ and\ \citenamefont
  {Uhlmann}(1999)}]{DittmannUhlmann1999}%
  \BibitemOpen
  \bibfield  {author} {\bibinfo {author} {\bibfnamefont {J.}~\bibnamefont
  {Dittmann}}\ and\ \bibinfo {author} {\bibfnamefont {A.}~\bibnamefont
  {Uhlmann}},\ }\bibfield  {title} {\bibinfo {title} {Connections and metrics
  respecting purification of quantum states},\ }\href
  {https://doi.org/10.1063/1.532884} {\bibfield  {journal} {\bibinfo  {journal}
  {J. Math. Phys.}\ }\textbf {\bibinfo {volume} {40}},\ \bibinfo {pages} {3246}
  (\bibinfo {year} {1999})}\BibitemShut {NoStop}%
\bibitem [{\citenamefont {Carollo}\ \emph {et~al.}(2018)\citenamefont
  {Carollo}, \citenamefont {Spagnolo},\ and\ \citenamefont
  {Valenti}}]{Carollo2018}%
  \BibitemOpen
  \bibfield  {author} {\bibinfo {author} {\bibfnamefont {A.}~\bibnamefont
  {Carollo}}, \bibinfo {author} {\bibfnamefont {B.}~\bibnamefont {Spagnolo}},\
  and\ \bibinfo {author} {\bibfnamefont {D.}~\bibnamefont {Valenti}},\
  }\bibfield  {title} {\bibinfo {title} {{U}hlmann curvature in dissipative
  phase transitions},\ }\href {https://doi.org/10.1038/s41598-018-27362-9}
  {\bibfield  {journal} {\bibinfo  {journal} {Sci. Rep.}\ }\textbf {\bibinfo
  {volume} {8}},\ \bibinfo {pages} {9852} (\bibinfo {year} {2018})}\BibitemShut
  {NoStop}%
\bibitem [{\citenamefont {Carollo}\ \emph {et~al.}(2019)\citenamefont
  {Carollo}, \citenamefont {Spagnolo}, \citenamefont {Dubkov},\ and\
  \citenamefont {Valenti}}]{Carollo2019}%
  \BibitemOpen
  \bibfield  {author} {\bibinfo {author} {\bibfnamefont {A.}~\bibnamefont
  {Carollo}}, \bibinfo {author} {\bibfnamefont {B.}~\bibnamefont {Spagnolo}},
  \bibinfo {author} {\bibfnamefont {A.~A.}\ \bibnamefont {Dubkov}},\ and\
  \bibinfo {author} {\bibfnamefont {D.}~\bibnamefont {Valenti}},\ }\bibfield
  {title} {\bibinfo {title} {On quantumness in multi-parameter quantum
  estimation},\ }\href {https://doi.org/10.1088/1742-5468/ab3ccb} {\bibfield
  {journal} {\bibinfo  {journal} {J. Stat. Mech.: Theory Exp.}\ }\textbf
  {\bibinfo {volume} {2019}}\bibfield  {number} {\bibinfo  {number} { (9)},\
  \bibinfo {pages} {094010}},\ }\bibinfo {note}
  {\href{https://doi.org/10.1088/1742-5468/ab6f5e}{Erratum, J. Stat. Mech.
  (2020) 029902}}\BibitemShut {NoStop}%
\bibitem [{\citenamefont {Hou}\ and\ \citenamefont {Guo}(2026)}]{HouGuo2026}%
  \BibitemOpen
  \bibfield  {author} {\bibinfo {author} {\bibfnamefont {X.-Y.}\ \bibnamefont
  {Hou}}\ and\ \bibinfo {author} {\bibfnamefont {H.}~\bibnamefont {Guo}},\
  }\href {https://doi.org/10.48550/arXiv.2609.21875} {\bibinfo {title}
  {{U}hlmann geometry of fixed-rank density matrices: A fiber-bundle approach}}
  (\bibinfo {year} {2026}),\ \Eprint {https://arxiv.org/abs/2609.21875}
  {arXiv:2609.21875 [quant-ph]} \BibitemShut {NoStop}%
\bibitem [{\citenamefont {Ge}\ \emph {et~al.}(2026)\citenamefont {Ge},
  \citenamefont {Hu}, \citenamefont {Deng},\ and\ \citenamefont {Lu}}]{Ge2026}%
  \BibitemOpen
  \bibfield  {author} {\bibinfo {author} {\bibfnamefont {Y.-L.}\ \bibnamefont
  {Ge}}, \bibinfo {author} {\bibfnamefont {B.-S.}\ \bibnamefont {Hu}}, \bibinfo
  {author} {\bibfnamefont {L.-Y.}\ \bibnamefont {Deng}},\ and\ \bibinfo
  {author} {\bibfnamefont {X.-M.}\ \bibnamefont {Lu}},\ }\bibfield  {title}
  {\bibinfo {title} {Quantifying {U}hlmann curvature from {Y}ang--{M}ills-type
  action density and its implications in quantum multiparameter estimation},\
  }\bibfield  {journal} {\bibinfo  {journal} {Commun. Theor. Phys.}\ }\href
  {https://doi.org/10.1088/1572-9494/aeae0f} {10.1088/1572-9494/aeae0f}
  (\bibinfo {year} {2026}),\ \bibinfo {note} {in press}\BibitemShut {NoStop}%
\bibitem [{\citenamefont {Wigner}\ and\ \citenamefont
  {Yanase}(1963)}]{WignerYanase1963}%
  \BibitemOpen
  \bibfield  {author} {\bibinfo {author} {\bibfnamefont {E.~P.}\ \bibnamefont
  {Wigner}}\ and\ \bibinfo {author} {\bibfnamefont {M.~M.}\ \bibnamefont
  {Yanase}},\ }\bibfield  {title} {\bibinfo {title} {Information contents of
  distributions},\ }\href {https://doi.org/10.1073/pnas.49.6.910} {\bibfield
  {journal} {\bibinfo  {journal} {Proc. Natl. Acad. Sci. U.S.A.}\ }\textbf
  {\bibinfo {volume} {49}},\ \bibinfo {pages} {910} (\bibinfo {year}
  {1963})}\BibitemShut {NoStop}%
\bibitem [{\citenamefont {Vollbrecht}\ and\ \citenamefont
  {Werner}(2001)}]{VollbrechtWerner2001}%
  \BibitemOpen
  \bibfield  {author} {\bibinfo {author} {\bibfnamefont {K.~G.~H.}\
  \bibnamefont {Vollbrecht}}\ and\ \bibinfo {author} {\bibfnamefont {R.~F.}\
  \bibnamefont {Werner}},\ }\bibfield  {title} {\bibinfo {title} {Entanglement
  measures under symmetry},\ }\href
  {https://doi.org/10.1103/PhysRevA.64.062307} {\bibfield  {journal} {\bibinfo
  {journal} {Phys. Rev. A}\ }\textbf {\bibinfo {volume} {64}},\ \bibinfo
  {pages} {062307} (\bibinfo {year} {2001})}\BibitemShut {NoStop}%
\bibitem [{\citenamefont {Rungta}\ and\ \citenamefont
  {Caves}(2003)}]{RungtaCaves2003}%
  \BibitemOpen
  \bibfield  {author} {\bibinfo {author} {\bibfnamefont {P.}~\bibnamefont
  {Rungta}}\ and\ \bibinfo {author} {\bibfnamefont {C.~M.}\ \bibnamefont
  {Caves}},\ }\bibfield  {title} {\bibinfo {title} {Concurrence-based
  entanglement measures for isotropic states},\ }\href
  {https://doi.org/10.1103/PhysRevA.67.012307} {\bibfield  {journal} {\bibinfo
  {journal} {Phys. Rev. A}\ }\textbf {\bibinfo {volume} {67}},\ \bibinfo
  {pages} {012307} (\bibinfo {year} {2003})}\BibitemShut {NoStop}%
\bibitem [{\citenamefont {Benatti}\ \emph {et~al.}(2003)\citenamefont
  {Benatti}, \citenamefont {Narnhofer},\ and\ \citenamefont
  {Uhlmann}}]{Benatti2003}%
  \BibitemOpen
  \bibfield  {author} {\bibinfo {author} {\bibfnamefont {F.}~\bibnamefont
  {Benatti}}, \bibinfo {author} {\bibfnamefont {H.}~\bibnamefont {Narnhofer}},\
  and\ \bibinfo {author} {\bibfnamefont {A.}~\bibnamefont {Uhlmann}},\
  }\bibfield  {title} {\bibinfo {title} {Broken symmetries in the entanglement
  of formation},\ }\href {https://doi.org/10.1063/1.1570509} {\bibfield
  {journal} {\bibinfo  {journal} {J. Math. Phys.}\ }\textbf {\bibinfo {volume}
  {44}},\ \bibinfo {pages} {2402} (\bibinfo {year} {2003})}\BibitemShut
  {NoStop}%
\bibitem [{\citenamefont {Hellmund}(2013)}]{Hellmund2013}%
  \BibitemOpen
  \bibfield  {author} {\bibinfo {author} {\bibfnamefont {M.}~\bibnamefont
  {Hellmund}},\ }\bibfield  {title} {\bibinfo {title} {Entanglement and output
  entropy of the diagonal map},\ }\href {https://doi.org/10.26421/QIC13.5-6-2}
  {\bibfield  {journal} {\bibinfo  {journal} {Quantum Inf. Comput.}\ }\textbf
  {\bibinfo {volume} {13}},\ \bibinfo {pages} {379} (\bibinfo {year}
  {2013})}\BibitemShut {NoStop}%
\bibitem [{\citenamefont {Rastegin}(2023)}]{Rastegin2023}%
  \BibitemOpen
  \bibfield  {author} {\bibinfo {author} {\bibfnamefont {A.~E.}\ \bibnamefont
  {Rastegin}},\ }\bibfield  {title} {\bibinfo {title} {Entropic uncertainty
  relations from equiangular tight frames and their applications},\ }\href
  {https://doi.org/10.1098/rspa.2022.0546} {\bibfield  {journal} {\bibinfo
  {journal} {Proc. R. Soc. A}\ }\textbf {\bibinfo {volume} {479}},\ \bibinfo
  {pages} {20220546} (\bibinfo {year} {2023})}\BibitemShut {NoStop}%
\bibitem [{\citenamefont {Xia}\ \emph {et~al.}(2005)\citenamefont {Xia},
  \citenamefont {Zhou},\ and\ \citenamefont {Giannakis}}]{Xia2005}%
  \BibitemOpen
  \bibfield  {author} {\bibinfo {author} {\bibfnamefont {P.}~\bibnamefont
  {Xia}}, \bibinfo {author} {\bibfnamefont {S.}~\bibnamefont {Zhou}},\ and\
  \bibinfo {author} {\bibfnamefont {G.~B.}\ \bibnamefont {Giannakis}},\
  }\bibfield  {title} {\bibinfo {title} {Achieving the {W}elch bound with
  difference sets},\ }\href {https://doi.org/10.1109/TIT.2005.846411}
  {\bibfield  {journal} {\bibinfo  {journal} {IEEE Trans. Inf. Theory}\
  }\textbf {\bibinfo {volume} {51}},\ \bibinfo {pages} {1900} (\bibinfo {year}
  {2005})}\BibitemShut {NoStop}%
\bibitem [{\citenamefont {Renes}(2007)}]{Renes2007}%
  \BibitemOpen
  \bibfield  {author} {\bibinfo {author} {\bibfnamefont {J.~M.}\ \bibnamefont
  {Renes}},\ }\bibfield  {title} {\bibinfo {title} {Equiangular tight frames
  from {P}aley tournaments},\ }\href
  {https://doi.org/10.1016/j.laa.2007.05.029} {\bibfield  {journal} {\bibinfo
  {journal} {Linear Algebra Appl.}\ }\textbf {\bibinfo {volume} {426}},\
  \bibinfo {pages} {497} (\bibinfo {year} {2007})}\BibitemShut {NoStop}%
\bibitem [{\citenamefont {Yao}\ \emph {et~al.}(2014{\natexlab{a}})\citenamefont
  {Yao}, \citenamefont {Ge}, \citenamefont {Xiao}, \citenamefont {Wang},\ and\
  \citenamefont {Sun}}]{Yao2014}%
  \BibitemOpen
  \bibfield  {author} {\bibinfo {author} {\bibfnamefont {Y.}~\bibnamefont
  {Yao}}, \bibinfo {author} {\bibfnamefont {L.}~\bibnamefont {Ge}}, \bibinfo
  {author} {\bibfnamefont {X.}~\bibnamefont {Xiao}}, \bibinfo {author}
  {\bibfnamefont {X.}~\bibnamefont {Wang}},\ and\ \bibinfo {author}
  {\bibfnamefont {C.~P.}\ \bibnamefont {Sun}},\ }\bibfield  {title} {\bibinfo
  {title} {Multiple phase estimation for arbitrary pure states under white
  noise},\ }\href {https://doi.org/10.1103/PhysRevA.90.062113} {\bibfield
  {journal} {\bibinfo  {journal} {Phys. Rev. A}\ }\textbf {\bibinfo {volume}
  {90}},\ \bibinfo {pages} {062113} (\bibinfo {year}
  {2014}{\natexlab{a}})}\BibitemShut {NoStop}%
\bibitem [{\citenamefont {Yue}\ \emph {et~al.}(2014)\citenamefont {Yue},
  \citenamefont {Zhang},\ and\ \citenamefont {Fan}}]{YueZhangFan2014}%
  \BibitemOpen
  \bibfield  {author} {\bibinfo {author} {\bibfnamefont {J.-D.}\ \bibnamefont
  {Yue}}, \bibinfo {author} {\bibfnamefont {Y.-R.}\ \bibnamefont {Zhang}},\
  and\ \bibinfo {author} {\bibfnamefont {H.}~\bibnamefont {Fan}},\ }\bibfield
  {title} {\bibinfo {title} {Quantum-enhanced metrology for multiple phase
  estimation with noise},\ }\href {https://doi.org/10.1038/srep05933}
  {\bibfield  {journal} {\bibinfo  {journal} {Sci. Rep.}\ }\textbf {\bibinfo
  {volume} {4}},\ \bibinfo {pages} {5933} (\bibinfo {year} {2014})}\BibitemShut
  {NoStop}%
\bibitem [{\citenamefont {Sheng}(2026)}]{Sheng2026}%
  \BibitemOpen
  \bibfield  {author} {\bibinfo {author} {\bibfnamefont {J.}~\bibnamefont
  {Sheng}},\ }\href {https://doi.org/10.48550/arXiv.2608.02333} {\bibinfo
  {title} {Task-dependent syndrome memory in quantum sensing and state
  recovery}} (\bibinfo {year} {2026}),\ \Eprint
  {https://arxiv.org/abs/2608.02333} {arXiv:2608.02333 [quant-ph]} \BibitemShut
  {NoStop}%
\bibitem [{\citenamefont {Cerezo}\ \emph {et~al.}(2021)\citenamefont {Cerezo},
  \citenamefont {Sone}, \citenamefont {Beckey},\ and\ \citenamefont
  {Coles}}]{Cerezo2021}%
  \BibitemOpen
  \bibfield  {author} {\bibinfo {author} {\bibfnamefont {M.}~\bibnamefont
  {Cerezo}}, \bibinfo {author} {\bibfnamefont {A.}~\bibnamefont {Sone}},
  \bibinfo {author} {\bibfnamefont {J.~L.}\ \bibnamefont {Beckey}},\ and\
  \bibinfo {author} {\bibfnamefont {P.~J.}\ \bibnamefont {Coles}},\ }\bibfield
  {title} {\bibinfo {title} {Sub-quantum {F}isher information},\ }\href
  {https://doi.org/10.1088/2058-9565/abfbef} {\bibfield  {journal} {\bibinfo
  {journal} {Quantum Sci. Technol.}\ }\textbf {\bibinfo {volume} {6}},\
  \bibinfo {pages} {035008} (\bibinfo {year} {2021})}\BibitemShut {NoStop}%
\bibitem [{\citenamefont {Glashoff}\ and\ \citenamefont
  {Bronstein}(2013)}]{GlashoffBronstein2013}%
  \BibitemOpen
  \bibfield  {author} {\bibinfo {author} {\bibfnamefont {K.}~\bibnamefont
  {Glashoff}}\ and\ \bibinfo {author} {\bibfnamefont {M.~M.}\ \bibnamefont
  {Bronstein}},\ }\bibfield  {title} {\bibinfo {title} {Matrix commutators:
  Their asymptotic metric properties and relation to approximate joint
  diagonalization},\ }\href {https://doi.org/10.1016/j.laa.2013.07.013}
  {\bibfield  {journal} {\bibinfo  {journal} {Linear Algebra Appl.}\ }\textbf
  {\bibinfo {volume} {439}},\ \bibinfo {pages} {2503} (\bibinfo {year}
  {2013})}\BibitemShut {NoStop}%
\bibitem [{\citenamefont {Kiukas}\ \emph {et~al.}(2022)\citenamefont {Kiukas},
  \citenamefont {McNulty},\ and\ \citenamefont
  {Pellonp{\"a}{\"a}}}]{KiukasMcNultyPellonpaa2022}%
  \BibitemOpen
  \bibfield  {author} {\bibinfo {author} {\bibfnamefont {J.}~\bibnamefont
  {Kiukas}}, \bibinfo {author} {\bibfnamefont {D.}~\bibnamefont {McNulty}},\
  and\ \bibinfo {author} {\bibfnamefont {J.-P.}\ \bibnamefont
  {Pellonp{\"a}{\"a}}},\ }\bibfield  {title} {\bibinfo {title} {Amount of
  quantum coherence needed for measurement incompatibility},\ }\href
  {https://doi.org/10.1103/PhysRevA.105.012205} {\bibfield  {journal} {\bibinfo
   {journal} {Phys. Rev. A}\ }\textbf {\bibinfo {volume} {105}},\ \bibinfo
  {pages} {012205} (\bibinfo {year} {2022})}\BibitemShut {NoStop}%
\bibitem [{\citenamefont {Osborne}(2005)}]{Osborne2005}%
  \BibitemOpen
  \bibfield  {author} {\bibinfo {author} {\bibfnamefont {T.~J.}\ \bibnamefont
  {Osborne}},\ }\bibfield  {title} {\bibinfo {title} {Entanglement measure for
  rank-2 mixed states},\ }\href {https://doi.org/10.1103/PhysRevA.72.022309}
  {\bibfield  {journal} {\bibinfo  {journal} {Phys. Rev. A}\ }\textbf {\bibinfo
  {volume} {72}},\ \bibinfo {pages} {022309} (\bibinfo {year}
  {2005})}\BibitemShut {NoStop}%
\bibitem [{\citenamefont {Uhlmann}(2010)}]{Uhlmann2010}%
  \BibitemOpen
  \bibfield  {author} {\bibinfo {author} {\bibfnamefont {A.}~\bibnamefont
  {Uhlmann}},\ }\bibfield  {title} {\bibinfo {title} {Roofs and convexity},\
  }\href {https://doi.org/10.3390/e12071799} {\bibfield  {journal} {\bibinfo
  {journal} {Entropy}\ }\textbf {\bibinfo {volume} {12}},\ \bibinfo {pages}
  {1799} (\bibinfo {year} {2010})}\BibitemShut {NoStop}%
\bibitem [{\citenamefont {Yao}\ \emph {et~al.}(2014{\natexlab{b}})\citenamefont
  {Yao}, \citenamefont {Ge}, \citenamefont {Xiao}, \citenamefont {Wang},\ and\
  \citenamefont {Sun}}]{YaoCloner2014}%
  \BibitemOpen
  \bibfield  {author} {\bibinfo {author} {\bibfnamefont {Y.}~\bibnamefont
  {Yao}}, \bibinfo {author} {\bibfnamefont {L.}~\bibnamefont {Ge}}, \bibinfo
  {author} {\bibfnamefont {X.}~\bibnamefont {Xiao}}, \bibinfo {author}
  {\bibfnamefont {X.-g.}\ \bibnamefont {Wang}},\ and\ \bibinfo {author}
  {\bibfnamefont {C.-p.}\ \bibnamefont {Sun}},\ }\bibfield  {title} {\bibinfo
  {title} {Multiple phase estimation in quantum cloning machines},\ }\href
  {https://doi.org/10.1103/PhysRevA.90.022327} {\bibfield  {journal} {\bibinfo
  {journal} {Phys. Rev. A}\ }\textbf {\bibinfo {volume} {90}},\ \bibinfo
  {pages} {022327} (\bibinfo {year} {2014}{\natexlab{b}})}\BibitemShut
  {NoStop}%
\end{thebibliography}%


\begin{thebibliography}{65}%
\makeatletter
\providecommand \@ifxundefined [1]{%
 \@ifx{#1\undefined}
}%
\providecommand \@ifnum [1]{%
 \ifnum #1\expandafter \@firstoftwo
 \else \expandafter \@secondoftwo
 \fi
}%
\providecommand \@ifx [1]{%
 \ifx #1\expandafter \@firstoftwo
 \else \expandafter \@secondoftwo
 \fi
}%
\providecommand \natexlab [1]{#1}%
\providecommand \enquote  [1]{``#1''}%
\providecommand \bibnamefont  [1]{#1}%
\providecommand \bibfnamefont [1]{#1}%
\providecommand \citenamefont [1]{#1}%
\providecommand \href@noop [0]{\@secondoftwo}%
\providecommand \href [0]{\begingroup \@sanitize@url \@href}%
\providecommand \@href[1]{\@@startlink{#1}\@@href}%
\providecommand \@@href[1]{\endgroup#1\@@endlink}%
\providecommand \@sanitize@url [0]{\catcode `\\12\catcode `\$12\catcode
  `\&12\catcode `\#12\catcode `\^12\catcode `\_12\catcode `\%12\relax}%
\providecommand \@@startlink[1]{}%
\providecommand \@@endlink[0]{}%
\providecommand \url  [0]{\begingroup\@sanitize@url \@url }%
\providecommand \@url [1]{\endgroup\@href {#1}{\urlprefix }}%
\providecommand \urlprefix  [0]{URL }%
\providecommand \Eprint [0]{\href }%
\providecommand \doibase [0]{https://doi.org/}%
\providecommand \selectlanguage [0]{\@gobble}%
\providecommand \bibinfo  [0]{\@secondoftwo}%
\providecommand \bibfield  [0]{\@secondoftwo}%
\providecommand \translation [1]{[#1]}%
\providecommand \BibitemOpen [0]{}%
\providecommand \bibitemStop [0]{}%
\providecommand \bibitemNoStop [0]{.\EOS\space}%
\providecommand \EOS [0]{\spacefactor3000\relax}%
\providecommand \BibitemShut  [1]{\csname bibitem#1\endcsname}%
\let\auto@bib@innerbib\@empty
\bibitem [{\citenamefont {G{\'o}recki}\ and\ \citenamefont
  {Demkowicz-Dobrza{\'n}ski}(2022)}]{Gorecki2022}%
  \BibitemOpen
  \bibfield  {author} {\bibinfo {author} {\bibfnamefont {W.}~\bibnamefont
  {G{\'o}recki}}\ and\ \bibinfo {author} {\bibfnamefont {R.}~\bibnamefont
  {Demkowicz-Dobrza{\'n}ski}},\ }\bibfield  {title} {\bibinfo {title}
  {Multiple-phase quantum interferometry: Real and apparent gains of measuring
  all the phases simultaneously},\ }\href
  {https://doi.org/10.1103/PhysRevLett.128.040504} {\bibfield  {journal}
  {\bibinfo  {journal} {Phys. Rev. Lett.}\ }\textbf {\bibinfo {volume} {128}},\
  \bibinfo {pages} {040504} (\bibinfo {year} {2022})}\BibitemShut {NoStop}%
\bibitem [{\citenamefont {T{\'o}th}\ and\ \citenamefont
  {Petz}(2013)}]{TothPetz2013}%
  \BibitemOpen
  \bibfield  {author} {\bibinfo {author} {\bibfnamefont {G.}~\bibnamefont
  {T{\'o}th}}\ and\ \bibinfo {author} {\bibfnamefont {D.}~\bibnamefont
  {Petz}},\ }\bibfield  {title} {\bibinfo {title} {Extremal properties of the
  variance and the quantum {F}isher information},\ }\href
  {https://doi.org/10.1103/PhysRevA.87.032324} {\bibfield  {journal} {\bibinfo
  {journal} {Phys. Rev. A}\ }\textbf {\bibinfo {volume} {87}},\ \bibinfo
  {pages} {032324} (\bibinfo {year} {2013})}\BibitemShut {NoStop}%
\bibitem [{\citenamefont {Yu}(2013)}]{Yu2013}%
  \BibitemOpen
  \bibfield  {author} {\bibinfo {author} {\bibfnamefont {S.}~\bibnamefont
  {Yu}},\ }\href {https://doi.org/10.48550/arXiv.1302.5311} {\bibinfo {title}
  {Quantum {F}isher information as the convex roof of variance}} (\bibinfo
  {year} {2013}),\ \Eprint {https://arxiv.org/abs/1302.5311} {arXiv:1302.5311
  [quant-ph]} \BibitemShut {NoStop}%
\bibitem [{\citenamefont {T{\'o}th}\ and\ \citenamefont
  {Fr{\"o}wis}(2022)}]{TothFroewis2022}%
  \BibitemOpen
  \bibfield  {author} {\bibinfo {author} {\bibfnamefont {G.}~\bibnamefont
  {T{\'o}th}}\ and\ \bibinfo {author} {\bibfnamefont {F.}~\bibnamefont
  {Fr{\"o}wis}},\ }\bibfield  {title} {\bibinfo {title} {Uncertainty relations
  with the variance and the quantum {F}isher information based on convex
  decompositions of density matrices},\ }\href
  {https://doi.org/10.1103/PhysRevResearch.4.013075} {\bibfield  {journal}
  {\bibinfo  {journal} {Phys. Rev. Res.}\ }\textbf {\bibinfo {volume} {4}},\
  \bibinfo {pages} {013075} (\bibinfo {year} {2022})}\BibitemShut {NoStop}%
\bibitem [{\citenamefont {Helstrom}(1976)}]{Helstrom1976}%
  \BibitemOpen
  \bibfield  {author} {\bibinfo {author} {\bibfnamefont {C.~W.}\ \bibnamefont
  {Helstrom}},\ }\href@noop {} {\emph {\bibinfo {title} {Quantum Detection and
  Estimation Theory}}}\ (\bibinfo  {publisher} {Academic Press},\ \bibinfo
  {address} {New York},\ \bibinfo {year} {1976})\BibitemShut {NoStop}%
\bibitem [{\citenamefont {Braunstein}\ and\ \citenamefont
  {Caves}(1994)}]{BraunsteinCaves1994}%
  \BibitemOpen
  \bibfield  {author} {\bibinfo {author} {\bibfnamefont {S.~L.}\ \bibnamefont
  {Braunstein}}\ and\ \bibinfo {author} {\bibfnamefont {C.~M.}\ \bibnamefont
  {Caves}},\ }\bibfield  {title} {\bibinfo {title} {Statistical distance and
  the geometry of quantum states},\ }\href
  {https://doi.org/10.1103/PhysRevLett.72.3439} {\bibfield  {journal} {\bibinfo
   {journal} {Phys. Rev. Lett.}\ }\textbf {\bibinfo {volume} {72}},\ \bibinfo
  {pages} {3439} (\bibinfo {year} {1994})}\BibitemShut {NoStop}%
\bibitem [{\citenamefont {Schr{\"o}dinger}(1936)}]{Schroedinger1936}%
  \BibitemOpen
  \bibfield  {author} {\bibinfo {author} {\bibfnamefont {E.}~\bibnamefont
  {Schr{\"o}dinger}},\ }\bibfield  {title} {\bibinfo {title} {Probability
  relations between separated systems},\ }\href
  {https://doi.org/10.1017/S0305004100019137} {\bibfield  {journal} {\bibinfo
  {journal} {Math. Proc. Cambridge Philos. Soc.}\ }\textbf {\bibinfo {volume}
  {32}},\ \bibinfo {pages} {446} (\bibinfo {year} {1936})}\BibitemShut
  {NoStop}%
\bibitem [{\citenamefont {Gisin}(1989)}]{Gisin1989}%
  \BibitemOpen
  \bibfield  {author} {\bibinfo {author} {\bibfnamefont {N.}~\bibnamefont
  {Gisin}},\ }\bibfield  {title} {\bibinfo {title} {Stochastic quantum dynamics
  and relativity},\ }\href {https://doi.org/10.5169/seals-116034} {\bibfield
  {journal} {\bibinfo  {journal} {Helv. Phys. Acta}\ }\textbf {\bibinfo
  {volume} {62}},\ \bibinfo {pages} {363} (\bibinfo {year} {1989})}\BibitemShut
  {NoStop}%
\bibitem [{\citenamefont {Hughston}\ \emph {et~al.}(1993)\citenamefont
  {Hughston}, \citenamefont {Jozsa},\ and\ \citenamefont {Wootters}}]{HJW1993}%
  \BibitemOpen
  \bibfield  {author} {\bibinfo {author} {\bibfnamefont {L.~P.}\ \bibnamefont
  {Hughston}}, \bibinfo {author} {\bibfnamefont {R.}~\bibnamefont {Jozsa}},\
  and\ \bibinfo {author} {\bibfnamefont {W.~K.}\ \bibnamefont {Wootters}},\
  }\bibfield  {title} {\bibinfo {title} {A complete classification of quantum
  ensembles having a given density matrix},\ }\href
  {https://doi.org/10.1016/0375-9601(93)90880-9} {\bibfield  {journal}
  {\bibinfo  {journal} {Phys. Lett. A}\ }\textbf {\bibinfo {volume} {183}},\
  \bibinfo {pages} {14} (\bibinfo {year} {1993})}\BibitemShut {NoStop}%
\bibitem [{\citenamefont {Harremo{\"e}s}\ and\ \citenamefont
  {Tops{\o}e}(2001)}]{HarremoesTopsoe2001}%
  \BibitemOpen
  \bibfield  {author} {\bibinfo {author} {\bibfnamefont {P.}~\bibnamefont
  {Harremo{\"e}s}}\ and\ \bibinfo {author} {\bibfnamefont {F.}~\bibnamefont
  {Tops{\o}e}},\ }\bibfield  {title} {\bibinfo {title} {Inequalities between
  entropy and index of coincidence derived from information diagrams},\ }\href
  {https://doi.org/10.1109/18.959272} {\bibfield  {journal} {\bibinfo
  {journal} {IEEE Trans. Inf. Theory}\ }\textbf {\bibinfo {volume} {47}},\
  \bibinfo {pages} {2944} (\bibinfo {year} {2001})}\BibitemShut {NoStop}%
\bibitem [{\citenamefont {Lu}\ \emph {et~al.}(2020)\citenamefont {Lu},
  \citenamefont {Ma},\ and\ \citenamefont {Zhang}}]{LuMaZhang2020}%
  \BibitemOpen
  \bibfield  {author} {\bibinfo {author} {\bibfnamefont {X.-M.}\ \bibnamefont
  {Lu}}, \bibinfo {author} {\bibfnamefont {Z.}~\bibnamefont {Ma}},\ and\
  \bibinfo {author} {\bibfnamefont {C.}~\bibnamefont {Zhang}},\ }\bibfield
  {title} {\bibinfo {title} {Generalized-mean {C}ram{\'e}r--{R}ao bounds for
  multiparameter quantum metrology},\ }\href
  {https://doi.org/10.1103/PhysRevA.101.022303} {\bibfield  {journal} {\bibinfo
   {journal} {Phys. Rev. A}\ }\textbf {\bibinfo {volume} {101}},\ \bibinfo
  {pages} {022303} (\bibinfo {year} {2020})}\BibitemShut {NoStop}%
\bibitem [{\citenamefont {Li}\ \emph {et~al.}(2021)\citenamefont {Li},
  \citenamefont {Wang}, \citenamefont {Shen},\ and\ \citenamefont
  {Li}}]{LiEtAl2021}%
  \BibitemOpen
  \bibfield  {author} {\bibinfo {author} {\bibfnamefont {L.}~\bibnamefont
  {Li}}, \bibinfo {author} {\bibfnamefont {Q.-W.}\ \bibnamefont {Wang}},
  \bibinfo {author} {\bibfnamefont {S.-Q.}\ \bibnamefont {Shen}},\ and\
  \bibinfo {author} {\bibfnamefont {M.}~\bibnamefont {Li}},\ }\bibfield
  {title} {\bibinfo {title} {Quantum coherence measures based on {F}isher
  information with applications},\ }\href
  {https://doi.org/10.1103/PhysRevA.103.012401} {\bibfield  {journal} {\bibinfo
   {journal} {Phys. Rev. A}\ }\textbf {\bibinfo {volume} {103}},\ \bibinfo
  {pages} {012401} (\bibinfo {year} {2021})}\BibitemShut {NoStop}%
\bibitem [{\citenamefont {Xu}(2021)}]{Xu2021Preprint}%
  \BibitemOpen
  \bibfield  {author} {\bibinfo {author} {\bibfnamefont {J.}~\bibnamefont
  {Xu}},\ }\href {https://doi.org/10.48550/arXiv.2107.10615} {\bibinfo {title}
  {Quantifying coherence with respect to general measurements via quantum
  {F}isher information}} (\bibinfo {year} {2021}),\ \Eprint
  {https://arxiv.org/abs/2107.10615v1} {arXiv:2107.10615v1 [quant-ph]}
  \BibitemShut {NoStop}%
\bibitem [{\citenamefont {Xu}(2022)}]{Xu2022}%
  \BibitemOpen
  \bibfield  {author} {\bibinfo {author} {\bibfnamefont {J.}~\bibnamefont
  {Xu}},\ }\bibfield  {title} {\bibinfo {title} {Comment on ``{Q}uantum
  coherence measures based on {F}isher information with applications''},\
  }\href {https://doi.org/10.1103/PhysRevA.105.056401} {\bibfield  {journal}
  {\bibinfo  {journal} {Phys. Rev. A}\ }\textbf {\bibinfo {volume} {105}},\
  \bibinfo {pages} {056401} (\bibinfo {year} {2022})}\BibitemShut {NoStop}%
\bibitem [{\citenamefont {Alipour}\ and\ \citenamefont
  {Rezakhani}(2015)}]{AlipourRezakhani2015}%
  \BibitemOpen
  \bibfield  {author} {\bibinfo {author} {\bibfnamefont {S.}~\bibnamefont
  {Alipour}}\ and\ \bibinfo {author} {\bibfnamefont {A.~T.}\ \bibnamefont
  {Rezakhani}},\ }\bibfield  {title} {\bibinfo {title} {Extended convexity of
  quantum {F}isher information in quantum metrology},\ }\href
  {https://doi.org/10.1103/PhysRevA.91.042104} {\bibfield  {journal} {\bibinfo
  {journal} {Phys. Rev. A}\ }\textbf {\bibinfo {volume} {91}},\ \bibinfo
  {pages} {042104} (\bibinfo {year} {2015})}\BibitemShut {NoStop}%
\bibitem [{\citenamefont {Yadin}\ \emph {et~al.}(2021)\citenamefont {Yadin},
  \citenamefont {Fadel},\ and\ \citenamefont
  {Gessner}}]{YadinFadelGessner2021}%
  \BibitemOpen
  \bibfield  {author} {\bibinfo {author} {\bibfnamefont {B.}~\bibnamefont
  {Yadin}}, \bibinfo {author} {\bibfnamefont {M.}~\bibnamefont {Fadel}},\ and\
  \bibinfo {author} {\bibfnamefont {M.}~\bibnamefont {Gessner}},\ }\bibfield
  {title} {\bibinfo {title} {Metrological complementarity reveals the
  {E}instein--{P}odolsky--{R}osen paradox},\ }\href
  {https://doi.org/10.1038/s41467-021-22353-3} {\bibfield  {journal} {\bibinfo
  {journal} {Nat. Commun.}\ }\textbf {\bibinfo {volume} {12}},\ \bibinfo
  {pages} {2410} (\bibinfo {year} {2021})},\ \bibinfo {note}
  {\href{https://doi.org/10.1038/s41467-021-26597-x}{Author Correction, Nat.
  Commun. \textbf{12}, 6481 (2021)}}\BibitemShut {NoStop}%
\bibitem [{\citenamefont {Zhao}\ \emph {et~al.}(2022)\citenamefont {Zhao},
  \citenamefont {Zhang},\ and\ \citenamefont {Fei}}]{ZhaoZhangFei2022}%
  \BibitemOpen
  \bibfield  {author} {\bibinfo {author} {\bibfnamefont {M.-J.}\ \bibnamefont
  {Zhao}}, \bibinfo {author} {\bibfnamefont {L.}~\bibnamefont {Zhang}},\ and\
  \bibinfo {author} {\bibfnamefont {S.-M.}\ \bibnamefont {Fei}},\ }\bibfield
  {title} {\bibinfo {title} {Standard symmetrized variance with applications to
  coherence, uncertainty, and entanglement},\ }\href
  {https://doi.org/10.1103/PhysRevA.106.012417} {\bibfield  {journal} {\bibinfo
   {journal} {Phys. Rev. A}\ }\textbf {\bibinfo {volume} {106}},\ \bibinfo
  {pages} {012417} (\bibinfo {year} {2022})}\BibitemShut {NoStop}%
\bibitem [{\citenamefont {Kudo}\ and\ \citenamefont
  {Tajima}(2023)}]{KudoTajima2023}%
  \BibitemOpen
  \bibfield  {author} {\bibinfo {author} {\bibfnamefont {D.}~\bibnamefont
  {Kudo}}\ and\ \bibinfo {author} {\bibfnamefont {H.}~\bibnamefont {Tajima}},\
  }\bibfield  {title} {\bibinfo {title} {{F}isher information matrix as a
  resource measure in the resource theory of asymmetry with general
  connected-{L}ie-group symmetry},\ }\href
  {https://doi.org/10.1103/PhysRevA.107.062418} {\bibfield  {journal} {\bibinfo
   {journal} {Phys. Rev. A}\ }\textbf {\bibinfo {volume} {107}},\ \bibinfo
  {pages} {062418} (\bibinfo {year} {2023})}\BibitemShut {NoStop}%
\bibitem [{\citenamefont {T{\'o}th}\ and\ \citenamefont
  {Pitrik}(2026)}]{TothSpin2026}%
  \BibitemOpen
  \bibfield  {author} {\bibinfo {author} {\bibfnamefont {G.}~\bibnamefont
  {T{\'o}th}}\ and\ \bibinfo {author} {\bibfnamefont {J.}~\bibnamefont
  {Pitrik}},\ }\href {https://doi.org/10.48550/arXiv.2605.03022} {\bibinfo
  {title} {Quantum {F}isher information and separable energy minima in spin
  systems}} (\bibinfo {year} {2026}),\ \Eprint
  {https://arxiv.org/abs/2605.03022v3} {arXiv:2605.03022v3 [quant-ph]}
  \BibitemShut {NoStop}%
\bibitem [{\citenamefont {Uhlmann}(2010)}]{Uhlmann2010}%
  \BibitemOpen
  \bibfield  {author} {\bibinfo {author} {\bibfnamefont {A.}~\bibnamefont
  {Uhlmann}},\ }\bibfield  {title} {\bibinfo {title} {Roofs and convexity},\
  }\href {https://doi.org/10.3390/e12071799} {\bibfield  {journal} {\bibinfo
  {journal} {Entropy}\ }\textbf {\bibinfo {volume} {12}},\ \bibinfo {pages}
  {1799} (\bibinfo {year} {2010})}\BibitemShut {NoStop}%
\bibitem [{\citenamefont {Albarelli}\ and\ \citenamefont
  {Demkowicz-Dobrza{\'n}ski}(2022)}]{RandomSensing2022}%
  \BibitemOpen
  \bibfield  {author} {\bibinfo {author} {\bibfnamefont {F.}~\bibnamefont
  {Albarelli}}\ and\ \bibinfo {author} {\bibfnamefont {R.}~\bibnamefont
  {Demkowicz-Dobrza{\'n}ski}},\ }\bibfield  {title} {\bibinfo {title} {Probe
  incompatibility in multiparameter noisy quantum metrology},\ }\href
  {https://doi.org/10.1103/PhysRevX.12.011039} {\bibfield  {journal} {\bibinfo
  {journal} {Phys. Rev. X}\ }\textbf {\bibinfo {volume} {12}},\ \bibinfo
  {pages} {011039} (\bibinfo {year} {2022})}\BibitemShut {NoStop}%
\bibitem [{\citenamefont {Matsumoto}(2002)}]{Matsumoto2002}%
  \BibitemOpen
  \bibfield  {author} {\bibinfo {author} {\bibfnamefont {K.}~\bibnamefont
  {Matsumoto}},\ }\bibfield  {title} {\bibinfo {title} {A new approach to the
  {C}ram{\'e}r--{R}ao-type bound of the pure-state model},\ }\href
  {https://doi.org/10.1088/0305-4470/35/13/307} {\bibfield  {journal} {\bibinfo
   {journal} {J. Phys. A: Math. Gen.}\ }\textbf {\bibinfo {volume} {35}},\
  \bibinfo {pages} {3111} (\bibinfo {year} {2002})}\BibitemShut {NoStop}%
\bibitem [{\citenamefont {Pezz{\`e}}\ \emph {et~al.}(2017)\citenamefont
  {Pezz{\`e}}, \citenamefont {Ciampini}, \citenamefont {Spagnolo},
  \citenamefont {Humphreys}, \citenamefont {Datta}, \citenamefont {Walmsley},
  \citenamefont {Barbieri}, \citenamefont {Sciarrino},\ and\ \citenamefont
  {Smerzi}}]{Pezze2017}%
  \BibitemOpen
  \bibfield  {author} {\bibinfo {author} {\bibfnamefont {L.}~\bibnamefont
  {Pezz{\`e}}}, \bibinfo {author} {\bibfnamefont {M.~A.}\ \bibnamefont
  {Ciampini}}, \bibinfo {author} {\bibfnamefont {N.}~\bibnamefont {Spagnolo}},
  \bibinfo {author} {\bibfnamefont {P.~C.}\ \bibnamefont {Humphreys}}, \bibinfo
  {author} {\bibfnamefont {A.}~\bibnamefont {Datta}}, \bibinfo {author}
  {\bibfnamefont {I.~A.}\ \bibnamefont {Walmsley}}, \bibinfo {author}
  {\bibfnamefont {M.}~\bibnamefont {Barbieri}}, \bibinfo {author}
  {\bibfnamefont {F.}~\bibnamefont {Sciarrino}},\ and\ \bibinfo {author}
  {\bibfnamefont {A.}~\bibnamefont {Smerzi}},\ }\bibfield  {title} {\bibinfo
  {title} {Optimal measurements for simultaneous quantum estimation of multiple
  phases},\ }\href {https://doi.org/10.1103/PhysRevLett.119.130504} {\bibfield
  {journal} {\bibinfo  {journal} {Phys. Rev. Lett.}\ }\textbf {\bibinfo
  {volume} {119}},\ \bibinfo {pages} {130504} (\bibinfo {year}
  {2017})}\BibitemShut {NoStop}%
\bibitem [{\citenamefont {Holevo}(1982)}]{Holevo1982}%
  \BibitemOpen
  \bibfield  {author} {\bibinfo {author} {\bibfnamefont {A.~S.}\ \bibnamefont
  {Holevo}},\ }\href@noop {} {\emph {\bibinfo {title} {Probabilistic and
  Statistical Aspects of Quantum Theory}}}\ (\bibinfo  {publisher}
  {North-Holland},\ \bibinfo {address} {Amsterdam},\ \bibinfo {year}
  {1982})\BibitemShut {NoStop}%
\bibitem [{\citenamefont {Ragy}\ \emph {et~al.}(2016)\citenamefont {Ragy},
  \citenamefont {Jarzyna},\ and\ \citenamefont
  {Demkowicz-Dobrza{\'n}ski}}]{Ragy2016}%
  \BibitemOpen
  \bibfield  {author} {\bibinfo {author} {\bibfnamefont {S.}~\bibnamefont
  {Ragy}}, \bibinfo {author} {\bibfnamefont {M.}~\bibnamefont {Jarzyna}},\ and\
  \bibinfo {author} {\bibfnamefont {R.}~\bibnamefont
  {Demkowicz-Dobrza{\'n}ski}},\ }\bibfield  {title} {\bibinfo {title}
  {Compatibility in multiparameter quantum metrology},\ }\href
  {https://doi.org/10.1103/PhysRevA.94.052108} {\bibfield  {journal} {\bibinfo
  {journal} {Phys. Rev. A}\ }\textbf {\bibinfo {volume} {94}},\ \bibinfo
  {pages} {052108} (\bibinfo {year} {2016})},\ \bibinfo {note}
  {\href{https://doi.org/10.1103/PhysRevA.99.029905}{Phys. Rev. A \textbf{99},
  029905(E) (2019)}}\BibitemShut {NoStop}%
\bibitem [{\citenamefont {Kahn}\ and\ \citenamefont
  {Gu{\c{t}}{\u{a}}}(2009)}]{KahnGuta2009}%
  \BibitemOpen
  \bibfield  {author} {\bibinfo {author} {\bibfnamefont {J.}~\bibnamefont
  {Kahn}}\ and\ \bibinfo {author} {\bibfnamefont {M.}~\bibnamefont
  {Gu{\c{t}}{\u{a}}}},\ }\bibfield  {title} {\bibinfo {title} {Local asymptotic
  normality for finite dimensional quantum systems},\ }\href
  {https://doi.org/10.1007/s00220-009-0787-3} {\bibfield  {journal} {\bibinfo
  {journal} {Commun. Math. Phys.}\ }\textbf {\bibinfo {volume} {289}},\
  \bibinfo {pages} {597} (\bibinfo {year} {2009})}\BibitemShut {NoStop}%
\bibitem [{\citenamefont {Yamagata}\ \emph {et~al.}(2013)\citenamefont
  {Yamagata}, \citenamefont {Fujiwara},\ and\ \citenamefont
  {Gill}}]{Yamagata2013}%
  \BibitemOpen
  \bibfield  {author} {\bibinfo {author} {\bibfnamefont {K.}~\bibnamefont
  {Yamagata}}, \bibinfo {author} {\bibfnamefont {A.}~\bibnamefont {Fujiwara}},\
  and\ \bibinfo {author} {\bibfnamefont {R.~D.}\ \bibnamefont {Gill}},\
  }\bibfield  {title} {\bibinfo {title} {Quantum local asymptotic normality
  based on a new quantum likelihood ratio},\ }\href
  {https://doi.org/10.1214/13-AOS1147} {\bibfield  {journal} {\bibinfo
  {journal} {Ann. Stat.}\ }\textbf {\bibinfo {volume} {41}},\ \bibinfo {pages}
  {2197} (\bibinfo {year} {2013})}\BibitemShut {NoStop}%
\bibitem [{\citenamefont {Yang}\ \emph
  {et~al.}(2019{\natexlab{a}})\citenamefont {Yang}, \citenamefont
  {Chiribella},\ and\ \citenamefont {Hayashi}}]{YangCMP2019}%
  \BibitemOpen
  \bibfield  {author} {\bibinfo {author} {\bibfnamefont {Y.}~\bibnamefont
  {Yang}}, \bibinfo {author} {\bibfnamefont {G.}~\bibnamefont {Chiribella}},\
  and\ \bibinfo {author} {\bibfnamefont {M.}~\bibnamefont {Hayashi}},\
  }\bibfield  {title} {\bibinfo {title} {Attaining the ultimate precision limit
  in quantum state estimation},\ }\href
  {https://doi.org/10.1007/s00220-019-03433-4} {\bibfield  {journal} {\bibinfo
  {journal} {Commun. Math. Phys.}\ }\textbf {\bibinfo {volume} {368}},\
  \bibinfo {pages} {223} (\bibinfo {year} {2019}{\natexlab{a}})}\BibitemShut
  {NoStop}%
\bibitem [{\citenamefont {Chen}\ \emph {et~al.}(2022)\citenamefont {Chen},
  \citenamefont {Chen},\ and\ \citenamefont {Yuan}}]{ChenChenYuan2022}%
  \BibitemOpen
  \bibfield  {author} {\bibinfo {author} {\bibfnamefont {H.}~\bibnamefont
  {Chen}}, \bibinfo {author} {\bibfnamefont {Y.}~\bibnamefont {Chen}},\ and\
  \bibinfo {author} {\bibfnamefont {H.}~\bibnamefont {Yuan}},\ }\bibfield
  {title} {\bibinfo {title} {Incompatibility measures in multiparameter quantum
  estimation under hierarchical quantum measurements},\ }\href
  {https://doi.org/10.1103/PhysRevA.105.062442} {\bibfield  {journal} {\bibinfo
   {journal} {Phys. Rev. A}\ }\textbf {\bibinfo {volume} {105}},\ \bibinfo
  {pages} {062442} (\bibinfo {year} {2022})}\BibitemShut {NoStop}%
\bibitem [{\citenamefont {Fujiwara}\ and\ \citenamefont
  {Yamagata}(2023)}]{Fujiwara2023}%
  \BibitemOpen
  \bibfield  {author} {\bibinfo {author} {\bibfnamefont {A.}~\bibnamefont
  {Fujiwara}}\ and\ \bibinfo {author} {\bibfnamefont {K.}~\bibnamefont
  {Yamagata}},\ }\bibfield  {title} {\bibinfo {title} {Efficiency of estimators
  for locally asymptotically normal quantum statistical models},\ }\href
  {https://doi.org/10.1214/23-AOS2285} {\bibfield  {journal} {\bibinfo
  {journal} {Ann. Stat.}\ }\textbf {\bibinfo {volume} {51}},\ \bibinfo {pages}
  {1159} (\bibinfo {year} {2023})}\BibitemShut {NoStop}%
\bibitem [{\citenamefont {Suzuki}\ \emph {et~al.}(2020)\citenamefont {Suzuki},
  \citenamefont {Yang},\ and\ \citenamefont {Hayashi}}]{SuzukiYangHayashi2020}%
  \BibitemOpen
  \bibfield  {author} {\bibinfo {author} {\bibfnamefont {J.}~\bibnamefont
  {Suzuki}}, \bibinfo {author} {\bibfnamefont {Y.}~\bibnamefont {Yang}},\ and\
  \bibinfo {author} {\bibfnamefont {M.}~\bibnamefont {Hayashi}},\ }\bibfield
  {title} {\bibinfo {title} {Quantum state estimation with nuisance
  parameters},\ }\href {https://doi.org/10.1088/1751-8121/ab8b78} {\bibfield
  {journal} {\bibinfo  {journal} {J. Phys. A: Math. Theor.}\ }\textbf {\bibinfo
  {volume} {53}},\ \bibinfo {pages} {453001} (\bibinfo {year} {2020})},\
  \bibinfo {note} {\href{https://doi.org/10.1088/1751-8121/ad2f10}{Corrigendum,
  J. Phys. A: Math. Theor. \textbf{57}, 129501 (2024)}}\BibitemShut {NoStop}%
\bibitem [{\citenamefont {Lu}\ and\ \citenamefont {Wang}(2021)}]{LuWang2021}%
  \BibitemOpen
  \bibfield  {author} {\bibinfo {author} {\bibfnamefont {X.-M.}\ \bibnamefont
  {Lu}}\ and\ \bibinfo {author} {\bibfnamefont {X.}~\bibnamefont {Wang}},\
  }\bibfield  {title} {\bibinfo {title} {Incorporating {H}eisenberg's
  uncertainty principle into quantum multiparameter estimation},\ }\href
  {https://doi.org/10.1103/PhysRevLett.126.120503} {\bibfield  {journal}
  {\bibinfo  {journal} {Phys. Rev. Lett.}\ }\textbf {\bibinfo {volume} {126}},\
  \bibinfo {pages} {120503} (\bibinfo {year} {2021})}\BibitemShut {NoStop}%
\bibitem [{\citenamefont {Albarelli}\ \emph {et~al.}(2026)\citenamefont
  {Albarelli}, \citenamefont {Branford},\ and\ \citenamefont
  {Rubio}}]{ABR2026}%
  \BibitemOpen
  \bibfield  {author} {\bibinfo {author} {\bibfnamefont {F.}~\bibnamefont
  {Albarelli}}, \bibinfo {author} {\bibfnamefont {D.}~\bibnamefont
  {Branford}},\ and\ \bibinfo {author} {\bibfnamefont {J.}~\bibnamefont
  {Rubio}},\ }\bibfield  {title} {\bibinfo {title} {Measurement incompatibility
  in {B}ayesian multiparameter quantum estimation},\ }\href
  {https://doi.org/10.22331/q-2026-08-13-2192} {\bibfield  {journal} {\bibinfo
  {journal} {Quantum}\ }\textbf {\bibinfo {volume} {10}},\ \bibinfo {pages}
  {2192} (\bibinfo {year} {2026})}\BibitemShut {NoStop}%
\bibitem [{\citenamefont {Yang}\ \emph
  {et~al.}(2019{\natexlab{b}})\citenamefont {Yang}, \citenamefont {Pang},
  \citenamefont {Zhou},\ and\ \citenamefont {Jordan}}]{Yang2019}%
  \BibitemOpen
  \bibfield  {author} {\bibinfo {author} {\bibfnamefont {J.}~\bibnamefont
  {Yang}}, \bibinfo {author} {\bibfnamefont {S.}~\bibnamefont {Pang}}, \bibinfo
  {author} {\bibfnamefont {Y.}~\bibnamefont {Zhou}},\ and\ \bibinfo {author}
  {\bibfnamefont {A.~N.}\ \bibnamefont {Jordan}},\ }\bibfield  {title}
  {\bibinfo {title} {Optimal measurements for quantum multiparameter estimation
  with general states},\ }\href {https://doi.org/10.1103/PhysRevA.100.032104}
  {\bibfield  {journal} {\bibinfo  {journal} {Phys. Rev. A}\ }\textbf {\bibinfo
  {volume} {100}},\ \bibinfo {pages} {032104} (\bibinfo {year}
  {2019}{\natexlab{b}})}\BibitemShut {NoStop}%
\bibitem [{\citenamefont {Conlon}\ \emph {et~al.}(2025)\citenamefont {Conlon},
  \citenamefont {Suzuki}, \citenamefont {Lam},\ and\ \citenamefont
  {Assad}}]{Conlon2025}%
  \BibitemOpen
  \bibfield  {author} {\bibinfo {author} {\bibfnamefont {L.~O.}\ \bibnamefont
  {Conlon}}, \bibinfo {author} {\bibfnamefont {J.}~\bibnamefont {Suzuki}},
  \bibinfo {author} {\bibfnamefont {P.~K.}\ \bibnamefont {Lam}},\ and\ \bibinfo
  {author} {\bibfnamefont {S.~M.}\ \bibnamefont {Assad}},\ }\bibfield  {title}
  {\bibinfo {title} {Role of the extended {H}ilbert space in the attainability
  of the quantum {C}ram{\'e}r--{R}ao bound for multiparameter estimation},\
  }\href {https://doi.org/10.1016/j.physleta.2025.130445} {\bibfield  {journal}
  {\bibinfo  {journal} {Phys. Lett. A}\ }\textbf {\bibinfo {volume} {542}},\
  \bibinfo {pages} {130445} (\bibinfo {year} {2025})}\BibitemShut {NoStop}%
\bibitem [{\citenamefont {Yang}\ \emph {et~al.}(2026)\citenamefont {Yang},
  \citenamefont {Imai},\ and\ \citenamefont {Pezz{\`e}}}]{YangImaiPezze2026}%
  \BibitemOpen
  \bibfield  {author} {\bibinfo {author} {\bibfnamefont {J.}~\bibnamefont
  {Yang}}, \bibinfo {author} {\bibfnamefont {S.}~\bibnamefont {Imai}},\ and\
  \bibinfo {author} {\bibfnamefont {L.}~\bibnamefont {Pezz{\`e}}},\ }\href
  {https://doi.org/10.48550/arXiv.2601.21801} {\bibinfo {title} {A geometric
  criterion for optimal measurements in multiparameter quantum metrology}}
  (\bibinfo {year} {2026}),\ \Eprint {https://arxiv.org/abs/2601.21801}
  {arXiv:2601.21801 [quant-ph]} \BibitemShut {NoStop}%
\bibitem [{\citenamefont {Imai}\ \emph {et~al.}(2026)\citenamefont {Imai},
  \citenamefont {Yang},\ and\ \citenamefont {Pezz{\`e}}}]{ImaiYangPezze2026}%
  \BibitemOpen
  \bibfield  {author} {\bibinfo {author} {\bibfnamefont {S.}~\bibnamefont
  {Imai}}, \bibinfo {author} {\bibfnamefont {J.}~\bibnamefont {Yang}},\ and\
  \bibinfo {author} {\bibfnamefont {L.}~\bibnamefont {Pezz{\`e}}},\ }\href
  {https://doi.org/10.48550/arXiv.2602.12097} {\bibinfo {title} {Hierarchy of
  saturation conditions for multiparameter quantum metrology bounds}} (\bibinfo
  {year} {2026}),\ \Eprint {https://arxiv.org/abs/2602.12097} {arXiv:2602.12097
  [quant-ph]} \BibitemShut {NoStop}%
\bibitem [{\citenamefont {Matsumoto}(1997)}]{MatsumotoParallel1997}%
  \BibitemOpen
  \bibfield  {author} {\bibinfo {author} {\bibfnamefont {K.}~\bibnamefont
  {Matsumoto}},\ }\href {https://doi.org/10.48550/arXiv.quant-ph/9711027}
  {\bibinfo {title} {{U}hlmann's parallelism in quantum estimation theory}}
  (\bibinfo {year} {1997}),\ \Eprint {https://arxiv.org/abs/quant-ph/9711027}
  {arXiv:quant-ph/9711027 [quant-ph]} \BibitemShut {NoStop}%
\bibitem [{\citenamefont {Ge}\ \emph {et~al.}(2026)\citenamefont {Ge},
  \citenamefont {Hu}, \citenamefont {Deng},\ and\ \citenamefont {Lu}}]{Ge2026}%
  \BibitemOpen
  \bibfield  {author} {\bibinfo {author} {\bibfnamefont {Y.-L.}\ \bibnamefont
  {Ge}}, \bibinfo {author} {\bibfnamefont {B.-S.}\ \bibnamefont {Hu}}, \bibinfo
  {author} {\bibfnamefont {L.-Y.}\ \bibnamefont {Deng}},\ and\ \bibinfo
  {author} {\bibfnamefont {X.-M.}\ \bibnamefont {Lu}},\ }\bibfield  {title}
  {\bibinfo {title} {Quantifying {U}hlmann curvature from {Y}ang--{M}ills-type
  action density and its implications in quantum multiparameter estimation},\
  }\bibfield  {journal} {\bibinfo  {journal} {Commun. Theor. Phys.}\ }\href
  {https://doi.org/10.1088/1572-9494/aeae0f} {10.1088/1572-9494/aeae0f}
  (\bibinfo {year} {2026}),\ \bibinfo {note} {in press}\BibitemShut {NoStop}%
\bibitem [{\citenamefont {Uhlmann}(1986)}]{Uhlmann1986}%
  \BibitemOpen
  \bibfield  {author} {\bibinfo {author} {\bibfnamefont {A.}~\bibnamefont
  {Uhlmann}},\ }\bibfield  {title} {\bibinfo {title} {Parallel transport and
  ``quantum holonomy'' along density operators},\ }\href
  {https://doi.org/10.1016/0034-4877(86)90055-8} {\bibfield  {journal}
  {\bibinfo  {journal} {Rep. Math. Phys.}\ }\textbf {\bibinfo {volume} {24}},\
  \bibinfo {pages} {229} (\bibinfo {year} {1986})}\BibitemShut {NoStop}%
\bibitem [{\citenamefont {Dittmann}\ and\ \citenamefont
  {Uhlmann}(1999)}]{DittmannUhlmann1999}%
  \BibitemOpen
  \bibfield  {author} {\bibinfo {author} {\bibfnamefont {J.}~\bibnamefont
  {Dittmann}}\ and\ \bibinfo {author} {\bibfnamefont {A.}~\bibnamefont
  {Uhlmann}},\ }\bibfield  {title} {\bibinfo {title} {Connections and metrics
  respecting purification of quantum states},\ }\href
  {https://doi.org/10.1063/1.532884} {\bibfield  {journal} {\bibinfo  {journal}
  {J. Math. Phys.}\ }\textbf {\bibinfo {volume} {40}},\ \bibinfo {pages} {3246}
  (\bibinfo {year} {1999})}\BibitemShut {NoStop}%
\bibitem [{\citenamefont {Hou}\ and\ \citenamefont {Guo}(2026)}]{HouGuo2026}%
  \BibitemOpen
  \bibfield  {author} {\bibinfo {author} {\bibfnamefont {X.-Y.}\ \bibnamefont
  {Hou}}\ and\ \bibinfo {author} {\bibfnamefont {H.}~\bibnamefont {Guo}},\
  }\href {https://doi.org/10.48550/arXiv.2609.21875} {\bibinfo {title}
  {{U}hlmann geometry of fixed-rank density matrices: A fiber-bundle approach}}
  (\bibinfo {year} {2026}),\ \Eprint {https://arxiv.org/abs/2609.21875}
  {arXiv:2609.21875 [quant-ph]} \BibitemShut {NoStop}%
\bibitem [{\citenamefont {Carollo}\ \emph {et~al.}(2018)\citenamefont
  {Carollo}, \citenamefont {Spagnolo},\ and\ \citenamefont
  {Valenti}}]{Carollo2018}%
  \BibitemOpen
  \bibfield  {author} {\bibinfo {author} {\bibfnamefont {A.}~\bibnamefont
  {Carollo}}, \bibinfo {author} {\bibfnamefont {B.}~\bibnamefont {Spagnolo}},\
  and\ \bibinfo {author} {\bibfnamefont {D.}~\bibnamefont {Valenti}},\
  }\bibfield  {title} {\bibinfo {title} {{U}hlmann curvature in dissipative
  phase transitions},\ }\href {https://doi.org/10.1038/s41598-018-27362-9}
  {\bibfield  {journal} {\bibinfo  {journal} {Sci. Rep.}\ }\textbf {\bibinfo
  {volume} {8}},\ \bibinfo {pages} {9852} (\bibinfo {year} {2018})}\BibitemShut
  {NoStop}%
\bibitem [{\citenamefont {Carollo}\ \emph {et~al.}(2019)\citenamefont
  {Carollo}, \citenamefont {Spagnolo}, \citenamefont {Dubkov},\ and\
  \citenamefont {Valenti}}]{Carollo2019}%
  \BibitemOpen
  \bibfield  {author} {\bibinfo {author} {\bibfnamefont {A.}~\bibnamefont
  {Carollo}}, \bibinfo {author} {\bibfnamefont {B.}~\bibnamefont {Spagnolo}},
  \bibinfo {author} {\bibfnamefont {A.~A.}\ \bibnamefont {Dubkov}},\ and\
  \bibinfo {author} {\bibfnamefont {D.}~\bibnamefont {Valenti}},\ }\bibfield
  {title} {\bibinfo {title} {On quantumness in multi-parameter quantum
  estimation},\ }\href {https://doi.org/10.1088/1742-5468/ab3ccb} {\bibfield
  {journal} {\bibinfo  {journal} {J. Stat. Mech.: Theory Exp.}\ }\textbf
  {\bibinfo {volume} {2019}}\bibfield  {number} {\bibinfo  {number} { (9)},\
  \bibinfo {pages} {094010}},\ }\bibinfo {note}
  {\href{https://doi.org/10.1088/1742-5468/ab6f5e}{Erratum, J. Stat. Mech.
  (2020) 029902}}\BibitemShut {NoStop}%
\bibitem [{\citenamefont {Wigner}\ and\ \citenamefont
  {Yanase}(1963)}]{WignerYanase1963}%
  \BibitemOpen
  \bibfield  {author} {\bibinfo {author} {\bibfnamefont {E.~P.}\ \bibnamefont
  {Wigner}}\ and\ \bibinfo {author} {\bibfnamefont {M.~M.}\ \bibnamefont
  {Yanase}},\ }\bibfield  {title} {\bibinfo {title} {Information contents of
  distributions},\ }\href {https://doi.org/10.1073/pnas.49.6.910} {\bibfield
  {journal} {\bibinfo  {journal} {Proc. Natl. Acad. Sci. U.S.A.}\ }\textbf
  {\bibinfo {volume} {49}},\ \bibinfo {pages} {910} (\bibinfo {year}
  {1963})}\BibitemShut {NoStop}%
\bibitem [{\citenamefont {Cerezo}\ \emph {et~al.}(2021)\citenamefont {Cerezo},
  \citenamefont {Sone}, \citenamefont {Beckey},\ and\ \citenamefont
  {Coles}}]{Cerezo2021}%
  \BibitemOpen
  \bibfield  {author} {\bibinfo {author} {\bibfnamefont {M.}~\bibnamefont
  {Cerezo}}, \bibinfo {author} {\bibfnamefont {A.}~\bibnamefont {Sone}},
  \bibinfo {author} {\bibfnamefont {J.~L.}\ \bibnamefont {Beckey}},\ and\
  \bibinfo {author} {\bibfnamefont {P.~J.}\ \bibnamefont {Coles}},\ }\bibfield
  {title} {\bibinfo {title} {Sub-quantum {F}isher information},\ }\href
  {https://doi.org/10.1088/2058-9565/abfbef} {\bibfield  {journal} {\bibinfo
  {journal} {Quantum Sci. Technol.}\ }\textbf {\bibinfo {volume} {6}},\
  \bibinfo {pages} {035008} (\bibinfo {year} {2021})}\BibitemShut {NoStop}%
\bibitem [{\citenamefont {Glashoff}\ and\ \citenamefont
  {Bronstein}(2013)}]{GlashoffBronstein2013}%
  \BibitemOpen
  \bibfield  {author} {\bibinfo {author} {\bibfnamefont {K.}~\bibnamefont
  {Glashoff}}\ and\ \bibinfo {author} {\bibfnamefont {M.~M.}\ \bibnamefont
  {Bronstein}},\ }\bibfield  {title} {\bibinfo {title} {Matrix commutators:
  Their asymptotic metric properties and relation to approximate joint
  diagonalization},\ }\href {https://doi.org/10.1016/j.laa.2013.07.013}
  {\bibfield  {journal} {\bibinfo  {journal} {Linear Algebra Appl.}\ }\textbf
  {\bibinfo {volume} {439}},\ \bibinfo {pages} {2503} (\bibinfo {year}
  {2013})}\BibitemShut {NoStop}%
\bibitem [{\citenamefont {Rastegin}(2023)}]{Rastegin2023}%
  \BibitemOpen
  \bibfield  {author} {\bibinfo {author} {\bibfnamefont {A.~E.}\ \bibnamefont
  {Rastegin}},\ }\bibfield  {title} {\bibinfo {title} {Entropic uncertainty
  relations from equiangular tight frames and their applications},\ }\href
  {https://doi.org/10.1098/rspa.2022.0546} {\bibfield  {journal} {\bibinfo
  {journal} {Proc. R. Soc. A}\ }\textbf {\bibinfo {volume} {479}},\ \bibinfo
  {pages} {20220546} (\bibinfo {year} {2023})}\BibitemShut {NoStop}%
\bibitem [{\citenamefont {Xia}\ \emph {et~al.}(2005)\citenamefont {Xia},
  \citenamefont {Zhou},\ and\ \citenamefont {Giannakis}}]{Xia2005}%
  \BibitemOpen
  \bibfield  {author} {\bibinfo {author} {\bibfnamefont {P.}~\bibnamefont
  {Xia}}, \bibinfo {author} {\bibfnamefont {S.}~\bibnamefont {Zhou}},\ and\
  \bibinfo {author} {\bibfnamefont {G.~B.}\ \bibnamefont {Giannakis}},\
  }\bibfield  {title} {\bibinfo {title} {Achieving the {W}elch bound with
  difference sets},\ }\href {https://doi.org/10.1109/TIT.2005.846411}
  {\bibfield  {journal} {\bibinfo  {journal} {IEEE Trans. Inf. Theory}\
  }\textbf {\bibinfo {volume} {51}},\ \bibinfo {pages} {1900} (\bibinfo {year}
  {2005})}\BibitemShut {NoStop}%
\bibitem [{\citenamefont {Renes}(2007)}]{Renes2007}%
  \BibitemOpen
  \bibfield  {author} {\bibinfo {author} {\bibfnamefont {J.~M.}\ \bibnamefont
  {Renes}},\ }\bibfield  {title} {\bibinfo {title} {Equiangular tight frames
  from {P}aley tournaments},\ }\href
  {https://doi.org/10.1016/j.laa.2007.05.029} {\bibfield  {journal} {\bibinfo
  {journal} {Linear Algebra Appl.}\ }\textbf {\bibinfo {volume} {426}},\
  \bibinfo {pages} {497} (\bibinfo {year} {2007})}\BibitemShut {NoStop}%
\bibitem [{\citenamefont {Yao}\ \emph {et~al.}(2014{\natexlab{a}})\citenamefont
  {Yao}, \citenamefont {Ge}, \citenamefont {Xiao}, \citenamefont {Wang},\ and\
  \citenamefont {Sun}}]{Yao2014}%
  \BibitemOpen
  \bibfield  {author} {\bibinfo {author} {\bibfnamefont {Y.}~\bibnamefont
  {Yao}}, \bibinfo {author} {\bibfnamefont {L.}~\bibnamefont {Ge}}, \bibinfo
  {author} {\bibfnamefont {X.}~\bibnamefont {Xiao}}, \bibinfo {author}
  {\bibfnamefont {X.}~\bibnamefont {Wang}},\ and\ \bibinfo {author}
  {\bibfnamefont {C.~P.}\ \bibnamefont {Sun}},\ }\bibfield  {title} {\bibinfo
  {title} {Multiple phase estimation for arbitrary pure states under white
  noise},\ }\href {https://doi.org/10.1103/PhysRevA.90.062113} {\bibfield
  {journal} {\bibinfo  {journal} {Phys. Rev. A}\ }\textbf {\bibinfo {volume}
  {90}},\ \bibinfo {pages} {062113} (\bibinfo {year}
  {2014}{\natexlab{a}})}\BibitemShut {NoStop}%
\bibitem [{\citenamefont {Das}\ \emph {et~al.}(2025)\citenamefont {Das},
  \citenamefont {Conlon}, \citenamefont {Suzuki}, \citenamefont {Yung},
  \citenamefont {Lam},\ and\ \citenamefont {Assad}}]{Das2025}%
  \BibitemOpen
  \bibfield  {author} {\bibinfo {author} {\bibfnamefont {A.}~\bibnamefont
  {Das}}, \bibinfo {author} {\bibfnamefont {L.~O.}\ \bibnamefont {Conlon}},
  \bibinfo {author} {\bibfnamefont {J.}~\bibnamefont {Suzuki}}, \bibinfo
  {author} {\bibfnamefont {S.~K.}\ \bibnamefont {Yung}}, \bibinfo {author}
  {\bibfnamefont {P.~K.}\ \bibnamefont {Lam}},\ and\ \bibinfo {author}
  {\bibfnamefont {S.~M.}\ \bibnamefont {Assad}},\ }\bibfield  {title} {\bibinfo
  {title} {{H}olevo {C}ram{\'e}r--{R}ao bound: How close can we get without
  entangling measurements?},\ }\href
  {https://doi.org/10.22331/q-2025-09-30-1867} {\bibfield  {journal} {\bibinfo
  {journal} {Quantum}\ }\textbf {\bibinfo {volume} {9}},\ \bibinfo {pages}
  {1867} (\bibinfo {year} {2025})}\BibitemShut {NoStop}%
\bibitem [{\citenamefont {Gill}\ and\ \citenamefont
  {Massar}(2000)}]{GillMassar2000}%
  \BibitemOpen
  \bibfield  {author} {\bibinfo {author} {\bibfnamefont {R.~D.}\ \bibnamefont
  {Gill}}\ and\ \bibinfo {author} {\bibfnamefont {S.}~\bibnamefont {Massar}},\
  }\bibfield  {title} {\bibinfo {title} {State estimation for large
  ensembles},\ }\href {https://doi.org/10.1103/PhysRevA.61.042312} {\bibfield
  {journal} {\bibinfo  {journal} {Phys. Rev. A}\ }\textbf {\bibinfo {volume}
  {61}},\ \bibinfo {pages} {042312} (\bibinfo {year} {2000})}\BibitemShut
  {NoStop}%
\bibitem [{\citenamefont {Yao}\ \emph {et~al.}(2014{\natexlab{b}})\citenamefont
  {Yao}, \citenamefont {Ge}, \citenamefont {Xiao}, \citenamefont {Wang},\ and\
  \citenamefont {Sun}}]{YaoCloner2014}%
  \BibitemOpen
  \bibfield  {author} {\bibinfo {author} {\bibfnamefont {Y.}~\bibnamefont
  {Yao}}, \bibinfo {author} {\bibfnamefont {L.}~\bibnamefont {Ge}}, \bibinfo
  {author} {\bibfnamefont {X.}~\bibnamefont {Xiao}}, \bibinfo {author}
  {\bibfnamefont {X.-g.}\ \bibnamefont {Wang}},\ and\ \bibinfo {author}
  {\bibfnamefont {C.-p.}\ \bibnamefont {Sun}},\ }\bibfield  {title} {\bibinfo
  {title} {Multiple phase estimation in quantum cloning machines},\ }\href
  {https://doi.org/10.1103/PhysRevA.90.022327} {\bibfield  {journal} {\bibinfo
  {journal} {Phys. Rev. A}\ }\textbf {\bibinfo {volume} {90}},\ \bibinfo
  {pages} {022327} (\bibinfo {year} {2014}{\natexlab{b}})}\BibitemShut
  {NoStop}%
\bibitem [{\citenamefont {Kiukas}\ \emph {et~al.}(2022)\citenamefont {Kiukas},
  \citenamefont {McNulty},\ and\ \citenamefont
  {Pellonp{\"a}{\"a}}}]{KiukasMcNultyPellonpaa2022}%
  \BibitemOpen
  \bibfield  {author} {\bibinfo {author} {\bibfnamefont {J.}~\bibnamefont
  {Kiukas}}, \bibinfo {author} {\bibfnamefont {D.}~\bibnamefont {McNulty}},\
  and\ \bibinfo {author} {\bibfnamefont {J.-P.}\ \bibnamefont
  {Pellonp{\"a}{\"a}}},\ }\bibfield  {title} {\bibinfo {title} {Amount of
  quantum coherence needed for measurement incompatibility},\ }\href
  {https://doi.org/10.1103/PhysRevA.105.012205} {\bibfield  {journal} {\bibinfo
   {journal} {Phys. Rev. A}\ }\textbf {\bibinfo {volume} {105}},\ \bibinfo
  {pages} {012205} (\bibinfo {year} {2022})}\BibitemShut {NoStop}%
\bibitem [{\citenamefont {Osborne}(2005)}]{Osborne2005}%
  \BibitemOpen
  \bibfield  {author} {\bibinfo {author} {\bibfnamefont {T.~J.}\ \bibnamefont
  {Osborne}},\ }\bibfield  {title} {\bibinfo {title} {Entanglement measure for
  rank-2 mixed states},\ }\href {https://doi.org/10.1103/PhysRevA.72.022309}
  {\bibfield  {journal} {\bibinfo  {journal} {Phys. Rev. A}\ }\textbf {\bibinfo
  {volume} {72}},\ \bibinfo {pages} {022309} (\bibinfo {year}
  {2005})}\BibitemShut {NoStop}%
\bibitem [{\citenamefont {Vollbrecht}\ and\ \citenamefont
  {Werner}(2001)}]{VollbrechtWerner2001}%
  \BibitemOpen
  \bibfield  {author} {\bibinfo {author} {\bibfnamefont {K.~G.~H.}\
  \bibnamefont {Vollbrecht}}\ and\ \bibinfo {author} {\bibfnamefont {R.~F.}\
  \bibnamefont {Werner}},\ }\bibfield  {title} {\bibinfo {title} {Entanglement
  measures under symmetry},\ }\href
  {https://doi.org/10.1103/PhysRevA.64.062307} {\bibfield  {journal} {\bibinfo
  {journal} {Phys. Rev. A}\ }\textbf {\bibinfo {volume} {64}},\ \bibinfo
  {pages} {062307} (\bibinfo {year} {2001})}\BibitemShut {NoStop}%
\bibitem [{\citenamefont {Benatti}\ \emph {et~al.}(2003)\citenamefont
  {Benatti}, \citenamefont {Narnhofer},\ and\ \citenamefont
  {Uhlmann}}]{Benatti2003}%
  \BibitemOpen
  \bibfield  {author} {\bibinfo {author} {\bibfnamefont {F.}~\bibnamefont
  {Benatti}}, \bibinfo {author} {\bibfnamefont {H.}~\bibnamefont {Narnhofer}},\
  and\ \bibinfo {author} {\bibfnamefont {A.}~\bibnamefont {Uhlmann}},\
  }\bibfield  {title} {\bibinfo {title} {Broken symmetries in the entanglement
  of formation},\ }\href {https://doi.org/10.1063/1.1570509} {\bibfield
  {journal} {\bibinfo  {journal} {J. Math. Phys.}\ }\textbf {\bibinfo {volume}
  {44}},\ \bibinfo {pages} {2402} (\bibinfo {year} {2003})}\BibitemShut
  {NoStop}%
\bibitem [{\citenamefont {Hellmund}(2013)}]{Hellmund2013}%
  \BibitemOpen
  \bibfield  {author} {\bibinfo {author} {\bibfnamefont {M.}~\bibnamefont
  {Hellmund}},\ }\bibfield  {title} {\bibinfo {title} {Entanglement and output
  entropy of the diagonal map},\ }\href {https://doi.org/10.26421/QIC13.5-6-2}
  {\bibfield  {journal} {\bibinfo  {journal} {Quantum Inf. Comput.}\ }\textbf
  {\bibinfo {volume} {13}},\ \bibinfo {pages} {379} (\bibinfo {year}
  {2013})}\BibitemShut {NoStop}%
\bibitem [{\citenamefont {Rungta}\ and\ \citenamefont
  {Caves}(2003)}]{RungtaCaves2003}%
  \BibitemOpen
  \bibfield  {author} {\bibinfo {author} {\bibfnamefont {P.}~\bibnamefont
  {Rungta}}\ and\ \bibinfo {author} {\bibfnamefont {C.~M.}\ \bibnamefont
  {Caves}},\ }\bibfield  {title} {\bibinfo {title} {Concurrence-based
  entanglement measures for isotropic states},\ }\href
  {https://doi.org/10.1103/PhysRevA.67.012307} {\bibfield  {journal} {\bibinfo
  {journal} {Phys. Rev. A}\ }\textbf {\bibinfo {volume} {67}},\ \bibinfo
  {pages} {012307} (\bibinfo {year} {2003})}\BibitemShut {NoStop}%
\bibitem [{\citenamefont {Valeri}\ \emph {et~al.}(2020)\citenamefont {Valeri},
  \citenamefont {Polino}, \citenamefont {Poderini}, \citenamefont {Gianani},
  \citenamefont {Corrielli}, \citenamefont {Crespi}, \citenamefont {Osellame},
  \citenamefont {Spagnolo},\ and\ \citenamefont {Sciarrino}}]{Valeri2020}%
  \BibitemOpen
  \bibfield  {author} {\bibinfo {author} {\bibfnamefont {M.}~\bibnamefont
  {Valeri}}, \bibinfo {author} {\bibfnamefont {E.}~\bibnamefont {Polino}},
  \bibinfo {author} {\bibfnamefont {D.}~\bibnamefont {Poderini}}, \bibinfo
  {author} {\bibfnamefont {I.}~\bibnamefont {Gianani}}, \bibinfo {author}
  {\bibfnamefont {G.}~\bibnamefont {Corrielli}}, \bibinfo {author}
  {\bibfnamefont {A.}~\bibnamefont {Crespi}}, \bibinfo {author} {\bibfnamefont
  {R.}~\bibnamefont {Osellame}}, \bibinfo {author} {\bibfnamefont
  {N.}~\bibnamefont {Spagnolo}},\ and\ \bibinfo {author} {\bibfnamefont
  {F.}~\bibnamefont {Sciarrino}},\ }\bibfield  {title} {\bibinfo {title}
  {Experimental adaptive {B}ayesian estimation of multiple phases with limited
  data},\ }\href {https://doi.org/10.1038/s41534-020-00326-6} {\bibfield
  {journal} {\bibinfo  {journal} {npj Quantum Inf.}\ }\textbf {\bibinfo
  {volume} {6}},\ \bibinfo {pages} {92} (\bibinfo {year} {2020})}\BibitemShut
  {NoStop}%
\bibitem [{\citenamefont {Humphreys}\ \emph {et~al.}(2013)\citenamefont
  {Humphreys}, \citenamefont {Barbieri}, \citenamefont {Datta},\ and\
  \citenamefont {Walmsley}}]{Humphreys2013}%
  \BibitemOpen
  \bibfield  {author} {\bibinfo {author} {\bibfnamefont {P.~C.}\ \bibnamefont
  {Humphreys}}, \bibinfo {author} {\bibfnamefont {M.}~\bibnamefont {Barbieri}},
  \bibinfo {author} {\bibfnamefont {A.}~\bibnamefont {Datta}},\ and\ \bibinfo
  {author} {\bibfnamefont {I.~A.}\ \bibnamefont {Walmsley}},\ }\bibfield
  {title} {\bibinfo {title} {Quantum enhanced multiple phase estimation},\
  }\href {https://doi.org/10.1103/PhysRevLett.111.070403} {\bibfield  {journal}
  {\bibinfo  {journal} {Phys. Rev. Lett.}\ }\textbf {\bibinfo {volume} {111}},\
  \bibinfo {pages} {070403} (\bibinfo {year} {2013})}\BibitemShut {NoStop}%
\bibitem [{\citenamefont {Escher}\ \emph {et~al.}(2011)\citenamefont {Escher},
  \citenamefont {de~Matos~Filho},\ and\ \citenamefont
  {Davidovich}}]{Escher2011}%
  \BibitemOpen
  \bibfield  {author} {\bibinfo {author} {\bibfnamefont {B.~M.}\ \bibnamefont
  {Escher}}, \bibinfo {author} {\bibfnamefont {R.~L.}\ \bibnamefont
  {de~Matos~Filho}},\ and\ \bibinfo {author} {\bibfnamefont {L.}~\bibnamefont
  {Davidovich}},\ }\bibfield  {title} {\bibinfo {title} {General framework for
  estimating the ultimate precision limit in noisy quantum-enhanced
  metrology},\ }\href {https://doi.org/10.1038/nphys1958} {\bibfield  {journal}
  {\bibinfo  {journal} {Nat. Phys.}\ }\textbf {\bibinfo {volume} {7}},\
  \bibinfo {pages} {406} (\bibinfo {year} {2011})}\BibitemShut {NoStop}%
\bibitem [{\citenamefont {Yue}\ \emph {et~al.}(2014)\citenamefont {Yue},
  \citenamefont {Zhang},\ and\ \citenamefont {Fan}}]{YueZhangFan2014}%
  \BibitemOpen
  \bibfield  {author} {\bibinfo {author} {\bibfnamefont {J.-D.}\ \bibnamefont
  {Yue}}, \bibinfo {author} {\bibfnamefont {Y.-R.}\ \bibnamefont {Zhang}},\
  and\ \bibinfo {author} {\bibfnamefont {H.}~\bibnamefont {Fan}},\ }\bibfield
  {title} {\bibinfo {title} {Quantum-enhanced metrology for multiple phase
  estimation with noise},\ }\href {https://doi.org/10.1038/srep05933}
  {\bibfield  {journal} {\bibinfo  {journal} {Sci. Rep.}\ }\textbf {\bibinfo
  {volume} {4}},\ \bibinfo {pages} {5933} (\bibinfo {year} {2014})}\BibitemShut
  {NoStop}%
\bibitem [{\citenamefont {Proctor}\ \emph {et~al.}(2018)\citenamefont
  {Proctor}, \citenamefont {Knott},\ and\ \citenamefont
  {Dunningham}}]{Proctor2018}%
  \BibitemOpen
  \bibfield  {author} {\bibinfo {author} {\bibfnamefont {T.~J.}\ \bibnamefont
  {Proctor}}, \bibinfo {author} {\bibfnamefont {P.~A.}\ \bibnamefont {Knott}},\
  and\ \bibinfo {author} {\bibfnamefont {J.~A.}\ \bibnamefont {Dunningham}},\
  }\bibfield  {title} {\bibinfo {title} {Multiparameter estimation in networked
  quantum sensors},\ }\href {https://doi.org/10.1103/PhysRevLett.120.080501}
  {\bibfield  {journal} {\bibinfo  {journal} {Phys. Rev. Lett.}\ }\textbf
  {\bibinfo {volume} {120}},\ \bibinfo {pages} {080501} (\bibinfo {year}
  {2018})}\BibitemShut {NoStop}%
\end{thebibliography}%

\end{document}


\title{Supplemental Material for ``Preparation Incompatibility in Multiparameter Quantum Metrology''}

\author{Hai Wang}
\affiliation{School of Mathematics and Statistics, Nanjing University of Science and Technology, Nanjing 210094, Jiangsu, China}
\author{Xingze Qiu}
\email{xingze@tongji.edu.cn}
\affiliation{School of Physics Science and Engineering, Tongji University, Shanghai 200092, China}

\date{\today}

\maketitle

\setcounter{secnumdepth}{2}
\setcounter{tocdepth}{2}

This Supplemental Material (SM) provides complete, self-contained derivations and extended analyses supporting all results in the Main Text. Section~\ref{sec:s1} introduces the relative-phase simplex, proves the single-generator variance-roof theorem, establishes the record-erasure identity and block additivity, and solves the direction-late sensing game. Section~\ref{sec:s2} establishes the coherence-graph identifiability criterion, constructs the record-conditioned single-copy readout and finite-sample score estimator, proves Theorem~1 of the Main Text via an arbitrary-rank collective attainability lemma, and extends the equivalence to singular cost matrices. Section~\ref{sec:s3} derives the matrix loss decomposition and its auxiliary estimation representation, establishes Theorem~2 of the Main Text, and proves both generic strictness and the complete rank-one classification. Section~\ref{sec:s4} derives the optimization-free two-sided bounds and characterizes saturation of the universal ceiling via complex equiangular tight frames (ETFs). Section~\ref{sec:s5} solves arbitrary-weight single-copy precision limits and partial-erasure laws for permutation-symmetric interferometers, together with prime-$N$ Fourier difference-set interferometers. Section~\ref{sec:s6} characterizes the rank-two recorded QFIM region and worst-case risk, solves the qutrit benchmarks, and derives the exact symmetric convex roof in all dimensions $d\geq 3$. Section~\ref{sec:s7} proves the identical-QFIM threshold reversal, opposite compatibility classes for every $N\geq 3$, and full-interval gap ordering. Section~\ref{sec:s8} details experimental tests across three physical platforms. The derivations proceed sequentially, except that the converse of Theorem~1(ii) in Sec.~\ref{sec:s2} invokes the operator identity proved independently in Sec.~\ref{sec:s3}. For convenient navigation, Tables~\ref{tab:notation} and \ref{tab:roadmap} summarize the core symbols and Main Text correspondence ahead of the table of contents. Internal labels carry the prefix ``S'', whereas Main Text references are stated explicitly.

\clearpage

\begin{table}[!htbp]
\caption{\label{tab:notation}Summary of the main mathematical symbols used across the Main Text and Supplemental Material.}
\small
\begin{ruledtabular}
\begin{tabular}{ll}
Symbol & Definition and operational role \\
\hline
$\cP=\{P_n\}_{n=1}^N$, $p_n$ & $N$-sector PVM ($\sum_n P_n=\id$) and populations $p_n=\Tr(\rho P_n)$ (Sec.~\ref{sec:s1}.1) \\
$H_\alpha$, $\bm{H}_{\cP}$ & Simplex generators $H_\alpha=\sum_n\xi_{\alpha n}P_n$ ($\alpha=1,\ldots,N-1$) (Sec.~\ref{sec:s1}.1) \\
$\cS$, $\cK$, $P_{\cS}$, $\rho_{\cS}$ & Support $\operatorname{supp}\rho$, kernel $\ker\rho$, projector $P_{\cS}$, and $\rho_{\cS}=P_{\cS}\rho P_{\cS}$ (Sec.~\ref{sec:s1}.1) \\
$\Fmat$, $\Fmat_{\cE}$, $\bm{D}_{\cE}$ & Unrecorded QFIM, recorded QFIM $\sum_i w_i\Fmat(|\psi_i\rangle\langle\psi_i|)$, and $\bm{D}_{\cE}=\Fmat_{\cE}-\Fmat$ (Sec.~\ref{sec:s1}.3) \\
$T_{\cP}(\rho)$, $C_{\cP}(\rho)$ & Direction-wise roof sum $\Tr\Fmat/4$ and shared linear-entropy roof (Sec.~\ref{sec:s1}.3) \\
$\Delta_{\cP}(\rho)$ & Preparation gap $\min_{\cE}\Tr(\Fmat_{\cE}-\Fmat)/4=C_{\cP}(\rho)-T_{\cP}(\rho)$ (Sec.~\ref{sec:s1}.3) \\
$\cG(\rho,\cP)$ & Coherence graph connecting sectors $n\neq k$ whenever $P_n\rho P_k\neq 0$ (Sec.~\ref{sec:s2}.1) \\
$c_{\mathrm{coll}}$, $c_{\mathrm{sep}}$, $c_{\mathrm{record}}$ & Asymptotic collective, unrecorded single-copy, and recorded risks (Sec.~\ref{sec:s2}.2) \\
$Y_n$, $Y(H_\alpha)$ & Yu operators solving $\{\rho,Y(O)\}/2=\sqrt{\rho}\,O\sqrt{\rho}$ on $\cS$ (Sec.~\ref{sec:s3}.1) \\
$\bm{V}$, $\bm{G}$, $\bm{J}_{\cE}$ & Generator, Yu-operator, and ensemble covariances ($\bm{D}_{\cE}/4=\bm{G}-\bm{J}_{\cE}$) (Sec.~\ref{sec:s3}.1) \\
$B_{\cP}$, $I_{\cP}$, $U_{\mathrm{sq}}$ & Commutator lower bound, Wigner-Yanase sum, and square-root upper bound (Sec.~\ref{sec:s4}.1) \\
$\mathcal{R}(v,d)$, $\rho_*^{(d)}$ & Single-copy penalty $c_{\mathrm{sep}}/c_{\mathrm{coll}}$ and endpoint probe $(\id_d-\dyad{s_d})/(d-1)$ (Sec.~\ref{sec:s5}.2) \\
$c_{\mathrm{best}}$, $c_{\mathrm{worst}}$, $g_{\mathrm{guar}}$ & Best and worst recorded risks and gain $c_{\mathrm{coll}}-c_{\mathrm{worst}}$ (Secs.~\ref{sec:s1}.3, \ref{sec:s7}.1) \\
$\eta_{\mathrm{best}}$, $\eta_{\mathrm{guar}}$ & Optimal and universal partial-erasure retention thresholds (Secs.~\ref{sec:s5}.3, \ref{sec:s6}.3) \\
\end{tabular}
\end{ruledtabular}
\end{table}

\begin{table}[!htbp]
\caption{\label{tab:roadmap}Correspondence between the Main Text results and their derivations in this Supplemental Material.}
\small
\begin{ruledtabular}
\begin{tabular}{ll}
Main Text result & Supplemental Material \\
\hline
Phase simplex, gap Eqs.~(1)--(3), block additivity & Sec.~\ref{sec:s1}, Lemma~\ref{smlem:direct-sum} \\
Coherence graph, Theorem~1 [Eqs.~(4)--(5)], singular costs & Sec.~\ref{sec:s2}, Prop.~\ref{smprop:identifiability}, Lemma~\ref{smlem:weak-comm-attain} \\
Loss matrix, Theorem~2 [Eqs.~(6)--(7)], rank-one classification & Sec.~\ref{sec:s3}, Props.~\ref{smprop:matrix-residual}--\ref{smprop:path-classification} \\
Bounds [Eq.~(8)], complex ETFs, even-$N$ impossibility & Sec.~\ref{sec:s4}, Props.~\ref{smprop:bounds}, \ref{smprop:etf-necessity} \\
Symmetric probes [Eq.~(9)], erasure scaling, 7-port ETF & Sec.~\ref{sec:s5}, Table~\ref{tab:seven-port} \\
Rank-two theory, $\rho_*$ thresholds, all-$d$ symmetric roof & Sec.~\ref{sec:s6}, Props.~\ref{smprop:rank2-exact}, \ref{smprop:global-qutrit}, Table~\ref{tab:rhostar-ensembles} \\
Identical-QFIM threshold reversal and compatibility classes & Sec.~\ref{sec:s7}, Prop.~\ref{smprop:zero-vs-pos} \\
Photonic chip, multiphoton imaging, sensor networks & Sec.~\ref{sec:s8} \\
\end{tabular}
\end{ruledtabular}
\end{table}

\clearpage

\tableofcontents

\clearpage

\section{Phase Models and Preparation Records}
\label{sec:s1}

This section establishes the mathematical framework for commuting multiparameter phase estimation with classical preparation records. We begin by introducing relative-phase simplex coordinates and the symmetric pairwise phase cost. We then prove the single-generator variance-roof theorem via support frames, connect the operational record-erasure loss in Eq.~(1) of the Main Text to the convex-roof difference in Eq.~(2), establish compactness and block additivity, and solve the direction-late sensing game in Eq.~(3).

\subsection{Relative-phase coordinates and symmetric phase loss}

Consider a $d$-dimensional probe state $\rho$ of rank $r$ with spectral decomposition
\begin{equation}
 \rho=\sum_{j=1}^d\mu_j\dyad{\phi_j},
 \qquad \mu_1\geq\cdots\geq\mu_r>0,\qquad \mu_j=0\quad(r<j\leq d).
 \label{smeq:spectral-rho}
\end{equation}
Its support subspace is $\cS\equiv\operatorname{supp}\rho=\operatorname{span}\{\ket{\phi_1},\ldots,\ket{\phi_r}\}$ and its kernel is $\cK\equiv\ker\rho=\cS^\perp$, with orthogonal projectors
\begin{equation}
 P_{\cS}=\sum_{j=1}^r\dyad{\phi_j},
 \qquad P_{\cK}=\id-P_{\cS}.
 \label{smeq:supp-ker-proj}
\end{equation}
Throughout this document, $\rho_{\cS}\equiv P_{\cS}\rho P_{\cS}$ denotes the strictly positive restriction of $\rho$ to $\cS$. Operators acting on $\cS$ are identified with their zero extensions to $\cH$ when needed, and inverses such as $\rho_{\cS}^{-1/2}$ are taken strictly on $\cS$.

Let $\cP=\{P_n\}_{n=1}^N$ be a finite projection-valued measure (PVM) with $N\geq 2$ nonzero orthogonal projectors obeying $P_n P_k=\delta_{nk}P_n$ and $\sum_{n=1}^N P_n=\id$. Because each sector has $\operatorname{rank}P_n\geq 1$, we have $N\leq d$. Denote the sector populations by $p_n=\Tr(\rho P_n)$ and collect them in the vector $\bm{p}$. Phases are dimensionless and we set $\hbar=1$. A commuting phase shift across the $N$ sectors acts through the unitary
\begin{equation}
 U_{\bm{\varphi}}=\exp\qty(-i\sum_{n=1}^N\varphi_n P_n),
 \label{smeq:sector-encoding}
\end{equation}
multiplying every vector in sector $\operatorname{ran}P_n$ by ${\rm exp}(-i\varphi_n)$. Shifting all phases uniformly by $\varphi_n\mapsto\varphi_n+\varphi_0$ only multiplies $U_{\bm{\varphi}}$ by the unobservable global factor ${\rm exp}(-i\varphi_0)$. Working locally in an unwrapped phase chart, we remove this redundancy by restricting relative-phase coordinates to the $(N-1)$-dimensional zero-sum subspace
\begin{equation}
 \bm{1}^\perp\equiv\qty{\bm{\xi}\in\mathbb{R}^N:\ \sum_{n=1}^N\xi_n=0},
 \qquad m\equiv N-1.
 \label{smeq:zero-sum-space}
\end{equation}
Any real orthonormal basis $\{\bm{\xi}_\alpha\}_{\alpha=1}^m$ of $\bm{1}^\perp$ defines an $m\times N$ real matrix $\Xi=(\xi_{\alpha n})$ whose rows are $\bm{\xi}_\alpha^{\mathsf T}$. Orthonormality and completeness inside $\bm{1}^\perp$ yield
\begin{equation}
 \Xi\Xi^{\mathsf T}=\id_m,
 \qquad
 \Xi^{\mathsf T}\Xi=\id_N-\frac{1}{N}\bm{1}\bm{1}^{\mathsf T},
 \label{smeq:xi-identities}
\end{equation}
where $\bm{1}=(1,\ldots,1)^{\mathsf T}\in\mathbb{R}^N$. Setting $\bm{\varphi}=\Xi^{\mathsf T}\bm{\theta}$ ($\bm{\theta}\in\mathbb{R}^m$) and defining the commuting simplex generators
\begin{equation}
 H_\alpha\equiv\sum_{n=1}^N\xi_{\alpha n}P_n
 \qquad(\alpha=1,\ldots,m),
 \label{smeq:simplex-generators}
\end{equation}
we obtain $U_{\bm{\theta}}={\rm exp}(-i\sum_{\alpha=1}^m\theta_\alpha H_\alpha)=U_{\bm{\varphi}}$ and $\rho_{\bm{\theta}}\equiv U_{\bm{\theta}}\rho U_{\bm{\theta}}^\dagger$, with $\bm{H}_{\cP}\equiv(H_1,\ldots,H_m)$ denoting the generator tuple.

Simplex coordinates $\bm{\theta}$ carry a natural symmetric normalization for multiparameter phase imaging. Let $\hat{\bm{\theta}}$ be any finite-variance estimator of $\bm{\theta}$ (using any number $\nu\geq 1$ of probe copies) with bias $\bm{b}(\bm{\theta})=\mathbb{E}_{\bm{\theta}}[\hat{\bm{\theta}}]-\bm{\theta}$, and let $\hat{\bm{\varphi}}=\Xi^{\mathsf T}\hat{\bm{\theta}}$ be the induced zero-sum sector phase estimate. By Eq.~\eqref{smeq:xi-identities}, the sector error $\delta\bm{\varphi}\equiv\hat{\bm{\varphi}}-\bm{\varphi}=\Xi^{\mathsf T}(\hat{\bm{\theta}}-\bm{\theta})$ satisfies $\sum_{n=1}^N\delta\varphi_n=0$ and preserves the Euclidean norm,
\begin{equation}
 \norm{\delta\bm{\varphi}}^2
 =(\hat{\bm{\theta}}-\bm{\theta})^{\mathsf T}\Xi\Xi^{\mathsf T}(\hat{\bm{\theta}}-\bm{\theta})
 =\norm{\hat{\bm{\theta}}-\bm{\theta}}^2.
 \label{smeq:norm-preserve}
\end{equation}
Expanding the sum of squared errors over all unordered sector pairs gives
\begin{equation}
\begin{aligned}
 \sum_{1\leq n<k\leq N}(\delta\varphi_n-\delta\varphi_k)^2
 &=\frac{1}{2}\sum_{n,k=1}^N\bigl(\delta\varphi_n^2-2\delta\varphi_n\delta\varphi_k+\delta\varphi_k^2\bigr)\\
 &=N\sum_{n=1}^N\delta\varphi_n^2-\qty(\sum_{n=1}^N\delta\varphi_n)^2
 =N\norm{\hat{\bm{\theta}}-\bm{\theta}}^2.
\end{aligned}
\label{smeq:pairwise-algebra}
\end{equation}
Taking expectations establishes the symmetric phase-imaging mean-square error (MSE) identity
\begin{equation}
 \mathbb{E}\bigl[\norm{\hat{\bm{\theta}}-\bm{\theta}}^2\bigr]
 =\Tr\Cov(\hat{\bm{\theta}})+\norm{\bm{b}}^2
 =\frac{1}{N}\sum_{1\leq n<k\leq N}\mathbb{E}\Bigl[\bigl((\hat{\varphi}_n-\hat{\varphi}_k)-(\varphi_n-\varphi_k)\bigr)^2\Bigr].
 \label{smeq:symmetric-phase-loss}
\end{equation}
Thus the unweighted cost $\bm{W}=\id_m$ in simplex coordinates equals the sum of squared errors across all unordered sector pairs divided by $N$. Averaging instead over all $\binom{N}{2}$ pairs simply rescales Eq.~\eqref{smeq:symmetric-phase-loss} by $2/(N-1)$.

By contrast, referencing all phases to a single path \cite{Gorecki2022} uses coordinates $\vartheta_j=\varphi_j-\varphi_N$ ($j=1,\ldots,m$). In matrix form, $\bm{\vartheta}=D\bm{\varphi}=B\bm{\theta}$ with $D_{jn}=\delta_{jn}-\delta_{Nn}$ and $B\equiv D\Xi^{\mathsf T}$. Direct multiplication gives
\begin{equation}
 D^{\mathsf T}D=\id_N-\bm{1}\bm{e}_N^{\mathsf T}-\bm{e}_N\bm{1}^{\mathsf T}+N\bm{e}_N\bm{e}_N^{\mathsf T},
 \label{smeq:dtd-expand}
\end{equation}
where $\bm{e}_N$ is the $N$th standard basis vector of $\mathbb{R}^N$. Because $\Xi\bm{1}=\bm{0}$, transforming the unweighted reference-sector error $\mathbb{E}\norm{\hat{\bm{\vartheta}}-\bm{\vartheta}}^2$ back into simplex coordinates introduces the anisotropic weight matrix
\begin{equation}
 \bm{W}_{\bm{\theta}}
 =B^{\mathsf T}B
 =\Xi D^{\mathsf T}D\Xi^{\mathsf T}
 =\id_m+N(\Xi\bm{e}_N)(\Xi\bm{e}_N)^{\mathsf T}.
 \label{smeq:ref-weight}
\end{equation}
From Eq.~\eqref{smeq:xi-identities}, the vector $\Xi\bm{e}_N$ has squared norm $\norm{\Xi\bm{e}_N}^2=\bm{e}_N^{\mathsf T}\Xi^{\mathsf T}\Xi\bm{e}_N=1-1/N$. Since Eq.~\eqref{smeq:ref-weight} is a rank-one update of $\id_m$, its unique nontrivial eigenvalue equals $1+N\norm{\Xi\bm{e}_N}^2=N$, giving spectrum $\{N,1,\ldots,1\}$ with $1$ of multiplicity $m-1$. Conversely, expressing the symmetric simplex error $\mathbb{E}\norm{\hat{\bm{\theta}}-\bm{\theta}}^2$ in reference-sector coordinates produces $\bm{W}_{\bm{\vartheta}}=B^{-\mathsf T}B^{-1}$, whose eigenvalues are $\{1/N,1,\ldots,1\}$.

\subsection{Single-parameter QFI and the variance-roof theorem}

Before turning to multiple commuting phases, we prove the single-generator variance-roof theorem. This identity was conjectured and established in special cases by T\'oth and Petz \cite{TothPetz2013}, and proved in full generality by Yu \cite{Yu2013} (see also Ref.~\cite{TothFroewis2022}). For a single Hermitian generator $O$ imprinting $U_\theta={\rm exp}(-i\theta O)$, convexity of the quantum Fisher information (QFI) implies that the ensemble-averaged pure-state variance over any decomposition $\cE=\{w_i,|\psi_i\rangle\}$ of $\rho$ is at least $\FQ[\rho,O]/4$. Parametrizing all pure decompositions via support frames and completing a square with the Yu operator on $\cS$ yields an exact residual identity whose eigenbasis saturates this bound.

\emph{Step 1. Spectral formula for single-parameter QFI.} The Hermitian symmetric logarithmic derivative (SLD) $L_O$ solves the Lyapunov equation
\begin{equation}
 \frac{1}{2}\bigl(\rho L_O+L_O\rho\bigr)=-i[O,\rho].
 \label{smeq:sld-lyapunov-single}
\end{equation}
Taking matrix elements in the eigenbasis $\{\ket{\phi_j}\}_{j=1}^d$ of Eq.~\eqref{smeq:spectral-rho} with $O_{jk}\equiv\mel{\phi_j}{O}{\phi_k}$ gives
\begin{equation}
 \frac{\mu_j+\mu_k}{2}(L_O)_{jk}=i(\mu_j-\mu_k)O_{jk},
 \qquad
 (L_O)_{jk}=2i\frac{\mu_j-\mu_k}{\mu_j+\mu_k}O_{jk}\quad(\mu_j+\mu_k>0).
 \label{smeq:sld-matrix-elem}
\end{equation}
The kernel-to-kernel block $P_{\cK}L_O P_{\cK}$ is undetermined by Eq.~\eqref{smeq:sld-lyapunov-single}, does not affect the QFI, and is set to zero throughout. Because $L_O$ is Hermitian, $\abs{(L_O)_{jk}}=\abs{(L_O)_{kj}}$, so symmetrizing over $(j,k)$ in $\FQ[\rho,O]=\Tr(\rho L_O^2)$ yields the spectral formula \cite{Helstrom1976,BraunsteinCaves1994}
\begin{equation}
\begin{aligned}
 \FQ[\rho,O]
 &=\sum_{j,k=1}^d\mu_j\abs{(L_O)_{jk}}^2
 =\frac{1}{2}\sum_{j,k:\,\mu_j+\mu_k>0}(\mu_j+\mu_k)\abs{(L_O)_{jk}}^2\\
 &=2\sum_{j,k:\,\mu_j+\mu_k>0}\frac{(\mu_j-\mu_k)^2}{\mu_j+\mu_k}\abs{\mel{\phi_j}{O}{\phi_k}}^2.
\end{aligned}
\label{smeq:qfi-single-spectral}
\end{equation}
For any pure state $\rho=\dyad{\psi}$ ($\mu_1=1$, $\mu_{k\geq 2}=0$), only transitions between $\ket{\psi}$ and $\ket{\psi}^\perp$ survive, reducing Eq.~\eqref{smeq:qfi-single-spectral} to
\begin{equation}
 \FQ\bigl[\dyad{\psi},O\bigr]
 =4\sum_{k=2}^d\abs{\mel{\phi_k}{O}{\psi}}^2
 =4\Var_\psi(O).
 \label{smeq:pure-qfi-var}
\end{equation}

\emph{Step 2. Support-frame parametrization and Yu operator.} By the Schr\"odinger-HJW theorem \cite{Schroedinger1936,Gisin1989,HJW1993}, every finite labeled pure-state ensemble $\cE=\{w_i,|\psi_i\rangle\}$ realizing $\rho=\sum_i w_i|\psi_i\rangle\langle\psi_i|$ ($w_i>0$, $|\psi_i\rangle\in\cS$) corresponds bijectively, up to phases and zero-weight placeholders, to a labeled support frame $\{\ket{u_i}\}\subset\cS$ obeying $\sum_i\dyad{u_i}=P_{\cS}$, via
\begin{equation}
 \sqrt{w_i}|\psi_i\rangle=\rho_{\cS}^{1/2}\ket{u_i},
 \qquad w_i=\mel{u_i}{\rho}{u_i}>0.
 \label{smeq:hjw-frame}
\end{equation}
The frame vectors $\{\ket{u_i}\}$ need not be normalized or mutually orthogonal. From Eq.~\eqref{smeq:hjw-frame}, the ensemble-averaged second moment and branch expectation $\langle O\rangle_i\equiv\langle\psi_i|O|\psi_i\rangle$ take the form
\begin{equation}
 \sum_i w_i\langle\psi_i|O^2|\psi_i\rangle=\Tr(\rho O^2),
 \qquad
 \langle O\rangle_i=\frac{\mel{u_i}{\sqrt{\rho}\,O\sqrt{\rho}}{u_i}}{w_i}.
 \label{smeq:hjw-moments}
\end{equation}
Substituting Eq.~\eqref{smeq:hjw-moments} into the ensemble-averaged pure-state variance gives
\begin{equation}
 \sum_i w_i\Var_{\psi_i}(O)
 =\sum_i w_i\bigl(\langle\psi_i|O^2|\psi_i\rangle-\langle O\rangle_i^2\bigr)
 =\Tr(\rho O^2)-\sum_i\frac{\abs{\mel{u_i}{\sqrt{\rho}\,O\sqrt{\rho}}{u_i}}^2}{\mel{u_i}{\rho}{u_i}}.
 \label{smeq:var-frame-form}
\end{equation}
To express the excess variance as a sum of nonnegative squares, define the Hermitian \emph{Yu operator} $Y(O)$ supported on $\cS$ as the unique solution on $\cS$ to the Lyapunov equation
\begin{equation}
 \frac{1}{2}\bigl[\rho Y(O)+Y(O)\rho\bigr]=\sqrt{\rho}\,O\sqrt{\rho},
 \qquad
 \bigl[Y(O)\bigr]_{jk}=\frac{2\sqrt{\mu_j\mu_k}}{\mu_j+\mu_k}\mel{\phi_j}{O}{\phi_k}\quad(1\leq j,k\leq r).
 \label{smeq:yu-general-lyapunov}
\end{equation}

\emph{Step 3. Exact residual identity and saturation.} From Eqs.~\eqref{smeq:hjw-moments} and \eqref{smeq:yu-general-lyapunov}, the weighted branch expectation satisfies
\begin{equation}
 w_i\langle O\rangle_i
 =\mel{u_i}{\sqrt{\rho}\,O\sqrt{\rho}}{u_i}
 =\frac{1}{2}\mel{u_i}{\rho Y(O)+Y(O)\rho}{u_i}
 =\operatorname{Re}\mel{u_i}{\rho Y(O)}{u_i}.
 \label{smeq:wi-expect-yu}
\end{equation}
Introduce the residual vector
\begin{equation}
 \ket{e_i(O)}\equiv\bigl[Y(O)-\langle O\rangle_i P_{\cS}\bigr]\ket{u_i}\in\cS,
 \label{smeq:residual-vec-def}
\end{equation}
which vanishes precisely when $\ket{u_i}$ is an eigenvector of $Y(O)$ with eigenvalue $\langle O\rangle_i$. Expanding its $\rho$-weighted squared norm via Eq.~\eqref{smeq:wi-expect-yu} gives
\begin{equation}
\begin{aligned}
 \mel{e_i(O)}{\rho}{e_i(O)}
 &=\mel{u_i}{Y(O)\rho Y(O)}{u_i}-2\langle O\rangle_i\operatorname{Re}\mel{u_i}{\rho Y(O)}{u_i}+\langle O\rangle_i^2\mel{u_i}{\rho}{u_i}\\
 &=\mel{u_i}{Y(O)\rho Y(O)}{u_i}-w_i\langle O\rangle_i^2\geq 0.
\end{aligned}
\label{smeq:single-residual-step}
\end{equation}
Summing Eq.~\eqref{smeq:single-residual-step} over $i$ and using $\sum_i\dyad{u_i}=P_{\cS}$ yields
\begin{equation}
 \sum_i\mel{u_i}{Y(O)\rho Y(O)}{u_i}
 =\Tr\qty[\qty(\sum_i\dyad{u_i})Y(O)\rho Y(O)]
 =\Tr\bigl[\rho Y(O)^2\bigr],
 \label{smeq:frame-trace-yu2}
\end{equation}
transforming Eq.~\eqref{smeq:var-frame-form} into
\begin{equation}
 \sum_i w_i\Var_{\psi_i}(O)
 =\Bigl[\Tr(\rho O^2)-\Tr\bigl(\rho Y(O)^2\bigr)\Bigr]+\sum_i\mel{e_i(O)}{\rho}{e_i(O)}.
 \label{smeq:single-residual-id}
\end{equation}

Next, separate Eq.~\eqref{smeq:qfi-single-spectral} into support-to-support ($1\leq j,k\leq r$) and support-to-kernel ($1\leq j\leq r<k\leq d$, where $\mu_k=0$) transitions. Using the elementary identity
\begin{equation}
 \frac{(\mu_j-\mu_k)^2}{\mu_j+\mu_k}=\mu_j+\mu_k-\frac{4\mu_j\mu_k}{\mu_j+\mu_k}
 \label{smeq:spectral-split-alg}
\end{equation}
together with the symmetrization relation (valid since $Y(O)$ is Hermitian)
\begin{equation}
 \sum_{j,k=1}^r\frac{\mu_j+\mu_k}{2}\abs{[Y(O)]_{jk}}^2
 =\sum_{j,k=1}^r\mu_j\abs{[Y(O)]_{jk}}^2
 =\Tr\bigl[\rho Y(O)^2\bigr]
 \label{smeq:yu-sq-trace-sym}
\end{equation}
identifies the bracketed term in Eq.~\eqref{smeq:single-residual-id} with $\FQ[\rho,O]/4$,
\begin{equation}
\begin{aligned}
 \frac{1}{4}\FQ[\rho,O]
 &=\frac{1}{2}\sum_{j,k=1}^r\qty(\mu_j+\mu_k-\frac{4\mu_j\mu_k}{\mu_j+\mu_k})\abs{O_{jk}}^2
  +\sum_{j=1}^r\sum_{k=r+1}^d\mu_j\abs{O_{jk}}^2\\
 &=\sum_{j=1}^r\mu_j\sum_{k=1}^d\abs{O_{jk}}^2
  -\sum_{j,k=1}^r\frac{\mu_j+\mu_k}{2}\abs{[Y(O)]_{jk}}^2
 =\Tr(\rho O^2)-\Tr\bigl(\rho Y(O)^2\bigr).
\end{aligned}
\label{smeq:qfi-yu-general-proof}
\end{equation}
Substituting Eq.~\eqref{smeq:qfi-yu-general-proof} into Eq.~\eqref{smeq:single-residual-id} gives the exact single-generator residual identity
\begin{equation}
 \sum_i w_i\Var_{\psi_i}(O)
 =\frac{1}{4}\FQ[\rho,O]+\sum_i\mel{e_i(O)}{\rho}{e_i(O)}
 \geq\frac{1}{4}\FQ[\rho,O].
 \label{smeq:single-residual-final}
\end{equation}
Because $Y(O)$ is Hermitian on $\cS$, it possesses an orthonormal eigenbasis $\{\ket{u_i^*}\}_{i=1}^r$ on $\cS$ satisfying $Y(O)\ket{u_i^*}=y_i\ket{u_i^*}$ and $\sum_{i=1}^r\dyad{u_i^*}=P_{\cS}$. The induced $r$-member ensemble $\cE_O^*=\{w_i^*,|\psi_i^*\rangle\}$ obeys
\begin{equation}
 w_i^*\langle\psi_i^*|O|\psi_i^*\rangle
 =\frac{1}{2}\mel{u_i^*}{\rho Y(O)+Y(O)\rho}{u_i^*}
 =y_i w_i^*,
 \label{smeq:eigen-saturate-check}
\end{equation}
so $\langle O\rangle_i^*=y_i$ and $\ket{e_i^*(O)}=0$ for every $i$. Thus $\cE_O^*$ saturates Eq.~\eqref{smeq:single-residual-final}, proving
\begin{equation}
 \frac{1}{4}\FQ[\rho,O]=\min_{\cE}\sum_i w_i\Var_{\psi_i}(O).
 \label{smeq:variance-roof-final}
\end{equation}
Physically, each generator $O$ selects a preferred Hermitian operator $Y(O)$ on $\cS$ whose eigenbasis constructs a lossless decomposition. Preparation incompatibility arises when multiple commuting generators induce noncommuting Yu operators that cannot be diagonalized simultaneously.

\subsection{Record-erasure identity, compactness, and block additivity}

We now connect the operational record-erasure loss in Eq.~(1) of the Main Text to the convex-roof difference in Eq.~(2), verify compactness of the attainable recorded QFIM set, and prove additivity across PVM-invariant blocks.

\emph{Step 1. Pure-state total variance and mixed-state QFIM trace.} For any pure state $\ket{\psi}$ with sector populations $q_n(\psi)=\mel{\psi}{P_n}{\psi}$, orthogonality $P_n P_k=\delta_{nk}P_n$ yields the projector covariance
\begin{equation}
 \Cov_\psi(P_n,P_k)
 =\mel{\psi}{P_n P_k}{\psi}-\mel{\psi}{P_n}{\psi}\mel{\psi}{P_k}{\psi}
 =\delta_{nk}q_n(\psi)-q_n(\psi)q_k(\psi),
 \label{smeq:pure-proj-cov}
\end{equation}
whose rows sum to zero because $\sum_{k=1}^N q_k(\psi)=1$. Contracting Eq.~\eqref{smeq:pure-proj-cov} with Eq.~\eqref{smeq:xi-identities} removes the $\bm{1}\bm{1}^{\mathsf T}/N$ term and gives the basis-independent identity
\begin{equation}
\begin{aligned}
 \sum_{\alpha=1}^m\Var_\psi(H_\alpha)
 &=\sum_{n,k=1}^N\qty(\delta_{nk}-\frac{1}{N})\Cov_\psi(P_n,P_k)\\
 &=\sum_{n=1}^N\Var_\psi(P_n)
 =\sum_{n=1}^N\bigl[q_n(\psi)-q_n^2(\psi)\bigr]
 =L\qty(\bm{q}(\psi)),
\end{aligned}
\label{smeq:purity-identity-proof}
\end{equation}
where $L(\bm{q})\equiv 1-\sum_{n=1}^N q_n^2$ is the linear entropy of the sector distribution, equal to one minus its index of coincidence \cite{HarremoesTopsoe2001}. Physically, $L(\bm{q}(\psi))$ vanishes when $\ket{\psi}$ is localized in one sector and reaches its maximum $(N-1)/N$ when $\ket{\psi}$ populates all $N$ sectors equally.

For a mixed probe $\rho$, define the real symmetric $N\times N$ QFIM in unreduced sector coordinates $\Fmat^{\mathrm{raw}}$ by
\begin{equation}
 F^{\mathrm{raw}}_{nk}
 \equiv 2\sum_{j,l:\,\mu_j+\mu_l>0}\frac{(\mu_j-\mu_l)^2}{\mu_j+\mu_l}\operatorname{Re}\bigl(\mel{\phi_j}{P_n}{\phi_l}\mel{\phi_l}{P_k}{\phi_j}\bigr).
 \label{smeq:fraw-def}
\end{equation}
Its diagonal entries are $F^{\mathrm{raw}}_{nn}=\FQ[\rho,P_n]$. Since $\sum_k P_k=\id$ commutes with $\rho$, every row of $\Fmat^{\mathrm{raw}}$ sums to zero, so $\sum_{n,k=1}^N F^{\mathrm{raw}}_{nk}=\FQ[\rho,\id]=0$. By linearity of the SLD equation, $H_\alpha=\sum_{n=1}^N\xi_{\alpha n}P_n$ implies $L_\alpha=\sum_{n=1}^N\xi_{\alpha n}L_{P_n}$, giving
\begin{equation}
 F_{\alpha\beta}
 =\frac{1}{2}\Tr\bigl[\rho(L_\alpha L_\beta+L_\beta L_\alpha)\bigr]
 =\sum_{n,k=1}^N\xi_{\alpha n}\xi_{\beta k}F^{\mathrm{raw}}_{nk}.
 \label{smeq:qfim-from-raw}
\end{equation}
Taking the trace and applying Eq.~\eqref{smeq:xi-identities} yields
\begin{equation}
 \Tr\Fmat(\rho,\bm{H}_{\cP})
 =\sum_{n,k=1}^N\qty(\delta_{nk}-\frac{1}{N})F^{\mathrm{raw}}_{nk}
 =\sum_{n=1}^N F^{\mathrm{raw}}_{nn}-\frac{1}{N}\sum_{n,k=1}^N F^{\mathrm{raw}}_{nk}
 =\sum_{n=1}^N\FQ[\rho,P_n],
 \label{smeq:trace-contraction-proof}
\end{equation}
valid for any orthonormal relative-phase basis and arbitrary sector ranks \cite{LuMaZhang2020,LiEtAl2021,Xu2021Preprint,Xu2022}.

\emph{Step 2. Recorded QFIM, record-erasure identity, and compactness.} Let $S$ denote the probe system. When the source prepares $\rho$ via $\cE=\{w_i,|\psi_i\rangle\}$ with $\bm{\theta}$-independent weights and stores label $i$ in an orthogonal classical register $R$, the encoded classical-quantum state is
\begin{equation}
 \rho_{RS}^{\cE}(\bm{\theta})
 =\sum_i w_i\dyad{i}_R\otimes U_{\bm{\theta}}|\psi_i\rangle\langle\psi_i|U_{\bm{\theta}}^\dagger.
 \label{smeq:cq-recorded-state}
\end{equation}
Tracing out $R$ recovers the unrecorded state $\rho_{\bm{\theta}}=U_{\bm{\theta}}\rho U_{\bm{\theta}}^\dagger$. Let $L_\alpha^{(i)}$ be the pure-state SLD solving $\frac{1}{2}\{|\psi_i\rangle\langle\psi_i|,L_\alpha^{(i)}\}=-i[H_\alpha,|\psi_i\rangle\langle\psi_i|]$, and construct the block-diagonal operator
\begin{equation}
 L_\alpha^{RS}\equiv\sum_i\dyad{i}_R\otimes L_\alpha^{(i)}.
 \label{smeq:joint-sld-def}
\end{equation}
Because $\braket{i}{j}_R=\delta_{ij}$, direct substitution confirms
\begin{equation}
\begin{aligned}
 \frac{1}{2}\bigl\{\rho_{RS}^{\cE}(\bm{0}),\,L_\alpha^{RS}\bigr\}
 &=\sum_i w_i\dyad{i}_R\otimes\frac{1}{2}\bigl\{|\psi_i\rangle\langle\psi_i|,L_\alpha^{(i)}\bigr\}\\
 &=\sum_i w_i\dyad{i}_R\otimes\bigl(-i[H_\alpha,|\psi_i\rangle\langle\psi_i|]\bigr)
 =\partial_{\theta_\alpha}\rho_{RS}^{\cE}\big\vert_{\bm{\theta}=\bm{0}}.
\end{aligned}
\label{smeq:joint-sld-verify}
\end{equation}
Thus $L_\alpha^{RS}$ is an exact SLD of $\rho_{RS}^{\cE}$, and the recorded QFIM equals the ensemble average of the pure-branch QFIMs \cite{AlipourRezakhani2015,YadinFadelGessner2021},
\begin{equation}
 \Fmat_{\cE}\equiv\Fmat\bigl(\rho_{RS}^{\cE}(\bm{0}),\,\id_R\otimes\bm{H}_{\cP}\bigr)
 =\sum_i w_i\Fmat\bigl(|\psi_i\rangle\langle\psi_i|,\bm{H}_{\cP}\bigr)
 =4\sum_i w_i\Cov_{\psi_i}(\bm{H}_{\cP}).
 \label{smeq:recorded-qfim}
\end{equation}
By contrast, a coarse label identifying only a mixed sub-ensemble replaces pure branches by mixed conditional states and need not yield the same gain. Taking one-quarter of the trace in Eq.~\eqref{smeq:recorded-qfim} and applying Eq.~\eqref{smeq:purity-identity-proof} gives
\begin{equation}
 \frac{1}{4}\Tr\Fmat_{\cE}=\sum_i w_i L\qty(\bm{q}(\psi_i)).
 \label{smeq:recorded-trace}
\end{equation}
Because tracing out $R$ is a $\bm{\theta}$-independent completely positive trace-preserving (CPTP) map, monotonicity of the QFIM implies $\bm{D}_{\cE}\equiv\Fmat_{\cE}-\Fmat\succeq 0$ (equivalently, apply Eq.~\eqref{smeq:single-residual-final} in every real direction). Minimizing $\Tr\bm{D}_{\cE}/4$ over all pure decompositions $\cE$ of $\rho$ establishes the equivalence between Eqs.~(1) and (2) of the Main Text,
\begin{equation}
 \Delta_{\cP}(\rho)
 \equiv\frac{1}{4}\min_{\cE}\Tr(\Fmat_{\cE}-\Fmat)
 =\min_{\cE}\sum_i w_i L\qty(\bm{q}(\psi_i))-\frac{1}{4}\Tr\Fmat
 =C_{\cP}(\rho)-T_{\cP}(\rho)\geq 0.
 \label{smeq:erasure-convex-roof}
\end{equation}
The underlying inequality compares a shared variance convex roof with the sum of direction-wise variance roofs \cite{Xu2021Preprint,Xu2022,TothFroewis2022,ZhaoZhangFei2022,KudoTajima2023,TothSpin2026}, while the classical register endows their difference with an operational meaning as an unavoidable record-erasure loss.

To verify that all ensemble extrema are attained by finite ensembles, let $\bm{h}(\psi)\equiv(\mel{\psi}{H_1}{\psi},\ldots,\mel{\psi}{H_m}{\psi})^{\mathsf T}\in\mathbb{R}^m$ for any unit vector $\ket{\psi}\in\cS$, and write $\overline{\bm{h}}\equiv\Tr(\rho\bm{H}_{\cP})$. Averaging $\Cov_{\psi_i}(H_\alpha,H_\beta)=\frac{1}{2}\langle\psi_i|\{H_\alpha,H_\beta\}|\psi_i\rangle-h_\alpha(\psi_i)h_\beta(\psi_i)$ over $w_i$ and adding and subtracting $\overline{\bm{h}}\overline{\bm{h}}^{\mathsf T}$ expresses $\Fmat_{\cE}$ via the law of total covariance,
\begin{equation}
\begin{aligned}
 \Fmat_{\cE}
 &=4\qty[\frac{1}{2}\Tr\bigl(\rho\{\bm{H}_{\cP},\bm{H}_{\cP}^{\mathsf T}\}\bigr)-\overline{\bm{h}}\overline{\bm{h}}^{\mathsf T}]
  -4\qty[\sum_i w_i\bm{h}(\psi_i)\bm{h}(\psi_i)^{\mathsf T}-\overline{\bm{h}}\overline{\bm{h}}^{\mathsf T}]\\
 &=4\Bigl[\bm{V}-\Cov_{i\sim w}\bigl(\bm{h}(\psi_i)\bigr)\Bigr].
\end{aligned}
\label{smeq:recorded-second-moment}
\end{equation}
As $\ket{\psi}$ ranges over the compact unit sphere of $\cS$, the set $\mathcal{K}_{\cS}\equiv\bigl\{\bigl(\dyad{\psi},\,\bm{h}(\psi)\bm{h}(\psi)^{\mathsf T}\bigr)\bigr\}$ is compact in the finite-dimensional real space $\mathrm{Herm}(\cS)\times\mathrm{Sym}(\mathbb{R}^m)$. The trace-one constraint leaves $r^2-1$ real parameters for $\dyad{\psi}$, while a real symmetric $m\times m$ matrix has $m(m+1)/2$ independent entries, so the affine dimension of $\mathcal{K}_{\cS}$ is at most $r^2-1+m(m+1)/2$. By Carath\'eodory's theorem, $\operatorname{conv}(\mathcal{K}_{\cS})$ is compact and every point is realized by a finite ensemble of at most $r^2+m(m+1)/2$ pure states (covering barycenters of arbitrary probability measures on pure states as well). Taking the slice where the first component equals $\rho$ yields a compact convex set
\begin{equation}
 \fF_{\mathrm{record}}(\rho,\cP)\equiv\bigl\{\Fmat_{\cE}:\ \cE\text{ is a pure decomposition of }\rho\bigr\}
 \label{smeq:frecord-def}
\end{equation}
of attainable recorded QFIMs. For the graph $\{(\dyad{\psi},f(\psi))\}$ of any continuous scalar pure-state functional $f$, the affine dimension is at most $(r^2-1)+1=r^2$, bounding the optimal ensemble size by $r^2+1$ \cite{Uhlmann2010}. Whenever $\Fmat\succ 0$ and $\bm{W}\succeq 0$, every $\Fmat_{\cE}\in\fF_{\mathrm{record}}(\rho,\cP)$ satisfies $\Fmat_{\cE}\succeq\Fmat\succ 0$. Hence $\Fmat_{\cE}\mapsto\Tr(\bm{W}\Fmat_{\cE}^{-1})$ is continuous on the compact set $\fF_{\mathrm{record}}(\rho,\cP)$ and attains both its minimum $c_{\mathrm{best}}(\rho,\bm{W})$ and its maximum $c_{\mathrm{worst}}(\rho,\bm{W})$.

Three trivial regimes always give $\Delta_{\cP}(\rho)=0$. Pure states admit only a single pure projector, and states block-diagonal across $\cP$ ($[P_n,\rho]=0$) have $\Fmat=\bm{0}$ while decomposing within each sector gives $L(\bm{q}(\psi_i))=0$. Finally, any two-sector model ($N=2$) has $m=1$, where Eq.~\eqref{smeq:variance-roof-final} applies directly.

\emph{Step 3. Direct-sum additivity across PVM-invariant blocks.} When $\cH$ splits into orthogonal blocks invariant under $\cP$, the gap decomposes additively. For each block $\cH_b$ below, we use the restricted projectors $P_n^{(b)}\equiv\Pi_b P_n\Pi_b$ (allowing zero restrictions on blocks that occupy fewer than $N$ sectors), with the phase coordinates and generators inherited from the full model.

\begin{lemma}[Direct-sum additivity]
\label{smlem:direct-sum}
Suppose the Hilbert space decomposes into mutually orthogonal subspaces $\cH=\bigoplus_b\cH_b$ that are each invariant under every projector $P_n\in\cP$ ($P_n\Pi_b=\Pi_b P_n$ for all $n,b$, where $\Pi_b$ projects onto $\cH_b$). For any block-diagonal state $\rho=\bigoplus_b\lambda_b\rho_b$ with $\lambda_b>0$, $\sum_b\lambda_b=1$, and $\operatorname{supp}\rho_b\subset\cH_b$, the preparation incompatibility gap is additive,
\begin{equation}
 T_{\cP}(\rho)=\sum_b\lambda_b T_{\cP}(\rho_b),\qquad
 C_{\cP}(\rho)=\sum_b\lambda_b C_{\cP}(\rho_b),\qquad
 \Delta_{\cP}(\rho)=\sum_b\lambda_b\Delta_{\cP}(\rho_b).
 \label{smeq:direct-sum-add}
\end{equation}
\end{lemma}

\begin{proof}
Because each $\cH_b$ is invariant under every $P_n$ (hence under $U_{\bm{\theta}}$) and the block weights $\lambda_b$ are $\bm{\theta}$-independent, the SLD decomposes blockwise as $L_\alpha=\bigoplus_b L_\alpha^{(b)}$. This yields $\Fmat(\rho,\bm{H}_{\cP})=\sum_b\lambda_b\Fmat(\rho_b,\bm{H}_{\cP})$ and therefore $T_{\cP}(\rho)=\sum_b\lambda_b T_{\cP}(\rho_b)$.

For $C_{\cP}(\rho)$, let $\cE=\{w_i,|\psi_i\rangle\}$ be any pure decomposition of $\rho$. Projecting each branch onto the orthogonal blocks writes $|\psi_i\rangle=\sum_b\sqrt{t_{ib}}|\psi_{ib}\rangle$, where $t_{ib}\equiv\langle\psi_i|\Pi_b|\psi_i\rangle\geq 0$, $\sum_b t_{ib}=1$, and $|\psi_{ib}\rangle\in\cH_b$ is normalized whenever $t_{ib}>0$. Since $P_n$ commutes with $\Pi_b$, cross-terms between distinct blocks vanish,
\begin{equation}
 q_n(\psi_i)=\langle\psi_i|P_n|\psi_i\rangle
 =\sum_b t_{ib}\langle\psi_{ib}|P_n|\psi_{ib}\rangle
 =\sum_b t_{ib}\,q_n(\psi_{ib}),
 \qquad\text{so}\quad \bm{q}(\psi_i)=\sum_b t_{ib}\,\bm{q}(\psi_{ib}).
 \label{smeq:block-prob-convex}
\end{equation}
Applying $\Pi_b(\cdot)\Pi_b$ to $\rho=\sum_i w_i|\psi_i\rangle\langle\psi_i|$ gives $\lambda_b\rho_b=\sum_i w_i t_{ib}|\psi_{ib}\rangle\langle\psi_{ib}|$ with $\sum_i w_i t_{ib}=\Tr(\Pi_b\rho)=\lambda_b$. Hence $\cE_b\equiv\{w_i t_{ib}/\lambda_b,\,|\psi_{ib}\rangle\}$ (over $t_{ib}>0$) is a valid pure decomposition of $\rho_b$. Concavity of the linear entropy $L(\bm{q})=1-\norm{\bm{q}}^2$ yields
\begin{equation}
 \sum_i w_i L\qty(\bm{q}(\psi_i))
 \geq\sum_i w_i\sum_b t_{ib}L\qty(\bm{q}(\psi_{ib}))
 =\sum_b\lambda_b\sum_{i:\,t_{ib}>0}\frac{w_i t_{ib}}{\lambda_b}L\qty(\bm{q}(\psi_{ib}))
 \geq\sum_b\lambda_b C_{\cP}(\rho_b).
 \label{smeq:block-c-lower}
\end{equation}
Minimizing over $\cE$ gives $C_{\cP}(\rho)\geq\sum_b\lambda_b C_{\cP}(\rho_b)$. Conversely, taking the weighted union of optimal pure decompositions $\cE_b^*$ of each $\rho_b$ constructs a valid decomposition of $\rho$ attaining $\sum_b\lambda_b C_{\cP}(\rho_b)$. Thus $C_{\cP}(\rho)=\sum_b\lambda_b C_{\cP}(\rho_b)$, and subtracting $T_{\cP}(\rho)$ proves $\Delta_{\cP}(\rho)=\sum_b\lambda_b\Delta_{\cP}(\rho_b)$.
\end{proof}

\subsection{Direction-late sensing game}

We next derive the scalar operational interpretation in Eq.~(3) of the Main Text. Consider an interferometer that imprints a normalized relative-phase pattern
\begin{equation}
 \bm{\xi}=\Xi^{\mathsf T}\bm{c}=\sum_{\alpha=1}^m c_\alpha\bm{\xi}_\alpha\in\bm{1}^\perp,
 \qquad \bm{c}\in\mathbb{R}^m,\ \norm{\bm{c}}=1,
 \label{smeq:dir-pattern-def}
\end{equation}
with an unknown scalar amplitude $\theta$ ($\varphi_n=\theta\xi_n$), generated by $H(\bm{\xi})=\sum_{n=1}^N\xi_n P_n=\sum_{\alpha=1}^m c_\alpha H_\alpha$. On any pure state $\ket{\psi}$, using $H(\bm{\xi})^2=\sum_{n=1}^N\xi_n^2 P_n$ and $\sum_{n=1}^N q_n(\psi)=1$, the directional QFI takes the pairwise interferometric form
\begin{equation}
 \FQ\bigl[\dyad{\psi},H(\bm{\xi})\bigr]
 =4\qty[\sum_{n=1}^N q_n(\psi)\xi_n^2-\qty(\sum_{n=1}^N q_n(\psi)\xi_n)^2]
 =4\sum_{1\leq n<k\leq N}q_n(\psi)q_k(\psi)(\xi_n-\xi_k)^2.
 \label{smeq:pairwise-pure-qfi}
\end{equation}
A sector pair $(n,k)$ thus contributes sensitivity only when both sectors are populated and receive distinct phase shifts ($\xi_n\neq\xi_k$).

For any fixed direction $\bm{c}$ and decomposition $\cE$, linearity of the SLD ($L_{\bm{\xi}}=\sum_{\alpha=1}^m c_\alpha L_\alpha$) gives the recorded QFI, erased QFI, and directional gain,
\begin{equation}
\begin{aligned}
 \FQ^{\mathrm{record}}(\cE,\bm{c})&=4\sum_i w_i\Var_{\psi_i}\bigl(H(\bm{\xi})\bigr)=\bm{c}^{\mathsf T}\Fmat_{\cE}\bm{c},\\
 \FQ^{\mathrm{erased}}(\bm{c})&=\FQ\bigl[\rho,H(\bm{\xi})\bigr]=\bm{c}^{\mathsf T}\Fmat\bm{c},\\
 \delta\FQ(\cE,\bm{c})&\equiv\FQ^{\mathrm{record}}(\cE,\bm{c})-\FQ^{\mathrm{erased}}(\bm{c})=\bm{c}^{\mathsf T}\bm{D}_{\cE}\bm{c}\geq 0.
\end{aligned}
\label{smeq:dir-qfi-quad}
\end{equation}
Comparing the two preparation orderings yields Eq.~(3) of the Main Text.
\begin{itemize}
 \item \emph{Direction-early ordering.} When $\bm{c}$ is announced before probe preparation, the source selects a direction-dependent ensemble $\cE_{\bm{c}}^*$ whose branch-label distribution may depend on $\bm{c}$. Equation~\eqref{smeq:variance-roof-final} guarantees $\delta\FQ(\cE_{\bm{c}}^*,\bm{c})=0$, so $\mathbb{E}_{\bm{c}}[\min_{\cE}\delta\FQ(\cE,\bm{c})]=0$.
 \item \emph{Direction-late ordering.} Suppose the source commits to a single $\cE$ before $\bm{c}$ is drawn independently of $i$ from any isotropic distribution on $\mathbb{R}^m$ obeying $\mathbb{E}_{\bm{c}}[\bm{c}\bm{c}^{\mathsf T}]=\id_m/m$. Examples include uniform switching among the $m$ standard basis vectors $\{\bm{e}_\alpha\}_{\alpha=1}^m\subset\mathbb{R}^m$ (physical patterns $\{\bm{\xi}_\alpha\}_{\alpha=1}^m\subset\bm{1}^\perp$) and Haar-uniform sampling on $\mathbb{S}^{m-1}$. Linearity of expectation yields
 \begin{equation}
  \mathbb{E}_{\bm{c}}\bigl[\delta\FQ(\cE,\bm{c})\bigr]
  =\Tr\bigl(\mathbb{E}_{\bm{c}}[\bm{c}\bm{c}^{\mathsf T}]\bm{D}_{\cE}\bigr)
  =\frac{\Tr\bm{D}_{\cE}}{m}
  =\frac{\delta F_{\cE}}{N-1}.
  \label{smeq:isotropic-avg}
 \end{equation}
 Minimizing over $\cE$ gives $\min_{\cE}\mathbb{E}_{\bm{c}}[\delta\FQ(\cE,\bm{c})]=4\Delta_{\cP}(\rho)/(N-1)$, proving Eq.~(3) of the Main Text.
\end{itemize}
More generally, for any direction distribution with positive-definite second-moment matrix $\bm{K}_{\bm{c}}\equiv\mathbb{E}_{\bm{c}}[\bm{c}\bm{c}^{\mathsf T}]\succ 0$, we obtain
\begin{equation}
 \mathbb{E}_{\bm{c}}\bigl[\delta\FQ(\cE,\bm{c})\bigr]
 =\Tr(\bm{K}_{\bm{c}}\bm{D}_{\cE})
 \geq\lambda_{\min}(\bm{K}_{\bm{c}})\Tr\bm{D}_{\cE}
 \geq 4\lambda_{\min}(\bm{K}_{\bm{c}})\Delta_{\cP}(\rho),
 \label{smeq:kc-bound}
\end{equation}
which stays strictly positive whenever $\Delta_{\cP}(\rho)>0$, distinguishing this fixed-state obstruction from probe incompatibility across distinct pure inputs \cite{RandomSensing2022}. If a common scalar amplitude $\theta$ is estimated across $\nu$ independent runs that each sample and announce an independent direction $\bm{c}$, measuring the scalar SLD for $\bm{c}$ at the working point gives per-run Fisher informations $J_{\mathrm{record}}=\mathbb{E}_{\bm{c}}[\bm{c}^{\mathsf T}\Fmat_{\cE}\bm{c}]$ and $J_0=\mathbb{E}_{\bm{c}}[\bm{c}^{\mathsf T}\Fmat\bm{c}]$. Whenever $J_0>0$, retaining the label reduces the optimal locally unbiased variance coefficient by
\begin{equation}
 \frac{1}{J_0}-\frac{1}{J_{\mathrm{record}}}
 =\frac{J_{\mathrm{record}}-J_0}{J_0 J_{\mathrm{record}}}.
 \label{smeq:scalar-var-red}
\end{equation}

\section{Universal Record-Assisted Precision}
\label{sec:s2}

Having established $\Delta_{\cP}(\rho)$ as an unavoidable information loss upon record erasure, we now move from scalar sensing to simultaneous estimation of all $m=N-1$ relative phases and prove Theorem~1 of the Main Text. We first characterize local identifiability (local estimability) via the coherence graph, next construct the record-conditioned single-copy readout and finite-sample score estimator, then prove the finite-sample risk guarantee in Theorem~1(i), establish arbitrary-rank collective attainability with $O(\nu^{-1/3})$ scaled covariance convergence to prove Theorem~1(ii), and finally extend the asymptotic equivalence to general singular cost matrices.

\subsection{Local identifiability and the coherence graph}

Simultaneous estimation of all $m=N-1$ relative phases with finite risk and local unbiasedness in the unrecorded model requires $\Fmat(\rho,\bm{H}_{\cP})\succ 0$. Without local unbiasedness, a constant estimator achieves finite risk at a single point even when phases are unidentifiable. Under local unbiasedness, however, any null direction $\bm{c}\neq\bm{0}$ of $\Fmat$ satisfies $[H(\Xi^{\mathsf T}\bm{c}),\rho]=0$, making $\rho_{\bm{\theta}}$ locally constant along $\bm{c}$ and contradicting unit response along $\bm{c}$. The following criterion translates $\Fmat\succ 0$ directly into connectivity of an undirected graph associated with $\rho$.

\begin{proposition}[Coherence-graph criterion]
\label{smprop:identifiability}
Let $\cG(\rho,\cP)$ be the undirected graph on vertices $\{1,\ldots,N\}$ with an edge between distinct vertices $n$ and $k$ if and only if $P_n\rho P_k\neq 0$. If $\cG(\rho,\cP)$ has $g$ connected components (counting isolated vertices), then $\operatorname{rank}\Fmat(\rho,\bm{H}_{\cP})=N-g$. Consequently, $\Fmat(\rho,\bm{H}_{\cP})\succ 0$ if and only if $\cG(\rho,\cP)$ is connected ($g=1$).
\end{proposition}

\begin{proof}
A vector $\bm{c}\in\mathbb{R}^m$ lies in $\ker\Fmat$ if and only if $\bm{c}^{\mathsf T}\Fmat\bm{c}=\FQ[\rho,H(\bm{h})]=0$, where $\bm{h}=\Xi^{\mathsf T}\bm{c}\in\bm{1}^\perp$ and $H(\bm{h})=\sum_{n=1}^N h_n P_n$. By Eq.~\eqref{smeq:qfi-single-spectral}, $\FQ[\rho,H(\bm{h})]=0$ holds if and only if $(\mu_j-\mu_k)\mel{\phi_j}{H(\bm{h})}{\phi_k}=0$ for all $j,k$, which is equivalent to $[H(\bm{h}),\rho]=0$. Projecting onto sector pair $(n,k)$ gives
\begin{equation}
 P_n\bigl[H(\bm{h}),\rho\bigr]P_k=(h_n-h_k)P_n\rho P_k.
 \label{smeq:graph-comm}
\end{equation}
Thus $[H(\bm{h}),\rho]=0$ holds if and only if $h_n=h_k$ across every edge of $\cG(\rho,\cP)$, meaning $\bm{h}$ is constant on each of the $g$ connected components. Intersecting this $g$-dimensional subspace of $\mathbb{R}^N$ with $\bm{1}^\perp$ removes the constant vector $\bm{1}$, leaving $\dim\ker\Fmat=g-1$ and $\operatorname{rank}\Fmat=(N-1)-(g-1)=N-g$.
\end{proof}

\subsection{Record-conditioned readout and finite-sample score estimator}

Throughout the remainder of Sec.~\ref{sec:s2}, we assume $\Fmat\succ 0$. Except when explicitly treating a scalar target, we restrict all protocols to estimators $\hat{\bm{\theta}}$ with finite second moments (permitting differentiation under the expectation) that are locally unbiased at the calibrated operating point $\bm{\theta}_0$,
\begin{equation}
 \mathbb{E}_{\bm{\theta}_0}[\hat{\bm{\theta}}]=\bm{\theta}_0,
 \qquad
 \partial_{\theta_\beta}\mathbb{E}_{\bm{\theta}}[\hat{\theta}_\alpha]\big\vert_{\bm{\theta}_0}=\delta_{\alpha\beta}
 \quad(\alpha,\beta=1,\ldots,m),
 \label{smeq:lu-def}
\end{equation}
with $\MSE_\nu(\hat{\bm{\theta}})=\mathbb{E}_{\bm{\theta}_0}[(\hat{\bm{\theta}}-\bm{\theta}_0)(\hat{\bm{\theta}}-\bm{\theta}_0)^{\mathsf T}]$. For $\nu$ independently prepared copies, we denote by $c_0^{(\nu)}(\bm{W})\equiv\nu\Tr[\bm{W}\,\MSE_\nu(\hat{\bm{\theta}})]$ the scaled weighted risk of any eligible unrecorded strategy. Optimizing over all collective measurements on $\rho_{\bm{\theta}}^{\otimes\nu}$ and locally unbiased estimators defines
\begin{equation}
 c_{\mathrm{coll}}^{(\nu)}(\rho,\bm{W})\equiv\inf_{\cM_\nu,\hat{\bm{\theta}}}\nu\Tr\bigl[\bm{W}\,\MSE_\nu(\hat{\bm{\theta}})\bigr],
 \label{smeq:ccoll-nu-def}
\end{equation}
while restricting to single-copy (possibly classically adaptive) measurements defines $c_{\mathrm{sep}}^{(\nu)}(\rho,\bm{W})$. The corresponding asymptotic risk coefficients are
\begin{equation}
 c_{\mathrm{coll}}(\rho,\bm{W})\equiv\liminf_{\nu\to\infty}c_{\mathrm{coll}}^{(\nu)}(\rho,\bm{W}),
 \qquad
 c_{\mathrm{sep}}(\rho,\bm{W})\equiv\liminf_{\nu\to\infty}c_{\mathrm{sep}}^{(\nu)}(\rho,\bm{W}),
 \label{smeq:asymp-risk-defs}
\end{equation}
with analogous notation $c_{\mathrm{record}}^{(\nu)}(\cE,\bm{W})$ and $c_{\mathrm{record}}(\cE,\bm{W})$ for the recorded model. Here a single-copy measurement acts on one probe at a time and may mix all modes of that probe coherently. The decomposition $\cE$ is known, each trial carries an independent label, and local unbiasedness averages over the joint distribution of labels and outcomes. Unless stated otherwise, suppressing $\bm{W}$ specifies $\bm{W}=\id_m$.

When preparation record $i$ of any pure decomposition $\cE=\{w_i,|\psi_i\rangle\}$ is retained, single-copy projective measurements saturate $\Fmat_{\cE}$ even when individual branches $|\psi_i\rangle$ occupy fewer than $N$ sectors and have singular branch QFIMs. Commutativity $[H_\alpha,H_\beta]=0$ yields a branch-conditioned projective readout whose classical Fisher information matrix (CFIM) matches $\Fmat(|\psi_i\rangle\langle\psi_i|,\bm{H}_{\cP})$ \cite{Matsumoto2002,Pezze2017}, and averaging across branches gives $\Fmat_{\mathrm{cl}}^{\mathrm{record}}(\cE)=\Fmat_{\cE}\succeq\Fmat\succ 0$.

\emph{Step 1. Active subspace and projective readout on branch $i$.} Set $\bm{\theta}_0=\bm{0}$ without loss of generality (for general $\bm{\theta}_0$, applying the same construction to $U_{\bm{\theta}_0}|\psi_i\rangle$ leaves $\Fmat_{\cE}$ invariant). Let $s_i\equiv\#\{n:q_n(\psi_i)>0\}$ count the populated sectors on branch $|\psi_i\rangle$. Because $\{\id,H_1,\ldots,H_m\}$ spans the commutative algebra of $\{P_n\}_{n=1}^N$, the encoded orbit $U_{\bm{\theta}}|\psi_i\rangle$ stays inside the $s_i$-dimensional active subspace
\begin{equation}
 \cH_i\equiv\operatorname{span}_{\mathbb{C}}\bigl\{P_n|\psi_i\rangle:\ q_n(\psi_i)>0\bigr\},
 \qquad \dim\cH_i=s_i.
 \label{smeq:active-subspace}
\end{equation}
Expanding $U_{\bm{\theta}}|\psi_i\rangle$ to first order gives
\begin{equation}
 U_{\bm{\theta}}|\psi_i\rangle
 =|\psi_i\rangle+\sum_{\alpha=1}^m\theta_\alpha\Bigl(|t_{i\alpha}\rangle-i\langle H_\alpha\rangle_i|\psi_i\rangle\Bigr)+O(\norm{\bm{\theta}}^2),
 \label{smeq:branch-taylor}
\end{equation}
where the horizontal tangent vectors $|t_{i\alpha}\rangle\equiv -i\bigl(H_\alpha-\langle H_\alpha\rangle_i\id\bigr)|\psi_i\rangle\in\cH_i$ are each orthogonal to $|\psi_i\rangle$. Because $[H_\alpha,H_\beta]=0$, their Gram matrix is purely real,
\begin{equation}
 \langle t_{i\alpha}|t_{i\beta}\rangle=\Cov_{\psi_i}(H_\alpha,H_\beta)\in\mathbb{R}.
 \label{smeq:real-gram}
\end{equation}
On the $s_i$ active sectors, the phase algebra generates arbitrary real phase shifts. Removing the global phase leaves $k_i=s_i-1\in\{0,1,\ldots,\min\{m,d-1\}\}$ linearly independent horizontal tangent directions, so $\operatorname{span}_{\mathbb{C}}\{|\psi_i\rangle,|t_{i1}\rangle,\ldots,|t_{im}\rangle\}=\cH_i$. Applying real-coefficient Gram-Schmidt orthonormalization yields an orthonormal basis $\{|e_a^{(i)}\rangle\}_{a=1}^{k_i}$ of $\cH_i\cap|\psi_i\rangle^\perp$ (together with $|e_0^{(i)}\rangle\equiv|\psi_i\rangle$) such that
\begin{equation}
 |t_{i\alpha}\rangle=\sum_{a=1}^{k_i}T_{a\alpha}^{(i)}|e_a^{(i)}\rangle,
 \qquad
 \sum_{a=1}^{k_i}T_{a\alpha}^{(i)}T_{a\beta}^{(i)}=\Cov_{\psi_i}(H_\alpha,H_\beta),
 \label{smeq:real-gs-expand}
\end{equation}
with real coefficients $T_{a\alpha}^{(i)}$ (when $k_i=0$, i.e., $s_i=1$, the empty sum vanishes and $\Cov_{\psi_i}(\bm{H}_{\cP})=\bm{0}$).

Choose any $(k_i+1)\times(k_i+1)$ real orthogonal matrix $O^{(i)}$ whose first-column entries are all nonzero, $O_{x0}^{(i)}\neq 0$ for all $x=0,\ldots,k_i$ (taking $O^{(i)}=(1)$ if $k_i=0$), and define the orthonormal basis of $\cH_i$,
\begin{equation}
 |m_x^{(i)}\rangle\equiv\sum_{a=0}^{k_i}O_{xa}^{(i)}|e_a^{(i)}\rangle
 \qquad(x=0,\ldots,k_i).
 \label{smeq:branch-proj}
\end{equation}
Complete $\{|m_x^{(i)}\rangle\}_{x=0}^{k_i}$ to an orthonormal basis of $\cH$ using any orthonormal basis of $\cH_i^\perp$. Because $U_{\bm{\theta}}|\psi_i\rangle\in\cH_i$ for all $\bm{\theta}$, every outcome in $\cH_i^\perp$ has identically zero probability $p_x(\bm{\theta}|i)\equiv 0$ for all $\bm{\theta}$ and drops out of the sample space without $0/0$ ambiguity. On the active outcomes $x=0,\ldots,k_i$, contracting Eq.~\eqref{smeq:branch-taylor} with $\langle m_x^{(i)}|$ gives
\begin{equation}
 \langle m_x^{(i)}|U_{\bm{\theta}}|\psi_i\rangle
 =O_{x0}^{(i)}+\sum_{\alpha=1}^m\theta_\alpha\qty(\sum_{a=1}^{k_i}O_{xa}^{(i)}T_{a\alpha}^{(i)}-i\langle H_\alpha\rangle_i O_{x0}^{(i)})+O(\norm{\bm{\theta}}^2).
 \label{smeq:branch-amp}
\end{equation}
Since $O_{x0}^{(i)}$ and $\sum_{a=1}^{k_i}O_{xa}^{(i)}T_{a\alpha}^{(i)}$ are real, taking the squared modulus eliminates the imaginary linear term and yields
\begin{equation}
 p_x(\bm{0}|i)=\bigl(O_{x0}^{(i)}\bigr)^2>0,
 \qquad
 \partial_{\theta_\alpha}p_x(\bm{0}|i)=2O_{x0}^{(i)}\sum_{a=1}^{k_i}O_{xa}^{(i)}T_{a\alpha}^{(i)}.
 \label{smeq:active-probs}
\end{equation}
By orthogonality $\sum_{x=0}^{k_i}O_{xa}^{(i)}O_{xb}^{(i)}=\delta_{ab}$, the conditional branch CFIM equals the branch QFIM,
\begin{equation}
 \bigl[\Fmat_{\mathrm{cl}}^{(i)}\bigr]_{\alpha\beta}
 =\sum_{x=0}^{k_i}\frac{\partial_{\theta_\alpha}p_x(\bm{0}|i)\,\partial_{\theta_\beta}p_x(\bm{0}|i)}{p_x(\bm{0}|i)}
 =4\sum_{a=1}^{k_i}T_{a\alpha}^{(i)}T_{a\beta}^{(i)}
 =4\Cov_{\psi_i}(H_\alpha,H_\beta)
 =\bigl[\Fmat(|\psi_i\rangle\langle\psi_i|,\bm{H}_{\cP})\bigr]_{\alpha\beta}.
 \label{smeq:pure-cfim-saturation}
\end{equation}
Averaging over $i$ produces $\Fmat_{\mathrm{cl}}^{\mathrm{record}}(\cE)=\sum_i w_i\Fmat_{\mathrm{cl}}^{(i)}=\Fmat_{\cE}\succeq\Fmat\succ 0$.

\emph{Step 2. Exact finite-sample locally unbiased score estimator.} Across $\nu\geq 1$ independent probe uses, let $(i_j,x_j)$ ($j=1,\ldots,\nu$) denote the joint outcomes drawn from $p(i,x|\bm{\theta})=w_i p_x(\bm{\theta}|i)$, and define the classical score vector $\bm{s}(i,x)\equiv\nabla_{\bm{\theta}}\ln p(i,x|\bm{\theta})\vert_{\bm{\theta}=\bm{\theta}_0}$ on the active support. Because $\bm{s}(i,x)$ is held fixed at $\bm{\theta}_0$, its expectation obeys $\mathbb{E}_{\bm{\theta}_0}[\bm{s}]=\bm{0}$ and its local response Jacobian equals its covariance,
\begin{equation}
 \partial_{\theta_\beta}\mathbb{E}_{\bm{\theta}}[s_\alpha]\big\vert_{\bm{\theta}_0}
 =\sum_{i,x}\frac{\partial_{\theta_\alpha}p(i,x|\bm{\theta}_0)\,\partial_{\theta_\beta}p(i,x|\bm{\theta}_0)}{p(i,x|\bm{\theta}_0)}
 =\mathbb{E}_{\bm{\theta}_0}[s_\alpha s_\beta]
 =(\Fmat_{\cE})_{\alpha\beta}.
 \label{smeq:score-jacobian}
\end{equation}
Since $\Fmat_{\cE}\succ 0$, the linear local score estimator
\begin{equation}
 \hat{\bm{\theta}}=\bm{\theta}_0+\frac{1}{\nu}\Fmat_{\cE}^{-1}\sum_{j=1}^\nu \bm{s}(i_j,x_j)
 \label{smeq:local-score-estimator}
\end{equation}
satisfies Eq.~\eqref{smeq:lu-def} identically. By independence across the $\nu$ trials and Eq.~\eqref{smeq:score-jacobian}, its exact finite-sample MSE matrix evaluates to
\begin{equation}
 \MSE_\nu(\hat{\bm{\theta}})
 =\Cov_{\bm{\theta}_0}(\hat{\bm{\theta}})
 =\frac{1}{\nu^2}\Fmat_{\cE}^{-1}\bigl(\nu\Fmat_{\cE}\bigr)\Fmat_{\cE}^{-1}
 =\frac{1}{\nu}\Fmat_{\cE}^{-1}
 \qquad\forall\,\nu\geq 1.
 \label{smeq:score-exact-cov}
\end{equation}
This saturates the SLD bound of the recorded model even against collective readout, proving
\begin{equation}
 c_{\mathrm{record}}^{(\nu)}(\cE,\bm{W})
 =c_{\mathrm{record}}(\cE,\bm{W})
 =\Tr(\bm{W}\Fmat_{\cE}^{-1})
 \qquad\forall\,\nu\geq 1.
 \label{smeq:record-finite-attain}
\end{equation}
This construction assumes a calibrated operating point $\bm{\theta}_0$; an unknown working point requires an additional localization step.

\subsection{Proof of Theorem~1(i)}

We now prove the finite-sample and asymptotic risk guarantee in Eq.~(4) of the Main Text by linear interpolation between $\Fmat$ and $\Fmat_{\cE}$ together with Weyl's inequality.

\begin{proof}[Proof of Theorem~1(i) of the Main Text]
Let $\bm{D}_{\cE}=\Fmat_{\cE}-\Fmat\succeq 0$ and $\delta\equiv\Tr\bm{D}_{\cE}\geq 4\Delta_{\cP}(\rho)$. When $\delta=0$, we have $\bm{D}_{\cE}=\bm{0}$ and $\Delta_{\cP}(\rho)=0$, so Eq.~(4) of the Main Text holds trivially. Suppose $\delta>0$, and define the positive-definite linear path $\Fmat_t\equiv\Fmat+t\bm{D}_{\cE}\succ 0$ for $t\in[0,1]$. Differentiating the identity $\Fmat_t\Fmat_t^{-1}=\id_m$ gives
\begin{equation}
 \frac{\dd}{\dd t}\Fmat_t^{-1}=-\Fmat_t^{-1}\bm{D}_{\cE}\Fmat_t^{-1},
 \qquad
 \Fmat^{-1}-\Fmat_{\cE}^{-1}=\int_0^1 \Fmat_t^{-1}\bm{D}_{\cE}\Fmat_t^{-1}\,\dd t.
 \label{smeq:inv-path-integral}
\end{equation}
Because $\bm{D}_{\cE}\succeq 0$, its largest eigenvalue obeys $\lambda_{\max}(\bm{D}_{\cE})\leq\Tr\bm{D}_{\cE}=\delta$. By Weyl's inequality, $\lambda_{\max}(\Fmat_t)\leq\alpha_{\max}+t\delta$, where $\alpha_{\max}\equiv\lambda_{\max}(\Fmat)>0$. Since $x\mapsto x^{-2}$ is strictly decreasing on $(0,\infty)$ and $\Fmat_t$ commutes with $\Fmat_t^{-2}$, we have $\Fmat_t^{-2}\succeq(\alpha_{\max}+t\delta)^{-2}\id_m$, and hence
\begin{equation}
 \Fmat_t^{-1}\bm{W}\Fmat_t^{-1}
 \succeq\lambda_{\min}(\bm{W})\Fmat_t^{-2}
 \succeq\frac{\lambda_{\min}(\bm{W})}{(\alpha_{\max}+t\delta)^2}\,\id_m.
 \label{smeq:weyl-path-bound}
\end{equation}
Contracting Eq.~\eqref{smeq:weyl-path-bound} with $\bm{D}_{\cE}\succeq 0$ inside Eq.~\eqref{smeq:inv-path-integral} and integrating over $t\in[0,1]$ yields
\begin{equation}
\begin{aligned}
 \Tr\bigl[\bm{W}(\Fmat^{-1}-\Fmat_{\cE}^{-1})\bigr]
 &=\int_0^1\Tr\bigl(\bm{D}_{\cE}\Fmat_t^{-1}\bm{W}\Fmat_t^{-1}\bigr)\dd t
 \geq\lambda_{\min}(\bm{W})\delta\int_0^1\frac{\dd t}{(\alpha_{\max}+t\delta)^2}\\
 &=\frac{\lambda_{\min}(\bm{W})\delta}{\alpha_{\max}(\alpha_{\max}+\delta)}
 \geq\frac{4\lambda_{\min}(\bm{W})\Delta_{\cP}(\rho)}{\alpha_{\max}\bigl[\alpha_{\max}+4\Delta_{\cP}(\rho)\bigr]},
\end{aligned}
\label{smeq:mse-integral-bound}
\end{equation}
where the final step uses monotonicity of $\delta\mapsto\delta/(\alpha_{\max}+\delta)$ for $\delta\geq 4\Delta_{\cP}(\rho)$.

For any finite $\nu\geq 1$, every collective measurement $\cM_\nu$ on $\rho_{\bm{\theta}}^{\otimes\nu}$ paired with a locally unbiased estimator at $\bm{\theta}_0$ obeys the multiparameter quantum Cram\'er-Rao bound $\MSE_\nu\succeq\Fmat^{-1}/\nu$ \cite{Helstrom1976,Holevo1982}, hence $c_0^{(\nu)}(\bm{W})\geq\Tr(\bm{W}\Fmat^{-1})$. Combining this with Eqs.~\eqref{smeq:record-finite-attain} and \eqref{smeq:mse-integral-bound} proves Eq.~(4) of the Main Text for every finite $\nu\geq 1$. Taking the lower limit as $\nu\to\infty$ establishes the corresponding asymptotic bound.
\end{proof}

Writing $c_{\mathrm{S}}(\rho,\bm{W})\equiv\Tr(\bm{W}\Fmat^{-1})$, the total asymptotic risk advantage of recorded single-copy estimation over optimal unrecorded single-copy estimation splits into three nonnegative layers,
\begin{equation}
\begin{aligned}
 c_{\mathrm{sep}}(\rho,\bm{W})-c_{\mathrm{record}}(\cE,\bm{W})
 &=\underbrace{\bigl[c_{\mathrm{sep}}(\rho,\bm{W})-c_{\mathrm{coll}}(\rho,\bm{W})\bigr]}_{\text{single-copy vs.\ collective cost }\geq 0}
 +\underbrace{\bigl[c_{\mathrm{coll}}(\rho,\bm{W})-c_{\mathrm{S}}(\rho,\bm{W})\bigr]}_{\text{collective-SLD gap }\geq 0}\\
 &\quad+\underbrace{\Tr\bigl[\bm{W}(\Fmat^{-1}-\Fmat_{\cE}^{-1})\bigr]}_{\text{record-erasure information cost }\geq 0}.
\end{aligned}
\label{smeq:three-layer-mse}
\end{equation}
When $c_{\mathrm{coll}}(\rho,\bm{W})$ equals the Holevo Cram\'er-Rao bound $c_{\mathrm{H}}(\rho,\bm{W})$, the middle layer reduces to the standard Holevo-SLD gap.

\subsection{Collective attainability and proof of Theorem~1(ii)}

Weak commutativity is a standard condition for asymptotic attainability of the SLD bound under collective measurements \cite{Ragy2016,KahnGuta2009,Yamagata2013,YangCMP2019,ChenChenYuan2022,Fujiwara2023}. To establish Theorem~1(ii) at arbitrary rank within our calibrated locally unbiased framework without invoking full-rank or nondegenerate-spectrum assumptions, we prove a self-contained collective attainability lemma via sequential Gaussian-pointer measurements.

Even when the SLD-dual observables $X_\alpha$ fail to commute on a single copy, weak commutativity $\Tr(\rho[X_\alpha,X_\beta])=0$ ensures that the collective fluctuation averages $A_\alpha^{(\nu)}=\nu^{-1/2}\sum_{\ell=1}^\nu X_\alpha^{[\ell]}$ have commutators whose state-weighted mean-square norm vanishes as $\nu^{-1}\Tr(\rho[X_\alpha,X_\beta]^\dagger[X_\alpha,X_\beta])$. Coupling these averages sequentially to $m$ independent Gaussian pointers with position standard deviation $\sigma_\nu=\nu^{-1/6}$ incurs $O(\nu^{-1/3})$ readout noise and $O(\nu^{-1/3})$ back-action mean-square error. Because centering eliminates all distinct-copy linear perturbation terms, the calibrated linear estimator achieves scaled covariance $\Fmat^{-1}+O(\nu^{-1/3})$ for any fixed local model.

\begin{lemma}[Arbitrary-rank collective attainability under weak commutativity]
\label{smlem:weak-comm-attain}
Let $\rho_{\bm{\theta}}=U_{\bm{\theta}}\rho U_{\bm{\theta}}^\dagger$ be a finite-dimensional smooth unitary model around $\bm{\theta}_0=\bm{0}$ with $U_{\bm{0}}=\id$, $\Fmat\succ 0$, and arbitrary rank $r\leq d$. If weak commutativity holds, $\Tr(\rho[L_\alpha,L_\beta])=0$ for all $\alpha,\beta=1,\ldots,m$, then for every $\bm{W}\succ 0$,
\begin{equation}
 c_{\mathrm{coll}}(\rho,\bm{W})=\Tr(\bm{W}\Fmat^{-1}).
 \label{smeq:weak-comm-attain}
\end{equation}
\end{lemma}

\begin{proof}
Define the bounded Hermitian SLD-dual observables (with kernel-to-kernel blocks of $L_\alpha$ set to zero)
\begin{equation}
 X_\alpha\equiv\sum_{\beta=1}^m(\Fmat^{-1})_{\alpha\beta}L_\beta
 \qquad(\alpha=1,\ldots,m),
 \qquad C_X\equiv\max_{1\leq\gamma\leq m}\norm{X_\gamma}_\infty<\infty.
 \label{smeq:dual-obs}
\end{equation}
By the SLD equation $\partial_{\theta_\beta}\rho\vert_{\bm{0}}=\frac{1}{2}(\rho L_\beta+L_\beta\rho)$ (valid on $\cH$ at arbitrary rank), these operators satisfy
\begin{equation}
 \Tr(\rho X_\alpha)=0,\qquad
 \Tr\bigl[(\partial_{\theta_\beta}\rho)X_\alpha\bigr]=\delta_{\alpha\beta},\qquad
 \frac{1}{2}\Tr\bigl(\rho\{X_\alpha,X_\beta\}\bigr)=(\Fmat^{-1})_{\alpha\beta},
 \label{smeq:dual-obs-props}
\end{equation}
and weak commutativity gives $\Tr(\rho[X_\alpha,X_\beta])=0$ for all $\alpha,\beta$. Throughout the proof, all constants $C_1,C_2,C_3,C_4$ depend only on the fixed local model and are independent of $\nu$ and of the pointer momenta. We denote the operator norm by $\norm{\cdot}_\infty$ and the Euclidean norm on real vectors by $\norm{\cdot}$.

\emph{Step 1. Sequential Gaussian-pointer coupling.} On $\nu$ independent copies, define the collective fluctuation observables
\begin{equation}
 A_\alpha^{(\nu)}\equiv\frac{1}{\sqrt{\nu}}\sum_{\ell=1}^\nu X_\alpha^{[\ell]},
 \label{smeq:coll-fluct}
\end{equation}
where $X_\alpha^{[\ell]}$ acts as $X_\alpha$ on copy $\ell$ and as $\id$ elsewhere. Introduce $m$ independent continuous-variable pointers with canonical quadratures $[Q_\alpha^{\mathrm{ptr}},P_\beta^{\mathrm{ptr}}]=i\delta_{\alpha\beta}$, each initialized in the pure real, even Gaussian state
\begin{equation}
 \psi_\nu(q)=\frac{1}{(2\pi\sigma_\nu^2)^{1/4}}\exp\qty(-\frac{q^2}{4\sigma_\nu^2}),
 \qquad \sigma_\nu\equiv\nu^{-1/6}.
 \label{smeq:gauss-pointer}
\end{equation}
Each pointer has $\langle Q_\alpha^{\mathrm{ptr}}\rangle=\langle P_\alpha^{\mathrm{ptr}}\rangle=0$, position variance $\Var(Q_\alpha^{\mathrm{ptr}})=\sigma_\nu^2=\nu^{-1/3}$, and momentum variance $\Var(P_\alpha^{\mathrm{ptr}})=1/(4\sigma_\nu^2)=\nu^{1/3}/4$. Couple the $\nu$ probe copies sequentially to pointers $1,2,\ldots,m$ via
\begin{equation}
 U\equiv U_m\cdots U_2 U_1,
 \qquad U_\alpha\equiv\exp\bigl(-i A_\alpha^{(\nu)} P_\alpha^{\mathrm{ptr}}\bigr),
 \label{smeq:seq-unitary}
\end{equation}
and jointly measure the commuting pointer positions $\{Q_1^{\mathrm{ptr}},\ldots,Q_m^{\mathrm{ptr}}\}$, recording the outcome vector $\bm{q}^{\mathrm{out}}\in\mathbb{R}^m$ (distinct from the sector distribution $\bm{q}(\psi)$).

In the Heisenberg picture, $U^\dagger Q_\alpha^{\mathrm{ptr}} U = Q_\alpha^{\mathrm{out}}\equiv Q_\alpha^{\mathrm{ptr}} + \tilde{A}_\alpha^{(\nu)}(\bm{P}_{<\alpha}^{\mathrm{ptr}})$, where $\bm{P}_{<\alpha}^{\mathrm{ptr}}=(P_1^{\mathrm{ptr}},\ldots,P_{\alpha-1}^{\mathrm{ptr}})$. For any momentum eigenvalue vector $\bm{y}=(y_1,\ldots,y_{\alpha-1})\in\mathbb{R}^{\alpha-1}$,
\begin{equation}
 \tilde{A}_\alpha^{(\nu)}(\bm{y})\equiv\frac{1}{\sqrt{\nu}}\sum_{\ell=1}^\nu\bigl[V_{\alpha-1}(\bm{y})^\dagger X_\alpha V_{\alpha-1}(\bm{y})\bigr]^{[\ell]},
 \qquad
 V_{\alpha-1}(\bm{y})\equiv e^{-i y_{\alpha-1}X_{\alpha-1}/\sqrt{\nu}}\cdots e^{-i y_1 X_1/\sqrt{\nu}},
 \label{smeq:heisenberg-shift}
\end{equation}
with $V_0\equiv\id$. Because $U_1,\ldots,U_{\alpha-1}$ act identically on every copy, the back-action rotates each single-copy observable $X_\alpha$ by the same unitary $V_{\alpha-1}(\bm{y})$.

\emph{Step 2. Vanishing cross-covariances and uniform back-action bounds.} For any $\alpha<\beta$, the measured observables $Q_\alpha^{\mathrm{out}}$ and $Q_\beta^{\mathrm{out}}$ commute. For the real Gaussian momentum wavefunction $\tilde{\psi}_\nu(y)$ and any smooth real function $f(y)$ such that $f$ and $f'$ grow at most polynomially, integration by parts (with boundary terms vanishing by Gaussian decay) gives
\begin{equation}
\begin{aligned}
 \frac{1}{2}\mel{\psi_\nu}{\{Q_\alpha^{\mathrm{ptr}},\,f(P_\alpha^{\mathrm{ptr}})\}}{\psi_\nu}
 &=\frac{i}{2}\int_{-\infty}^\infty\tilde{\psi}_\nu(y)\Bigl[\partial_y\bigl(f(y)\tilde{\psi}_\nu(y)\bigr)+f(y)\partial_y\tilde{\psi}_\nu(y)\Bigr]\dd y\\
 &=\frac{i}{2}\int_{-\infty}^\infty\partial_y\bigl[f(y)\tilde{\psi}_\nu(y)^2\bigr]\dd y=0.
\end{aligned}
\label{smeq:cross-term-zero}
\end{equation}
For $\alpha<\beta$, averaging $\Tr[\rho^{\otimes\nu}\tilde{A}_\beta^{(\nu)}(\bm{P}_{<\beta}^{\mathrm{ptr}})]$ over all pointers other than $\alpha$ yields a smooth function $f(y_\alpha)$ to which Eq.~\eqref{smeq:cross-term-zero} applies. For $\alpha\geq\beta$, $Q_\alpha^{\mathrm{ptr}}$ is independent of $\bm{P}_{<\beta}^{\mathrm{ptr}}$ and has zero mean. Every symmetrized covariance between a free pointer position and a shifted system observable therefore vanishes.

Define the single-copy back-action operator $B_\alpha(\bm{y})\equiv V_{\alpha-1}(\bm{y})^\dagger X_\alpha V_{\alpha-1}(\bm{y})-X_\alpha$, and consider the smooth path $g_\alpha(s)\equiv V_{\alpha-1}(s\bm{y})^\dagger X_\alpha V_{\alpha-1}(s\bm{y})$ for $s\in[0,1]$. Differentiating $V_{\alpha-1}(s\bm{y})$ once and twice with respect to $s$ and applying Cauchy-Schwarz ($\sum_{j=1}^{\alpha-1}\abs{y_j}\leq\sqrt{m}\norm{\bm{y}}$) yields
\begin{equation}
 \norm{V_{\alpha-1}'(s\bm{y})}_\infty\leq\frac{C_X\sqrt{m}}{\sqrt{\nu}}\norm{\bm{y}},
 \qquad
 \norm{V_{\alpha-1}''(s\bm{y})}_\infty\leq\frac{m C_X^2}{\nu}\norm{\bm{y}}^2.
 \label{smeq:V-deriv-bounds}
\end{equation}
Applying the product rule to $g_\alpha(s)$ gives
\begin{equation}
 g_\alpha'=V'^\dagger X_\alpha V+V^\dagger X_\alpha V',
 \qquad
 g_\alpha''=V''^\dagger X_\alpha V+2V'^\dagger X_\alpha V'+V^\dagger X_\alpha V'',
 \label{smeq:g-prod-rule}
\end{equation}
whose operator norms are bounded via Eq.~\eqref{smeq:V-deriv-bounds} by
\begin{equation}
 \norm{g_\alpha'(s)}_\infty\leq\frac{2C_X^2\sqrt{m}}{\sqrt{\nu}}\norm{\bm{y}},
 \qquad
 \norm{g_\alpha''(s)}_\infty\leq\frac{4m C_X^3}{\nu}\norm{\bm{y}}^2.
 \label{smeq:g-deriv-bounds}
\end{equation}
Integrating $B_\alpha(\bm{y})=g_\alpha(1)-g_\alpha(0)=\int_0^1 g_\alpha'(s)\,\dd s$ yields
\begin{equation}
 \norm{B_\alpha(\bm{y})}_\infty\leq\frac{C_1\norm{\bm{y}}}{\sqrt{\nu}},
 \qquad C_1\equiv 2C_X^2\sqrt{m}.
 \label{smeq:B-op-bound}
\end{equation}
Moreover, the first derivative at $s=0$ is $g_\alpha'(0)=\frac{i}{\sqrt{\nu}}\sum_{j<\alpha}y_j[X_j,X_\alpha]$, whose expectation in $\rho$ vanishes by weak commutativity. Using the integral Taylor remainder $B_\alpha(\bm{y})-g_\alpha'(0)=\int_0^1(1-s)g_\alpha''(s)\,\dd s$ gives
\begin{equation}
 \abs{\Tr\bigl[\rho B_\alpha(\bm{y})\bigr]}
 =\abs{\Tr\Bigl[\rho\bigl(B_\alpha(\bm{y})-g_\alpha'(0)\bigr)\Bigr]}
 \leq\int_0^1(1-s)\norm{g_\alpha''(s)}_\infty\,\dd s
 \leq\frac{C_2\norm{\bm{y}}^2}{\nu},
 \qquad C_2\equiv 2m C_X^3.
 \label{smeq:B-mean-bound}
\end{equation}
For the collective operator deviation $\delta A_\alpha^{(\nu)}(\bm{y})\equiv\tilde{A}_\alpha^{(\nu)}(\bm{y})-A_\alpha^{(\nu)}=\nu^{-1/2}\sum_{\ell=1}^\nu B_\alpha(\bm{y})^{[\ell]}$, expanding the square on $\rho^{\otimes\nu}$ gives
\begin{equation}
 \Tr\Bigl[\rho^{\otimes\nu}\bigl(\delta A_\alpha^{(\nu)}(\bm{y})\bigr)^2\Bigr]
 =\Tr\bigl[\rho B_\alpha(\bm{y})^2\bigr]+(\nu-1)\bigl(\Tr[\rho B_\alpha(\bm{y})]\bigr)^2
 \leq\frac{C_1^2\norm{\bm{y}}^2+C_2^2\norm{\bm{y}}^4}{\nu}.
 \label{smeq:delta-ms-bound}
\end{equation}
Let $\mathbb{E}_{\bm{y}}$ denote expectation over the independent Gaussian pointer momenta (using the relevant prefix of length $\alpha-1$ for each index). Because each momentum coordinate is centered Gaussian with variance $\nu^{1/3}/4$, we have $\mathbb{E}_{\bm{y}}[\norm{\bm{y}}^2]=\frac{\alpha-1}{4}\nu^{1/3}=O(\nu^{1/3})$ and $\mathbb{E}_{\bm{y}}[\norm{\bm{y}}^4]=O(\nu^{2/3})$. Averaging Eq.~\eqref{smeq:delta-ms-bound} gives the back-action mean-square error (with $C_3$ uniform in $\alpha$)
\begin{equation}
 \varepsilon_\alpha^2(\nu)
 \equiv\mathbb{E}_{\bm{y}}\Tr\Bigl[\rho^{\otimes\nu}\bigl(\delta A_\alpha^{(\nu)}(\bm{y})\bigr)^2\Bigr]
 \leq\frac{C_3}{\nu^{1/3}}\xrightarrow{\nu\to\infty}0.
 \label{smeq:backaction-vanish}
\end{equation}
Defining the zero-point mean vector $\bm{m}_\nu\equiv\mathbb{E}_{\bm{0}}[\bm{q}^{\mathrm{out}}]$, Eq.~\eqref{smeq:B-mean-bound} bounds each component by
\begin{equation}
 \abs{m_{\nu,\alpha}}
 =\sqrt{\nu}\,\abs{\mathbb{E}_{\bm{y}}\Tr\bigl[\rho B_\alpha(\bm{y})\bigr]}
 \leq\frac{C_2\,\mathbb{E}_{\bm{y}}[\norm{\bm{y}}^2]}{\sqrt{\nu}}
 =O(\nu^{-1/6})\xrightarrow{\nu\to\infty}0.
 \label{smeq:mean-vanish}
\end{equation}

Now expand the second-moment matrix $\frac{1}{2}\langle\{Q_\alpha^{\mathrm{out}},Q_\beta^{\mathrm{out}}\}\rangle$ using $Q_\alpha^{\mathrm{out}}=Q_\alpha^{\mathrm{ptr}}+A_\alpha^{(\nu)}+\delta A_\alpha^{(\nu)}(\bm{P}_{<\alpha}^{\mathrm{ptr}})$ and Eq.~\eqref{smeq:cross-term-zero},
\begin{equation}
\begin{aligned}
 \frac{1}{2}\bigl\langle\{Q_\alpha^{\mathrm{out}},Q_\beta^{\mathrm{out}}\}\bigr\rangle
 &=\delta_{\alpha\beta}\sigma_\nu^2
 +\frac{1}{2}\Tr\bigl(\rho^{\otimes\nu}\{A_\alpha^{(\nu)},A_\beta^{(\nu)}\}\bigr)\\
 &\quad+\frac{1}{2}\mathbb{E}_{\bm{y}}\Tr\Bigl[\rho^{\otimes\nu}\bigl(\{A_\alpha^{(\nu)},\delta A_\beta^{(\nu)}\}+\{\delta A_\alpha^{(\nu)},A_\beta^{(\nu)}\}+\{\delta A_\alpha^{(\nu)},\delta A_\beta^{(\nu)}\}\bigr)\Bigr].
\end{aligned}
\label{smeq:four-term-cov}
\end{equation}
The second term equals $(\Fmat^{-1})_{\alpha\beta}$. For any fixed momentum vector $\bm{y}$, expanding the first linear perturbation product gives
\begin{equation}
 \frac{1}{2}\Tr\bigl[\rho^{\otimes\nu}\{A_\alpha^{(\nu)},\delta A_\beta^{(\nu)}(\bm{y})\}\bigr]
 =\frac{1}{2\nu}\sum_{\ell,\ell'=1}^\nu\Tr\bigl[\rho^{\otimes\nu}\{X_\alpha^{[\ell]},B_\beta(\bm{y})^{[\ell']}\}\bigr]
 =\frac{1}{2}\Tr\bigl[\rho\{X_\alpha,B_\beta(\bm{y})\}\bigr],
 \label{smeq:linear-cross-cancel}
\end{equation}
because every off-diagonal term ($\ell\neq\ell'$) factors as $\Tr(\rho X_\alpha)\Tr(\rho B_\beta(\bm{y}))=0$ by centering, leaving only the $\nu$ identical diagonal terms ($\ell=\ell'$). By Eq.~\eqref{smeq:B-op-bound}, the modulus of Eq.~\eqref{smeq:linear-cross-cancel} is at most $C_X C_1\norm{\bm{y}}/\sqrt{\nu}$. Averaging over $\bm{y}$ with $\mathbb{E}_{\bm{y}}[\norm{\bm{y}}]\leq(\mathbb{E}_{\bm{y}}[\norm{\bm{y}}^2])^{1/2}=O(\nu^{1/6})$ gives $O(\nu^{-1/3})$, and likewise with $\alpha$ and $\beta$ interchanged. By Cauchy-Schwarz and Eq.~\eqref{smeq:backaction-vanish}, the quadratic deviation is also $O(\nu^{-1/3})$, as are $\delta_{\alpha\beta}\sigma_\nu^2$ and $m_{\nu,\alpha}m_{\nu,\beta}$. Thus
\begin{equation}
 \bigl[\Cov_{\bm{0}}(\bm{q}^{\mathrm{out}})\bigr]_{\alpha\beta}
 =\bigl(\Fmat^{-1}\bigr)_{\alpha\beta}+O(\nu^{-1/3})
 \xrightarrow{\nu\to\infty}\bigl(\Fmat^{-1}\bigr)_{\alpha\beta}.
 \label{smeq:cov-converge}
\end{equation}

\emph{Step 3. Response matrix convergence and calibrated local unbiasedness.} Set the local parameter $\bm{h}=\sqrt{\nu}\,\bm{\theta}$ and define the response matrix $(\bm{R}_\nu)_{\alpha\beta}\equiv\partial_{h_\beta}\mathbb{E}_{\bm{h}}[q_\alpha^{\mathrm{out}}]\vert_{\bm{h}=\bm{0}}$. Because $V_{\alpha-1}(\bm{y})$ is unitary, $\norm{\tilde{A}_\alpha^{(\nu)}(\bm{y})}_\infty\leq\sqrt{\nu}\,C_X$ is independent of $\bm{y}$, permitting differentiation under the Gaussian expectation by dominated convergence. Expanding
\begin{equation}
 \partial_{h_\beta}\bigl(\rho_{\bm{h}/\sqrt{\nu}}^{\otimes\nu}\bigr)\big\vert_{\bm{0}}
 =\frac{1}{\sqrt{\nu}}\sum_{\ell'=1}^\nu\rho^{\otimes(\ell'-1)}\otimes\bigl(\partial_{\theta_\beta}\rho\vert_{\bm{0}}\bigr)\otimes\rho^{\otimes(\nu-\ell')},
 \label{smeq:product-deriv}
\end{equation}
every cross-term with $\ell\neq\ell'$ in $\Tr[\partial_{h_\beta}(\rho_{\bm{h}/\sqrt{\nu}}^{\otimes\nu})\vert_{\bm{0}}\,\tilde{A}_\alpha^{(\nu)}(\bm{y})]$ carries the factor $\Tr(\partial_{\theta_\beta}\rho\vert_{\bm{0}})=\Tr(\rho L_\beta)=0$ and vanishes. The $\nu$ diagonal terms ($\ell=\ell'$) coincide, and substituting $\partial_{\theta_\beta}\rho\vert_{\bm{0}}=\frac{1}{2}\{\rho,L_\beta\}$ gives
\begin{equation}
 (\bm{R}_\nu)_{\alpha\beta}
 =\mathbb{E}_{\bm{y}}\qty[\frac{1}{2}\Tr\bigl(\rho\{V_{\alpha-1}(\bm{y})^\dagger X_\alpha V_{\alpha-1}(\bm{y}),\,L_\beta\}\bigr)]
 =\delta_{\alpha\beta}+\mathbb{E}_{\bm{y}}\qty[\frac{1}{2}\Tr\bigl(\rho\{B_\alpha(\bm{y}),L_\beta\}\bigr)].
 \label{smeq:response-matrix}
\end{equation}
By Cauchy-Schwarz and Eq.~\eqref{smeq:B-op-bound}, the perturbation obeys
\begin{equation}
 \abs{\mathbb{E}_{\bm{y}}\qty[\frac{1}{2}\Tr\bigl(\rho\{B_\alpha(\bm{y}),L_\beta\}\bigr)]}
 \leq\sqrt{F_{\beta\beta}}\,\mathbb{E}_{\bm{y}}\bigl[\norm{B_\alpha(\bm{y})}_\infty\bigr]
 \leq\frac{C_4}{\nu^{1/3}}\xrightarrow{\nu\to\infty}0.
 \label{smeq:response-pert-bound}
\end{equation}
Hence $\bm{R}_\nu\to\id_m$, so $\bm{R}_\nu$ is invertible for all sufficiently large $\nu$. The linear calibrated estimator
\begin{equation}
 \hat{\bm{\theta}}\equiv\frac{1}{\sqrt{\nu}}\bm{R}_\nu^{-1}(\bm{q}^{\mathrm{out}}-\bm{m}_\nu)
 \label{smeq:gauss-lu-est}
\end{equation}
satisfies exact local unbiasedness~\eqref{smeq:lu-def} at $\bm{\theta}_0=\bm{0}$ with scaled covariance
\begin{equation}
 \nu\,\MSE_\nu(\hat{\bm{\theta}})
 =\bm{R}_\nu^{-1}\Cov_{\bm{0}}(\bm{q}^{\mathrm{out}})(\bm{R}_\nu^{-1})^{\mathsf T}
 =\Fmat^{-1}+O(\nu^{-1/3})
 \xrightarrow{\nu\to\infty}\Fmat^{-1}.
 \label{smeq:gauss-mse-limit}
\end{equation}

To obtain finite-outcome POVMs at each fixed $\nu$, let $\bm{q}^{\mathrm{out},(M)}$ be a truncated and discretized version of $\bm{q}^{\mathrm{out}}$ satisfying $\mathbb{E}_{\bm{0}}\norm{\bm{q}^{\mathrm{out},(M)}-\bm{q}^{\mathrm{out}}}^2\to 0$ as $M\to\infty$ (possible since $\bm{q}^{\mathrm{out}}$ has finite second moments). Because an SLD of $\rho_{\bm{h}/\sqrt{\nu}}^{\otimes\nu}$ with respect to $h_\beta$ at $\bm{h}=\bm{0}$ is $L_{\beta,h}^{(\nu)}=\nu^{-1/2}\sum_{\ell=1}^\nu L_\beta^{[\ell]}$ with $\Tr[\rho^{\otimes\nu}(L_{\beta,h}^{(\nu)})^2]=F_{\beta\beta}$, the SLD equation and Cauchy-Schwarz give
\begin{equation}
 \abs{\partial_{h_\beta}\mathbb{E}_{\bm{h}}\bigl[q_\alpha^{\mathrm{out},(M)}-q_\alpha^{\mathrm{out}}\bigr]\big\vert_{\bm{0}}}
 \leq\sqrt{\mathbb{E}_{\bm{0}}\bigl[(q_\alpha^{\mathrm{out},(M)}-q_\alpha^{\mathrm{out}})^2\bigr]}\,\sqrt{F_{\beta\beta}}\xrightarrow{M\to\infty}0.
 \label{smeq:discretize-response}
\end{equation}
Choosing $M=M(\nu)$ sufficiently large so that both the covariance and response errors are at most $\nu^{-1}$, and recalibrating both the mean $\bm{m}_\nu$ and response matrix $\bm{R}_\nu$ in Eq.~\eqref{smeq:gauss-lu-est}, preserves exact local unbiasedness and Eq.~\eqref{smeq:gauss-mse-limit}. Combining Eq.~\eqref{smeq:gauss-mse-limit} with $c_{\mathrm{coll}}(\rho,\bm{W})\geq\Tr(\bm{W}\Fmat^{-1})$ proves Eq.~\eqref{smeq:weak-comm-attain}.
\end{proof}

\begin{proof}[Proof of Theorem~1(ii) of the Main Text]
The ($\Rightarrow$) direction follows from Eq.~(4) of the Main Text since $c_{\mathrm{coll}}(\rho,\bm{W})\geq\Tr(\bm{W}\Fmat^{-1})$ and $\lambda_{\min}(\bm{W})>0$. For ($\Leftarrow$), suppose $\Delta_{\cP}(\rho)=0$. Then there exists a common lossless pure decomposition $\cE_*$ with $\bm{D}_{\cE_*}=\bm{0}$, giving $\Fmat_{\cE_*}=\Fmat$ and $c_{\mathrm{record}}(\cE_*,\bm{W})=\Tr(\bm{W}\Fmat^{-1})$. By Theorem~2 of the Main Text (whose proof in Sec.~\ref{sec:s3} uses only Sec.~\ref{sec:s1} and does not depend on Sec.~\ref{sec:s2}), $\Delta_{\cP}(\rho)=0$ implies $P_{\cS}[L_\alpha,L_\beta]P_{\cS}=0$, and hence weak commutativity $\Tr(\rho[L_\alpha,L_\beta])=0$ for all $\alpha,\beta$. Lemma~\ref{smlem:weak-comm-attain} then gives $c_{\mathrm{coll}}(\rho,\bm{W})=\Tr(\bm{W}\Fmat^{-1})=c_{\mathrm{record}}(\cE_*,\bm{W})$, contradicting strict improvement for $\cE_*$.
\end{proof}

At full rank ($P_{\cS}=\id$), this equivalence holds at every finite sample size $\nu\geq 1$ against collective measurements. When $\Delta_{\cP}(\rho)=0$, Theorem~2 gives $[L_\alpha,L_\beta]=0$ for all $\alpha,\beta$; measuring their common eigenbasis and applying the linear local score estimator attains $\Fmat^{-1}/\nu$ without a preparation record.

\subsection{Singular cost matrices and nuisance parameters}

To clarify why positive definiteness $\bm{W}\succ 0$ is needed in Theorem~1, consider estimating a subset of linear phase combinations encoded by a general positive-semidefinite cost $\bm{W}\succeq 0$ ($\bm{W}\neq\bm{0}$) while treating complementary directions as unknown nuisance parameters \cite{SuzukiYangHayashi2020} (still assuming $\Fmat\succ 0$). Define the effective task metric $\bm{K}_{\bm{W}}\equiv\Fmat^{-1}\bm{W}\Fmat^{-1}\succeq 0$ and the task-dependent preparation gap
\begin{equation}
 \Delta_{\bm{K}_{\bm{W}}}(\rho)\equiv\frac{1}{4}\min_{\cE}\Tr\bigl(\bm{K}_{\bm{W}}\bm{D}_{\cE}\bigr)\geq 0.
 \label{smeq:task-gap}
\end{equation}
Writing $\bm{A}\equiv\Fmat^{-1/2}\bm{D}_{\cE}\Fmat^{-1/2}\succeq 0$, we have $\Fmat_{\cE}=\Fmat^{1/2}(\id_m+\bm{A})\Fmat^{1/2}$, and hence
\begin{equation}
 \Fmat^{-1}-\Fmat_{\cE}^{-1}
 =\Fmat^{-1/2}\bigl[\id_m-(\id_m+\bm{A})^{-1}\bigr]\Fmat^{-1/2}
 =\Fmat^{-1/2}\bm{A}(\id_m+\bm{A})^{-1}\Fmat^{-1/2}.
 \label{smeq:matrix-A-inv-diff}
\end{equation}
Multiplying by $\bm{W}$ and taking the trace yields
\begin{equation}
 \Tr\bigl[\bm{W}(\Fmat^{-1}-\Fmat_{\cE}^{-1})\bigr]
 =\Tr\Bigl[\bm{W}^{1/2}\Fmat^{-1/2}\bm{A}(\id_m+\bm{A})^{-1}\Fmat^{-1/2}\bm{W}^{1/2}\Bigr]\geq 0.
 \label{smeq:semidef-diff}
\end{equation}
Because $\ker[\bm{A}(\id_m+\bm{A})^{-1}]=\ker\bm{A}$, Eq.~\eqref{smeq:semidef-diff} vanishes if and only if $\bm{A}\Fmat^{-1/2}\bm{W}^{1/2}=\bm{0}$, equivalently $\bm{D}_{\cE}\Fmat^{-1}\bm{W}^{1/2}=\bm{0}$, which holds if and only if $\Tr(\bm{K}_{\bm{W}}\bm{D}_{\cE})=0$. Minimizing over $\cE$ gives the task-dependent SLD criterion
\begin{equation}
 \Delta_{\bm{K}_{\bm{W}}}(\rho)>0
 \iff \Tr(\bm{W}\Fmat_{\cE}^{-1})<\Tr(\bm{W}\Fmat^{-1})\quad\forall\,\cE.
 \label{smeq:task-iff}
\end{equation}
Thus the directions governing task-specific preparation compatibility span $\Fmat^{-1}\operatorname{ran}\bm{W}$.

As an illustration, consider targeting a single linear combination $g=\bm{a}^{\mathsf T}\bm{\theta}$ ($\bm{a}\in\mathbb{R}^m\setminus\{\bm{0}\}$, or a smooth scalar function via its local gradient $\bm{a}$), and write $H_{\bm{v}}\equiv\sum_{\alpha=1}^m v_\alpha H_\alpha=H(\Xi^{\mathsf T}\bm{v})$ for any $\bm{v}\in\mathbb{R}^m$.
\begin{enumerate}
 \item If the $m-1$ phase combinations orthogonal to $\bm{a}$ are \emph{known}, setting $\bm{\theta}=\bm{\theta}_{\mathrm{ref}}+(g-g_{\mathrm{ref}})\bm{a}/\norm{\bm{a}}^2$ with $g_{\mathrm{ref}}\equiv\bm{a}^{\mathsf T}\bm{\theta}_{\mathrm{ref}}$ encodes $g$ via the single effective generator $H_{\bm{a}}/\norm{\bm{a}}^2$, so Eq.~\eqref{smeq:variance-roof-final} guarantees a decomposition with zero sensitivity loss for $g$.
 \item If the $m-1$ complementary combinations are \emph{unknown nuisance parameters} \cite{SuzukiYangHayashi2020}, the cost is rank one, $\bm{W}=\bm{a}\bm{a}^{\mathsf T}$, and the unrecorded locally unbiased variance bound for scalar estimation of $g$ is $\bm{a}^{\mathsf T}\Fmat^{-1}\bm{a}/\nu$. At $\bm{\theta}_0=\bm{0}$, this bound is attained at $\nu=1$ by measuring $X_{\bm{a}}\equiv\sum_\alpha(\bm{u}_{\bm{a}})_\alpha L_\alpha$ along the efficient direction $\bm{u}_{\bm{a}}\equiv\Fmat^{-1}\bm{a}$, since $\Tr(\rho X_{\bm{a}})=0$ and $\Tr[(\partial_{\theta_\beta}\rho)X_{\bm{a}}]=a_\beta$. Choosing a Yu-optimal pure decomposition $\cE^*$ for the single effective generator $H_{\bm{u}_{\bm{a}}}$ enforces $\bm{u}_{\bm{a}}^{\mathsf T}\bm{D}_{\cE^*}\bm{u}_{\bm{a}}=0$. Because $\bm{D}_{\cE^*}\succeq 0$, this forces $\bm{D}_{\cE^*}\bm{u}_{\bm{a}}=\bm{0}$, hence $\Fmat_{\cE^*}\bm{u}_{\bm{a}}=\Fmat\bm{u}_{\bm{a}}=\bm{a}$ and
 \begin{equation}
  \bm{a}^{\mathsf T}\Fmat_{\cE^*}^{-1}\bm{a}=\bm{a}^{\mathsf T}\bm{u}_{\bm{a}}=\bm{a}^{\mathsf T}\Fmat^{-1}\bm{a}.
  \label{smeq:nuisance-zero-loss}
 \end{equation}
 Thus $\Delta_{\bm{K}_{\bm{a}\bm{a}^{\mathsf T}}}(\rho)=0$ always holds even when all $N-2$ nuisance phases are unknown, confirming that $\bm{W}\succ 0$ is necessary for a guarantee based solely on $\Delta_{\cP}(\rho)>0$.
\end{enumerate}

\emph{Asymptotic collective equivalence for general singular costs.} In Eq.~\eqref{smeq:task-iff}, the SLD benchmark $\Tr(\bm{W}\Fmat^{-1})$ may be replaced by the asymptotic collective risk $c_{\mathrm{coll}}(\rho,\bm{W})$. Sufficiency follows from $c_{\mathrm{coll}}(\rho,\bm{W})\geq\Tr(\bm{W}\Fmat^{-1})$. For necessity, factor $\bm{W}=T^{\mathsf T}T$ where $T\in\mathbb{R}^{k_W\times m}$ has full row rank $k_W=\operatorname{rank}\bm{W}$ and rows $\bm{t}_j^{\mathsf T}$, and suppose $\Delta_{\bm{K}_{\bm{W}}}(\rho)=0$. A minimizing decomposition $\cE_*$ obeys $\bm{D}_{\cE_*}\bm{v}_j=\bm{0}$ for every $\bm{v}_j\equiv\Fmat^{-1}\bm{t}_j$ ($j=1,\ldots,k_W$). By Eq.~\eqref{smeq:single-residual-final}, its support frame consists of simultaneous eigenvectors of all $Y(H_{\bm{v}_j})$, so these Yu operators commute on $\cS$. By bilinearity of Theorem~2 [Eq.~(6) of the Main Text], the observables $Z_j\equiv\sum_\alpha T_{j\alpha}X_\alpha=\sum_\alpha(\bm{v}_j)_\alpha L_\alpha$ obey weak commutativity $\Tr(\rho[Z_j,Z_{j'}])=0$ together with
\begin{equation}
 \Tr(\rho Z_j)=0,
 \qquad
 \Tr\bigl[(\partial_{\theta_\beta}\rho)Z_j\bigr]=T_{j\beta},
 \qquad
 \frac{1}{2}\Tr\bigl(\rho\{Z_j,Z_{j'}\}\bigr)=(T\Fmat^{-1}T^{\mathsf T})_{jj'}.
 \label{smeq:Zj-props}
\end{equation}

For large $\nu$, split the $\nu$ copies into $n=\nu-k$ and $k=\lceil\nu^{2/3}\rceil$. Apply the sequential Gaussian-pointer coupling of Lemma~\ref{smlem:weak-comm-attain} to $\{Z_j\}_{j=1}^{k_W}$ on the $n$ copies, which requires only boundedness, centering, and weak commutativity prior to matrix inversion. The centered scaled output $\bm{z}\equiv(\bm{q}^{\mathrm{out}}-\mathbb{E}_{\bm{0}}[\bm{q}^{\mathrm{out}}])/\sqrt{n}\in\mathbb{R}^{k_W}$ obeys
\begin{equation}
 n\Cov_{\bm{0}}(\bm{z})=T\Fmat^{-1}T^{\mathsf T}+O(n^{-1/3}),
 \qquad
 \bm{R}\equiv\partial_{\bm{\theta}}\mathbb{E}_{\bm{\theta}}[\bm{z}]\big\vert_{\bm{0}}=T+O(n^{-1/3}).
 \label{smeq:z-moments-singular}
\end{equation}
On the remaining $k$ copies, randomize uniformly among single-copy SLD eigenbasis measurements of $\{L_\alpha\}_{\alpha=1}^m$. A null vector $\bm{c}$ of the randomized CFIM $\Fmat_{\mathrm{cl}}^{\mathrm{rand}}$ would have zero response along every $L_\alpha$, giving $(\Fmat\bm{c})_\alpha=0$ and hence $\bm{c}=\bm{0}$; thus $\Fmat_{\mathrm{cl}}^{\mathrm{rand}}\succ 0$, and the local score estimator $\bm{u}$ on the $k$ copies is locally unbiased at $\bm{0}$ with $\Cov_{\bm{0}}(\bm{u})=O(k^{-1})$. Letting $T^+\equiv T^{\mathsf T}(TT^{\mathsf T})^{-1}$ ($TT^+=\id_{k_W}$), define the full-vector estimator
\begin{equation}
 \hat{\bm{\theta}}\equiv\bm{u}+T^+(\bm{z}-\bm{R}\bm{u}).
 \label{smeq:singular-cost-est}
\end{equation}
Direct differentiation confirms $\mathbb{E}_{\bm{0}}[\hat{\bm{\theta}}]=\bm{0}$ and $\partial_{\bm{\theta}}\mathbb{E}_{\bm{\theta}}[\hat{\bm{\theta}}]\vert_{\bm{0}}=\id_m+T^+(\bm{R}-\bm{R})=\id_m$, so $\hat{\bm{\theta}}$ is exactly locally unbiased. Moreover, $T\hat{\bm{\theta}}=T\bm{u}+(\bm{z}-\bm{R}\bm{u})=\bm{z}+(T-\bm{R})\bm{u}$. Using $\bm{W}=T^{\mathsf T}T$ gives $\Tr[\bm{W}\,\MSE_\nu(\hat{\bm{\theta}})]=\Tr[\Cov_{\bm{0}}(T\hat{\bm{\theta}})]$, so by independence of $\bm{z}$ and $\bm{u}$,
\begin{equation}
 \nu\Tr\bigl[\bm{W}\,\MSE_\nu(\hat{\bm{\theta}})\bigr]
 =\frac{\nu}{n}\Tr\bigl[n\Cov_{\bm{0}}(\bm{z})\bigr]
 +\nu\Tr\bigl[(T-\bm{R})\Cov_{\bm{0}}(\bm{u})(T-\bm{R})^{\mathsf T}\bigr]
 =\Tr(\bm{W}\Fmat^{-1})+O(\nu^{-1/3}),
 \label{smeq:singular-cost-risk}
\end{equation}
since $\nu n^{-2/3}k^{-1}=O(\nu^{-1/3})\to 0$. Thus $c_{\mathrm{coll}}(\rho,\bm{W})=\Tr(\bm{W}\Fmat^{-1})=c_{\mathrm{record}}(\cE_*,\bm{W})$, establishing $\Delta_{\bm{K}_{\bm{W}}}(\rho)>0\iff c_{\mathrm{coll}}(\rho,\bm{W})>c_{\mathrm{record}}(\cE,\bm{W})$ for all $\cE$ and every nonzero $\bm{W}\succeq 0$.

\section{Operator Structure of Preparation Incompatibility}
\label{sec:s3}

Theorem~1 ties universal precision advantage to positivity of $\Delta_{\cP}(\rho)$, which by definition involves a minimization over all pure decompositions. This section removes that optimization bottleneck by characterizing preparation incompatibility directly through operators on the support $\cS$. Using only the definitions of Sec.~\ref{sec:s1}, we generalize the scalar residual identity to the full QFIM loss matrix and an auxiliary estimation model, prove the arbitrary-rank SLD operator identity in Theorem~2 of the Main Text together with its Uhlmann-curvature interpretation, and establish both generic strictness for arbitrary PVMs and a complete deterministic classification for connected rank-one phase sectors.

\subsection{Yu operators, loss matrix, and auxiliary model}

Specializing Eqs.~\eqref{smeq:yu-general-lyapunov}--\eqref{smeq:qfi-yu-general-proof} to $O=P_n$ defines the Hermitian sector Yu operators $Y_n\equiv Y(P_n)$ on $\cS$. To verify their integral representation, notice that
\begin{equation}
 \frac{\dd}{\dd t}\qty(e^{-t\rho_{\cS}}\sqrt{\rho_{\cS}}\,P_n\sqrt{\rho_{\cS}}\,e^{-t\rho_{\cS}})
 =-\bigl\{\rho_{\cS},\,e^{-t\rho_{\cS}}\sqrt{\rho_{\cS}}\,P_n\sqrt{\rho_{\cS}}\,e^{-t\rho_{\cS}}\bigr\}.
 \label{smeq:yu-int-deriv}
\end{equation}
Integrating Eq.~\eqref{smeq:yu-int-deriv} over $t\in[0,\infty)$ (using $\rho_{\cS}\succ 0$) confirms that the unique solution to Eq.~\eqref{smeq:yu-general-lyapunov} on $\cS$ is
\begin{equation}
 Y_n=2\int_0^\infty e^{-t\rho_{\cS}}\sqrt{\rho_{\cS}}\,P_n\sqrt{\rho_{\cS}}\,e^{-t\rho_{\cS}}\,\dd t.
 \label{smeq:yu-integral}
\end{equation}
Because the integrand is positive semidefinite for every $t\geq 0$, Eq.~\eqref{smeq:yu-integral} immediately gives $0\preceq Y_n\preceq P_{\cS}$ and $\sum_{n=1}^N Y_n=Y(\id)=P_{\cS}$. Since $P_n^2=P_n$ gives $\Tr(\rho P_n^2)=p_n$, Eq.~\eqref{smeq:qfi-yu-general-proof} yields $\FQ[\rho,P_n]/4=p_n-\Tr(\rho Y_n^2)$, and summing over $n=1,\ldots,N$ gives
\begin{equation}
 T_{\cP}(\rho)=\frac{1}{4}\sum_{n=1}^N\FQ[\rho,P_n]=1-\sum_{n=1}^N\Tr(\rho Y_n^2).
 \label{smeq:trace-yu}
\end{equation}

For any two Hermitian operators $A,B$, let $\Cov_\rho(A,B)\equiv\frac{1}{2}\Tr(\rho\{A,B\})-\Tr(\rho A)\Tr(\rho B)$ denote their symmetrized covariance. Define the simplex Yu operators $Y(H_\alpha)\equiv\sum_{n=1}^N\xi_{\alpha n}Y_n$ on $\cS$, their centered versions $\overline{Y}_\alpha\equiv Y(H_\alpha)-\Tr(\rho H_\alpha)P_{\cS}$, and three real symmetric $m\times m$ matrices,
\begin{equation}
\begin{aligned}
 V_{\alpha\beta}&\equiv\Cov_\rho(H_\alpha,H_\beta)=\bigl[\Xi\bigl(\diag(\bm{p})-\bm{p}\bm{p}^{\mathsf T}\bigr)\Xi^{\mathsf T}\bigr]_{\alpha\beta},\\
 G_{\alpha\beta}&\equiv\Cov_\rho\bigl(Y(H_\alpha),Y(H_\beta)\bigr)=\frac{1}{2}\Tr\bigl(\rho\{\overline{Y}_\alpha,\overline{Y}_\beta\}\bigr),\\
 (J_{\cE})_{\alpha\beta}&\equiv\Cov_{i\sim w}(h_{i\alpha},h_{i\beta})
 =\sum_i w_i\bigl(h_{i\alpha}-\Tr(\rho H_\alpha)\bigr)\bigl(h_{i\beta}-\Tr(\rho H_\beta)\bigr),
\end{aligned}
\label{smeq:matrix-VGJ}
\end{equation}
where $h_{i\alpha}\equiv\langle\psi_i|H_\alpha|\psi_i\rangle$.

\begin{proposition}[Matrix residual and information-loss identity]
\label{smprop:matrix-residual}
For every pure decomposition $\cE=\{w_i,|\psi_i\rangle\}$ with support frame $\{\ket{u_i}\}\subset\cS$ and residual vectors $\ket{e_{i\alpha}}\equiv[Y(H_\alpha)-h_{i\alpha}P_{\cS}]\ket{u_i}$, the unrecorded QFIM, recorded QFIM, and loss matrix obey
\begin{equation}
\begin{aligned}
 \Fmat&=4(\bm{V}-\bm{G}),\qquad
 \Fmat_{\cE}=4(\bm{V}-\bm{J}_{\cE}),\\
 \frac{1}{4}(\bm{D}_{\cE})_{\alpha\beta}
 &=G_{\alpha\beta}-(J_{\cE})_{\alpha\beta}
 =\sum_i\operatorname{Re}\mel{e_{i\alpha}}{\rho_{\cS}}{e_{i\beta}}.
\end{aligned}
\label{smeq:matrix-residual}
\end{equation}
In particular, $0\preceq\bm{J}_{\cE}\preceq\bm{G}$ for every pure decomposition $\cE$. Equivalently, in terms of sector residuals $\ket{e_i(P_n)}\equiv[Y_n-q_n(\psi_i)P_{\cS}]\ket{u_i}$, the trace loss satisfies
\begin{equation}
 \frac{1}{4}\delta F_{\cE}
 =\sum_i w_i L\qty(\bm{q}(\psi_i))-T_{\cP}(\rho)
 =\sum_{i,n}\mel{e_i(P_n)}{\rho_{\cS}}{e_i(P_n)}\geq 0.
 \label{smeq:residual-identity-exact}
\end{equation}
\end{proposition}

\begin{proof}
Applying Eq.~\eqref{smeq:qfi-yu-general-proof} to $O=H_\alpha+H_\beta$ and $O=H_\alpha-H_\beta$ and taking one-quarter of the difference yields
\begin{equation}
 \frac{1}{4}F_{\alpha\beta}
 =\frac{1}{2}\Tr\bigl(\rho\{H_\alpha,H_\beta\}\bigr)
 -\frac{1}{2}\Tr\bigl(\rho\{Y(H_\alpha),Y(H_\beta)\}\bigr).
 \label{smeq:polar-F}
\end{equation}
Using $\Tr[\rho Y(H_\alpha)]=\Tr(\sqrt{\rho}H_\alpha\sqrt{\rho})=\Tr(\rho H_\alpha)$, subtracting $\Tr(\rho H_\alpha)\Tr(\rho H_\beta)$ from both terms gives $\Fmat=4(\bm{V}-\bm{G})$. Together with Eq.~\eqref{smeq:recorded-second-moment}, $\Fmat_{\cE}=4(\bm{V}-\bm{J}_{\cE})$, subtracting gives $\bm{D}_{\cE}/4=\bm{G}-\bm{J}_{\cE}\succeq 0$, so $0\preceq\bm{J}_{\cE}\preceq\bm{G}$. Expanding the residual inner product via $w_i h_{i\alpha}=\operatorname{Re}\mel{u_i}{\rho Y(H_\alpha)}{u_i}$ yields
\begin{equation}
 \operatorname{Re}\mel{e_{i\alpha}}{\rho_{\cS}}{e_{i\beta}}
 =\operatorname{Re}\mel{u_i}{Y(H_\alpha)\rho Y(H_\beta)}{u_i}-w_i h_{i\alpha}h_{i\beta}.
 \label{smeq:matrix-res-term}
\end{equation}
Summing Eq.~\eqref{smeq:matrix-res-term} over $i$ via $\sum_i\dyad{u_i}=P_{\cS}$ and shifting both terms by $\Tr(\rho H_\alpha)\Tr(\rho H_\beta)$ proves the rightmost equality in Eq.~\eqref{smeq:matrix-residual}. Taking the trace and contracting via Eq.~\eqref{smeq:xi-identities} yields Eq.~\eqref{smeq:residual-identity-exact}.
\end{proof}

Equation~\eqref{smeq:matrix-residual} reveals exactly what covariance information $(\bm{p},\Fmat)$ fails to capture. The sector populations $\bm{p}$ determine $\bm{V}$, so $(\bm{p},\Fmat)$ jointly fix the Yu-operator covariance matrix $\bm{G}=\bm{V}-\Fmat/4$, yet they leave undetermined the attainable set $\fJ(\rho,\cP)\equiv\{\bm{J}_{\cE}:\cE\text{ decomposes }\rho\}$ of classical branch-expectation covariances. The preparation gap equals the irreducible trace gap $\Delta_{\cP}(\rho)=\Tr\bm{G}-\max_{\bm{J}\in\fJ(\rho,\cP)}\Tr\bm{J}$.

\emph{Auxiliary local estimation model and Bayesian interpretation.} Equation~\eqref{smeq:matrix-residual} also establishes a direct structural isomorphism between preparation incompatibility and measurement incompatibility. For $\bm{t}\in\mathbb{R}^m$ sufficiently close to $\bm{0}$, define the auxiliary local state family on $\cS$,
\begin{equation}
 \sigma_{\bm{t}}\equiv\sqrt{\rho}\qty[\id+\sum_{\alpha=1}^m t_\alpha\bigl(H_\alpha-\Tr(\rho H_\alpha)\id\bigr)]\sqrt{\rho}.
 \label{smeq:aux-model}
\end{equation}
Differentiating at $\bm{t}=\bm{0}$ and comparing with Eq.~\eqref{smeq:yu-general-lyapunov} gives
\begin{equation}
 \partial_{t_\alpha}\sigma_{\bm{t}}\big\vert_{\bm{0}}
 =\sqrt{\rho}\bigl(H_\alpha-\Tr(\rho H_\alpha)\id\bigr)\sqrt{\rho}
 =\frac{1}{2}\bigl\{\rho,\overline{Y}_\alpha\bigr\},
 \label{smeq:aux-sld}
\end{equation}
so the auxiliary SLDs are precisely $\overline{Y}_\alpha$ and the auxiliary QFIM is $\Fmat_{\mathrm{aux}}=\bm{G}$. Through Eq.~\eqref{smeq:hjw-frame}, every pure decomposition corresponds to a rank-one POVM $M=\{M_i=\dyad{u_i}\}$ on $\cS$ whose probabilities $p_i(\bm{t})=\mel{u_i}{\sigma_{\bm{t}}}{u_i}$ obey
\begin{equation}
 p_i(\bm{0})=w_i,
 \qquad
 \partial_{t_\alpha}\ln p_i(\bm{0})=h_{i\alpha}-\Tr(\rho H_\alpha),
 \label{smeq:aux-score}
\end{equation}
yielding auxiliary CFIM $\Fmat_{\mathrm{cl,aux}}(M)=\bm{J}_{\cE}$. Because refining any POVM on $\cS$ into rank-one elements cannot decrease its CFIM, minimizing $\Tr\bm{D}_{\cE}/4=\Tr(\bm{G}-\bm{J}_{\cE})$ yields
\begin{equation}
 \Delta_{\cP}(\rho)=\min_{M}\Tr\bigl[\Fmat_{\mathrm{aux}}-\Fmat_{\mathrm{cl,aux}}(M)\bigr].
 \label{smeq:aux-regret}
\end{equation}
Thus preparation incompatibility equals the minimum total Fisher-information regret of the auxiliary model~\eqref{smeq:aux-model} \cite{LuWang2021}. Equivalently, in a Bayesian estimation problem over active hypotheses $n$ with prior $p_n>0$, states $\tau_n=\sqrt{\rho}\,P_n\sqrt{\rho}/p_n$, and parameter values $\Xi\bm{e}_n$, the HJW measurement produces posterior probabilities $q_n(\psi_i)$, so $C_{\cP}(\rho)$ equals the optimal joint quadratic Bayesian risk while $T_{\cP}(\rho)$ equals the sum of independently optimized scalar risks \cite{ABR2026}.

\subsection{Proof of Theorem~2 and Uhlmann curvature}

From Eq.~\eqref{smeq:residual-identity-exact} and $\rho_{\cS}\succ 0$, $\delta F_{\cE}=0$ holds if and only if every frame vector $\ket{u_i}$ is a simultaneous eigenvector of all $\{Y_n\}_{n=1}^N$. Because any support frame spans $\cS$ and conversely any common orthonormal eigenbasis defines a frame, $\Delta_{\cP}(\rho)=0$ holds if and only if $[Y_n,Y_k]=0$ for all $n,k$ on $\cS$, recovering Xu's simultaneous-diagonalization criterion \cite{Xu2021Preprint,Xu2022}.

Connecting this criterion to the SLDs at arbitrary rank requires care. Directly projecting $L_\alpha$ onto $\cS$ before forming the commutator omits transitions through the kernel because
\begin{equation}
 P_{\cS}[L_\alpha,L_\beta]P_{\cS}
 =\bigl[P_{\cS}L_\alpha P_{\cS},\,P_{\cS}L_\beta P_{\cS}\bigr]
 +P_{\cS}L_\alpha P_{\cK}L_\beta P_{\cS}
 -P_{\cS}L_\beta P_{\cK}L_\alpha P_{\cS}.
 \label{smeq:virtual-kernel-decomp}
\end{equation}
Equation~\eqref{smeq:virtual-kernel-decomp} involves only the uniquely determined blocks $P_{\cS}L_\alpha P_{\cS}$, $P_{\cS}L_\alpha P_{\cK}$, and $P_{\cK}L_\alpha P_{\cS}$, so $P_{\cS}[L_\alpha,L_\beta]P_{\cS}$ is independent of the arbitrary kernel-to-kernel block $P_{\cK}L_\alpha P_{\cK}$. Whenever $\rho_{\cS}=P_{\cS}/r$ has a flat spectrum, $P_{\cS}L_\alpha P_{\cS}=0$ vanishes identically while the kernel-mediated terms $P_{\cS}L_\alpha P_{\cK}L_\beta P_{\cS}$ can remain nonzero. We therefore introduce an auxiliary operator $A_\alpha\equiv L_\alpha+2i H_\alpha$ on $\cH$ that leaves $\cS$ invariant and reduces to a similarity transform of $Y(H_\alpha)$ on $\cS$.

\begin{proof}[Proof of Theorem~2 of the Main Text]
Because $\{\bm{\xi}_\alpha\}_{\alpha=1}^m$ and $\bm{1}/\sqrt{N}$ span $\mathbb{R}^N$ while $\sum_{n=1}^N Y_n=P_{\cS}$ commutes with all operators on $\cS$, $[Y_n,Y_k]=0$ for all $n,k$ is equivalent to $K_{\alpha\beta}\equiv[Y(H_\alpha),Y(H_\beta)]=0$ for all $\alpha,\beta$. Define $A_\alpha\equiv L_\alpha+2i H_\alpha$ on $\cH$, where $(L_\alpha)_{jk}$ is given by Eq.~\eqref{smeq:sld-matrix-elem} whenever $\mu_j+\mu_k>0$ and $P_{\cK}L_\alpha P_{\cK}=0$. Inspecting its blocks between $\cS$ ($1\leq j\leq r$, $\mu_j>0$) and $\cK$ ($r<k\leq d$, $\mu_k=0$) yields two exact identities.
\begin{enumerate}
 \item \emph{Support block $\cS\times\cS$ ($1\leq j,k\leq r$).} Rewriting the spectral factor as
 \begin{equation}
  \frac{\mu_j-\mu_k}{\mu_j+\mu_k}+1
  =\frac{2\mu_j}{\mu_j+\mu_k}
  =\sqrt{\frac{\mu_j}{\mu_k}}\,\frac{2\sqrt{\mu_j\mu_k}}{\mu_j+\mu_k}
  \label{smeq:A-factor-alg}
 \end{equation}
 gives
 \begin{equation}
  (A_\alpha)_{jk}=2i\sqrt{\frac{\mu_j}{\mu_k}}\,\bigl[Y(H_\alpha)\bigr]_{jk},
  \qquad\text{or equivalently}\quad
  P_{\cS}A_\alpha P_{\cS}=2i\rho_{\cS}^{1/2}Y(H_\alpha)\rho_{\cS}^{-1/2}.
  \label{smeq:A-support-block}
 \end{equation}
 \item \emph{Support-to-kernel block $\cK\times\cS$ ($r<k\leq d$, $1\leq j\leq r$).} Since $\mu_k=0$, Eq.~\eqref{smeq:sld-matrix-elem} gives $(L_\alpha)_{kj}=-2i(H_\alpha)_{kj}$, so $(A_\alpha)_{kj}=0$, i.e.,
 \begin{equation}
  P_{\cK}A_\alpha P_{\cS}=0.
  \label{smeq:A-invariance}
 \end{equation}
\end{enumerate}

Because $\cS$ is invariant under every $A_\alpha$ ($A_\alpha P_{\cS}=P_{\cS}A_\alpha P_{\cS}$), compressing $[A_\alpha,A_\beta]$ onto $\cS$ incurs zero kernel leakage,
\begin{equation}
 P_{\cS}[A_\alpha,A_\beta]P_{\cS}
 =\bigl[P_{\cS}A_\alpha P_{\cS},\,P_{\cS}A_\beta P_{\cS}\bigr]
 =-4\rho_{\cS}^{1/2}K_{\alpha\beta}\rho_{\cS}^{-1/2}.
 \label{smeq:ps-a-comm}
\end{equation}
Conversely, expanding $A_\alpha=L_\alpha+2i H_\alpha$ on $\cH$ and using $[H_\alpha,H_\beta]=0$ gives
\begin{equation}
 P_{\cS}[A_\alpha,A_\beta]P_{\cS}
 =P_{\cS}[L_\alpha,L_\beta]P_{\cS}
 +2i P_{\cS}\bigl([L_\alpha,H_\beta]+[H_\alpha,L_\beta]\bigr)P_{\cS}.
 \label{smeq:ps-a-expand}
\end{equation}
Because $L_\alpha$ and $H_\beta$ are Hermitian, $[L_\alpha,L_\beta]^\dagger=-[L_\alpha,L_\beta]$ is skew-Hermitian, whereas $(2i[L_\alpha,H_\beta])^\dagger=-2i[H_\beta,L_\alpha]=2i[L_\alpha,H_\beta]$ is Hermitian. Taking the skew-Hermitian part $\frac{1}{2}(X-X^\dagger)$ of Eqs.~\eqref{smeq:ps-a-comm} and \eqref{smeq:ps-a-expand} eliminates the second term and yields
\begin{equation}
 -2\Bigl(\rho_{\cS}^{1/2}K_{\alpha\beta}\rho_{\cS}^{-1/2}
 +\rho_{\cS}^{-1/2}K_{\alpha\beta}\rho_{\cS}^{1/2}\Bigr)
 =P_{\cS}[L_\alpha,L_\beta]P_{\cS}.
 \label{smeq:skew-part}
\end{equation}
Multiplying Eq.~\eqref{smeq:skew-part} on the left and right by $\rho_{\cS}^{1/2}$ and dividing by $-2$ proves Eq.~(6) of the Main Text. In the eigenbasis of $\rho_{\cS}$, this reads elementwise
\begin{equation}
 (K_{\alpha\beta})_{jk}
 =-\frac{\sqrt{\mu_j\mu_k}}{2(\mu_j+\mu_k)}\bigl(P_{\cS}[L_\alpha,L_\beta]P_{\cS}\bigr)_{jk}
 \qquad(1\leq j,k\leq r).
 \label{smeq:yu-sld-elementwise}
\end{equation}
Since $-\sqrt{\mu_j\mu_k}/[2(\mu_j+\mu_k)]<0$ for all $1\leq j,k\leq r$, we have $K_{\alpha\beta}=0$ on $\cS$ if and only if $P_{\cS}[L_\alpha,L_\beta]P_{\cS}=0$. Combining this with Eq.~\eqref{smeq:residual-identity-exact} proves Eq.~(7) of the Main Text. For single-copy QFIM saturation, the projected commutator condition is necessary by Theorem~3 of Ref.~\cite{Yang2019} and sufficient at full rank, whereas for general rank-deficient models additional kernel conditions can be relevant \cite{ChenChenYuan2022,Conlon2025,YangImaiPezze2026,ImaiYangPezze2026}.
\end{proof}

\emph{Geometric interpretation via Uhlmann curvature.} The link between Uhlmann curvature and partial commutativity has a general geometric formulation at fixed rank \cite{MatsumotoParallel1997,Ge2026}. Here its connection to preparation follows directly in the comoving gauge. Taking the fixed-rank amplitude $w(\bm{\theta})=U_{\bm{\theta}}\sqrt{\rho}\vert_{\cS}:\cS\to\cH$ ($w^\dagger w=\rho_{\cS}$) \cite{Uhlmann1986,DittmannUhlmann1999,HouGuo2026} in the Hermitian-connection convention \cite{Carollo2018,Carollo2019}, the horizontal condition fixes the Uhlmann connection $A_\alpha^{\mathrm{U}}$ via
\begin{equation}
 \{\rho_{\cS},A_\alpha^{\mathrm{U}}\}
 =i\bigl(w^\dagger\partial_\alpha w-(\partial_\alpha w)^\dagger w\bigr)
 =2\sqrt{\rho}\,H_\alpha\sqrt{\rho}\big\vert_{\cS}.
 \label{smeq:uhlmann-conn}
\end{equation}
Comparing with Eq.~\eqref{smeq:yu-general-lyapunov} gives $A_\alpha^{\mathrm{U}}=Y(H_\alpha)$ identically. Because $A_\alpha^{\mathrm{U}}$ is independent of $\bm{\theta}$ in this gauge, the Uhlmann curvature two-form and its mean evaluate to
\begin{equation}
 \Omega_{\alpha\beta}=-i[A_\alpha^{\mathrm{U}},A_\beta^{\mathrm{U}}]=-i K_{\alpha\beta},
 \qquad
 \Tr(\rho\Omega_{\alpha\beta})=\frac{i}{4}\Tr(\rho[L_\alpha,L_\beta]),
 \label{smeq:uhlmann-curv-mean}
\end{equation}
where the second equality follows by taking the trace of Eq.~(6) of the Main Text (the opposite sign convention of Ref.~\cite{Ge2026} leaves its zero locus unchanged). Thus a probe can have vanishing mean curvature (weak commutativity, ensuring asymptotic collective attainability when $\Fmat\succ 0$) while retaining nonzero operator curvature $\Omega_{\alpha\beta}\neq 0$ and $\Delta_{\cP}(\rho)>0$.

\subsection{Microscopic origins, genericity, and rank-one classification}

Writing $(Y_n)_{jk}=\gamma_{jk}(P_n)_{jk}$ with spectral dressing weights $\gamma_{jk}\equiv 2\sqrt{\mu_j\mu_k}/(\mu_j+\mu_k)\in(0,1]$ ($1\leq j,k\leq r$) expands the commutator on $\cS$ as
\begin{equation}
 \bigl([Y_n,Y_k]\bigr)_{jl}
 =\sum_{a=1}^r\gamma_{ja}\gamma_{al}\Bigl[(P_n)_{ja}(P_k)_{al}-(P_k)_{ja}(P_n)_{al}\Bigr]
 \qquad(1\leq j,l\leq r).
 \label{smeq:transduction-commutator}
\end{equation}
Because $[P_n,P_k]=0$ on $\cH$, the unweighted sum over $a=1,\ldots,d$ vanishes identically. Equation~\eqref{smeq:transduction-commutator} identifies two microscopic mechanisms that generate noncommuting Yu operators from an originally commuting PVM.
\begin{enumerate}
 \item \emph{Spectral reweighting (possible at any rank $r\geq 2$).} Unequal positive eigenvalues produce $\gamma_{ja}<1$ whenever $\mu_j\neq\mu_a$, preventing cancellation between terms in the sum.
 \item \emph{Support compression (in rank-deficient states, $r<d$).} Even when $\rho_{\cS}$ has a flat spectrum ($\gamma_{ja}=1$ on $\cS$), truncating the sum at $r<d$ discards virtual transitions through $\ker\rho$, which can yield $[P_{\cS}P_n P_{\cS},\,P_{\cS}P_k P_{\cS}]\neq 0$.
\end{enumerate}

Coherence ($[\rho,P_n]\neq 0$), mixedness ($r\geq 2$), and a connected coherence graph ($\Fmat\succ 0$) do not always imply $\Delta_{\cP}(\rho)>0$. On $\mathbb{C}^3$ with $\cP=\{\dyad{n}\}_{n=1}^3$ and $\ket{a}=(\ket{1}+\ket{2})/\sqrt{2}$, consider the rank-two state
\begin{equation}
 \rho_{\mathrm{ex}}
 =\frac{1}{2}\dyad{a}+\frac{1}{2}\dyad{3}+\frac{1}{4}\bigl(\ketbra{a}{3}+\ketbra{3}{a}\bigr)
 =\begin{pmatrix}
  1/4 & 1/4 & 1/(4\sqrt{2})\\
  1/4 & 1/4 & 1/(4\sqrt{2})\\
  1/(4\sqrt{2}) & 1/(4\sqrt{2}) & 1/2
 \end{pmatrix},
 \label{smeq:rho0-counterexample}
\end{equation}
closely related to the rank-two qutrit model in Example~7 of Ref.~\cite{ImaiYangPezze2026}. This state has spectrum $(3/4,1/4,0)$, strictly nonzero off-diagonal entries across all pairs, and invertible QFIM $\Fmat(\rho_{\mathrm{ex}},\bm{H}_{\cP})=\diag(1,3/8)\succ 0$ in the basis $H_1=(P_1-P_2)/\sqrt{2}$, $H_2=(P_1+P_2-2P_3)/\sqrt{6}$. On $\cS=\operatorname{span}\{\ket{a},\ket{3}\}$, the compressed projectors obey $P_{\cS}P_1 P_{\cS}=P_{\cS}P_2 P_{\cS}=\frac{1}{2}\dyad{a}$ and $P_{\cS}P_3 P_{\cS}=P_{\cS}-\dyad{a}$. Consequently,
\begin{equation}
 Y_1=Y_2=\frac{1}{2}Y_Q,\qquad
 Y_3=P_{\cS}-Y_Q,\qquad
 Y_Q=\frac{1}{2}P_{\cS}+\frac{\sqrt{3}}{4}\bigl(\dyad{a}-\dyad{3}\bigr).
 \label{smeq:rho0-yu-explicit}
\end{equation}
All $Y_n$ commute, so $\Delta_{\cP}(\rho_{\mathrm{ex}})=0$ with $C_{\cP}=T_{\cP}=11/32$, attained with equal weights $w_1=w_2=1/2$ by
\begin{equation}
 |\psi_{1,2}\rangle=\frac{\sqrt{3}\pm 1}{2\sqrt{2}}\ket{a}+\frac{\sqrt{3}\mp 1}{2\sqrt{2}}\ket{3}.
 \label{smeq:rho0-opt-branches}
\end{equation}
Moreover, $\bm{V}=\diag(1/4,3/8)$ and $\Fmat/4=\diag(1/4,3/32)$, giving $\bm{G}=\bm{V}-\Fmat/4=\diag(0,9/32)$ of rank one, anticipating Proposition~\ref{smprop:path-classification} below.

\begin{proposition}[Generic strictness for arbitrary-rank PVMs]
\label{smprop:generic}
For any finite PVM $\cP=\{P_n\}_{n=1}^N$ with $N\geq 3$ nonzero outcomes, $\Delta_{\cP}(\rho)>0$ (and at least one pair of SLDs fails to commute) holds for almost every full-rank density operator $\rho$ with respect to Lebesgue measure on the affine space of trace-one Hermitian operators.
\end{proposition}

\begin{proof}
On the connected open real-analytic manifold $\mathcal{M}_+$ of full-rank states, the function $\Phi(\rho)\equiv\sum_{1\leq n<k\leq N}\norm{[Y_n(\rho),Y_k(\rho)]}_{\mathrm{HS}}^2$ (with $\norm{A}_{\mathrm{HS}}^2=\Tr(A^\dagger A)$) is real analytic because both $\rho\mapsto\sqrt{\rho}$ and the inverse Lyapunov map~\eqref{smeq:yu-general-lyapunov} are real analytic on $\mathcal{M}_+$. It therefore suffices to exhibit a single full-rank state with $\Phi(\rho)>0$.

Select unit vectors $\ket{e_n}\in\operatorname{ran}P_n$ ($n=1,2,3$), set $\cH_3=\operatorname{span}\{\ket{e_1},\ket{e_2},\ket{e_3}\}$ and $\ket{s_3}=(\ket{e_1}+\ket{e_2}+\ket{e_3})/\sqrt{3}$, and consider the full-rank qutrit state $\rho_v=\frac{1-v}{3}\id_3+v\dyad{s_3}$ ($0<v<1$) with eigenvalues $\mu_a=(1+2v)/3$ on $P_0\equiv\dyad{s_3}$ and $\mu_b=(1-v)/3$ on $P_\perp\equiv\id_3-P_0$. Its spectral dressing weight satisfies
\begin{equation}
 \gamma\equiv\frac{2\sqrt{\mu_a\mu_b}}{\mu_a+\mu_b}=\frac{2\sqrt{(1+2v)(1-v)}}{2+v},
 \qquad 1-\gamma^2=\frac{9v^2}{(2+v)^2}.
 \label{smeq:gamma-qutrit}
\end{equation}
On $\cH_3$, Eq.~\eqref{smeq:yu-general-lyapunov} gives the block expansion
\begin{equation}
 Y_n(\rho_v)=P_0 P_n P_0+P_\perp P_n P_\perp+\gamma\bigl(P_0 P_n P_\perp+P_\perp P_n P_0\bigr).
 \label{smeq:yn-qutrit-block}
\end{equation}
Using $P_1 P_2=0$ and $P_0+P_\perp=\id_3$, both off-diagonal blocks of $Y_1(\rho_v)Y_2(\rho_v)$ vanish. Its $(0,0)$ block is $(1-\gamma^2)P_0 P_1 P_0 P_2 P_0=\frac{1-\gamma^2}{9}P_0$ (symmetric in $1,2$), while its $(\perp,\perp)$ block is $-(1-\gamma^2)P_\perp P_1 P_0 P_2 P_\perp$. Setting $\ket{\tilde{n}}\equiv P_\perp\ket{e_n}$ ($\norm{\ket{\tilde{n}}}^2=2/3$, $\braket{\tilde{1}}{\tilde{2}}=-1/3$) gives
\begin{equation}
 \bigl[Y_1(\rho_v),\,Y_2(\rho_v)\bigr]
 =-\frac{1-\gamma^2}{3}\bigl(\ketbra{\tilde{1}}{\tilde{2}}-\ketbra{\tilde{2}}{\tilde{1}}\bigr)
 =-\frac{3v^2}{(2+v)^2}\bigl(\ketbra{\tilde{1}}{\tilde{2}}-\ketbra{\tilde{2}}{\tilde{1}}\bigr).
 \label{smeq:y1y2-comm-explicit}
\end{equation}
Since $\norm{\ketbra{\tilde{1}}{\tilde{2}}-\ketbra{\tilde{2}}{\tilde{1}}}_{\mathrm{HS}}^2=2(\norm{\ket{\tilde{1}}}^2\norm{\ket{\tilde{2}}}^2-\abs{\braket{\tilde{1}}{\tilde{2}}}^2)=2/3$, we obtain
\begin{equation}
 \norm{\bigl[Y_1(\rho_v),\,Y_2(\rho_v)\bigr]}_{\mathrm{HS}}^2=\frac{6v^4}{(2+v)^4}>0.
 \label{smeq:y1y2-norm-explicit}
\end{equation}
Taking $\rho=\rho_v$ ($d=3$) or $\rho=\frac{1}{2}\rho_v\oplus\frac{1}{2}\sigma$ with any full-rank state $\sigma$ on $\cH_3^\perp$ ($d>3$) gives $\Phi(\rho)>0$, since the sector projectors preserve $\cH_3$ and the common factor $1/2$ cancels from the Lyapunov equation on this block. Because the zero locus of a nonidentically vanishing real-analytic function on a connected manifold has Lebesgue measure zero, $\Delta_{\cP}(\rho)>0$ holds for almost every $\rho\in\mathcal{M}_+$.
\end{proof}

For rank-one phase sectors ($P_n=\dyad{n}$), this genericity result strengthens into an exact deterministic classification that fully accounts for Eq.~\eqref{smeq:rho0-counterexample} and certifies strict preparation incompatibility for every identifiable probe of rank at least three.

\begin{proposition}[Complete classification for connected rank-one phase sectors]
\label{smprop:path-classification}
Let $\cP=\{\dyad{n}\}_{n=1}^d$ be a rank-one PVM on $\mathbb{C}^d$ and suppose the coherence graph $\cG(\rho,\cP)$ is connected ($\Fmat\succ 0$). Then the following three conditions are equivalent,
\begin{enumerate}
 \item $\Delta_{\cP}(\rho)=0$;
 \item $\rho$ is pure ($r=1$), or $\rho$ has rank two ($r=2$) and its support $\cS$ admits an orthonormal basis of two vectors with disjoint path supports;
 \item the Yu-operator covariance matrix $\bm{G}=\bm{V}-\Fmat/4$ satisfies $\operatorname{rank}\bm{G}\leq 1$.
\end{enumerate}
In particular, every locally estimable rank-one interferometer probe of rank $r\geq 3$ satisfies $\Delta_{\cP}(\rho)>0$.
\end{proposition}

\begin{proof}
\emph{(1) $\Rightarrow$ (2).} Suppose $\Delta_{\cP}(\rho)=0$ and $r\geq 2$. By Theorem~2, all $\{Y_n\}_{n=1}^d$ commute on $\cS$ and therefore share an orthonormal common eigenbasis $\{\ket{u_i}\}_{i=1}^r$ on $\cS$. Because $\rho_{\cS}^{1/2}$ is invertible on $\cS$, the induced branches $|\psi_i\rangle=\rho_{\cS}^{1/2}\ket{u_i}/\sqrt{w_i}$ from Eq.~\eqref{smeq:hjw-frame} are $r$ linearly independent unit vectors. Set $z_{ni}\equiv\langle n|\psi_i\rangle$, $q_{in}\equiv\abs{z_{ni}}^2$, and $s_{ij}\equiv\langle\psi_i|\psi_j\rangle$. By Eq.~\eqref{smeq:eigen-saturate-check}, $Y_n\ket{u_i}=q_{in}\ket{u_i}$. Taking the $(i,j)$ matrix element of $\frac{1}{2}(\rho Y_n+Y_n\rho)=\sqrt{\rho}\dyad{n}\sqrt{\rho}$ in $\{\ket{u_i}\}$ and dividing by $\sqrt{w_i w_j}$ yields
\begin{equation}
 z_{ni}^* z_{nj}=\frac{q_{in}+q_{jn}}{2}\,s_{ij}
 \qquad(n=1,\ldots,d,\ 1\leq i,j\leq r).
 \label{smeq:path-overlap}
\end{equation}
If $s_{ij}=0$, then $z_{ni}^* z_{nj}=0$ for every $n$, so $|\psi_i\rangle$ and $|\psi_j\rangle$ occupy disjoint path sets. If $s_{ij}\neq 0$, then $z_{ni}=0\iff z_{nj}=0$, so $|\psi_i\rangle$ and $|\psi_j\rangle$ occupy identical path sets. Partitioning branches by their path support would block-diagonalize $\rho$ across disjoint path sets, while any unoccupied path would be an isolated vertex; connectivity of $\cG(\rho,\cP)$ therefore forces $z_{ni}\neq 0$ for all $n,i$ and $s_{ij}\neq 0$ for all $i,j$.

Choose branch phases so that $z_{1i}>0$ for all $i=1,\ldots,r$. Evaluating Eq.~\eqref{smeq:path-overlap} at $n=1$ shows $s_{ij}>0$ for all $i,j$. For every remaining path $n$, Eq.~\eqref{smeq:path-overlap} then forces $z_{ni}^*z_{nj}>0$, so all entries in row $n$ share a common phase $\phi_n$, namely $z_{ni}={\rm exp}(i\phi_n)\abs{z_{ni}}$. Setting $x_{ni}\equiv\ln\abs{z_{ni}}\in\mathbb{R}$, taking magnitudes in Eq.~\eqref{smeq:path-overlap}, and dividing both sides by $\abs{z_{ni}}\abs{z_{nj}}s_{ij}$ yields
\begin{equation}
 \cosh(x_{ni}-x_{nj})=\frac{1}{s_{ij}},
 \label{smeq:path-distances}
\end{equation}
so the real-line distance $\abs{x_{ni}-x_{nj}}$ is independent of the path index $n$. Because $|\psi_1\rangle$ and $|\psi_2\rangle$ are linearly independent, $s_{12}<1$ and thus $x_{11}\neq x_{12}$. On the real line, mapping two distinct points $(x_{11},x_{12})$ isometrically to $(x_{n1},x_{n2})$ determines a unique translation and optional reflection, which fixes all remaining points $x_{ni}$ by their distances to $x_{n1}$ and $x_{n2}$. Consequently, there exist $b_n\in\mathbb{R}$ and signs $\epsilon_n\in\{+1,-1\}$ such that $x_{ni}=b_n+\epsilon_n x_{1i}$ for all $n,i$. Defining the two vectors with disjoint path supports
\begin{equation}
 \ket{v_+}\equiv\sum_{n:\,\epsilon_n=+1}e^{b_n+i\phi_n}\ket{n},
 \qquad
 \ket{v_-}\equiv\sum_{n:\,\epsilon_n=-1}e^{b_n+i\phi_n}\ket{n},
 \label{smeq:disjoint-vpm}
\end{equation}
every ensemble branch takes the two-term form
\begin{equation}
 |\psi_i\rangle=e^{x_{1i}}\ket{v_+}+e^{-x_{1i}}\ket{v_-}.
 \label{smeq:branch-two-term}
\end{equation}
Linear independence of $\{|\psi_i\rangle\}_{i=1}^r$ forces $r=2$ and requires both path groups to be nonempty; normalizing $\ket{v_+}$ and $\ket{v_-}$ produces the stated orthonormal basis of $\cS$.

\emph{(2) $\Rightarrow$ (3).} If $\rho$ is pure, $\overline{Y}_\alpha=0$ and $\bm{G}=\bm{0}$. If $\cS$ is spanned by two normalized vectors $\ket{\hat{v}_+},\ket{\hat{v}_-}$ with disjoint path supports, every compressed projector $P_{\cS}\dyad{n}P_{\cS}$ is proportional either to $Q\equiv\dyad{\hat{v}_+}$ or to $P_{\cS}-Q=\dyad{\hat{v}_-}$. By linearity of the Yu map and $Y(P_{\cS})=P_{\cS}$, every centered simplex Yu operator $\overline{Y}_\alpha$ is a real scalar multiple of $Y(Q)-\Tr(\rho Q)P_{\cS}$, giving $\operatorname{rank}\bm{G}\leq 1$.

\emph{(3) $\Rightarrow$ (1).} Because $\rho_{\cS}\succ 0$, the symmetrized inner product $\langle A,B\rangle_\rho\equiv\frac{1}{2}\Tr(\rho\{A,B\})$ is strictly positive definite on $\mathrm{Herm}(\cS)$. Since $\bm{G}$ is the Gram matrix of $\{\overline{Y}_\alpha\}_{\alpha=1}^m$ in this inner product, $\operatorname{rank}\bm{G}\leq 1$ implies that all $\overline{Y}_\alpha$ lie in a one-dimensional real subspace and hence commute pairwise, yielding $\Delta_{\cP}(\rho)=0$ by Theorem~2.
\end{proof}

For a disconnected coherence graph with rank-one sectors, Lemma~\ref{smlem:direct-sum} applies Proposition~\ref{smprop:path-classification} independently to each occupied connected component (with single-vertex components contributing zero). Notice that Eq.~\eqref{smeq:path-overlap} relies on $P_n=\dyad{n}$ being rank one, explaining why the opposite-compatibility full-rank construction in Sec.~\ref{sec:s7}.2 requires degenerate phase sectors.

\section{Quantitative Bounds and Extremal Geometry}
\label{sec:s4}

Theorem~2 determines when $\Delta_{\cP}(\rho)$ vanishes, while practical diagnostics also require quantitative bounds that avoid ensemble optimization. This section proves the two-sided bounds in Eq.~(8) of the Main Text via commutator norms and the canonical square-root ensemble, computes the exact gap of complex equiangular tight frame (ETF) subspace states, and characterizes when the universal ceiling $(N-1)/(4N)$ can be saturated.

\subsection{Optimization-free two-sided bounds}

Introduce the summed Wigner-Yanase skew information relative to $\cP$ \cite{WignerYanase1963},
\begin{equation}
 I_{\cP}(\rho)\equiv\sum_{n=1}^N I_{\mathrm{WY}}(\rho,P_n)
 =1-\sum_{n=1}^N\Tr\bigl(\sqrt{\rho}\,P_n\sqrt{\rho}\,P_n\bigr)
 =\sum_{n=1}^N\sum_{1\leq j<k\leq d}\qty(\sqrt{\mu_j}-\sqrt{\mu_k})^2\abs{(P_n)_{jk}}^2.
 \label{smeq:wy-sum-def}
\end{equation}
By Eqs.~\eqref{smeq:qfi-single-spectral} and \eqref{smeq:trace-contraction-proof}, the trace quantity $T_{\cP}(\rho)$ has the spectral expansion
\begin{equation}
 T_{\cP}(\rho)=\sum_{n=1}^N\sum_{j<k:\,\mu_j+\mu_k>0}\frac{(\mu_j-\mu_k)^2}{\mu_j+\mu_k}\abs{(P_n)_{jk}}^2.
 \label{smeq:tp-spectral}
\end{equation}
Comparing Eqs.~\eqref{smeq:wy-sum-def} and \eqref{smeq:tp-spectral} term by term establishes $0\leq I_{\cP}(\rho)\leq T_{\cP}(\rho)\leq C_{\cP}(\rho)\leq L(\bm{p})\leq 1-1/N$, with the purely support-internal difference
\begin{equation}
 T_{\cP}(\rho)-I_{\cP}(\rho)
 =\sum_{n=1}^N\sum_{1\leq j<k\leq r}\frac{2\sqrt{\mu_j\mu_k}\qty(\sqrt{\mu_j}-\sqrt{\mu_k})^2}{\mu_j+\mu_k}\abs{(P_n)_{jk}}^2\geq 0.
 \label{smeq:tp-minus-ip}
\end{equation}
In addition, the block off-diagonal Hilbert-Schmidt weight $\cW_{\cP}(\rho)\equiv\sum_{n\neq k}\norm{P_n\rho P_k}_{\mathrm{HS}}^2$ (one-fourth of the summed sub-QFI over $\{P_n\}$ \cite{Cerezo2021}) satisfies $\sum_n\norm{[\rho,P_n]}_{\mathrm{HS}}^2=2\cW_{\cP}(\rho)$ and therefore admits the spectral form
\begin{equation}
 \cW_{\cP}(\rho)=\sum_{n=1}^N\sum_{1\leq j<k\leq d}(\mu_j-\mu_k)^2\abs{(P_n)_{jk}}^2\leq T_{\cP}(\rho),
 \label{smeq:wp-spectral}
\end{equation}
where the inequality follows term by term from $0<\mu_j+\mu_k\leq 1$. On the other hand, expanding $\Tr(\rho^2)$ across sector blocks and using $\Tr[(P_n\rho P_n)^2]\leq[\Tr(P_n\rho P_n)]^2=p_n^2$ yields
\begin{equation}
 \cW_{\cP}(\rho)=\Tr(\rho^2)-\sum_{n=1}^N\Tr\bigl[(P_n\rho P_n)^2\bigr]
 \geq\Tr(\rho^2)-\sum_{n=1}^N p_n^2
 =L(\bm{p})-\bigl[1-\Tr(\rho^2)\bigr].
 \label{smeq:purity-ceiling-step}
\end{equation}
Combining Eqs.~\eqref{smeq:wp-spectral} and \eqref{smeq:purity-ceiling-step} with $C_{\cP}(\rho)\leq L(\bm{p})$ produces the purity ceiling $\Delta_{\cP}(\rho)=C_{\cP}(\rho)-T_{\cP}(\rho)\leq 1-\Tr(\rho^2)$.

Next, define the real, symmetric, entrywise nonnegative $N\times N$ \emph{square-root overlap matrix}
\begin{equation}
 K_{nk}^{\mathrm{sq}}\equiv\Tr\bigl(\sqrt{\rho}\,P_n\sqrt{\rho}\,P_k\bigr)
 =\norm{P_k\sqrt{\rho}\,P_n}_{\mathrm{HS}}^2\geq 0,
 \qquad\sum_{k=1}^N K_{nk}^{\mathrm{sq}}=p_n,
 \qquad\sum_{n=1}^N K_{nn}^{\mathrm{sq}}=1-I_{\cP}(\rho).
 \label{smeq:ksq-def}
\end{equation}
For each active sector $p_n>0$, normalizing row $n$ defines the coarse-grained square-root sector distribution $q_k^{(n)}\equiv K_{nk}^{\mathrm{sq}}/p_n$. Averaging its linear entropy defines the directly computable \emph{square-root ensemble upper bound}
\begin{equation}
 U_{\mathrm{sq}}(\rho)
 \equiv\sum_{n:\,p_n>0}p_n L\bigl(\bm{q}^{(n)}\bigr)
 =1-\sum_{n:\,p_n>0}\frac{1}{p_n}\sum_{k=1}^N\bigl(K_{nk}^{\mathrm{sq}}\bigr)^2.
 \label{smeq:usq-def}
\end{equation}

\begin{proposition}[Two-sided quantitative bounds]
\label{smprop:bounds}
With $\mu_{\min}^+\equiv\min_{1\leq j\leq r}\mu_j>0$ and the commutator certificate
\begin{equation}
 B_{\cP}(\rho)\equiv\frac{\mu_{\min}^+}{4}\sum_{1\leq n<k\leq N}\norm{[Y_n,Y_k]}_{\mathrm{HS}}^2,
 \label{smeq:comm-cert-def}
\end{equation}
every state with $L(\bm{p})>0$ obeys
\begin{equation}
\begin{aligned}
 B_{\cP}(\rho)\leq\Delta_{\cP}(\rho)
 &\leq U_{\mathrm{sq}}(\rho)-T_{\cP}(\rho)
 \leq I_{\cP}(\rho)\qty[1-\frac{I_{\cP}(\rho)}{L(\bm{p})}]-\bigl[T_{\cP}(\rho)-I_{\cP}(\rho)\bigr]\\
 &\leq T_{\cP}(\rho)\qty[1-\frac{T_{\cP}(\rho)}{L(\bm{p})}]
 \leq\frac{L(\bm{p})}{4}\leq\frac{N-1}{4N},
\end{aligned}
\label{smeq:full-sandwich}
\end{equation}
while $\Delta_{\cP}(\rho)=B_{\cP}(\rho)=0$ whenever $L(\bm{p})=0$. For every state, $B_{\cP}(\rho)>0\iff\Delta_{\cP}(\rho)>0$ (while $\Delta_{\cP}$ is continuous across rank boundaries, as proved in Sec.~\ref{sec:s4}.3, $B_{\cP}$ can jump at rank changes because $\mu_{\min}^+$ jumps).
\end{proposition}

\begin{proof}
\emph{Step 1. Lower bound.} Commutator norms also quantify obstructions to approximate joint diagonalization \cite{GlashoffBronstein2013}; here we establish a bound valid for arbitrary overcomplete support frames. Let $\{\ket{u_i}\}$ be any support frame realizing $\rho$, set $E_{in}\equiv Y_n-q_n(\psi_i)P_{\cS}$, and write $\ket{e_i(P_n)}\equiv E_{in}\ket{u_i}$. Because $[Y_n,Y_k]\ket{u_i}=[E_{in},E_{ik}]\ket{u_i}=E_{in}\ket{e_i(P_k)}-E_{ik}\ket{e_i(P_n)}$, the squared-norm inequality $\norm{a-b}^2\leq 2\norm{a}^2+2\norm{b}^2$ yields
\begin{equation}
 \sum_{1\leq n<k\leq N}\norm{[Y_n,Y_k]\ket{u_i}}^2
 \leq 2\sum_{n\neq k}\norm{E_{in}\ket{e_i(P_k)}}^2
 \leq 2\sum_{k=1}^N\sum_{n=1}^N\mel{e_i(P_k)}{E_{in}^2}{e_i(P_k)}.
 \label{smeq:residual-pair-sum}
\end{equation}
Since $0\preceq Y_n\preceq P_{\cS}$, each sector Yu operator obeys $Y_n^2\preceq Y_n$. Together with $\sum_{n=1}^N Y_n=P_{\cS}$, $q_n(\psi_i)\geq 0$, and $\sum_{n=1}^N q_n^2(\psi_i)\leq 1$, this gives
\begin{equation}
 \sum_{n=1}^N E_{in}^2
 =\sum_{n=1}^N Y_n^2-2\sum_{n=1}^N q_n(\psi_i)Y_n+\sum_{n=1}^N q_n^2(\psi_i)P_{\cS}
 \preceq\sum_{n=1}^N Y_n+P_{\cS}=2P_{\cS}.
 \label{smeq:Ein-sq-bound}
\end{equation}
Substituting Eq.~\eqref{smeq:Ein-sq-bound} into Eq.~\eqref{smeq:residual-pair-sum} gives $\sum_{n<k}\norm{[Y_n,Y_k]\ket{u_i}}^2\leq 4\sum_{k=1}^N\norm{\ket{e_i(P_k)}}^2$. Summing over $i$ via $\sum_i\dyad{u_i}=P_{\cS}$ and applying $\rho_{\cS}\succeq\mu_{\min}^+ P_{\cS}$ in Eq.~\eqref{smeq:residual-identity-exact} yields
\begin{equation}
 \sum_{1\leq n<k\leq N}\norm{[Y_n,Y_k]}_{\mathrm{HS}}^2
 \leq 4\sum_{i,k}\norm{\ket{e_i(P_k)}}^2
 \leq\frac{4}{\mu_{\min}^+}\sum_{i,k}\mel{e_i(P_k)}{\rho_{\cS}}{e_i(P_k)}
 =\frac{\delta F_{\cE}}{\mu_{\min}^+}.
 \label{smeq:comm-lower-final}
\end{equation}
Minimizing Eq.~\eqref{smeq:comm-lower-final} over $\cE$ establishes $B_{\cP}(\rho)\leq\Delta_{\cP}(\rho)$.

\emph{Step 2. Square-root ensemble upper bound.} Choose an orthonormal basis $\{\ket{n,l}\}$ for each sector $\operatorname{ran}P_n$ ($P_n=\sum_l\dyad{n,l}$), and form the square-root ensemble $\cE_{\mathrm{sq}}=\{w_{nl},|\psi_{nl}\rangle\}$ over active pairs with $w_{nl}=\mel{n,l}{\rho}{n,l}>0$ and $|\psi_{nl}\rangle=\sqrt{\rho}\ket{n,l}/\sqrt{w_{nl}}$. Then $\sum_{n,l}w_{nl}|\psi_{nl}\rangle\langle\psi_{nl}|=\sqrt{\rho}(\sum_{n,l}\dyad{n,l})\sqrt{\rho}=\rho$, so $\cE_{\mathrm{sq}}$ is a valid pure decomposition. Coarse-graining over $l$ within each active sector $n$ ($p_n=\sum_l w_{nl}>0$) averages the branch distributions to
\begin{equation}
 \frac{1}{p_n}\sum_l w_{nl}\,q_k(\psi_{nl})
 =\frac{1}{p_n}\sum_l\mel{n,l}{\sqrt{\rho}\,P_k\sqrt{\rho}}{n,l}
 =\frac{K_{nk}^{\mathrm{sq}}}{p_n}=q_k^{(n)}.
 \label{smeq:coarse-grain-sq}
\end{equation}
Concavity of $L(\bm{q})=1-\norm{\bm{q}}^2$ therefore yields
\begin{equation}
 C_{\cP}(\rho)\leq\sum_{n,l}w_{nl}L\bigl(\bm{q}(\psi_{nl})\bigr)
 \leq\sum_{n:\,p_n>0}p_n L\bigl(\bm{q}^{(n)}\bigr)=U_{\mathrm{sq}}(\rho).
 \label{smeq:c-leq-usq}
\end{equation}

\emph{Step 3. Cauchy-Schwarz relaxation.} Draw an active sector index $n$ with probability $p_n>0$, and define two $\mathbb{R}^N$-valued random vectors $\bm{X}\equiv\bm{e}_n$ (the $n$th standard basis vector) and $\bm{Z}\equiv\bm{q}^{(n)}$. By Eq.~\eqref{smeq:ksq-def}, both share mean $\mathbb{E}[\bm{X}]=\mathbb{E}[\bm{Z}]=\bm{p}$, and their second moments evaluate to
\begin{equation}
\begin{aligned}
 \mathbb{E}\bigl[\norm{\bm{X}-\bm{p}}^2\bigr]
 &=\sum_{n:\,p_n>0}p_n\bigl(1-2p_n+\norm{\bm{p}}^2\bigr)=1-\norm{\bm{p}}^2=L(\bm{p}),\\
 \mathbb{E}\bigl[\norm{\bm{Z}-\bm{p}}^2\bigr]
 &=\sum_{n:\,p_n>0}p_n\norm{\bm{q}^{(n)}}^2-\norm{\bm{p}}^2
 =\bigl[1-U_{\mathrm{sq}}(\rho)\bigr]-\bigl[1-L(\bm{p})\bigr]=L(\bm{p})-U_{\mathrm{sq}}(\rho),\\
 \mathbb{E}\bigl[(\bm{Z}-\bm{p})\cdot(\bm{X}-\bm{p})\bigr]
 &=\sum_{n:\,p_n>0}p_n q_n^{(n)}-\norm{\bm{p}}^2
 =\sum_{n=1}^N K_{nn}^{\mathrm{sq}}-\bigl[1-L(\bm{p})\bigr]=L(\bm{p})-I_{\cP}(\rho).
\end{aligned}
\label{smeq:xz-moments}
\end{equation}
Applying the Cauchy-Schwarz inequality $\bigl(\mathbb{E}[(\bm{Z}-\bm{p})\cdot(\bm{X}-\bm{p})]\bigr)^2\leq\mathbb{E}[\norm{\bm{X}-\bm{p}}^2]\,\mathbb{E}[\norm{\bm{Z}-\bm{p}}^2]$ for $L(\bm{p})>0$ gives
\begin{equation}
 C_{\cP}(\rho)\leq U_{\mathrm{sq}}(\rho)
 \leq 2I_{\cP}(\rho)-\frac{I_{\cP}^2(\rho)}{L(\bm{p})}
 \leq 2T_{\cP}(\rho)-\frac{T_{\cP}^2(\rho)}{L(\bm{p})},
 \label{smeq:c-parabolic-bound}
\end{equation}
where the last step uses monotonicity of $x\mapsto 2x-x^2/L(\bm{p})$ on $[0,L(\bm{p})]$ together with $I_{\cP}\leq T_{\cP}\leq L(\bm{p})$. Subtracting $T_{\cP}(\rho)$ and applying $\max_{x\in[0,L]}x(1-x/L)=L/4\leq(N-1)/(4N)$ proves Eq.~\eqref{smeq:full-sandwich}.
\end{proof}

Substituting $B_{\cP}(\rho)\leq\Delta_{\cP}(\rho)$ into Theorem~1 of the Main Text gives an optimization-free lower bound on the multiparameter risk reduction whenever $\cG(\rho,\cP)$ is connected and $\bm{W}\succ 0$,
\begin{equation}
 c_0^{(\nu)}(\bm{W})-c_{\mathrm{record}}(\cE,\bm{W})
 \geq\frac{4\lambda_{\min}(\bm{W})B_{\cP}(\rho)}{\alpha_{\max}\bigl[\alpha_{\max}+4B_{\cP}(\rho)\bigr]}.
 \label{smeq:optfree-mse}
\end{equation}

\subsection{Complex ETF subspace states}

Complex ETFs provide an analytically solvable family showing when support compression saturates the universal ceiling $(N-1)/(4N)$ in Eq.~\eqref{smeq:full-sandwich}.

Suppose $\{\ket{\zeta_n}\}_{n=1}^N\subset\mathbb{C}^r$ ($1<r<N$, $\norm{\ket{\zeta_n}}=1$) forms an $(N,r)$ complex ETF obeying the tight-frame and equiangularity conditions
\begin{equation}
 \sum_{n=1}^N\dyad{\zeta_n}=\frac{N}{r}\id_r,
 \qquad
 \abs{\braket{\zeta_n}{\zeta_k}}^2=a_{\mathrm{ETF}}\equiv\frac{N-r}{r(N-1)}\quad(n\neq k).
 \label{smeq:etf-def}
\end{equation}
Selecting one unit vector $\ket{e_n}\in\operatorname{ran}P_n$ per sector, let $\cH_N\equiv\operatorname{span}\{\ket{e_1},\ldots,\ket{e_N}\}$ and define the isometry $V\equiv\sum_{n=1}^N\sqrt{r/N}\,\ket{e_n}\bra{\zeta_n}$ ($V^\dagger V=\id_r$), the rank-$r$ projector $Q\equiv VV^\dagger$ inside $\cH_N$, and the flat subspace probe $\rho=Q/r$. On $\cH_N$, the matrix elements of $Q$ obey
\begin{equation}
 Q_{nn}=\frac{r}{N},\qquad
 p_n=\frac{1}{N},\qquad
 \abs{Q_{nk}}^2=\frac{r^2}{N^2}a_{\mathrm{ETF}}=\frac{r(N-r)}{N^2(N-1)}\quad(n\neq k).
 \label{smeq:etf-Q-elems}
\end{equation}
Because $\rho_{\cS}=Q/r$ has a flat spectrum, only support-to-kernel transitions contribute in Eq.~\eqref{smeq:fraw-def}, giving
\begin{equation}
 F^{\mathrm{raw}}_{nk}
 =\frac{4}{r}\operatorname{Re}\Tr\bigl[Q P_n(\id-Q)P_k\bigr]
 =\frac{4}{r}\bigl(\delta_{nk}Q_{nn}-\abs{Q_{nk}}^2\bigr).
 \label{smeq:etf-fraw}
\end{equation}
Projecting Eq.~\eqref{smeq:etf-fraw} onto $\bm{1}^\perp$ via Eq.~\eqref{smeq:xi-identities} yields
\begin{equation}
 \Fmat(\rho,\bm{H}_{\cP})=\frac{4(N-r)}{N(N-1)}\id_{N-1},
 \qquad T_{\cP}\qty(\frac{Q}{r})=1-\frac{r}{N}.
 \label{smeq:etf-qfim}
\end{equation}
Moreover, flat support implies $L_\alpha=2i[Q H_\alpha(\id-Q)-(\id-Q)H_\alpha Q]$, so the mean SLD commutator vanishes identically,
\begin{equation}
 \Tr(\rho[L_\alpha,L_\beta])
 =-\frac{4}{r}\Tr\bigl[Q H_\alpha(\id-Q)H_\beta-Q H_\beta(\id-Q)H_\alpha\bigr]
 =-\frac{4}{r}\Tr\bigl(Q[H_\alpha,H_\beta]\bigr)+\frac{4}{r}\Tr\bigl([Q H_\alpha Q,\,Q H_\beta Q]\bigr)
 =0.
 \label{smeq:etf-weak-comm}
\end{equation}
By Lemma~\ref{smlem:weak-comm-attain}, weak commutativity gives the asymptotic locally unbiased collective risk
\begin{equation}
 c_{\mathrm{coll}}\qty(\frac{Q}{r},\id_{N-1})=\Tr(\Fmat^{-1})=\frac{N(N-1)^2}{4(N-r)}.
 \label{smeq:etf-ccoll}
\end{equation}

To evaluate $C_{\cP}(Q/r)$, write any pure state in $\operatorname{supp}\rho=\operatorname{ran}Q$ as $\ket{\psi_x}=V\ket{x}$ ($\norm{\ket{x}}=1$). Its sector populations are
\begin{equation}
 q_n(\psi_x)=\frac{r}{N}\abs{\braket{\zeta_n}{x}}^2=\frac{1}{N}+\frac{r}{N}\Tr(\tilde{\Pi}_n\tilde{\Pi}_x),
 \label{smeq:etf-qn}
\end{equation}
where $\tilde{\Pi}_n\equiv\dyad{\zeta_n}-\frac{1}{r}\id_r$ and $\tilde{\Pi}_x\equiv\dyad{x}-\frac{1}{r}\id_r$ are traceless Hermitian operators on $\mathbb{C}^r$ satisfying $\sum_{n=1}^N\tilde{\Pi}_n=0$. Define the linear synthesis map $\mathcal{T}:\mathbb{R}^N\to\mathrm{Herm}_0(\mathbb{C}^r)$ by $\mathcal{T}(\bm{v})\equiv\sum_{n=1}^N v_n\tilde{\Pi}_n$, with Hilbert-Schmidt adjoint $[\mathcal{T}^\dagger(A)]_n=\Tr(\tilde{\Pi}_n A)$. Its Gram matrix $\Gamma\equiv\mathcal{T}^\dagger\mathcal{T}$ has entries
\begin{equation}
 \Gamma_{nk}=\Tr(\tilde{\Pi}_n\tilde{\Pi}_k)
 =\delta_{nk}(1-a_{\mathrm{ETF}})+\qty(a_{\mathrm{ETF}}-\frac{1}{r}).
 \label{smeq:etf-gram}
\end{equation}
Because $\Gamma$ has eigenvalue $0$ along $\bm{1}$ and uniform eigenvalue $1-a_{\mathrm{ETF}}=\frac{N(r-1)}{r(N-1)}$ on $\bm{1}^\perp$, the nonzero eigenvalues of $\mathcal{T}\mathcal{T}^\dagger$ coincide with those of $\mathcal{T}^\dagger\mathcal{T}=\Gamma$. Hence
\begin{equation}
 \sum_{n=1}^N\bigl[\Tr(\tilde{\Pi}_n\tilde{\Pi}_x)\bigr]^2
 =\norm{\mathcal{T}^\dagger(\tilde{\Pi}_x)}^2
 =\bigl\langle\tilde{\Pi}_x,\,\mathcal{T}\mathcal{T}^\dagger(\tilde{\Pi}_x)\bigr\rangle_{\mathrm{HS}}
 \leq\lambda_{\max}(\Gamma)\Tr(\tilde{\Pi}_x^2)
 =(1-a_{\mathrm{ETF}})\qty(1-\frac{1}{r})
 =\frac{N(r-1)^2}{r^2(N-1)}.
 \label{smeq:etf-frame-bound}
\end{equation}
Summing $q_n^2(\psi_x)$ via Eqs.~\eqref{smeq:etf-qn} and \eqref{smeq:etf-frame-bound} yields the collision bound \cite{Rastegin2023}
\begin{equation}
 \sum_{n=1}^N q_n^2(\psi_x)
 =\frac{1}{N}+\frac{r^2}{N^2}\sum_{n=1}^N\bigl[\Tr(\tilde{\Pi}_n\tilde{\Pi}_x)\bigr]^2
 \leq\frac{1}{N}+\frac{(r-1)^2}{N(N-1)}\equiv\Lambda_{N,r}.
 \label{smeq:etf-general-collision}
\end{equation}
Choosing $\ket{x}=\ket{\zeta_k}$ ($k=1,\ldots,N$) sets $\tilde{\Pi}_x=\tilde{\Pi}_k$, saturating Eq.~\eqref{smeq:etf-general-collision} for every member of the ETF ensemble $\cE_{\mathrm{ETF}}=\{1/N,\,\ket{\psi_k}=V\ket{\zeta_k}\}$ while reconstructing $\frac{1}{N}\sum_{k=1}^N\dyad{\psi_k}=Q/r=\rho$. Hence $C_{\cP}(Q/r)=1-\Lambda_{N,r}$, proving
\begin{equation}
\begin{aligned}
 T_{\cP}\qty(\frac{Q}{r})&=1-\frac{r}{N},\qquad
 C_{\cP}\qty(\frac{Q}{r})=1-\frac{1}{N}-\frac{(r-1)^2}{N(N-1)},\\
 \Delta_{\cP}\qty(\frac{Q}{r})&=\frac{(r-1)(N-r)}{N(N-1)}
 =\frac{N-1}{4N}-\frac{\bigl(r-\frac{N+1}{2}\bigr)^2}{N(N-1)}.
\end{aligned}
\label{smeq:etf-general-gap}
\end{equation}
Setting $r=(N+1)/2$ saturates the universal ceiling $(N-1)/(4N)$ whenever an $(N,(N+1)/2)$ complex ETF exists. Explicit infinite odd families arise for all $N=2^k-1$ ($k\geq 2$) via complements of binary Singer difference sets and for all prime powers $N\equiv 3\pmod{4}$ via complements of Paley difference sets over finite fields \cite{Xia2005,Renes2007}. Furthermore, each member $\ket{\psi_k}\in\cE_{\mathrm{ETF}}$ has sector populations $q_{n|k}=\frac{1}{N}+\beta(\delta_{nk}-\frac{1}{N})$ with $\beta=(r-1)/(N-1)$. Its branch-mean vector is $\bm{h}_k=\beta\Xi\bm{e}_k$, giving classical covariance $\bm{J}_{\cE_{\mathrm{ETF}}}=\frac{\beta^2}{N}\Xi\Xi^{\mathsf T}=\frac{\beta^2}{N}\id_{N-1}$. Subtracting from $\bm{V}=\frac{1}{N}\id_{N-1}$ in Eq.~\eqref{smeq:matrix-residual} yields
\begin{equation}
 \Fmat_{\cE_{\mathrm{ETF}}}=\frac{4(1-\beta^2)}{N}\id_{N-1},
 \qquad \beta=\frac{r-1}{N-1}.
 \label{smeq:etf-recorded-qfim}
\end{equation}

As an application of Eq.~\eqref{smeq:etf-general-gap} and Lemma~\ref{smlem:direct-sum}, embed the $(3,2)$ ETF projector state $\rho_*=\frac{1}{2}(\id_3-\dyad{s_3})$ ($T_{\cP}(\rho_*)=I_{\cP}(\rho_*)=1/3$, $C_{\cP}(\rho_*)=1/2$) into the disconnected four-path state $\rho=\frac{1}{2}\rho_*\oplus\frac{1}{2}\dyad{4}$. Here $L(\bm{p})=2/3$ and $I_{\cP}(\rho)=T_{\cP}(\rho)=1/6$, yielding
\begin{equation}
 C_{\cP}(\rho)=U_{\mathrm{sq}}(\rho)=\frac{1}{4}
 <\frac{7}{24}=2I_{\cP}(\rho)-\frac{I_{\cP}^2(\rho)}{L(\bm{p})}.
 \label{smeq:usq-strict-tighter}
\end{equation}
Thus $U_{\mathrm{sq}}$ can be strictly tighter than the parabolic relaxation in Proposition~\ref{smprop:bounds} for $N\geq 4$.

\subsection{Rank-one saturation and even-\texorpdfstring{$N$}{N} impossibility}

For rank-one PVMs, the ETF construction above is both sufficient and necessary to saturate $(N-1)/(4N)$.

\begin{proposition}[Rank-one saturation characterization and even-$N$ impossibility]
\label{smprop:etf-necessity}
For a rank-one PVM $\cP=\{\dyad{n}\}_{n=1}^N$ ($N\geq 3$) on $\mathbb{C}^N$, a state $\rho$ satisfies $\Delta_{\cP}(\rho)=(N-1)/(4N)$ if and only if $\rho=Q/r$ is the normalized Gram projector of an $(N,r)$ complex ETF with $r=(N+1)/2$. Consequently, for every even $N\geq 4$,
\begin{equation}
 \max_{\rho\in\mathcal{D}(\mathbb{C}^N)}\Delta_{\cP}(\rho)<\frac{N-1}{4N}
 \label{smeq:even-strict-impossibility}
\end{equation}
strictly for rank-one PVMs (the argument does not settle saturation for higher-rank sectors).
\end{proposition}

\begin{proof}
Sufficiency follows from Eq.~\eqref{smeq:etf-general-gap}. For necessity, assume $\Delta_{\cP}(\rho)=(N-1)/(4N)$, which forces equality throughout the upper-bound chain starting from $\Delta_{\cP}(\rho)$ in Eq.~\eqref{smeq:full-sandwich} (no equality in the lower bound $B_{\cP}$ is required).

\emph{Step 1. Cauchy-Schwarz saturation fixes all coarse-grained square-root distributions.} Equality in the upper-bound chain of Eq.~\eqref{smeq:full-sandwich} forces $L(\bm{p})=(N-1)/N$ (so $p_n=1/N$ for all $n$), $T_{\cP}(\rho)=I_{\cP}(\rho)=L(\bm{p})/2=(N-1)/(2N)$, and equality in the Cauchy-Schwarz step~\eqref{smeq:c-parabolic-bound}. Equality in Cauchy-Schwarz gives $\bm{Z}-\bm{p}=\kappa_0(\bm{X}-\bm{p})$ almost surely with $\kappa_0=[L(\bm{p})-I_{\cP}(\rho)]/L(\bm{p})=1/2$, fixing every distribution $q_k^{(n)}=N\abs{\mel{k}{\sqrt{\rho}}{n}}^2$ to
\begin{equation}
 q_k^{(n)}=\frac{1}{N}+\frac{1}{2}\qty(\delta_{kn}-\frac{1}{N})=
 \begin{cases}
  \dfrac{N+1}{2N},&k=n,\\[6pt]
  \dfrac{1}{2N},&k\neq n.
 \end{cases}
 \label{smeq:sat-qkn}
\end{equation}

\emph{Step 2. Vanishing Wigner-Yanase difference forces a flat support spectrum.} In Eq.~\eqref{smeq:tp-minus-ip}, $T_{\cP}(\rho)-I_{\cP}(\rho)=0$ forces $(\mu_j-\mu_k)\abs{\braket{\phi_j}{n}}^2\abs{\braket{\phi_k}{n}}^2=0$ for all $1\leq j<k\leq r$ and all $n$. Setting $\ket{v_n}\equiv P_{\cS}\ket{n}$ ($\norm{\ket{v_n}}^2\geq\mel{n}{\rho}{n}=1/N>0$), each $\ket{v_n}$ must lie wholly inside a single eigenspace of $\rho_{\cS}$. Since Eq.~\eqref{smeq:sat-qkn} gives $\abs{\mel{v_k}{\rho_{\cS}^{1/2}}{v_n}}^2=\abs{\mel{k}{\sqrt{\rho}}{n}}^2=1/(2N^2)>0$ for every $k\neq n$, no two vectors $\ket{v_n},\ket{v_k}$ can belong to distinct eigenspaces. Hence all $\{\ket{v_n}\}_{n=1}^N$ lie in one eigenspace of $\rho_{\cS}$. Because $\sum_{n=1}^N\dyad{v_n}=P_{\cS}$ spans $\cS$, $\rho_{\cS}$ is flat, giving $\rho=Q/r$ with $Q=P_{\cS}$ and $\sqrt{\rho}=Q/\sqrt{r}$.

\emph{Step 3. Flat-spectrum matching fixes the rank and ETF geometry.} Substituting $\sqrt{\rho}=Q/\sqrt{r}$ into Eq.~\eqref{smeq:sat-qkn} gives
\begin{equation}
 Q_{nn}^2=\frac{r(N+1)}{2N^2},
 \qquad
 \abs{Q_{kn}}^2=\frac{r}{2N^2}\quad(k\neq n).
 \label{smeq:sat-Q-match}
\end{equation}
Matching with $p_n=\mel{n}{Q/r}{n}=1/N$, which implies $Q_{nn}=r/N$, yields $(r/N)^2=r(N+1)/(2N^2)$ and fixes
\begin{equation}
 r=\frac{N+1}{2},\qquad Q_{nn}=\frac{N+1}{2N},\qquad \abs{Q_{kn}}^2=\frac{N+1}{4N^2}\quad(k\neq n).
 \label{smeq:sat-r-etf}
\end{equation}
Thus the vectors $\ket{\zeta_n}\equiv\sqrt{N/r}\,Q\ket{n}$ in $\operatorname{ran}Q$ satisfy Eq.~\eqref{smeq:etf-def} with $r=(N+1)/2$, forming an $(N,(N+1)/2)$ complex ETF. Since $r=\operatorname{rank}\rho$ must be an integer, no state attains $(N-1)/(4N)$ when $N$ is even.

\emph{Step 4. Cross-rank continuity implies strict inequality for all even $N\geq 4$.} We show that the convex roof $\hat{h}(\rho)\equiv\min_{\cE}\sum_i w_i h(\psi_i)$ of any continuous phase-invariant real function $h$ on the unit sphere of $\cH$ (in particular $h(\psi)=L(\bm{q}(\psi))$ for $C_{\cP}$ and $h(\psi)=\Var_\psi(H_\alpha)$ for each summand of $T_{\cP}$) is continuous across the entire compact state space $\mathcal{D}(\cH)$, including rank-changing boundaries \cite{Uhlmann2010}.
\begin{itemize}
 \item \emph{Lower semicontinuity.} For any sequence $\rho_\ell\to\rho$, extract a subsequence attaining $\liminf_{\ell\to\infty}\hat{h}(\rho_\ell)$. By Carath\'eodory's theorem, each $\rho_\ell$ of rank $r_\ell\leq d$ admits an optimal decomposition of at most $r_\ell^2+1\leq K\equiv d^2+1$ terms (padding with zero-weight terms if needed). Passing to a further convergent subsequence in the compact product of the probability simplex and unit spheres (discarding terms whose limit weights vanish) yields a valid decomposition of $\rho$, proving $\liminf_{\ell\to\infty}\hat{h}(\rho_\ell)\geq\hat{h}(\rho)$.
 \item \emph{Upper semicontinuity.} Choose an optimal rank-one support frame $\{\ket{u_i}\}_{i=1}^{K_0}$ with $K_0\leq K$ nonzero elements ($\sum_{i=1}^{K_0}\dyad{u_i}=P_{\cS}$, $w_i=\mel{u_i}{\rho}{u_i}>0$) realizing $\hat{h}(\rho)$, and complete it on $\ker\rho$ with an orthonormal basis $\{\ket{z_a}\}$. Applying $\rho_\ell^{1/2}$ ($\rho_\ell\to\rho$) generates a valid decomposition of $\rho_\ell$. By continuity of the positive matrix square root, the support weights converge to $w_i^{(\ell)}=\mel{u_i}{\rho_\ell}{u_i}\to w_i>0$ with $|\psi_i^{(\ell)}\rangle=\rho_\ell^{1/2}\ket{u_i}/\sqrt{w_i^{(\ell)}}\to|\psi_i\rangle$, while the kernel weights satisfy $\tilde{w}_a^{(\ell)}=\mel{z_a}{\rho_\ell}{z_a}\to 0$. Because $\abs{h}\leq M_h$ is bounded, the kernel contribution vanishes as $\ell\to\infty$, giving $\limsup_{\ell\to\infty}\hat{h}(\rho_\ell)\leq\hat{h}(\rho)$.
\end{itemize}
Hence $C_{\cP}$, $T_{\cP}$, and $\Delta_{\cP}=C_{\cP}-T_{\cP}$ are continuous on the compact set $\mathcal{D}(\cH)$, so $\Delta_{\cP}$ attains its global maximum on $\mathcal{D}(\cH)$, which must lie strictly below $(N-1)/(4N)$ for every even $N\geq 4$.
\end{proof}

\section{Symmetric and Difference-Set Interferometers}
\label{sec:s5}

This section solves two analytically tractable families of multimode interferometers supporting the high-dimensional scaling laws in the Main Text and the benchmarks in Secs.~\ref{sec:s6} and \ref{sec:s7}. We first introduce the Fourier phase-mask preparation channel and collective limit of $d$-dimensional permutation-symmetric probes. We next derive their exact unrecorded single-copy precision limit for both unweighted and arbitrary positive-definite costs, proving Eq.~(9) of the Main Text. Finally, we establish the unified partial-erasure law, finite relative gain under sparse label retention, the universal lower bound $\eta_{\mathrm{guar}}(\rho_*^{(d)})\geq 1/2$, and prime-$N$ Fourier difference-set interferometers (Table~\ref{tab:seven-port}).

\subsection{Fourier phase-mask channel and collective limit}

Consider the $d$-dimensional permutation-symmetric probe
\begin{equation}
 \rho_v=\frac{1-v}{d}\id_d+v\dyad{s_d},
 \qquad d\geq 3,\quad -\frac{1}{d-1}\leq v\leq 1,\quad \ket{s_d}=\frac{1}{\sqrt{d}}\sum_{n=1}^d\ket{n},
 \label{smeq:rhov-def}
\end{equation}
under the rank-one path PVM $\cP=\{\dyad{n}\}_{n=1}^d$. Define the primitive root of unity $\omega_d\equiv{\rm exp}(2\pi i/d)$, the clock unitary $Z\equiv\sum_{n=1}^d\omega_d^{n-1}\dyad{n}$, and the discrete Fourier basis
\begin{equation}
 \ket{f_k}\equiv Z^k\ket{s_d}=\frac{1}{\sqrt{d}}\sum_{n=1}^d\omega_d^{k(n-1)}\ket{n}
 \qquad(k=0,\ldots,d-1).
 \label{smeq:fourier-basis}
\end{equation}
Across the full physical domain $-1/(d-1)\leq v\leq 1$, the probabilities
\begin{equation}
 w_0=\frac{1+(d-1)v}{d}\geq 0,
 \qquad
 w_k=\frac{1-v}{d}\geq 0\quad(k=1,\ldots,d-1)
 \label{smeq:fourier-weights}
\end{equation}
sum to unity. Applying $Z^k$ with probability $w_k$ defines the random-unitary CPTP channel
\begin{equation}
 \Phi_v(X)\equiv\sum_{k=0}^{d-1}w_k Z^k X Z^{-k}.
 \label{smeq:fourier-channel}
\end{equation}
For any off-diagonal matrix unit $\ketbra{n}{l}$ ($n\neq l$), the root-of-unity sum $\sum_{k=1}^{d-1}\omega_d^{k(n-l)}=-1$ gives
\begin{equation}
 \Phi_v\bigl(\ketbra{n}{l}\bigr)
 =\qty(w_0+\frac{1-v}{d}\sum_{k=1}^{d-1}\omega_d^{k(n-l)})\ketbra{n}{l}
 =\bigl(w_0-w_1\bigr)\ketbra{n}{l}
 =v\ketbra{n}{l},
 \label{smeq:fourier-channel-action}
\end{equation}
while diagonal elements $\dyad{n}$ remain unchanged. Acting on $\dyad{s_d}$ therefore prepares $\Phi_v(\dyad{s_d})=\sum_{k=0}^{d-1}w_k\dyad{f_k}=\rho_v$ for both positive and negative $v$, with the mask index $k$ serving as a classical preparation record.

With simplex generators $H_\alpha=\sum_{n=1}^d\xi_{\alpha n}\dyad{n}$ ($\alpha=1,\ldots,m=d-1$), the vectors $\ket{s_d}$ and $\ket{e_\alpha}\equiv\sqrt{d}\,H_\alpha\ket{s_d}=\sum_{n=1}^d\xi_{\alpha n}\ket{n}$ form an orthonormal eigenbasis of $\rho_v$ with eigenvalues
\begin{equation}
 \mu_a=\frac{1+(d-1)v}{d}\quad(\text{on }\ket{s_d}),
 \qquad
 \mu_b=\frac{1-v}{d}\quad(\text{of multiplicity }d-1\text{ on }\ket{s_d}^\perp).
 \label{smeq:rhov-eigs}
\end{equation}
Differentiating $\rho_v(\bm{\theta})=U_{\bm{\theta}}\rho_v U_{\bm{\theta}}^\dagger$ at $\bm{\theta}=\bm{0}$ gives
\begin{equation}
 \partial_{\theta_\alpha}\rho_v(\bm{\theta})\big\vert_{\bm{0}}
 =-i[H_\alpha,\rho_v]
 =-\frac{iv}{\sqrt{d}}\bigl(\ketbra{e_\alpha}{s_d}-\ketbra{s_d}{e_\alpha}\bigr).
 \label{smeq:rhov-deriv}
\end{equation}
Solving the SLD equation for $v\neq 0$ yields the canonical SLDs and isotropic QFIM, agreeing with the white-noise model of Ref.~\cite{Yao2014} on the positive branch $v>0$ after transforming to simplex coordinates and extending directly to negative $v$,
\begin{equation}
 L_\alpha=i\kappa\bigl(\ketbra{s_d}{e_\alpha}-\ketbra{e_\alpha}{s_d}\bigr),\qquad
 \kappa=\frac{2v\sqrt{d}}{2+(d-2)v},\qquad
 \Fmat(\rho_v,\bm{H}_{\cP})=\alpha_d(v)\id_{d-1},\qquad
 \alpha_d(v)\equiv\frac{4v^2}{2+(d-2)v}.
 \label{smeq:d-sld-qfim}
\end{equation}
For $\alpha\neq\beta$, the commutator evaluates to
\begin{equation}
 [L_\alpha,L_\beta]=\kappa^2\bigl(\ketbra{e_\alpha}{e_\beta}-\ketbra{e_\beta}{e_\alpha}\bigr)\neq 0,
 \qquad \Tr(\rho_v[L_\alpha,L_\beta])=0.
 \label{smeq:rhov-sld-comm}
\end{equation}
At the pure endpoint $v=1$, these full-space SLDs still fail to commute, yet $P_{\cS}[L_\alpha,L_\beta]P_{\cS}=0$ because $P_{\cS}=\dyad{s_d}$ is orthogonal to $\ket{e_\alpha}$, consistent with Theorem~2 of the Main Text. By Lemma~\ref{smlem:weak-comm-attain}, weak commutativity establishes the asymptotic locally unbiased collective risk for any $\bm{W}\succ 0$,
\begin{equation}
 c_{\mathrm{coll}}(\rho_v,\bm{W})
 =\Tr(\bm{W}\Fmat^{-1})
 =\frac{\bigl[2+(d-2)v\bigr]\Tr\bm{W}}{4v^2}
 =\frac{(\mu_a+\mu_b)\Tr\bm{W}}{g_v},
 \qquad g_v\equiv\frac{4v^2}{d},
 \label{smeq:ccoll-d}
\end{equation}
valid on $-1/(d-1)\leq v\leq 1$ with $v\neq 0$. At $v=0$, $\rho_0=\id_d/d$ is phase insensitive and unidentifiable, so no finite-risk locally unbiased estimator exists for all relative phases.

\subsection{Exact single-copy precision for general costs}

Refining POVM outcomes into rank-one elements cannot decrease the CFIM by conditional averaging of scores under coarse graining (replacing sums by integrals for continuous POVMs via rank-one refinement relative to the trace measure). For any $v\neq 0$, write a refined single-copy POVM $\cM$ as $M_x=\gamma_x\dyad{m_x}$ ($\gamma_x>0$, $\norm{\ket{m_x}}=1$, $\sum_x\gamma_x\dyad{m_x}=\id_d$) and expand each unit vector in the eigenbasis of $\rho_v$,
\begin{equation}
 \ket{m_x}=a_x\ket{s_d}+\sum_{\alpha=1}^{d-1}b_{\alpha x}\ket{e_\alpha},
 \qquad t_x\equiv\abs{a_x}^2\in[0,1],
 \qquad \sum_{\alpha=1}^{d-1}\abs{b_{\alpha x}}^2=1-t_x.
 \label{smeq:povm-expand}
\end{equation}
Taking the trace and the $\ket{s_d}$ expectation of $\sum_x\gamma_x\dyad{m_x}=\id_d$ enforces
\begin{equation}
 \sum_x\gamma_x=d,
 \qquad \sum_x\gamma_x t_x=1.
 \label{smeq:povm-complete-constraints}
\end{equation}
Evaluating the outcome probabilities and first derivatives via Eq.~\eqref{smeq:rhov-deriv} gives
\begin{equation}
 p_x(\bm{0})=\gamma_x(\mu_b+v t_x),
 \qquad
 \partial_{\theta_\alpha}p_x(\bm{0})=-\frac{2v}{\sqrt{d}}\gamma_x\operatorname{Im}(a_x^* b_{\alpha x}).
 \label{smeq:povm-prob-deriv}
\end{equation}

\emph{Step 1. Exact unweighted single-copy risk and ancilla-free multiport realization.} Because $[\operatorname{Im}(a_x^* b_{\alpha x})]^2\leq\abs{a_x}^2\abs{b_{\alpha x}}^2$, summing over $\alpha=1,\ldots,d-1$ gives
\begin{equation}
 \sum_{\alpha=1}^{d-1}\bigl(\partial_{\theta_\alpha}p_x(\bm{0})\bigr)^2
 \leq\frac{4v^2}{d}\gamma_x^2 t_x(1-t_x).
 \label{smeq:deriv-sq-sum}
\end{equation}
Dividing by $p_x(\bm{0})$ and summing over active outcomes yields
\begin{equation}
 \Tr\Fmat_{\mathrm{cl}}(\cM)
 =\sum_{x:\,p_x>0}\frac{\sum_{\alpha=1}^{d-1}(\partial_{\theta_\alpha}p_x)^2}{p_x}
 \leq\frac{4v^2}{d}\sum_x\gamma_x\,g(t_x),
 \qquad g(t)\equiv\frac{t(1-t)}{\mu_b+v t}.
 \label{smeq:tr-fcl-g}
\end{equation}
At the rank-deficient endpoints, $g$ extends continuously as a nonnegative upper bound, namely $g(t)=(d-1)t$ at $v=-1/(d-1)$ and $1-t$ at $v=1$, while zero-probability outcomes contribute zero pointwise score information. Using $\mu_b+v=\mu_a$ and setting $u\equiv\mu_b+v t$, partial-fraction decomposition expresses $g(t)$ for $v\neq 0$ as
\begin{equation}
 g(t)=\frac{(u-\mu_b)(\mu_a-u)}{v^2 u}
 =\frac{1}{v^2}\qty[-(\mu_b+vt)+(\mu_a+\mu_b)-\frac{\mu_a\mu_b}{\mu_b+vt}],
 \label{smeq:g-partial-frac}
\end{equation}
whose second derivative is
\begin{equation}
 g''(t)=-\frac{2\mu_a\mu_b}{(\mu_b+vt)^3}\leq 0
 \qquad(0<t<1).
 \label{smeq:g-second-deriv}
\end{equation}
Thus $g(t)$ is concave on $[0,1]$. Applying Jensen's inequality with probability weights $\tilde{\gamma}_x=\gamma_x/d$ (which satisfy $\sum_x\tilde{\gamma}_x t_x=1/d$ by Eq.~\eqref{smeq:povm-complete-constraints}) and $\mu_b+v/d=1/d$ yields the single-copy trace bound
\begin{equation}
 \Tr\Fmat_{\mathrm{cl}}(\cM)\leq 4v^2\,g\qty(\frac{1}{d})=\frac{4v^2(d-1)}{d}.
 \label{smeq:fcl-trace-bound-d}
\end{equation}
For $\nu$-round adaptive single-copy protocols, zero-mean conditional scores imply additivity $\Fmat_{\mathrm{cl}}^{(\nu)}=\sum_{\ell=1}^\nu\mathbb{E}[\Fmat_{\mathrm{cl}}(\cM_\ell|x_{<\ell})]$, so $\Tr\Fmat_{\mathrm{cl}}^{(\nu)}\leq 4\nu v^2(d-1)/d$. By the classical Cram\'er-Rao and Cauchy-Schwarz inequalities,
\begin{equation}
 \nu\Tr\Bigl[\bigl(\Fmat_{\mathrm{cl}}^{(\nu)}\bigr)^{-1}\Bigr]
 \geq\frac{\nu(d-1)^2}{\Tr\Fmat_{\mathrm{cl}}^{(\nu)}}
 \geq\frac{d(d-1)}{4v^2}.
 \label{smeq:adaptive-sep-lower}
\end{equation}

This lower bound is saturated for all $v\neq 0$ without ancillas by the $d$-outcome orthonormal projective measurement $\{\dyad{m_n}\}_{n=1}^d$ generated by the multiport unitary
\begin{equation}
 U_d\equiv -i\id_d+(1+i)\dyad{s_d},\qquad
 \ket{m_n}\equiv U_d\ket{n}=\frac{1+i}{\sqrt{d}}\ket{s_d}-i\ket{n}\qquad(n=1,\ldots,d).
 \label{smeq:native-d-proj}
\end{equation}
Measuring in $\{\ket{m_n}\}$ applies the adjoint multiport unitary $U_d^\dagger=i\id_d+(1-i)\dyad{s_d}$ immediately before path detection $\{\dyad{n}\}_{n=1}^d$. Because $U_d^\dagger\ket{s_d}=\ket{s_d}$ while $U_d^\dagger\ket{e_\alpha}=i\ket{e_\alpha}$ (a $\pi/2$ phase shift on $\ket{s_d}^\perp$), the transformed derivative becomes real in the eigenbasis,
\begin{equation}
 U_d^\dagger\bigl(\partial_{\theta_\alpha}\rho_v(\bm{\theta})\big\vert_{\bm{0}}\bigr)U_d
 =\frac{v}{\sqrt{d}}\bigl(\ketbra{e_\alpha}{s_d}+\ketbra{s_d}{e_\alpha}\bigr).
 \label{smeq:ud-rotated-deriv}
\end{equation}
Evaluating diagonal elements in the path basis yields
\begin{equation}
 p_n(\bm{0})=\frac{1}{d}>0,
 \qquad
 \partial_{\theta_\alpha}p_n(\bm{0})=\frac{2v}{d}\xi_{\alpha n},
 \qquad
 \bigl[\Fmat_{\mathrm{cl}}\bigr]_{\alpha\beta}=\frac{4v^2}{d}\sum_{n=1}^d\xi_{\alpha n}\xi_{\beta n}=\frac{4v^2}{d}\delta_{\alpha\beta}.
 \label{smeq:ud-cfim-eval}
\end{equation}
Pairing this measurement with the local score estimator of Sec.~\ref{sec:s2}.2 attains Eq.~\eqref{smeq:adaptive-sep-lower} at every sample size $\nu\geq 1$, proving Eq.~(9) of the Main Text,
\begin{equation}
 c_{\mathrm{sep}}(\rho_v)=\frac{d(d-1)}{4v^2},\qquad
 \mathcal{R}(v,d)\equiv\frac{c_{\mathrm{sep}}(\rho_v)}{c_{\mathrm{coll}}(\rho_v)}=\frac{d}{2+(d-2)v}.
 \label{smeq:c-sep-d}
\end{equation}
Although $\mathcal{R}$ is undefined at $v=0$, its continuous limit is $d/2$. At fixed $v\in(0,1)$, $\mathcal{R}\to 1/v$; along $v=\kappa_v/d$ ($\kappa_v>-1$, $\kappa_v\neq 0$), $\mathcal{R}\sim d/(2+\kappa_v)$ grows linearly with $d$; and at the negative endpoint $v=-1/(d-1)$, $\mathcal{R}=d-1=m$ saturates the random-switching bound obtained by uniformly measuring $m$ orthogonal SLD eigenbases (see Ref.~\cite{Das2025} for full-rank comparisons). For this isotropic $m=d-1$ family, the Gill-Massar single-copy bound $c_{\mathrm{GM}}=(\Tr\Fmat^{-1/2})^2/(d-1)$ \cite{GillMassar2000} collapses to $c_{\mathrm{coll}}(\rho_v)$. Equation~\eqref{smeq:c-sep-d} strictly tightens it for every mixed $v\neq 0$, for example giving $c_{\mathrm{sep}}/c_{\mathrm{coll}}=2(d+1)/(d+4)>1$ for the single-copy marginal of an optimal $1\to 2$ universal quantum cloner at $v_{\mathrm{U}}=(d+2)/[2(d+1)]$ \cite{YaoCloner2014}.

\emph{Step 2. Exact arbitrary-weight single-copy precision across the full symmetric family.} We now extend Eq.~\eqref{smeq:c-sep-d} to any positive-definite cost matrix $\bm{W}\succ 0$ across all $v\neq 0$. Choose the simplex basis $\{\bm{\xi}_\alpha\}$ to diagonalize $\bm{W}=\diag(w_1,\ldots,w_m)$ ($w_j>0$). For any rank-one effect $M_x=\gamma_x\dyad{m_x}$ expanded as in Eq.~\eqref{smeq:povm-expand}, define nonnegative weights $A_x\equiv\gamma_x\abs{a_x}^2$ and $B_x\equiv\gamma_x(1-\abs{a_x}^2)$, together with the real vector $\bm{u}_x\in\mathbb{R}^m$ whose entries are
\begin{equation}
 u_{xj}\equiv
 \begin{cases}
  \dfrac{\operatorname{Im}(a_x^* b_{jx})}{\abs{a_x}\sqrt{1-\abs{a_x}^2}},&A_x B_x>0,\\[6pt]
  0,&A_x B_x=0.
 \end{cases}
 \label{smeq:weighted-ux-def}
\end{equation}
By construction $\norm{\bm{u}_x}\leq 1$, while POVM completeness $\sum_x\gamma_x\dyad{m_x}=\id_d$ implies
\begin{equation}
 \sum_x A_x=1,
 \qquad
 \sum_x B_x u_{xj}^2\leq\sum_x\gamma_x\abs{b_{jx}}^2=1\quad(j=1,\ldots,m).
 \label{smeq:weighted-povm-constraints}
\end{equation}
Using $\mu_b+v t_x=\mu_a t_x+\mu_b(1-t_x)$ in Eq.~\eqref{smeq:povm-prob-deriv} expresses the CFIM as
\begin{equation}
 \Fmat_{\mathrm{cl}}(\cM)
 =g_v\sum_{x:\,p_x>0}\frac{A_x B_x}{\mu_a A_x+\mu_b B_x}\,\bm{u}_x\bm{u}_x^{\mathsf T}.
 \label{smeq:weighted-cfim-form}
\end{equation}
Define $f(A,B)\equiv AB/(\mu_a A+\mu_b B)$ on $\mathbb{R}_{\geq 0}^2$, extended continuously by $0$ when $A=0$ or $B=0$. Because $f$ takes the harmonic-mean form $1/(\mu_b/A+\mu_a/B)$ on the positive quadrant, it is concave, positively homogeneous of degree one, and nondecreasing in each argument, hence superadditive,
\begin{equation}
 f(A_1+A_2,B_1+B_2)\geq f(A_1,B_1)+f(A_2,B_2).
 \label{smeq:f-superadd}
\end{equation}
Setting $z_j\equiv\sum_x A_x u_{xj}^2\geq 0$ (which obeys $\sum_{j=1}^m z_j\leq\sum_x A_x=1$) and using Eq.~\eqref{smeq:weighted-povm-constraints} gives, for each diagonal entry,
\begin{equation}
 \bigl[\Fmat_{\mathrm{cl}}(\cM)\bigr]_{jj}
 =g_v\sum_x f\bigl(A_x u_{xj}^2,\,B_x u_{xj}^2\bigr)
 \leq g_v\,f\Bigl(\sum_x A_x u_{xj}^2,\,\sum_x B_x u_{xj}^2\Bigr)
 \leq g_v\frac{z_j}{\mu_a z_j+\mu_b}.
 \label{smeq:weighted-diag-bound}
\end{equation}
By the same concavity across $\nu$ adaptive rounds, $\mathbb{E}[\Fmat_{\mathrm{cl}}^{(\nu)}/\nu]_{jj}\leq g_v z_j/(\mu_a z_j+\mu_b)$ for some $z_j\geq 0$ summing to at most $1$. Using $[(\Fmat_{\mathrm{cl}}^{(\nu)})^{-1}]_{jj}\geq 1/[\Fmat_{\mathrm{cl}}^{(\nu)}]_{jj}$ and Cauchy-Schwarz yields
\begin{equation}
 \nu\Tr\Bigl[\bm{W}\bigl(\Fmat_{\mathrm{cl}}^{(\nu)}\bigr)^{-1}\Bigr]
 \geq\frac{1}{g_v}\sum_{j=1}^m w_j\qty(\mu_a+\frac{\mu_b}{z_j})
 \geq\frac{\mu_a\Tr\bm{W}+\mu_b(\Tr\sqrt{\bm{W}})^2}{g_v}.
 \label{smeq:weighted-sym-lower}
\end{equation}
Equality is attained at every sample size by the $2m$-outcome rank-one POVM with unnormalized vectors
\begin{equation}
 \ket{m_{j,\pm}}=\frac{\sqrt{z_j}\ket{s_d}\pm i\ket{e_j}}{\sqrt{2}},
 \qquad z_j=\frac{\sqrt{w_j}}{\sum_{k=1}^m\sqrt{w_k}}
 \qquad(j=1,\ldots,m).
 \label{smeq:weighted-opt-povm}
\end{equation}
Direct summation confirms completeness,
\begin{equation}
 \sum_{j=1}^m\bigl(\dyad{m_{j,+}}+\dyad{m_{j,-}}\bigr)
 =\sum_{j=1}^m z_j\dyad{s_d}+\sum_{j=1}^m\dyad{e_j}
 =\id_d,
 \label{smeq:weighted-povm-check}
\end{equation}
and direct evaluation gives diagonal CFIM $[\Fmat_{\mathrm{cl}}]_{jj}=g_v z_j/(\mu_a z_j+\mu_b)$, saturating Eq.~\eqref{smeq:weighted-sym-lower}. Comparing with Eq.~\eqref{smeq:ccoll-d} establishes
\begin{equation}
 c_{\mathrm{sep}}(\rho_v,\bm{W})
 =\frac{\mu_a\Tr\bm{W}+\mu_b\bigl(\Tr\sqrt{\bm{W}}\bigr)^2}{g_v},
 \qquad
 \frac{c_{\mathrm{sep}}(\rho_v,\bm{W})}{c_{\mathrm{coll}}(\rho_v,\bm{W})}
 =\frac{\mu_a+\mu_b K_{\bm{W}}}{\mu_a+\mu_b},
 \qquad K_{\bm{W}}\equiv\frac{\bigl(\Tr\sqrt{\bm{W}}\bigr)^2}{\Tr\bm{W}}\in[1,d-1].
 \label{smeq:rhov-weighted-exact}
\end{equation}
For $\bm{W}=\id_{d-1}$, $K_{\bm{W}}=d-1$ recovers Eq.~\eqref{smeq:c-sep-d}. At the negative endpoint $v=-1/(d-1)$ ($\mu_a=0$, $\mu_b=1/(d-1)$), Eq.~\eqref{smeq:rhov-weighted-exact} reduces to $c_{\mathrm{sep}}(\rho_*^{(d)},\bm{W})/c_{\mathrm{coll}}(\rho_*^{(d)},\bm{W})=K_{\bm{W}}\leq d-1$.

\emph{Step 3. Negative-endpoint geometry and nonmaximality for $d\geq 5$.} At $v=-1/(d-1)$, the probe becomes the rank-$(d-1)$ flat projector $\rho_*^{(d)}\equiv Q_d/(d-1)$ with $Q_d=\id_d-\dyad{s_d}$, $\alpha_d\equiv\alpha_d(-1/(d-1))=4/[d(d-1)]$, and $T_{\cP}(\rho_*^{(d)})=1/d$ (cf.\ Ref.~\cite{KiukasMcNultyPellonpaa2022}). Since $\{\sqrt{d/(d-1)}\,Q_d\ket{n}\}_{n=1}^d$ forms a $(d,d-1)$ complex ETF, Eq.~\eqref{smeq:etf-general-gap} (via Rastegin's collision bound \cite{Rastegin2023}) gives
\begin{equation}
 C_{\cP}\bigl(\rho_*^{(d)}\bigr)=\frac{2d-3}{d(d-1)},\qquad
 \Delta_{\cP}\bigl(\rho_*^{(d)}\bigr)=\frac{d-2}{d(d-1)}.
 \label{smeq:rhod-gap}
\end{equation}
At $d=3$, $\rho_*^{(3)}=\rho_*$ uniquely maximizes $\Delta_{\cP}$ up to diagonal unitaries (Sec.~\ref{sec:s6}.2). For $d\geq 5$, embedding $\rho_*$ on three paths with zero population on the remaining $d-3$ paths, $\widetilde{\rho}_*=\rho_*\oplus 0_{d-3}$, yields $\Delta_{\cP}(\widetilde{\rho}_*)=1/6$ by Lemma~\ref{smlem:direct-sum}. Comparing the two values gives
\begin{equation}
 \frac{1}{6}-\frac{d-2}{d(d-1)}=\frac{(d-3)(d-4)}{6d(d-1)}>0
 \qquad(d\geq 5),
 \label{smeq:endpoint-nonmax}
\end{equation}
proving that $\rho_*^{(d)}$ is not globally optimal for $\Delta_{\cP}$ over $\mathcal{D}(\mathbb{C}^d)$ whenever $d\geq 5$. Note that $\widetilde{\rho}_*$ is unidentifiable on all $d$ paths, and at $d=4$ both states yield $1/6$, leaving global optimality at $d=4$ open. Furthermore, at $\rho_*^{(d)}$, Eq.~\eqref{smeq:fcl-trace-bound-d} gives $\Tr\Fmat_{\mathrm{cl}}\leq\alpha_d$, while measuring the SLD eigenbasis along any unit $\bm{u}\in\mathbb{R}^{d-1}$ attains $\bm{u}^{\mathsf T}\Fmat_{\mathrm{cl}}\bm{u}=\alpha_d$. Positivity and the trace bound then force $\Fmat_{\mathrm{cl}}=\alpha_d\bm{u}\bm{u}^{\mathsf T}$. Randomizing over directions (and mixing with a trivial measurement for smaller traces) therefore realizes every real symmetric matrix $\Fmat_{\mathrm{cl},0}\succeq 0$ obeying $\Tr\Fmat_{\mathrm{cl},0}\leq\alpha_d$.

\subsection{Partial erasure, sparse records, and difference-set interferometers}

\emph{Unified partial-erasure law.} Consider independent heralded partial record erasure with survival probability $\eta\in[0,1]$, where the erasure flag is revealed before readout selection and is independent of both the branch label and the unknown phases $\bm{\theta}$. Fix a locally identifiable probe $\rho$ at cost $\bm{W}=\id_{N-1}$. For a given pure decomposition $\cE$, let $c_{\mathrm{sep},\eta}^{\mathrm{opt}}(\rho;\cE)$ denote the infimum of the scaled single-copy risk when both the retained-branch conditional readout and the erased-branch single-copy readout are optimized (taking the closure of the attainable erased-branch CFIM set, which is independent of $\cE$). For $\eta>0$, the combined CFIM is at least $\eta\Fmat\succ 0$ under optimal retained readout, so $c_{\mathrm{sep},\eta}^{\mathrm{opt}}(\rho;\cE)$ is continuous in $\Fmat_{\cE}$ on the compact set $\fF_{\mathrm{record}}(\rho,\cP)$ (Sec.~\ref{sec:s1}.3); at $\eta=0$ it is independent of $\cE$. Compactness therefore guarantees attainment of both $\min_{\cE}$ and $\max_{\cE}$. Setting $c_{\mathrm{sep},\eta}^{\mathrm{opt}}(\rho)\equiv\min_{\cE}c_{\mathrm{sep},\eta}^{\mathrm{opt}}(\rho;\cE)$ and adopting $\inf\varnothing=+\infty$, we define the optimal and universal record-retention thresholds by
\begin{equation}
\begin{aligned}
 \eta_{\mathrm{best}}(\rho)&\equiv\inf\Bigl\{\eta\in[0,1]:\ \min_{\cE}c_{\mathrm{sep},\eta}^{\mathrm{opt}}(\rho;\cE)<c_{\mathrm{coll}}(\rho)\Bigr\},\\
 \eta_{\mathrm{guar}}(\rho)&\equiv\inf\Bigl\{\eta\in[0,1]:\ \max_{\cE}c_{\mathrm{sep},\eta}^{\mathrm{opt}}(\rho;\cE)<c_{\mathrm{coll}}(\rho)\Bigr\}.
\end{aligned}
\label{smeq:eta-thresholds-def}
\end{equation}

For the permutation-symmetric probe $\rho_v$, any pure decomposition $\cE$ and conditional single-copy readout satisfy $\Tr\Fmat_{\mathrm{cl}}^{\mathrm{retained}}\leq 4L(\bm{p})=4(d-1)/d$ and $\Tr\Fmat_{\mathrm{cl}}^{\mathrm{erased}}\leq 4v^2(d-1)/d$ [Eq.~\eqref{smeq:fcl-trace-bound-d}], so the combined CFIM obeys
\begin{equation}
 \Tr\Fmat_{\mathrm{cl}}^{(\eta)}
 =\eta\Tr\Fmat_{\mathrm{cl}}^{\mathrm{retained}}+(1-\eta)\Tr\Fmat_{\mathrm{cl}}^{\mathrm{erased}}
 \leq\frac{4(d-1)}{d}\bigl[v^2+\eta(1-v^2)\bigr].
 \label{smeq:erasure-trace-bound}
\end{equation}
Applying the Cauchy-Schwarz inequality yields the lower bound
\begin{equation}
 c_{\mathrm{sep},\eta}^{\mathrm{opt}}(\rho_v)
 \geq\frac{(d-1)^2}{\Tr\Fmat_{\mathrm{cl}}^{(\eta)}}
 \geq\frac{d(d-1)}{4\bigl[v^2+\eta(1-v^2)\bigr]}.
 \label{smeq:erasure-cs-lower}
\end{equation}
Pairing the Fourier phase-mask ensemble with $U_d^\dagger Z^{-k}$ on retained shots (measuring in $\ket{m_n^{(k)}}=Z^k U_d\ket{n}$, which yields $\Fmat_{\mathrm{cl}}^{(k)}=(4/d)\id_{d-1}$ because $[Z^k,U_{\bm{\theta}}]=0$) and $U_d^\dagger$ on erased shots (yielding $\Fmat_{\mathrm{cl}}^{\mathrm{erased}}=(4v^2/d)\id_{d-1}$) saturates Eq.~\eqref{smeq:erasure-cs-lower}. Comparing against Eq.~\eqref{smeq:ccoll-d} establishes the unified partial-erasure law for $d\geq 3$ and mixed $v\neq 0$,
\begin{equation}
\begin{aligned}
 c_{\mathrm{sep},\eta}^{\mathrm{opt}}(\rho_v)&=\frac{d(d-1)}{4\bigl[v^2+\eta(1-v^2)\bigr]},\\
 c_{\mathrm{sep},\eta}^{\mathrm{opt}}(\rho_v)<c_{\mathrm{coll}}(\rho_v)
 &\iff \eta>\eta_{\mathrm{best}}(v,d)\equiv\frac{(d-2)v^2}{(1+v)\bigl[2+(d-2)v\bigr]}.
\end{aligned}
\label{smeq:unified-erasure}
\end{equation}
Separately, at $v=0$ ($\rho_0=\id_d/d$), $c_{\mathrm{sep},\eta}^{\mathrm{opt}}=d(d-1)/(4\eta)$ for any $\eta>0$; at $v=1$, no record gain exists ($c_{\mathrm{sep},\eta}^{\mathrm{opt}}=c_{\mathrm{coll}}$); and as $v\to 1^-$ through mixed states, $\eta_{\mathrm{best}}(v,d)\to (d-2)/(2d)$.

\emph{Finite relative precision gain from sparse records and universal lower bound at $\rho_*^{(d)}$.} Substituting $v=-1/(d-1)$ into Eq.~\eqref{smeq:unified-erasure} and dividing by $c_{\mathrm{coll}}(\rho_*^{(d)})=d(d-1)^2/4$ expresses the optimal partial-erasure risk ratio at the negative endpoint in compact dimensionless form,
\begin{equation}
 \frac{c_{\mathrm{sep},\eta}^{\mathrm{opt}}\bigl(\rho_*^{(d)}\bigr)}{c_{\mathrm{coll}}\bigl(\rho_*^{(d)}\bigr)}
 =\frac{d-1}{1+\eta d(d-2)},
 \qquad \eta_{\mathrm{best}}\bigl(\rho_*^{(d)}\bigr)=\frac{1}{d}.
 \label{smeq:endpoint-erasure-ratio}
\end{equation}
Setting $\eta=\kappa/d$ with any fixed constant $\kappa>1$ gives
\begin{equation}
 \frac{c_{\mathrm{sep},\kappa/d}^{\mathrm{opt}}\bigl(\rho_*^{(d)}\bigr)}{c_{\mathrm{coll}}\bigl(\rho_*^{(d)}\bigr)}
 =\frac{d-1}{1+\kappa(d-2)}
 \xrightarrow{d\to\infty}\frac{1}{\kappa}.
 \label{smeq:sparse-finite-gain}
\end{equation}
Thus retaining a vanishing fraction $\kappa/d$ of Fourier labels achieves a finite relative risk ratio approaching $1/\kappa$, corresponding to a relative risk reduction approaching $1-1/\kappa$ (for example, a $50\%$ reduction at $\eta=2/d$ and an $80\%$ reduction at $\eta=5/d$). Because the Fourier decomposition of $\rho_*^{(d)}$ uses $d-1$ equiprobable masks with entropy $H(R)=\log_2(d-1)$, the expected ideal classical information per emitted probe, even including the binary erasure flag with entropy $h_2(\eta)$, vanishes as
\begin{equation}
 h_2\qty(\frac{\kappa}{d})+\frac{\kappa}{d}\log_2(d-1)
 =O\qty(\frac{\log d}{d})\xrightarrow{d\to\infty}0.
 \label{smeq:label-entropy-rate}
\end{equation}

By contrast, this vanishing threshold depends crucially on preparation control and does not hold uniformly over all pure decompositions. Consider the $(d,d-1)$ ETF decomposition $\cE_{\mathrm{ETF}}$ of $\rho_*^{(d)}$ from Sec.~\ref{sec:s4}.2, which has $\beta=(d-2)/(d-1)$. By Eq.~\eqref{smeq:etf-recorded-qfim}, its recorded QFIM is
\begin{equation}
 \Fmat_{\cE_{\mathrm{ETF}}}
 =\frac{4(2d-3)}{d(d-1)^2}\id_{d-1}
 =\alpha_d\qty(2-\frac{1}{d-1})\id_{d-1}.
 \label{smeq:rhod-etf-qfim}
\end{equation}
Since every erased-branch CFIM obeys $\Tr\Fmat_{\mathrm{cl},0}\leq\alpha_d$, the combined CFIM trace for $\cE_{\mathrm{ETF}}$ satisfies
\begin{equation}
 \Tr\Fmat_{\mathrm{cl}}^{(\eta)}
 \leq\eta\alpha_d(2d-3)+(1-\eta)\alpha_d
 =\alpha_d\bigl[1+2\eta(d-2)\bigr].
 \label{smeq:etf-erasure-trace}
\end{equation}
Applying Cauchy-Schwarz gives
\begin{equation}
 \frac{c_{\mathrm{sep},\eta}^{\mathrm{opt}}\bigl(\rho_*^{(d)};\cE_{\mathrm{ETF}}\bigr)}{c_{\mathrm{coll}}\bigl(\rho_*^{(d)}\bigr)}
 \geq\frac{d-1}{1+2\eta(d-2)},
 \label{smeq:etf-universal-bound}
\end{equation}
with equality attained by the isotropic erased-branch readout $\Fmat_{\mathrm{cl},0}=[\alpha_d/(d-1)]\id_{d-1}$. The right-hand side of Eq.~\eqref{smeq:etf-universal-bound} is at least $1$ for every $\eta\leq 1/2$, proving the all-dimensional universal lower bound
\begin{equation}
 \eta_{\mathrm{guar}}\bigl(\rho_*^{(d)}\bigr)\geq\frac{1}{2}
 \qquad\forall\,d\geq 3,
 \label{smeq:all-d-guar-bound}
\end{equation}
in sharp contrast with $\eta_{\mathrm{best}}(\rho_*^{(d)})=1/d\to 0$.

\emph{Prime-$N$ Fourier difference-set interferometers.} To construct explicit high-dimensional interferometers saturating $\max_\rho\Delta_{\cP}=(N-1)/(4N)$ from Sec.~\ref{sec:s4}.2, let $N\equiv 3\pmod{4}$ be any prime port number and let $\chi$ be the quadratic Legendre character modulo $N$, obeying $\chi(0)=0$ and $\chi(-1)=-1$. Define the difference set $\mathcal{D}\equiv\{0\}\cup\{k\in\{1,\ldots,N-1\}:\chi(k)=+1\}$ of cardinality $r=(N+1)/2$. Equally mixing the discrete Fourier masks $\ket{f_k}$ ($f_k(n)=\omega_N^{k(n-1)}/\sqrt{N}$, $\omega_N={\rm exp}(2\pi i/N)$) over $k\in\mathcal{D}$ prepares $\rho=Q/r$ with $Q=\sum_{k\in\mathcal{D}}\dyad{f_k}$ and $Q_{nn}=r/N$. For any $j\neq n$ ($h=j-n\not\equiv 0\pmod{N}$), the indicator of $\mathcal{D}\setminus\{0\}$ on $\{1,\ldots,N-1\}$ is $[1+\chi(k)]/2$. Using $\sum_{k=1}^{N-1}\omega_N^{kh}=-1$ and $\sum_{k=1}^{N-1}\chi(k)\omega_N^{kh}=\chi(h)\mathcal{G}_N$ gives
\begin{equation}
 N Q_{jn}
 =1+\sum_{k=1}^{N-1}\frac{1+\chi(k)}{2}\omega_N^{kh}
 =1-\frac{1}{2}+\frac{\chi(h)\mathcal{G}_N}{2}
 =\frac{1+\chi(h)\mathcal{G}_N}{2},
 \label{smeq:gauss-sum-qjn}
\end{equation}
where $\mathcal{G}_N\equiv\sum_{k=1}^{N-1}\chi(k)\omega_N^k$ is the quadratic Gauss sum. Because $\chi(-1)=-1$, $\mathcal{G}_N$ is purely imaginary ($\overline{\mathcal{G}_N}=-\mathcal{G}_N$). Changing variables via $k=t\ell\pmod{N}$ in $\abs{\mathcal{G}_N}^2=\sum_{k,\ell=1}^{N-1}\chi(k)\chi(\ell)\omega_N^{k-\ell}$ and using $\sum_{t=1}^{N-1}\chi(t)=0$ gives
\begin{equation}
 \abs{\mathcal{G}_N}^2
 =\sum_{t=1}^{N-1}\chi(t)\sum_{\ell=1}^{N-1}\omega_N^{(t-1)\ell}
 =(N-1)-\sum_{t=2}^{N-1}\chi(t)
 =(N-1)+\chi(1)
 =N.
 \label{smeq:gauss-sum-mag}
\end{equation}
Since $\mathcal{G}_N$ is purely imaginary and $\chi(h)=\pm 1$, Eq.~\eqref{smeq:gauss-sum-qjn} yields $\abs{Q_{jn}}^2=(1+\abs{\mathcal{G}_N}^2)/(4N^2)=(N+1)/(4N^2)$ for all $j\neq n$. The vectors $\ket{\zeta_n}=\sqrt{N/r}\,Q\ket{n}$ thus form an $(N,(N+1)/2)$ complex ETF with $a_{\mathrm{ETF}}=1/(N+1)$, saturating $\max_\rho\Delta_{\cP}(\rho)=(N-1)/(4N)$ for all primes $N=3,7,11,19,23,31,\ldots$ \cite{Xia2005}. Prime-power generalizations replace cyclic Fourier modes by additive characters of finite fields \cite{Xia2005,Renes2007}.

\begin{table}[!htbp]
\caption{\label{tab:seven-port}Exact multiparameter sensitivity and asymptotic risk coefficients for the seven-port Fourier difference-set interferometer ($N=7$, $r=4$, $\rho=Q/4$ with $Q=\sum_{k\in\{0,1,2,4\}}\dyad{f_k}$), saturating $\max_\rho\Delta_{\cP}=3/14$. Here $\bm{W}=\id_6$, and the final two columns report $\Tr\Fmat_{\mathrm{reg}}$ and $\Tr(\Fmat_{\mathrm{reg}}^{-1})$, where $\Fmat_{\mathrm{reg}}=\Fmat$ in the unrecorded regime and $\Fmat_{\mathrm{reg}}=\Fmat_{\cE}$ in the recorded regimes. The unrecorded collective risk $21$ is proved asymptotically attainable via Lemma~\ref{smlem:weak-comm-attain}. For $\cE_{\mathrm{ETF}}$, $\log_2 7$ bits is the Shannon entropy per shot (fixed-length binary storage requires $3$ bits per shot).}
\begin{ruledtabular}
\begin{tabular}{lcccc}
Preparation / readout regime & Record alphabet & Directional QFI & QFIM trace & Risk coefficient \\
\hline
Erased (collective limit) & None & $2/7$ & $12/7$ & $21$ \\
Retained ETF ensemble $\cE_{\mathrm{ETF}}$ & $7$ labels ($\log_2 7$ bits) & $3/7$ & $18/7$ & $14$ \\
Retained Fourier masks $\cE_{\mathrm{F}}$ & $4$ labels ($2$ bits) & $4/7$ & $24/7$ & $21/2=10.5$ \\
\end{tabular}
\end{ruledtabular}
\end{table}

Table~\ref{tab:seven-port} summarizes the seven-port interferometer ($N=7$, $r=4$, $\mathcal{D}=\{0,1,2,4\}$, $\bm{W}=\id_6$). Here $\rho=Q/4$ achieves $T_{\cP}=3/7$, $C_{\cP}=9/14$, and $\Delta_{\cP}=3/14$, with $\Fmat=(2/7)\id_6$, $\Fmat_{\cE_{\mathrm{ETF}}}=(3/7)\id_6$ (from $\beta=1/2$), and $\Fmat_{\cE_{\mathrm{F}}}=(4/7)\id_6$. The 4-label Fourier mask preparation uses a smaller record alphabet ($2$ bits per shot) than the 7-label ETF ensemble while achieving a lower recorded risk ($10.5$ versus $14$, half the unrecorded collective risk of $21$).

\section{Rank-Two Theory, Qutrit Benchmarks, and the Symmetric Roof}
\label{sec:s6}

Building on the general bounds of Sec.~\ref{sec:s4} and the exact single-copy solutions of Sec.~\ref{sec:s5}, this section characterizes the full recorded QFIM region and exact worst-case weighted risk for rank-two probes, solves the three-outcome ($N=3$) benchmarks completely (Table~\ref{tab:rhostar-ensembles}), and derives the exact convex roof of the permutation-symmetric family in every dimension $d\geq 3$.

\subsection{Rank-two recorded QFIM region and spectral bounds}

Consider any quantum state $\rho$ of rank at most two and any finite $N$-outcome PVM $\cP=\{P_n\}_{n=1}^N$ in dimension $d\geq 2$. Let $V:\mathbb{C}^2\to\cH$ ($V^\dagger V=\id_2$) be an isometry onto a two-dimensional subspace $\cS_2\subset\cH$ containing $\operatorname{supp}\rho$ ($\cS_2=\cS$ when $\operatorname{rank}\rho=2$, while pure states correspond to unit Bloch length). Expanding the compressed state, sector projectors, and simplex generators in the Pauli basis $\bm{\sigma}=(\sigma_x,\sigma_y,\sigma_z)^{\mathsf T}$ gives
\begin{equation}
 V^\dagger\rho V=\frac{1}{2}(\id_2+\bm{r}\cdot\bm{\sigma}),\qquad
 V^\dagger P_n V=a_n\id_2+\bm{b}_n\cdot\bm{\sigma},\qquad
 V^\dagger H_\alpha V=h_{\alpha 0}\id_2+\tilde{\bm{b}}_\alpha\cdot\bm{\sigma},
 \label{smeq:rank2-setup}
\end{equation}
where $r_{\mathrm{B}}\equiv\norm{\bm{r}}\leq 1$, $\sum_{n=1}^N a_n=1$, $\sum_{n=1}^N\bm{b}_n=\bm{0}$, $p_n=a_n+\bm{b}_n\cdot\bm{r}$, $h_{\alpha 0}=\sum_n\xi_{\alpha n}a_n$, and $\tilde{\bm{b}}_\alpha=\sum_{n=1}^N\xi_{\alpha n}\bm{b}_n$. Stack $\tilde{\bm{b}}_\alpha^{\mathsf T}$ as rows of the $m\times 3$ real matrix $\bm{B}$, and define the $3\times 3$ positive-semidefinite geometry matrix
\begin{equation}
 \bm{M}\equiv\sum_{n=1}^N\bm{b}_n\bm{b}_n^{\mathsf T}=\bm{B}^{\mathsf T}\bm{B}\succeq 0,
 \label{smeq:rank2-M}
\end{equation}
whose largest eigenvalue $\lambda_{\max}(\bm{M})$ has unit eigenvector $\hat{\bm{e}}_1$.

Every pure member $|\psi_i\rangle=V\ket{\phi_i}\in\cS_2$ corresponds to a unit Bloch vector $\hat{\bm{n}}_i\in\mathbb{R}^3$ satisfying $\sum_i w_i\hat{\bm{n}}_i=\bm{r}$, with
\begin{equation}
 q_n(\psi_i)=p_n+\bm{b}_n\cdot(\hat{\bm{n}}_i-\bm{r}),
 \qquad
 \langle\psi_i|H_\alpha|\psi_i\rangle=\Tr(\rho H_\alpha)+\tilde{\bm{b}}_\alpha\cdot(\hat{\bm{n}}_i-\bm{r}).
 \label{smeq:rank2-branch-means}
\end{equation}
Introducing the Bloch covariance matrix
\begin{equation}
 \bm{\Sigma}\equiv\sum_i w_i(\hat{\bm{n}}_i-\bm{r})(\hat{\bm{n}}_i-\bm{r})^{\mathsf T}\succeq 0,
 \qquad \Tr\bm{\Sigma}=1-r_{\mathrm{B}}^2,
 \label{smeq:bloch-cov}
\end{equation}
the total Bloch variance is fixed by the mixedness $s\equiv 1-r_{\mathrm{B}}^2$, while the ensemble determines how this budget is allocated across Bloch directions. By Eq.~\eqref{smeq:matrix-residual}, $\bm{J}_{\cE}=\bm{B}\bm{\Sigma}\bm{B}^{\mathsf T}$, so $\Fmat_{\cE}=4\Cov_\rho(\bm{H}_{\cP})-4\bm{B}\bm{\Sigma}\bm{B}^{\mathsf T}$.

\begin{proposition}[Exact rank-two recorded QFIM region and closed forms]
\label{smprop:rank2-exact}
For any state $\rho$ of rank at most two with Bloch length $r_{\mathrm{B}}=\norm{\bm{r}}\leq 1$ and $s\equiv 1-r_{\mathrm{B}}^2$, the exact set of attainable recorded QFIMs over all pure decompositions of $\rho$ is
\begin{equation}
 \fF_{\mathrm{record}}(\rho,\cP)
 =\Bigl\{4\Cov_\rho(\bm{H}_{\cP})-4s\,\bm{B}\bm{X}\bm{B}^{\mathsf T}:\ \bm{X}\in\mathbb{R}^{3\times 3},\ \bm{X}=\bm{X}^{\mathsf T}\succeq 0,\ \Tr\bm{X}=1\Bigr\}.
 \label{smeq:rank2-qfim-region}
\end{equation}
Every matrix in $\fF_{\mathrm{record}}(\rho,\cP)$ can be realized by an ensemble of at most six pure states. Moreover, $C_{\cP}(\rho)$, $T_{\cP}(\rho)$, and $\Delta_{\cP}(\rho)$ admit the unified closed forms
\begin{equation}
 C_{\cP}(\rho)=L(\bm{p})-s\,\lambda_{\max}(\bm{M}),\qquad
 T_{\cP}(\rho)=L(\bm{p})-s\,\Tr\bm{M},\qquad
 \Delta_{\cP}(\rho)=s\bigl[\Tr\bm{M}-\lambda_{\max}(\bm{M})\bigr].
 \label{smeq:rank2-main}
\end{equation}
In particular, a rank-two mixed state ($s>0$) satisfies $\Delta_{\cP}(\rho)=0$ if and only if $\operatorname{rank}\bm{M}\leq 1$.
\end{proposition}

\begin{proof}
For any pure state ($s=0$), both Eqs.~\eqref{smeq:rank2-qfim-region} and \eqref{smeq:rank2-main} hold trivially. Assume $s>0$. Every pure decomposition has $\bm{\Sigma}=s\bm{X}$ with $\bm{X}\succeq 0$ and $\Tr\bm{X}=1$, showing $\fF_{\mathrm{record}}$ is contained in the right-hand side of Eq.~\eqref{smeq:rank2-qfim-region}. Conversely, for any unit vector $\hat{\bm{e}}\in\mathbb{R}^3$, decomposing $\bm{r}$ along the two-state Bloch chord parallel to $\hat{\bm{e}}$, namely $\hat{\bm{n}}_\pm=\bm{r}+t_\pm\hat{\bm{e}}$ with
\begin{equation}
 t_\pm=-\bm{r}\cdot\hat{\bm{e}}\pm\sqrt{(\bm{r}\cdot\hat{\bm{e}})^2+s}\quad(t_+>0>t_-),
 \qquad w_+=\frac{-t_-}{t_+-t_-},
 \qquad w_-=\frac{t_+}{t_+-t_-}
 \label{smeq:bloch-chord}
\end{equation}
(analogous to Osborne's rank-two construction \cite{Osborne2005}), realizes the rank-one covariance $\bm{\Sigma}=s\hat{\bm{e}}\hat{\bm{e}}^{\mathsf T}$ since $w_+ t_+^2+w_- t_-^2=-t_+ t_-=s$. Spectrally decomposing any $\bm{X}=\sum_{a=1}^3\lambda_a\hat{\bm{e}}_a\hat{\bm{e}}_a^{\mathsf T}$ ($\lambda_a\geq 0$, $\sum_a\lambda_a=1$) and probabilistically mixing the at most three corresponding two-state chord ensembles realizes $\bm{\Sigma}=s\bm{X}$ with at most six pure states, establishing Eq.~\eqref{smeq:rank2-qfim-region}.

Taking one-quarter of the trace in Eq.~\eqref{smeq:rank2-qfim-region} gives $\Tr\Fmat_{\cE}/4=L(\bm{p})-s\Tr(\bm{M}\bm{X})$, whose minimum over $\bm{X}\succeq 0$, $\Tr\bm{X}=1$ is attained by $\bm{X}=\hat{\bm{e}}_1\hat{\bm{e}}_1^{\mathsf T}$, yielding $C_{\cP}(\rho)=L(\bm{p})-s\lambda_{\max}(\bm{M})$. To compute $T_{\cP}(\rho)$, rotate the Pauli axes on $\cS_2$ so that $\bm{r}=(0,0,r_{\mathrm{B}})^{\mathsf T}$. In this eigenbasis, $V^\dagger\rho V=\diag(\mu_+,\mu_-)$ with $\mu_\pm=(1\pm r_{\mathrm{B}})/2>0$ and off-diagonal spectral weight $\gamma_{+-}=2\sqrt{\mu_+\mu_-}/(\mu_++\mu_-)=\sqrt{s}$, so Eq.~\eqref{smeq:yu-general-lyapunov} gives
\begin{equation}
 V^\dagger Y_n V=a_n\id_2+\sqrt{s}\bigl(b_{nx}\sigma_x+b_{ny}\sigma_y\bigr)+b_{nz}\sigma_z.
 \label{smeq:rank2-yu}
\end{equation}
Squaring Eq.~\eqref{smeq:rank2-yu} and taking the trace against $(\id_2+r_{\mathrm{B}}\sigma_z)/2$ gives
\begin{equation}
 \Tr(\rho Y_n^2)
 =a_n^2+2a_n b_{nz}r_{\mathrm{B}}+b_{nz}^2+s(b_{nx}^2+b_{ny}^2)
 =(a_n+b_{nz}r_{\mathrm{B}})^2+s\norm{\bm{b}_n}^2
 =p_n^2+s\norm{\bm{b}_n}^2.
 \label{smeq:rank2-tr-yn2}
\end{equation}
Substituting Eq.~\eqref{smeq:rank2-tr-yn2} into Eq.~\eqref{smeq:trace-yu} yields $T_{\cP}(\rho)=L(\bm{p})-s\Tr\bm{M}$, and subtracting from $C_{\cP}(\rho)$ gives $\Delta_{\cP}(\rho)=s[\Tr\bm{M}-\lambda_{\max}(\bm{M})]$.
\end{proof}

\emph{General-rank spectral bounds and exact rank-two worst-case weighted risk.} For any probe $\rho$ of arbitrary rank $r$, the matrix residual identity~\eqref{smeq:matrix-residual} yields complementary spectral bounds that become exact at $r=2$. Let $g_1\geq\cdots\geq g_m\geq 0$ be the eigenvalues of $\bm{G}=\bm{V}-\Fmat/4$, and let $\bm{X}\equiv\bm{G}^{+1/2}\bm{J}_{\cE}\bm{G}^{+1/2}$ (with Moore-Penrose inverse $\bm{G}^+$), which satisfies $0\preceq\bm{X}\preceq P_{\operatorname{ran}\bm{G}}$. Equip the centered Hermitian space $\mathcal{V}_0=\{A\in\mathrm{Herm}(\cS):\Tr(\rho A)=0\}$ with the real inner product $\langle A,B\rangle_\rho=\frac{1}{2}\Tr(\rho\{A,B\})$, and choose an orthonormal basis $\{S_a\}_{a=1}^k$ ($k=\operatorname{rank}\bm{G}$) of $\operatorname{span}\{\overline{Y}_\alpha\}$. For each support-frame vector $\ket{u_i}$ with $w_i=\mel{u_i}{\rho}{u_i}>0$, define $R_i\equiv w_i^{-1/2}(\dyad{u_i}-w_i P_{\cS})\in\mathcal{V}_0$. Direct evaluation gives
\begin{equation}
 \langle R_i,A\rangle_\rho=\frac{\operatorname{Re}\mel{u_i}{\rho A}{u_i}}{\sqrt{w_i}},
 \qquad
 \norm{R_i}_\rho^2=\Tr(\rho R_i^2)=\norm{\ket{u_i}}^2-w_i.
 \label{smeq:Ri-inner-norm}
\end{equation}
Applying Bessel's inequality to each $R_i$ and summing over $i$ via $\sum_i\dyad{u_i}=P_{\cS}$ yields
\begin{equation}
 \Tr\bm{X}
 =\sum_i\sum_{a=1}^k\langle R_i,S_a\rangle_\rho^2
 \leq\sum_i\norm{R_i}_\rho^2
 =\sum_i\bigl(\norm{\ket{u_i}}^2-w_i\bigr)
 =\Tr(P_{\cS})-\Tr(\rho)
 =r-1.
 \label{smeq:bessel-trace-X}
\end{equation}
Hence $\Tr\bm{J}_{\cE}=\Tr(\bm{G}\bm{X})\leq\sum_{j=1}^{r-1}g_j$, while choosing a Yu-optimal decomposition along a top eigenvector of $\bm{G}$ gives $\max_{\cE}\Tr\bm{J}_{\cE}\geq g_1$, proving (with empty sums equal to zero)
\begin{equation}
 \sum_{j=r}^m g_j\leq\Delta_{\cP}(\rho)\leq\sum_{j=2}^m g_j.
 \label{smeq:spectral-gap-bounds}
\end{equation}

When $\Fmat\succ 0$ and $\bm{W}\succ 0$, set $\bm{A}\equiv 4\bm{V}\succeq\Fmat\succ 0$ and $\bm{R}_{\bm{W}}\equiv\bm{W}^{1/2}(\Fmat^{-1}-\bm{A}^{-1})\bm{W}^{1/2}\succeq 0$ with eigenvalues $\gamma_1\geq\cdots\geq\gamma_m\geq 0$. Writing $\bm{B}_G\equiv(4\bm{G})^{1/2}$ (real and symmetric), we have $\Fmat_{\cE}=\bm{A}-\bm{B}_G\bm{X}\bm{B}_G$. By operator convexity of matrix inversion, maximizing $\Tr(\bm{W}\Fmat_{\cE}^{-1})$ over the convex set $\{0\preceq\bm{X}\preceq P_{\operatorname{ran}\bm{G}},\,\Tr\bm{X}\leq r-1\}$ attains its maximum at a real orthogonal projector $\Pi=UU^{\mathsf T}$ on $\operatorname{ran}\bm{G}$ of rank $k\leq r-1$ ($U\in\mathbb{R}^{m\times k}$, $U^{\mathsf T}U=\id_k$). Applying the Woodbury matrix identity to $\Fmat(\Pi)=\bm{A}-\bm{B}_G UU^{\mathsf T}\bm{B}_G$ gives
\begin{equation}
 \Fmat(\Pi)^{-1}-\bm{A}^{-1}
 =\bm{A}^{-1}\bm{B}_G U\bigl(\id_k-U^{\mathsf T}\bm{B}_G\bm{A}^{-1}\bm{B}_G U\bigr)^{-1}U^{\mathsf T}\bm{B}_G\bm{A}^{-1}.
 \label{smeq:woodbury-Pi}
\end{equation}
Because $\Fmat(\Pi)\succeq\Fmat$, Eq.~\eqref{smeq:woodbury-Pi} shows that $\bm{W}^{1/2}(\Fmat(\Pi)^{-1}-\bm{A}^{-1})\bm{W}^{1/2}$ is positive semidefinite, bounded above by $\bm{R}_{\bm{W}}$, and of rank at most $r-1$, so its trace is at most $\sum_{j=1}^{r-1}\gamma_j$. Conversely, choosing a Yu-optimal decomposition $\cE^*$ along $\bm{u}=\Fmat^{-1}\bm{W}^{1/2}\bm{x}_1$ (where $\bm{x}_1$ is a top unit eigenvector of $\bm{R}_{\bm{W}}$) enforces $\bm{D}_{\cE^*}\bm{u}=\bm{0}$, so $\Fmat_{\cE^*}^{-1}\bm{W}^{1/2}\bm{x}_1=\bm{u}=\Fmat^{-1}\bm{W}^{1/2}\bm{x}_1$ and hence
\begin{equation}
 \Tr\Bigl[\bm{W}\bigl(\Fmat_{\cE^*}^{-1}-\bm{A}^{-1}\bigr)\Bigr]
 \geq\bm{x}_1^{\mathsf T}\bm{W}^{1/2}\bigl(\Fmat_{\cE^*}^{-1}-\bm{A}^{-1}\bigr)\bm{W}^{1/2}\bm{x}_1
 =\bm{x}_1^{\mathsf T}\bm{R}_{\bm{W}}\bm{x}_1
 =\gamma_1.
 \label{smeq:cworst-lower-spectral}
\end{equation}
Combining both bounds yields
\begin{equation}
 \sum_{j=r}^m\gamma_j
 \leq\Tr(\bm{W}\Fmat^{-1})-c_{\mathrm{worst}}(\rho,\bm{W})
 \leq\sum_{j=2}^m\gamma_j.
 \label{smeq:spectral-cworst-bounds}
\end{equation}
For every locally identifiable rank-two probe ($r=2$), Eqs.~\eqref{smeq:spectral-gap-bounds} and \eqref{smeq:spectral-cworst-bounds} collapse to exact closed forms,
\begin{equation}
 \Delta_{\cP}(\rho)=\Tr\bm{G}-\lambda_{\max}(\bm{G}),
 \qquad
 c_{\mathrm{worst}}(\rho,\bm{W})
 =\Tr(\bm{W}\bm{A}^{-1})+\lambda_{\max}\Bigl[\bm{W}^{1/2}(\Fmat^{-1}-\bm{A}^{-1})\bm{W}^{1/2}\Bigr].
 \label{smeq:rank2-cworst-exact}
\end{equation}

\subsection{Three-outcome extremum and qutrit maximizers}

\begin{proposition}[Three-outcome global bound and qutrit maximizers]
\label{smprop:global-qutrit}
For every quantum state $\rho$ of arbitrary rank and every three-outcome PVM $\cP=\{P_n\}_{n=1}^3$ (of arbitrary sector ranks in any dimension $d$), $\Delta_{\cP}(\rho)\leq 1/6$. For a qutrit ($\cH_3=\mathbb{C}^3$) in the computational basis $\cP=\{\dyad{n}\}_{n=1}^3$, no full-rank state saturates $1/6$, and equality holds if and only if $\rho=\frac{1}{2}(\id_3-\dyad{n_0})$ with $\abs{\braket{n}{n_0}}=1/\sqrt{3}$ for $n=1,2,3$ (the diagonal-unitary orbit of $\rho_*=\frac{1}{2}(\id_3-\dyad{s_3})$).
\end{proposition}

\begin{proof}
Evaluating Proposition~\ref{smprop:bounds} [Eq.~\eqref{smeq:full-sandwich}] at $N=3$ gives $\Delta_{\cP}(\rho)\leq 1/6$. Saturating $1/6$ requires equality throughout the upper-bound chain starting from $\Delta_{\cP}(\rho)$ in Eq.~\eqref{smeq:full-sandwich}, in particular $T_{\cP}(\rho)=I_{\cP}(\rho)=1/3$. For any full-rank state ($\mu_j>0$ for all $j$), every spectral weight $\sqrt{\mu_j\mu_k}$ in Eq.~\eqref{smeq:tp-minus-ip} is strictly positive, so $T_{\cP}(\rho)>0$ forces $T_{\cP}(\rho)-I_{\cP}(\rho)>0$ and hence $\Delta_{\cP}(\rho)<1/6$ strictly. Because pure states have $\Delta_{\cP}=0$, any qutrit maximizer on $\mathbb{C}^3$ must have rank two.

Let $\rho$ be a rank-two qutrit state with kernel spanned by a unit vector $\ket{n_0}$, and set $u_n\equiv\abs{\braket{n}{n_0}}^2$ ($\sum_{n=1}^3 u_n=1$). Compressing each computational projector onto $\cS=\ket{n_0}^\perp$ gives $P_{\cS}\dyad{n}P_{\cS}=\dyad{\tilde{n}}$ ($\ket{\tilde{n}}=P_{\cS}\ket{n}$) of rank at most one and trace $1-u_n$, fixing $a_n=\norm{\bm{b}_n}=(1-u_n)/2$. For distinct $n\neq k$ (with $\{n,k,l\}=\{1,2,3\}$), evaluating $\Tr[(V^\dagger P_n V)(V^\dagger P_k V)]=\abs{\braket{\tilde{n}}{\tilde{k}}}^2=u_n u_k$ yields
\begin{equation}
 a_n a_k+\bm{b}_n\cdot\bm{b}_k=\frac{u_n u_k}{2},
 \qquad
 a_n a_k-\bm{b}_n\cdot\bm{b}_k=2a_n a_k-\frac{u_n u_k}{2}=\frac{u_l}{2}.
 \label{smeq:an-bn-dot}
\end{equation}
Because $\bm{b}_1+\bm{b}_2+\bm{b}_3=\bm{0}$, the three vectors are coplanar and share the same pairwise cross product $\bm{b}_1\times\bm{b}_2=\bm{b}_2\times\bm{b}_3=\bm{b}_3\times\bm{b}_1$, whose magnitude follows from Eq.~\eqref{smeq:an-bn-dot},
\begin{equation}
 \norm{\bm{b}_1\times\bm{b}_2}
 =\sqrt{\norm{\bm{b}_1}^2\norm{\bm{b}_2}^2-(\bm{b}_1\cdot\bm{b}_2)^2}
 =\sqrt{(a_1 a_2-\bm{b}_1\cdot\bm{b}_2)(a_1 a_2+\bm{b}_1\cdot\bm{b}_2)}
 =\frac{\sqrt{u_1 u_2 u_3}}{2}.
 \label{smeq:b1-cross-b2}
\end{equation}
Applying the Cauchy-Binet identity to $\bm{M}=\sum_{n=1}^3\bm{b}_n\bm{b}_n^{\mathsf T}$ restricted to any plane containing $\{\bm{b}_n\}$ gives $\lambda_+\lambda_-=\sum_{1\leq n<k\leq 3}\norm{\bm{b}_n\times\bm{b}_k}^2=3\norm{\bm{b}_1\times\bm{b}_2}^2$. Thus $\bm{M}$ has at most two positive eigenvalues, with its two largest eigenvalues $\lambda_+\geq\lambda_-\geq 0$ satisfying (with $\upsilon_2\equiv\sum_n u_n^2\geq 1/3$ and $\upsilon_3\equiv u_1 u_2 u_3\leq 1/27$)
\begin{equation}
 \lambda_++\lambda_-=\Tr\bm{M}=\frac{1+\upsilon_2}{4},\qquad
 \lambda_+\lambda_-=3\norm{\bm{b}_1\times\bm{b}_2}^2=\frac{3\upsilon_3}{4}\leq\frac{1}{36}.
 \label{smeq:qutrit-M-eigs}
\end{equation}
Therefore $\Delta_{\cP}(\rho)=(1-r_{\mathrm{B}}^2)\lambda_-\leq\sqrt{\lambda_+\lambda_-}=\sqrt{3\upsilon_3}/2\leq 1/6$. Equality holds if and only if $r_{\mathrm{B}}=0$, $\lambda_+=\lambda_-=1/6$, and $\upsilon_3=1/27$ (i.e., $u_1=u_2=u_3=1/3$), uniquely selecting $\rho=\frac{1}{2}(\id_3-\dyad{n_0})$.
\end{proof}

For $\rho_*=\frac{1}{2}(\id_3-\dyad{s_3})$, we have $\bm{r}=\bm{0}$, $p_n=1/3$, and $\bm{M}=\frac{1}{6}\Pi_{\mathrm{plane}}$, yielding $C_{\cP}(\rho_*)=1/2$, $T_{\cP}(\rho_*)=1/3$, and $\Delta_{\cP}(\rho_*)=1/6$. Strict positivity of a diagonally equivalent Fourier qutrit example was noted in Eqs.~(A26)--(A28) of Ref.~\cite{Xu2021Preprint} (multiplying by $Z$ shifts its Fourier indices $\{0,1\}$ to $\{1,2\}$).

\subsection{Risk hierarchy and retention thresholds of \texorpdfstring{$\rho_*$}{rho\_*}}

Consider simultaneous estimation of both relative phases ($m=2$, $\bm{W}=\id_2$) on $\rho_*$ using $H_1=(P_1-P_2)/\sqrt{2}$ and $H_2=(P_1+P_2-2P_3)/\sqrt{6}$. Here $\Fmat(\rho_*,\bm{H}_{\cP})=(2/3)\id_2$ obeys weak commutativity, so Lemma~\ref{smlem:weak-comm-attain} yields $c_{\mathrm{coll}}(\rho_*)=3$, while Eq.~\eqref{smeq:c-sep-d} at $d=3,v=-1/2$ yields $c_{\mathrm{sep}}(\rho_*)=6$. Applying Proposition~\ref{smprop:rank2-exact} [Eq.~\eqref{smeq:rank2-qfim-region}] with $4\Cov_{\rho_*}(\bm{H}_{\cP})=(4/3)\id_2$ and $4\bm{B}\bm{B}^{\mathsf T}=(2/3)\id_2$ characterizes the exact set of attainable recorded QFIMs of $\rho_*$,
\begin{equation}
 \fF_{\mathrm{record}}(\rho_*,\cP)
 =\qty{\Fmat_{\cE}\in\mathbb{R}^{2\times 2}:\ \Fmat_{\cE}=\Fmat_{\cE}^{\mathsf T},\ \frac{2}{3}\id_2\preceq\Fmat_{\cE}\preceq\frac{4}{3}\id_2,\ \Tr\Fmat_{\cE}\geq 2}.
 \label{smeq:rhostar-exact-region}
\end{equation}
To verify sufficiency in Eq.~\eqref{smeq:rhostar-exact-region}, choose a Bloch basis on $\cS$ in which
\begin{equation}
 \bm{B}=\frac{1}{\sqrt{6}}
 \begin{pmatrix}
  1 & 0 & 0\\
  0 & 1 & 0
 \end{pmatrix},
 \qquad
 \Fmat_{\cE}=\frac{4}{3}\id_2-\frac{2}{3}\bm{X}_{2\times 2},
 \label{smeq:rhostar-B-block}
\end{equation}
where $\bm{X}_{2\times 2}$ is the leading $2\times 2$ principal submatrix of $\bm{X}$. Any symmetric $\Fmat_{\cE}$ satisfying Eq.~\eqref{smeq:rhostar-exact-region} yields $\bm{X}_{2\times 2}\equiv 2\id_2-\frac{3}{2}\Fmat_{\cE}\succeq 0$ with $\Tr\bm{X}_{2\times 2}=4-\frac{3}{2}\Tr\Fmat_{\cE}\leq 1$, which extends to the valid matrix $\bm{X}=\diag(\bm{X}_{2\times 2},\,1-\Tr\bm{X}_{2\times 2})\succeq 0$ of trace $1$ in Eq.~\eqref{smeq:rank2-qfim-region}. Extremizing $\lambda_1^{-1}+\lambda_2^{-1}$ over eigenvalues $\lambda_1,\lambda_2\in[2/3,4/3]$ subject to $\lambda_1+\lambda_2\geq 2$ (or evaluating Eq.~\eqref{smeq:rank2-cworst-exact} at $\bm{A}=(4/3)\id_2$, $\Fmat=(2/3)\id_2$) establishes the exact risk hierarchy
\begin{equation}
 \frac{3}{2}\leq c_{\mathrm{record}}(\cE)=\Tr\bigl(\Fmat_{\cE}^{-1}\bigr)\leq\frac{9}{4}<c_{\mathrm{coll}}(\rho_*)=3<c_{\mathrm{sep}}(\rho_*)=6.
 \label{smeq:rhostar-hierarchy}
\end{equation}

\begin{table}[!htbp]
\caption{\label{tab:rhostar-ensembles}Comparison of three pure-state decompositions of the qutrit maximizer $\rho_*=(\id_3-\dyad{s_3})/2$ ($c_{\mathrm{sep}}=6$, $c_{\mathrm{coll}}=3$, $\bm{W}=\id_2$). Both $\cE_{\mathrm{worst}}$ and $\cE_{\mathrm{cyc}}$ are \emph{shared-roof minimizers} ($\Tr\Fmat_{\cE}=4C_{\cP}(\rho_*)=2$), whereas $\cE_{\mathrm{F}}$ is precision-optimal ($\Tr\Fmat_{\cE}=4L(\bm{p})=8/3$). Here ``Entropy'' gives the Shannon entropy per shot (fixed-length binary storage for $\cE_{\mathrm{cyc}}$ requires $2$ bits per shot). The final two columns contrast the critical retention threshold $\eta_{\mathrm{crit}}(\cE,\cM_{\mathrm{iso}})$ for a fixed isotropic erased-branch readout with the optimal threshold $\eta_{\mathrm{crit}}^{\mathrm{opt}}(\cE)$ obtained by re-optimizing the erased-branch single-copy readout for fixed $\cE$ (ties occur at the thresholds).}
\footnotesize
\begin{ruledtabular}
\begin{tabular}{lccccccc}
Decomposition $\cE$ & Size & Entropy & $\Fmat_{\cE}$ & $\Tr\Fmat_{\cE}$ & $c_{\mathrm{record}}(\cE)$ & $\eta_{\mathrm{crit}}(\cE,\cM_{\mathrm{iso}})$ & $\eta_{\mathrm{crit}}^{\mathrm{opt}}(\cE)$ \\
\hline
$\cE_{\mathrm{worst}}$ (real eigenbasis) & $2$ & $1$ bit & $\diag(4/3,\,2/3)$ & $2$ (min) & $9/4=2.25$ & $1/\sqrt{3}\approx 0.58$ & $1/2=0.50$ \\
$\cE_{\mathrm{cyc}}$ (symmetric two-path) & $3$ & $\log_2 3$ bits & $\id_2$ & $2$ (min) & $2$ & $1/2=0.50$ & $1/2=0.50$ \\
$\cE_{\mathrm{F}}$ (Fourier states) & $2$ & $1$ bit & $(4/3)\id_2$ & $8/3$ (max) & $3/2=1.50$ & $1/3\approx 0.33$ & $1/3\approx 0.33$ \\
\end{tabular}
\end{ruledtabular}
\end{table}

Using the partial-erasure framework and threshold definitions~\eqref{smeq:eta-thresholds-def} from Sec.~\ref{sec:s5}.3, Table~\ref{tab:rhostar-ensembles} compares three representative decompositions of $\rho_*$.
\begin{enumerate}
 \item \emph{Worst-case real eigendecomposition $\cE_{\mathrm{worst}}$.} Equally mixing $\ket{e_1}=(\ket{1}-\ket{2})/\sqrt{2}$ and $\ket{e_2}=(\ket{1}+\ket{2}-2\ket{3})/\sqrt{6}$ yields $\Fmat_{\cE_{\mathrm{worst}}}=\diag(4/3,2/3)$ and $c_{\mathrm{record}}(\cE_{\mathrm{worst}})=9/4$, saturating the asymptotic risk-reduction bound in Theorem~1 [Eq.~(4) of the Main Text],
 \begin{equation}
  c_{\mathrm{coll}}(\rho_*)-c_{\mathrm{record}}(\cE_{\mathrm{worst}})
  =3-\frac{9}{4}=\frac{3}{4}
  =\frac{4(1)(1/6)}{(2/3)\bigl[2/3+4(1/6)\bigr]}.
  \label{smeq:thm1-saturation-check}
 \end{equation}
 Under partial erasure, pairing $\cE_{\mathrm{worst}}$ with a fixed isotropic erased-branch CFIM $\id_2/3$ gives risk $3/(1+3\eta)+3/(1+\eta)$, beating $c_{\mathrm{coll}}=3$ only for $\eta>1/\sqrt{3}\approx 0.58$. By Sec.~\ref{sec:s5}.2, any $\Fmat_{\mathrm{cl},0}\succeq 0$ with $\Tr\Fmat_{\mathrm{cl},0}\leq 2/3$ is realizable on erased shots, and an optimum uses the full trace $2/3$. Because any positive-definite $2\times 2$ matrix with diagonal entries $(a_1,a_2)$ and off-diagonal entry $z$ obeys
 \begin{equation}
  \Tr(\bm{J}^{-1})=\frac{a_1+a_2}{a_1 a_2-z^2}\geq\frac{a_1+a_2}{a_1 a_2},
  \label{smeq:2x2-offdiag-opt}
 \end{equation}
 with equality at $z=0$, it suffices to mix SLD eigenbasis measurements along the two principal axes with weights $t$ and $1-t$ ($0\leq t\leq 1$), giving
 \begin{equation}
  \Fmat_{\mathrm{cl},\eta}(t)
  =\frac{2}{3}\diag\bigl(2\eta+(1-\eta)t,\ 1-(1-\eta)t\bigr).
  \label{smeq:worst-reopt-cfim}
 \end{equation}
 Equalizing diagonals via $t=(1-2\eta)/[2(1-\eta)]$ for $0\leq\eta\leq 1/2$ and setting $t=0$ for $1/2\leq\eta\leq 1$ yields
 \begin{equation}
  c_{\mathrm{sep},\eta}^{\mathrm{opt}}(\rho_*;\cE_{\mathrm{worst}})=
  \begin{cases}
   \dfrac{6}{1+2\eta},&0\leq\eta\leq\dfrac{1}{2},\\[6pt]
   \dfrac{3}{4\eta}+\dfrac{3}{2},&\dfrac{1}{2}\leq\eta\leq 1,
  \end{cases}
  \label{smeq:worst-reopt-mse}
 \end{equation}
 beating $c_{\mathrm{coll}}(\rho_*)=3$ whenever $\eta>1/2$.
 \item \emph{Symmetric (cyclic) two-path decomposition $\cE_{\mathrm{cyc}}$.} Equally mixing the three two-path states
 \begin{equation}
  |\psi_{12}\rangle=\frac{\ket{1}-\ket{2}}{\sqrt{2}},\qquad
  |\psi_{23}\rangle=\frac{\ket{2}-\ket{3}}{\sqrt{2}},\qquad
  |\psi_{31}\rangle=\frac{\ket{3}-\ket{1}}{\sqrt{2}}
  \label{smeq:ecyc-states}
 \end{equation}
 with complete three-outcome conditional projective readouts
 \begin{equation}
  \Bigl\{|\chi_+^{jk}\rangle\langle\chi_+^{jk}|,\ |\chi_-^{jk}\rangle\langle\chi_-^{jk}|,\ \dyad{l}\Bigr\},
  \qquad |\chi_\pm^{jk}\rangle=\frac{\ket{j}\pm i\ket{k}}{\sqrt{2}}
  \quad\bigl(l\notin\{j,k\}\bigr)
  \label{smeq:ecyc-readout}
 \end{equation}
 achieves $\Fmat_{\cE_{\mathrm{cyc}}}=\id_2$, giving $c_{\mathrm{record}}(\cE_{\mathrm{cyc}})=2$ and partial-erasure risk $6/(1+2\eta)$ already under the fixed isotropic erased readout $U_3^\dagger$, crossing $c_{\mathrm{coll}}=3$ at $\eta=1/2$.
 \item \emph{Precision-optimal Fourier decomposition $\cE_{\mathrm{F}}$.} Equally mixing the two Fourier states $\ket{f_k}=\frac{1}{\sqrt{3}}\sum_{n=1}^3\omega_3^{k(n-1)}\ket{n}$ ($k=1,2$, $\omega_3={\rm exp}(2\pi i/3)$, 1-bit record) yields $\Fmat_{\cE_{\mathrm{F}}}=(4/3)\id_2$, attaining $c_{\mathrm{best}}(\rho_*)=3/2$ and $\eta_{\mathrm{best}}(\rho_*)=1/3$.
\end{enumerate}

\emph{Proof of the exact thresholds $\eta_{\mathrm{best}}(\rho_*)=1/3$ and $\eta_{\mathrm{guar}}(\rho_*)=1/2$.} The optimal threshold $\eta_{\mathrm{best}}(\rho_*)=1/3$ follows from Eq.~\eqref{smeq:endpoint-erasure-ratio} at $d=3$, while $\eta_{\mathrm{guar}}(\rho_*)\geq 1/2$ follows from Eq.~\eqref{smeq:all-d-guar-bound}. To establish the matching upper bound $\eta_{\mathrm{guar}}(\rho_*)\leq 1/2$, set $a\equiv 2/3$ so $\Fmat=a\id_2$. By Eq.~\eqref{smeq:rhostar-exact-region}, any pure decomposition $\cE$ of $\rho_*$ obeys $a\id_2\preceq\Fmat_{\cE}\preceq 2a\id_2$ and $\Tr\Fmat_{\cE}\geq 3a$. Given $\Fmat_{\cE}$, define
\begin{equation}
 \Fmat_{\mathrm{cl},0}\equiv(2a\id_2-\Fmat_{\cE})+\frac{\Tr\Fmat_{\cE}-3a}{2}\id_2.
 \label{smeq:universal-J0}
\end{equation}
Since $\Fmat_{\cE}\preceq 2a\id_2$ and $\Tr\Fmat_{\cE}\geq 3a$, we have $\Fmat_{\mathrm{cl},0}\succeq 0$ and $\Tr\Fmat_{\mathrm{cl},0}=(4a-\Tr\Fmat_{\cE})+(\Tr\Fmat_{\cE}-3a)=a$, so $\Fmat_{\mathrm{cl},0}$ is physically realizable by Sec.~\ref{sec:s5}.2. At $\eta=1/2$,
\begin{equation}
 \Fmat_{\mathrm{cl},1/2}\equiv\frac{1}{2}\Fmat_{\cE}+\frac{1}{2}\Fmat_{\mathrm{cl},0}
 =\qty(a+\frac{\Tr\Fmat_{\cE}-3a}{4})\id_2\succeq a\id_2=\Fmat.
 \label{smeq:J-half}
\end{equation}
For any $\eta\in(1/2,1]$, keeping the same $\Fmat_{\mathrm{cl},0}$ gives
\begin{equation}
 \Fmat_{\mathrm{cl},\eta}
 =\eta\Fmat_{\cE}+(1-\eta)\Fmat_{\mathrm{cl},0}
 =2(1-\eta)\Fmat_{\mathrm{cl},1/2}+(2\eta-1)\Fmat_{\cE}
 \succeq\Fmat.
 \label{smeq:J-eta-dom}
\end{equation}
Since $\Tr\Fmat_{\cE}\geq 3a>2a=\Tr\Fmat$, we have $\Fmat_{\mathrm{cl},\eta}\neq\Fmat$, and therefore $c_{\mathrm{sep},\eta}^{\mathrm{opt}}(\rho_*;\cE)\leq\Tr(\Fmat_{\mathrm{cl},\eta}^{-1})<\Tr(\Fmat^{-1})=3$ for every pure decomposition $\cE$. Thus $\eta_{\mathrm{guar}}(\rho_*)=1/2$ is exact.

\subsection{Exact symmetric convex roof in arbitrary dimension}

We now derive the exact linear-entropy convex roof $C_{\cP}(\rho_v)$ for the $d$-dimensional permutation-symmetric family $\rho_v=[(1-v)/d]\id_d+v\dyad{s_d}$ ($-1/m\leq v\leq 1$, $m=d-1$) across both signs of $v$ and every dimension $d\geq 3$ under $\cP=\{\dyad{n}\}_{n=1}^d$.

\emph{Step 1. Permutation symmetry reduction to one variable.} Define $t(\psi)\equiv\abs{\sum_{j=1}^d\psi_j}^2=d\abs{\braket{s_d}{\psi}}^2\in[0,d]$ for any pure state $\ket{\psi}=\sum_{j=1}^d\psi_j\ket{j}$. Twirling $\dyad{\psi}$ over all $d!$ path permutations preserves $L(\bm{q}(\psi))$ while producing diagonal entries $1/d$ and off-diagonal entries $[t(\psi)-1]/(dm)$, namely $\rho_v$ with $1+mv=t(\psi)$. Define the fixed-overlap minimum
\begin{equation}
 L_{\min}(t)\equiv\min_{\ket{\psi}:\,t(\psi)=t}\qty(1-\sum_{j=1}^d\abs{\psi_j}^4)
 \qquad(0\leq t\leq d).
 \label{smeq:fixed-overlap-min}
\end{equation}
Every pure decomposition of $\rho_v$ obeys $\sum_i w_i t(\psi_i)=\bar{t}\equiv 1+mv$, so the lower convex envelope of $L_{\min}$ at $\bar{t}$ bounds $C_{\cP}(\rho_v)$ from below; conversely, permutation averaging the minimizing pure states at the support points of this envelope attains it \cite{VollbrechtWerner2001} (cf.\ Refs.~\cite{Benatti2003,Hellmund2013}).

\emph{Step 2. Reduction to two moduli at fixed overlap $t$.} Let $x$ be the largest modulus among $\{\abs{\psi_j}\}_{j=1}^d$ and $S$ the sum of the remaining $m$ moduli. Varying the relative phases sweeps $\sqrt{t}$ over $[\max(0,x-S),\,x+S]$ by the polygon inequality. Notice $x+S\geq 1$ and $x-S\leq 1$. For $0<t<1$, any maximizer of $\sum_j\abs{\psi_j}^4$ must saturate $x-S=\sqrt{t}$; for $1<t<d$, it must saturate $x+S=\sqrt{t}$. Otherwise, transferring a sufficiently small positive amount of squared modulus from another occupied path to a largest path preserves feasibility and strictly increases $\sum_j\abs{\psi_j}^4$. We may therefore take real amplitudes with $+x$ on the largest entry and common sign $\epsilon\equiv\operatorname{sgn}(t-1)$ on all remaining paths.

Suppose two of the remaining moduli $y,z$ differ. Holding all other components fixed, preserve the signed triple sum and squared norm,
\begin{equation}
 A\equiv x+\epsilon(y+z)>0,\qquad
 R^2\equiv x^2+y^2+z^2,\qquad
 e_2\equiv\frac{A^2-R^2}{2}.
 \label{smeq:triple-invariants}
\end{equation}
On the negative branch, $A\geq x-S=\sqrt{t}>0$. Because $x^2+(A-x)^2/2<R^2$, the larger root $x'$ of $u^2+(A-u)^2/2=R^2$ strictly exceeds $x$, and replacing the signed triple by $(x',(A-x')/2,(A-x')/2)$ preserves norm and sum (with $x'\leq A$ for $\epsilon=+1$ since $A^2\geq R^2$, and $x'>x\geq A$ for $\epsilon=-1$). For either triple with largest entry $u$, Vieta's formulas give the product $e_3(u)=u^3-Au^2+e_2 u$ of its three signed entries and express their fourth-power sum as $R^4-2e_2^2+4A e_3(u)$. Setting $\delta\equiv x'-x>0$ yields
\begin{equation}
 e_3(x')-e_3(x)
 =\delta(x-\epsilon y)(x-\epsilon z)+\delta^2(3x-A)+\delta^3>0,
 \label{smeq:e3-monotone}
\end{equation}
since $x\geq y,z$ and $3x-A=2x-\epsilon(y+z)\geq 0$. This contradicts maximality. Hence every optimizer has the form $(b,\epsilon a,\ldots,\epsilon a)$ with $b\geq a\geq 0$, obeying
\begin{equation}
 b+\epsilon m a=\sqrt{1+mv},
 \qquad b^2+m a^2=1.
 \label{smeq:ba-system}
\end{equation}
Solving Eq.~\eqref{smeq:ba-system} yields $b=[\sqrt{1+mv}+m\sqrt{1-v}]/d$ and $\epsilon a=[\sqrt{1+mv}-\sqrt{1-v}]/d$, giving
\begin{equation}
 h_d(v)\equiv a^2=\frac{\bigl(\sqrt{1+mv}-\sqrt{1-v}\bigr)^2}{d^2},\qquad
 L_{\min}(1+mv)=1-(b^4+m a^4)=2m h_d(v)-dm h_d(v)^2.
 \label{smeq:moduli-min}
\end{equation}
The same formula holds at $t=1$ (single occupied path), at $t=d$ (uniform superposition), and at $t=0$ (where all candidates lie in $\ket{s_d}^\perp$ and the $(d,d-1)$ ETF bound~\eqref{smeq:etf-general-collision} is saturated at $b=m a$).

\emph{Step 3. Convexification and optimal ensemble.} For $a>0$, parametrize by $\gamma\equiv b/a\geq 1$ and set $D\equiv\gamma^2+m$. Then $t=(\gamma+\epsilon m)^2/D$ and $L_{\min}=m(2\gamma^2+m-1)/D^2$. Differentiating away from the endpoints gives
\begin{equation}
 L_{\min}'(t)=\frac{2\epsilon\gamma(\gamma+\epsilon)}{(\gamma+\epsilon m)D},
 \qquad
 \dv{\gamma}\ln\abs{L_{\min}'(t)}
 =\frac{m-\gamma^2}{\gamma D}+\frac{\epsilon(m-1)}{(\gamma+\epsilon)(\gamma+\epsilon m)}.
 \label{smeq:f-second-deriv}
\end{equation}
On the destructive branch ($\epsilon=-1$, $\gamma>m$), both terms in the logarithmic derivative are strictly negative. On the constructive branch ($\epsilon=+1$, $\gamma\geq m\geq 2$), multiplying by $\gamma$ and noting that $(\gamma^2-m)/(\gamma^2+m)$ increases with $\gamma$ while $\gamma/[(\gamma+1)(\gamma+m)]$ decreases yields
\begin{equation}
 \frac{\gamma^2-m}{\gamma^2+m}
 \geq\frac{m-1}{m+1}
 >\frac{m-1}{2(m+1)}
 \geq\frac{(m-1)\gamma}{(\gamma+1)(\gamma+m)},
 \label{smeq:logderiv-neg-check}
\end{equation}
so the logarithmic derivative is again strictly negative. As $\gamma$ increases, $t$ increases on the destructive branch and decreases on the constructive branch, so $L_{\min}'(t)$ increases strictly with $t$ on each interval and approaches $0$ from both sides of $t=1$. Thus $L_{\min}(t)$ is convex on $[0,t_c]$, where $t_c\equiv 4m/d$ corresponds to $\gamma=m$ on the constructive branch ($v_c\equiv (3d-4)/[d(d-1)]$) with $L_{\min}'(t_c)=1/m$. On $[t_c,d]$, the tangent chord $v-1/d$ joins $(t_c,L_{\min}(t_c))$ to $(d,m/d)$ and lies everywhere below $L_{\min}$,
\begin{equation}
 L_{\min}(1+mv)-\qty(v-\frac{1}{d})
 =\frac{(\gamma-1)^2(\gamma-m)^2}{dD^2}\geq 0.
 \label{smeq:tangent-chord-gap}
\end{equation}
This establishes the exact convex roof for every $d\geq 3$,
\begin{equation}
 C_{\cP}(\rho_v)=
 \begin{cases}
  2m h_d(v)-dm h_d(v)^2,&-\dfrac{1}{m}\leq v\leq v_c,\\[6pt]
  v-\dfrac{1}{d},&v_c\leq v\leq 1,
 \end{cases}
 \qquad
 T_{\cP}(\rho_v)=\frac{m v^2}{2+(d-2)v},
 \qquad v_c=\frac{3d-4}{d(d-1)}.
 \label{smeq:isotropic-main}
\end{equation}
For $v\leq v_c$, equal-weight cyclic permutations of $(b,\epsilon a,\ldots,\epsilon a)$ realize $C_{\cP}(\rho_v)$, matching the columns of $\sqrt{d\rho_v}$ (the canonical square-root ensemble). For $v\geq v_c$, mixing the $v_c$ ensemble with weight $(1-v)/(1-v_c)$ and $\ket{s_d}$ with the remaining weight attains $v-1/d$. On $v\geq 0$, $C_{\cP}(\rho_v)$ equals half the bipartite isotropic-state I-tangle of Rungta and Caves \cite{RungtaCaves2003} at fidelity $(1+mv)/d$, whereas on $v<0$ the bipartite tangle vanishes while destructive path interference yields a positive roof.

\emph{Qutrit specialization ($d=3$).} Setting $d=3$ ($m=2$, $v_c=5/6$) gives $C_{\cP}(\rho_v)=4h_3(v)-6h_3(v)^2$ for $-1/2\leq v\leq 5/6$, $C_{\cP}(\rho_v)=v-1/3$ for $5/6\leq v\leq 1$, and $T_{\cP}(\rho_v)=2v^2/(v+2)$. Expanding near $v=0$ yields $\Delta_{\cP}(\rho_v)=\frac{3}{16}v^4-\frac{15}{32}v^5+O(v^6)$, whose fifth-order term favors the negative branch. On the full-rank open interval $-1/2<v<1$, $\mu_{\min}^+=\min\{1-v,1+2v\}/3$; substituting Eq.~\eqref{smeq:y1y2-norm-explicit} (for all three sector pairs) into Eq.~\eqref{smeq:comm-cert-def} gives
\begin{equation}
 B_{\cP}(\rho_v)=\frac{3}{2}\min\{1-v,\,1+2v\}\frac{v^4}{(v+2)^4}
 =\frac{3}{32}v^4+O(v^5)
 \qquad\qty(-\frac{1}{2}<v<1).
 \label{smeq:bp-isotropic}
\end{equation}
At $v=-1/2$, $\mu_{\min}^+$ jumps to $1/2$, giving $B_{\cP}(\rho_*)=1/36$ while $\Delta_{\cP}(\rho_v)$ remains continuous; at $v=1$, $B_{\cP}=0$.

\section{Identical-QFIM Probes with Distinct Properties}
\label{sec:s7}

This section uses the exact formulas of Secs.~\ref{sec:s5} and \ref{sec:s6} to compare full-rank probes sharing identical sector populations $\bm{p}$ and identical complete unrecorded QFIMs $\Fmat$. We first establish both worst-case risk separation and the reversal of optimal versus universal retention thresholds for full-rank qutrits. We next prove opposite preparation-compatibility classes for all $N\geq 3$ with degenerate sectors, and finally prove strict gap ordering across the entire full-rank QFIM-matched continuum in every dimension $d\geq 3$.

\subsection{Qutrit worst-case risks and threshold reversal}

Consider the full-rank permutation-symmetric qutrits $\rho_{-2/5}$ (spectrum $\{1/15,7/15,7/15\}$) and $\rho_{1/2}$ (spectrum $\{2/3,1/6,1/6\}$) from Sec.~\ref{sec:s6}.4. Both share identical uniform populations $p_n=1/3$, identical QFIM $\Fmat=(2/5)\id_2$, identical collective risk $c_{\mathrm{coll}}=5$, and identical optimal recorded risk $c_{\mathrm{best}}=3/2$ (attained by Fourier phase masks, Sec.~\ref{sec:s5}.3). Yet Eq.~\eqref{smeq:isotropic-main} yields
\begin{equation}
 \Delta_-\equiv\Delta_{\cP}(\rho_{-2/5})=\frac{161-56\sqrt{7}}{675}\approx 0.01901915,
 \qquad
 \Delta_+\equiv\Delta_{\cP}(\rho_{1/2})=\frac{1}{270}\approx 0.00370370,
 \label{smeq:dual-qutrit-gaps}
\end{equation}
differing by a factor of $\approx 5.14$. Meanwhile, Eqs.~\eqref{smeq:c-sep-d} and \eqref{smeq:unified-erasure} give distinct unrecorded single-copy risks $c_{\mathrm{sep}}(\rho_{-2/5})=75/8=9.375$ versus $c_{\mathrm{sep}}(\rho_{1/2})=6$ and distinct optimal retention thresholds $\eta_{\mathrm{best}}(\rho_{-2/5})=1/6$ versus $\eta_{\mathrm{best}}(\rho_{1/2})=1/15$.

\emph{Full-retention worst-case risk separation.} Recall $c_{\mathrm{worst}}(\rho,\bm{W})\equiv\max_{\cE}c_{\mathrm{record}}(\cE,\bm{W})$ and $g_{\mathrm{guar}}(\rho,\bm{W})\equiv c_{\mathrm{coll}}(\rho,\bm{W})-c_{\mathrm{worst}}(\rho,\bm{W})$ (attained by compactness, Sec.~\ref{sec:s1}.3). Fixing $\bm{W}=\id_2$ and considering any permutation-symmetric qutrit with $\Fmat=f\id_2$ ($f>0$), Theorem~1 [Eq.~(4) of the Main Text] gives the upper bound
\begin{equation}
 c_{\mathrm{worst}}(\rho_v)\leq\frac{2}{f}-\frac{4\Delta_{\cP}}{f(f+4\Delta_{\cP})}=\frac{1}{f}+\frac{1}{f+4\Delta_{\cP}}.
 \label{smeq:cworst-upper}
\end{equation}
Conversely, uniformly averaging a shared-roof minimizer $\cE_{\mathrm{roof}}$ ($\Tr\Fmat_{\cE_{\mathrm{roof}}}=4C_{\cP}(\rho_v)$) over $S_3$ yields a valid pure decomposition $\cE_{\mathrm{sym}}$ with isotropic recorded QFIM $\Fmat_{\cE_{\mathrm{sym}}}=2C_{\cP}(\rho_v)\id_2$, giving the lower bound
\begin{equation}
 c_{\mathrm{worst}}(\rho_v)\geq c_{\mathrm{record}}(\cE_{\mathrm{sym}})=\frac{1}{C_{\cP}(\rho_v)}.
 \label{smeq:cworst-lower}
\end{equation}
Substituting $f=2/5$, $C_{\cP}(\rho_{-2/5})=1/5+\Delta_-$, and $C_{\cP}(\rho_{1/2})=11/54$, and rounding outward to preserve strict inequalities, yields the disjoint intervals
\begin{equation}
\begin{aligned}
 4.56581 &\leq c_{\mathrm{worst}}(\rho_{-2/5}) \leq 4.60051,
 \qquad &0.39949 &\leq g_{\mathrm{guar}}(\rho_{-2/5}) \leq 0.43419,\\
 4.90909 &\leq c_{\mathrm{worst}}(\rho_{1/2}) \leq 4.91072,
 \qquad &0.08928 &\leq g_{\mathrm{guar}}(\rho_{1/2}) \leq 0.09091.
\end{aligned}
\label{smeq:cworst-separation}
\end{equation}
Thus the guaranteed record gain of $\rho_{-2/5}$ exceeds that of $\rho_{1/2}$ by a factor greater than $4.39$.

\emph{Universal partial-erasure bounds and reversal of source selection.} Define the worst-case single-copy partial-erasure risk across all known decompositions,
\begin{equation}
 R_v(\eta)\equiv\max_{\cE}c_{\mathrm{sep},\eta}^{\mathrm{opt}}(\rho_v;\cE).
 \label{smeq:Rv-def}
\end{equation}
With $f=2/5$, $g_v=4v^2/3$ (so $\Tr\Fmat_{\mathrm{cl},0}\leq 2g_v$ on erased shots by Eq.~\eqref{smeq:fcl-trace-bound-d}), and $h_v(\eta)\equiv(1-\eta)g_v+\eta f$, we prove the two-sided bound
\begin{equation}
 \frac{2}{h_v(\eta)+2\eta\Delta_v}
 \leq R_v(\eta)
 \leq\frac{1}{h_v(\eta)}+\frac{1}{h_v(\eta)+4\eta\Delta_v}.
 \label{smeq:Rv-two-sided}
\end{equation}
For the lower bound, evaluate $c_{\mathrm{sep},\eta}^{\mathrm{opt}}(\rho_v;\cE_{\mathrm{sym}})$ on the $S_3$-symmetrized shared-roof minimizer, which has $\Fmat_{\cE_{\mathrm{sym}}}=(f+2\Delta_v)\id_2$. Because every erased-branch CFIM obeys $\Tr\Fmat_{\mathrm{cl},0}\leq 2g_v$, the combined CFIM trace obeys
\begin{equation}
 \Tr\Fmat_{\mathrm{cl}}^{(\eta)}
 \leq 2(1-\eta)g_v+2\eta(f+2\Delta_v)
 =2\bigl[h_v(\eta)+2\eta\Delta_v\bigr],
 \label{smeq:Rv-lower-trace}
\end{equation}
so Cauchy-Schwarz gives $\Tr[(\Fmat_{\mathrm{cl}}^{(\eta)})^{-1}]\geq 4/\Tr\Fmat_{\mathrm{cl}}^{(\eta)}\geq 2/[h_v(\eta)+2\eta\Delta_v]$. For the upper bound, fix the isotropic erased-branch readout $U_3^\dagger$ ($\Fmat_{\mathrm{cl},0}=g_v\id_2$) for any pure decomposition $\cE$. Writing $\Fmat_{\cE}=f\id_2+\bm{D}_{\cE}$ where $\bm{D}_{\cE}\succeq 0$ has eigenvalues $d_1,d_2\geq 0$ with $d_1+d_2\geq 4\Delta_v$, the combined CFIM has eigenvalues $h_v(\eta)+\eta d_1$ and $h_v(\eta)+\eta d_2$. By convexity of $x\mapsto[h_v(\eta)+\eta x]^{-1}$, the inverse trace is maximized when the minimum trace excess $4\Delta_v$ concentrates along one eigenvalue, proving Eq.~\eqref{smeq:Rv-two-sided}.

Setting both sides of Eq.~\eqref{smeq:Rv-two-sided} equal to $c_{\mathrm{coll}}=5$ and rounding outward produces disjoint intervals for the universal retention thresholds,
\begin{equation}
 0.83071\leq\eta_{\mathrm{guar}}(\rho_{-2/5})\leq 0.84207
 \;<\;
 0.90000\leq\eta_{\mathrm{guar}}(\rho_{1/2})\leq 0.90151,
 \label{smeq:eta-guar-reversal}
\end{equation}
where the lower bound for $\rho_{1/2}$ is exact ($2/[h_+(\eta)+2\eta\Delta_+]=5\iff\eta=9/10$). Comparing against $\eta_{\mathrm{best}}(\rho_{-2/5})=1/6>1/15=\eta_{\mathrm{best}}(\rho_{1/2})$ reveals a complete reversal in source selection.
\begin{itemize}
 \item At $\eta=0.10$ with optimized Fourier preparation, Eq.~\eqref{smeq:unified-erasure} yields $c_{\mathrm{sep},0.1}^{\mathrm{opt}}(\rho_{1/2})=60/13\approx 4.615<5<6.148\approx 375/61=c_{\mathrm{sep},0.1}^{\mathrm{opt}}(\rho_{-2/5})$, so only $\rho_{1/2}$ beats the collective benchmark.
 \item At $\eta=0.85$ with a guarantee required across all known decompositions, Eq.~\eqref{smeq:Rv-two-sided} yields $R_{-2/5}(0.85)\leq 4.9783<5<5.0467\leq R_{1/2}(0.85)$, so $\rho_{-2/5}$ beats the benchmark for every decomposition whereas $\rho_{1/2}$ fails for at least one decomposition.
\end{itemize}

\subsection{Opposite compatibility classes for degenerate sectors}

We now prove that for degenerate phase sectors, $(\bm{p},\Fmat)$ cannot even determine whether $\Delta_{\cP}(\rho)=0$ or $\Delta_{\cP}(\rho)>0$.

\begin{proposition}[Opposite preparation-compatibility classes at identical $(\bm{p},\Fmat)$]
\label{smprop:zero-vs-pos}
For every $N\geq 3$, let $\cH=\mathbb{C}^N\otimes\mathbb{C}^{N-1}$ be equipped with the $N$-sector PVM $P_n=\dyad{n}\otimes\id_{N-1}$ ($n=1,\ldots,N$). There exist two full-rank probes $\rho_{\mathrm{pair}}$ and $\rho_{\mathrm{sym}}$ on $\cH$ with identical uniform sector populations $p_n=1/N$ and identical complete unrecorded QFIMs $\Fmat(\rho_{\mathrm{pair}},\bm{H}_{\cP})=\Fmat(\rho_{\mathrm{sym}},\bm{H}_{\cP})\succ 0$, such that
\begin{equation}
 \Delta_{\cP}(\rho_{\mathrm{pair}})=0
 \qquad\text{whereas}\qquad
 \Delta_{\cP}(\rho_{\mathrm{sym}})>0.
 \label{smeq:zero-vs-pos}
\end{equation}
\end{proposition}

\begin{proof}
Label an orthonormal basis of $\cH=\mathbb{C}^N\otimes\mathbb{C}^{N-1}$ by ordered pairs $\{\ket{n,k}:n,k\in\{1,\ldots,N\},\,n\neq k\}$, where the first index $n$ labels the phase sector ($P_n\ket{n',k}=\delta_{nn'}\ket{n',k}$) and the $N-1$ labels $k\neq n$ index the internal space within sector $n$.

\emph{Step 1. Preparation-compatible probe $\rho_{\mathrm{pair}}$.} For each unordered sector pair $1\leq n<k\leq N$, define the two-dimensional subspace $\cH_{nk}\equiv\operatorname{span}\{\ket{n,k},\ket{k,n}\}$. The $\binom{N}{2}$ subspaces $\{\cH_{nk}\}_{n<k}$ are mutually orthogonal, sum to $\cH$, and are each invariant under every projector $P_l\in\cP$. Placing the full-rank two-level state ($0<u<1$)
\begin{equation}
 \sigma_{nk}(u)\equiv\frac{1}{2}\Bigl(\dyad{n,k}+\dyad{k,n}+u\ketbra{n,k}{k,n}+u\ketbra{k,n}{n,k}\Bigr)
 \label{smeq:sigma-nk}
\end{equation}
inside each $\cH_{nk}$ defines the equal-weight direct sum
\begin{equation}
 \rho_{\mathrm{pair}}(u)\equiv\frac{2}{N(N-1)}\bigoplus_{1\leq n<k\leq N}\sigma_{nk}(u).
 \label{smeq:rho-pair}
\end{equation}
Because $0<u<1$, $\rho_{\mathrm{pair}}(u)$ is full rank on $\cH$ with $p_n=1/N$. Since only two sectors are active on each block $\cH_{nk}$, $\Delta_{\cP}(\sigma_{nk}(u))=0$, and Lemma~\ref{smlem:direct-sum} gives $\Delta_{\cP}(\rho_{\mathrm{pair}}(u))=0$. Moreover, measuring the orthogonal block projections $\{\Pi_{nk}\}$ directly on the probe identifies the active pair $(n,k)$ without disturbing phase encoding. Subsequently measuring the single-parameter SLD eigenbasis inside $\cH_{nk}$ saturates $\Fmat(\sigma_{nk}(u),\bm{H}_{\cP})$ on each block, giving $c_{\mathrm{sep}}(\rho_{\mathrm{pair}})=c_{\mathrm{coll}}(\rho_{\mathrm{pair}})$.

Let $\bm{d}_{nk}\equiv\Xi(\bm{e}_n-\bm{e}_k)/\sqrt{2}\in\mathbb{R}^m$ be the unit relative-phase vector between sectors $n$ and $k$. On $\sigma_{nk}(u)$ (eigenvalues $(1\pm u)/2$ on $(\ket{n,k}\pm\ket{k,n})/\sqrt{2}$), Eq.~\eqref{smeq:qfi-single-spectral} gives $\Fmat(\sigma_{nk}(u),\bm{H}_{\cP})=2u^2\bm{d}_{nk}\bm{d}_{nk}^{\mathsf T}$. Using $\sum_{1\leq n<k\leq N}(\bm{e}_n-\bm{e}_k)(\bm{e}_n-\bm{e}_k)^{\mathsf T}=N\id_N-\bm{1}\bm{1}^{\mathsf T}$ and Eq.~\eqref{smeq:xi-identities} yields $\sum_{n<k}\bm{d}_{nk}\bm{d}_{nk}^{\mathsf T}=(N/2)\id_m$, so
\begin{equation}
 \Fmat\bigl(\rho_{\mathrm{pair}}(u),\bm{H}_{\cP}\bigr)
 =\frac{2}{N(N-1)}\cdot 2u^2\cdot\frac{N}{2}\id_m
 =\frac{2u^2}{N-1}\id_m.
 \label{smeq:F-pair}
\end{equation}

\emph{Step 2. Preparation-incompatible probe $\rho_{\mathrm{sym}}$.} Regrouping $\cH=\mathbb{C}^N\otimes\mathbb{C}^{N-1}$ into $N-1$ orthogonal $N$-dimensional copies of $\mathbb{C}^N$ (each invariant under every $P_l$) and placing $\rho_{1/2}^{(N)}\equiv\frac{1}{2N}\id_N+\frac{1}{2}\dyad{s_N}$ on every copy defines
\begin{equation}
 \rho_{\mathrm{sym}}\equiv\rho_{1/2}^{(N)}\otimes\frac{\id_{N-1}}{N-1}.
 \label{smeq:rho-sym}
\end{equation}
Then $\rho_{\mathrm{sym}}$ is full rank on $\cH$ with $p_n=1/N$. By Eq.~\eqref{smeq:d-sld-qfim} at $d=N,v=1/2$,
\begin{equation}
 \Fmat(\rho_{\mathrm{sym}},\bm{H}_{\cP})
 =\frac{4(1/2)^2}{2+(N-2)(1/2)}\id_m
 =\frac{2}{N+2}\id_m.
 \label{smeq:F-sym}
\end{equation}
Setting
\begin{equation}
 u\equiv\sqrt{\frac{N-1}{N+2}}\in(0,1)
 \label{smeq:u-match}
\end{equation}
matches Eqs.~\eqref{smeq:F-pair} and \eqref{smeq:F-sym} for every $N\geq 3$. Yet on $\rho_{1/2}^{(N)}$, the full-rank SLDs in Eq.~\eqref{smeq:d-sld-qfim} satisfy $[L_\alpha,L_\beta]\neq 0$ for all $\alpha\neq\beta$; hence Theorem~2 of the Main Text implies $\Delta_{\cP}(\rho_{1/2}^{(N)})>0$, and Lemma~\ref{smlem:direct-sum} gives $\Delta_{\cP}(\rho_{\mathrm{sym}})=\Delta_{\cP}(\rho_{1/2}^{(N)})>0$.
\end{proof}

For $N=3$ ($d=6$, $u=\sqrt{2/5}$), setting $\rho_{\mathrm{triple}}\equiv\rho_{\mathrm{sym}}=\rho_{1/2}\otimes(\id_2/2)$ yields the six-dimensional pair in the Main Text ($p_n=1/3$, $\Fmat=(2/5)\id_2$, $c_{\mathrm{coll}}=5$). Notice that $\rho_{1/2}$ itself admits a pure decomposition into two-path superpositions,
\begin{equation}
 \rho_{1/2}=\frac{1}{3}\sum_{1\leq j<k\leq 3}|\psi_{jk}^+\rangle\langle\psi_{jk}^+|,
 \qquad |\psi_{jk}^+\rangle\equiv\frac{\ket{j}+\ket{k}}{\sqrt{2}},
 \label{smeq:rho12-twopath}
\end{equation}
which directly reproduces diagonal entries $1/3$ and off-diagonal entries $1/6$. The physical distinction between $\rho_{\mathrm{pair}}$ and $\rho_{\mathrm{triple}}$ is therefore not the absence of two-path realizations. Instead, the two-path blocks of $\rho_{\mathrm{pair}}$ occupy orthogonal subspaces preserved by phase encoding and readable without disturbance, whereas the independent internal mode $\id_2/2$ of $\rho_{\mathrm{triple}}$ carries no pair-identifying information. Indeed, every joint POVM $\{M_x\}$ on $\mathbb{C}^3\otimes\mathbb{C}^2$ induces an effective path POVM $\{\widetilde{M}_x\equiv\frac{1}{2}\Tr_{\mathrm{anc}}(M_x)\}$ obeying
\begin{equation}
 \Tr\qty[\qty(\rho_{1/2,\bm{\theta}}\otimes\frac{\id_2}{2})M_x]
 =\Tr\bigl(\rho_{1/2,\bm{\theta}}\widetilde{M}_x\bigr)
 \qquad\forall\,\bm{\theta},
 \label{smeq:ancilla-povm-reduction}
\end{equation}
confirming $c_{\mathrm{sep}}(\rho_{\mathrm{triple}})=c_{\mathrm{sep}}(\rho_{1/2})=6$ versus $c_{\mathrm{sep}}(\rho_{\mathrm{pair}})=5$.

\subsection{Full-interval gap separation for rank-one PVMs}

Even for rank-one PVMs $\cP=\{\dyad{n}\}_{n=1}^d$ on $\mathbb{C}^d$, every dimension $d\geq 3$ admits a continuum of full-rank pairs $(\rho_v,\rho_{v'})$ in the permutation-symmetric family with identical $(\bm{p},\Fmat)$ yet strictly ordered $\Delta_{\cP}$, $c_{\mathrm{sep}}$, and $\eta_{\mathrm{best}}$. From Eq.~\eqref{smeq:d-sld-qfim}, $\alpha_d(v)=4v^2/[2+(d-2)v]$ is invariant under the involution
\begin{equation}
 v\longmapsto v'\equiv-\frac{2v}{2+(d-2)v}
 \qquad\qty(0<v<\frac{2}{d}),
 \label{smeq:involution}
\end{equation}
yielding full-rank pairs $(\rho_v,\rho_{v'})$ with identical $p_n=1/d$ and identical $\Fmat(\rho_{v'},\bm{H}_{\cP})=\Fmat(\rho_v,\bm{H}_{\cP})$. Across the entire interval $0<v<2/d$, Eqs.~\eqref{smeq:c-sep-d} and \eqref{smeq:unified-erasure} give strictly larger single-copy risk and optimal erasure threshold on the negative branch,
\begin{equation}
 \frac{c_{\mathrm{sep}}(\rho_{v'})}{c_{\mathrm{sep}}(\rho_v)}=\frac{[2+(d-2)v]^2}{4}>1,
 \qquad
 \frac{\eta_{\mathrm{best}}(v',d)}{\eta_{\mathrm{best}}(v,d)}=\frac{1+v}{1+v'}>1.
 \label{smeq:dual-ratios-d}
\end{equation}

Using the all-dimensional exact convex roof~\eqref{smeq:isotropic-main}, we now prove that $\Delta_{\cP}(\rho_{v'})>\Delta_{\cP}(\rho_v)$ holds across the entire interval $0<v<2/d$. Define the eigenvalue square-root ratio $y(v)\equiv\sqrt{[1+(d-1)v]/(1-v)}$. Direct substitution of Eq.~\eqref{smeq:involution} gives
\begin{equation}
 y(v)>1,
 \qquad
 y(v')^2=\frac{2-dv}{2+dv}<1,
 \qquad
 y(v)^2 y(v')^2=1-\frac{d(d-2)v^2}{(1-v)(2+dv)}<1,
 \label{smeq:yv-product}
\end{equation}
and hence $0<y(v')<1/y(v)<1$. Rationalizing the numerator of $h_d(v)$ in Eq.~\eqref{smeq:moduli-min} and using $y(v)^2-1=dv/(1-v)$ together with $1+y(v)^2=[2+(d-2)v]/(1-v)$ yields
\begin{equation}
 h_d(v)=\frac{\alpha_d(v)}{4}\,\frac{1+y(v)^2}{\bigl[1+y(v)\bigr]^2}.
 \label{smeq:hd-y-identity}
\end{equation}
The function $y\mapsto(1+y^2)/(1+y)^2$ is invariant under inversion $y\mapsto 1/y$ and decreases strictly on $(0,1)$. Because $\alpha_d(v')=\alpha_d(v)$ and $0<y(v')<1/y(v)<1$, Eq.~\eqref{smeq:hd-y-identity} implies $h_d(v')>h_d(v)$. Moreover, for every $d\geq 3$,
\begin{equation}
 v_c-\frac{2}{d}=\frac{3d-4-2(d-1)}{d(d-1)}=\frac{d-2}{d(d-1)}>0,
 \label{smeq:vc-gt-2overd}
\end{equation}
so both $v$ and $v'$ lie strictly below $v_c$, where $0\leq h_d<1/d$ and $2m h_d-dm h_d^2$ increases strictly with $h_d$. Because $T_{\cP}(\rho_{v'})=T_{\cP}(\rho_v)$, Eq.~\eqref{smeq:isotropic-main} establishes
\begin{equation}
 C_{\cP}(\rho_{v'})>C_{\cP}(\rho_v),
 \qquad
 \Delta_{\cP}(\rho_{v'})>\Delta_{\cP}(\rho_v)
 \qquad\qty(d\geq 3,\ 0<v<\frac{2}{d}).
 \label{smeq:highdim-gap-separation}
\end{equation}
The same strict comparison extends to the endpoint $v=2/d$, $v'=-1/(d-1)$ by evaluating Eqs.~\eqref{smeq:yv-product} and \eqref{smeq:hd-y-identity} at $y(v')=0$.

\section{Experimental Tests on Physical Platforms}
\label{sec:s8}

This final section outlines how the analytical predictions established in Secs.~\ref{sec:s1}--\ref{sec:s7} translate into concrete local-estimation tests at a calibrated working point across three physical architectures.

\begin{enumerate}
 \item \emph{Programmable integrated glass photonic chips.} Femtosecond-laser-written three-port integrated glass interferometers \cite{Valeri2020} provide a suitable platform for testing both partial-erasure thresholds and the full-rank source-selection reversal. Each test assumes independent mask preparation, heralded erasure prior to readout selection, and calibrated local score estimation. First, synthesize $\rho_v$ via random Fourier phase masks $\ket{f_0},\ket{f_1},\ket{f_2}$ with probabilities~\eqref{smeq:fourier-weights}, apply conditional mask compensation $Z^{-k}$ on retained shots only, and apply $U_3^\dagger$ on every shot before path detection. This protocol tests both $c_{\mathrm{sep},\eta}^{\mathrm{opt}}(\rho_*)=6/(1+3\eta)$ crossing the theoretical collective limit $3$ at $\eta=1/3$ and the $\eta=0.10$ contrast between $\rho_{-2/5}$ ($375/61\approx 6.15>5$) and $\rho_{1/2}$ ($60/13\approx 4.62<5$). Second, the universal threshold $\eta_{\mathrm{guar}}(\rho_*)=1/2$ can be tested either by preparing the symmetric two-path decomposition $\cE_{\mathrm{cyc}}$ with fixed isotropic erased readout $U_3^\dagger$, or by preparing $\cE_{\mathrm{worst}}$, where re-optimizing the erased readout via Eq.~\eqref{smeq:worst-reopt-mse} lowers its crossing from $1/\sqrt{3}\approx 0.58$ to $1/2$ (Table~\ref{tab:rhostar-ensembles}). Similarly, comparing the symmetrized shared-roof minimizer of $\rho_{1/2}$ against arbitrary decompositions of $\rho_{-2/5}$ at $\eta=0.85$ tests the reversed ordering $R_{-2/5}(0.85)<4.98<5<5.04<R_{1/2}(0.85)$. In all cases, local outcome probabilities and first derivatives are calibrated independently at $\bm{\theta}_0$, and measured locally unbiased risks are compared against calculated collective benchmarks (the universal quantifier over all decompositions follows from Secs.~\ref{sec:s6}.3 and \ref{sec:s7}.1).
 \item \emph{Lossy multiphoton quantum phase imaging.} In the $K$-photon mode-occupied architecture of Humphreys \emph{et al.} \cite{Humphreys2013}, encoding each logical path $\ket{j}$ into $\ket{K_j}$ (all $K\geq 1$ photons in mode $j$) yields photon-number generator $K P_j$ inside the lossless logical subspace $\operatorname{span}\{\ket{K_1},\ldots,\ket{K_d}\}$. Under independent uniform vacuum loss channels of intensity transmissivity $\tau\in(0,1]$ \cite{Escher2011,YueZhangFan2014}, the system-environment isometry acts as
 \begin{equation}
  \ket{K_j}\ket{0}_{\mathrm{env}}
  \longmapsto\sum_{\ell=0}^K\sqrt{\binom{K}{\ell}\tau^{K-\ell}(1-\tau)^\ell}\,
  \ket{(K-\ell)_j}\ket{\ell_j}_{\mathrm{env}},
  \label{smeq:loss-isometry}
 \end{equation}
 where $\ket{0_j}$ denotes the common vacuum. Whenever $\ell>0$, the lost-photon environment states $\ket{\ell_j}_{\mathrm{env}}$ distinguish the occupied arms, erasing inter-arm coherence after tracing out the environment and contributing zero local phase derivative. Only the orthogonal all-survive sector ($\ell=0$) retains phase sensitivity, occurring with parameter- and label-independent probability $\tau^K$. By direct-sum additivity of the QFIM, per probe emission we obtain
 \begin{equation}
  \Fmat_{\mathrm{out}}=\tau^K K^2\Fmat,
  \qquad
  \Fmat_{\cE,\mathrm{out}}=\tau^K K^2\Fmat_{\cE},
  \qquad
  \min_{\cE}\Tr\bigl(\Fmat_{\cE,\mathrm{out}}-\Fmat_{\mathrm{out}}\bigr)=4\tau^K K^2\Delta_{\cP}(\rho),
  \label{smeq:loss-scaling}
 \end{equation}
 where minimization is over pure decompositions of the logical \emph{input} state (as distinct from the convex-roof gap over all pure decompositions of the full lossy output density matrix). Assuming total photon-number-resolving detection and coherent logical projective readouts on the lossless subspace (an additional physical requirement for $K>1$), both retained and erased CFIMs rescale by $\tau^K K^2$ (or $K^2$ conditioned on lossless postselection), leaving $\eta_{\mathrm{best}}$ invariant.
 \item \emph{Distributed quantum sensing networks.} In an $N$-node sensor network with one excitation shared across nodes $\{\ket{10\cdots 0},\ldots,\ket{0\cdots 01}\}$ \cite{Proctor2018}, let $\bm{\omega}$ denote the node frequencies and $\bm{\varphi}=t_0\bm{\omega}$ the phases accumulated over interrogation time $t_0>0$. In relative-frequency coordinates $\bm{\Omega}\equiv\Xi\bm{\omega}$, the relative-phase vector of Sec.~\ref{sec:s1}.1 is $\bm{\theta}=\Xi\bm{\varphi}=t_0\bm{\Omega}$, so $\Fmat_{\bm{\Omega}}=t_0^2\Fmat_{\bm{\theta}}$ and variances rescale as $t_0^{-2}$. Estimating all $N-1$ independent relative frequencies ($\bm{W}\succ 0$, connected $\cG(\rho,\cP)$) invokes Theorem~1 of the Main Text under global readouts across nodes (LOCC-constrained readouts require separate analysis). By contrast, when targeting a single linear frequency gradient $g=\bm{a}^{\mathsf T}\bm{\Omega}=\bm{a}^{\mathsf T}\bm{\theta}/t_0$ in the presence of $N-2$ unknown nuisance frequency combinations \cite{SuzukiYangHayashi2020}, Eq.~\eqref{smeq:nuisance-zero-loss} guarantees a pure decomposition along $\bm{u}_{\bm{a}}=\Fmat_{\bm{\Omega}}^{-1}\bm{a}$ with zero improvement in the target variance.
\end{enumerate}

\bibliography{Refs}